\documentclass[aps,prx,twocolumn,superscriptaddress,floatfix,10pt,nofootinbib]{revtex4-2}
\usepackage{silence}
\usepackage{amsmath,amssymb,amsthm}
\usepackage{graphicx}
\usepackage{dcolumn}          
\usepackage{bm}               
\usepackage{xcolor}
\usepackage{bbm}              
\usepackage{physics}          
\usepackage{booktabs}         
\usepackage{microtype}        
\usepackage{stmaryrd}
\usepackage{algpseudocode}
\usepackage{hyperref}
\usepackage[capitalise]{cleveref}
\usepackage{enumerate}
\usepackage{caption}
\DeclareCaptionJustification{fulljustified}{\leftskip=0pt\rightskip=0pt\parfillskip=0pt plus 1fil}
\usepackage{subcaption}
\usepackage[mathscr]{eucal}
\usepackage{multirow}
\usepackage{mathtools}
\usepackage{centernot}
\usepackage[normalem]{ulem} 
\usepackage{tikz}
\usetikzlibrary{quantikz2}
\usetikzlibrary{tikzmark, decorations.pathreplacing, calligraphy}
\usepackage[ruled]{algorithm2e}
\usepackage{mathrsfs}

\newcommand{\cfault}[1]{\tikz[baseline=-0.6ex]\node[draw=black,dashed,fill=red!20,rounded corners,inner sep=1.5pt]{$#1$};}
\usetikzlibrary{decorations.markings}
\newcommand{\ck}[2]{#2#1}
\newcommand{\pc}[3]{#2#1{.}#3}
\newcommand{\qb}[2]{#2#1}

\newtheorem{theorem}{Theorem}
\newtheorem{lemma}[theorem]{Lemma}
\newtheorem{corollary}[theorem]{Corollary}
\newtheorem{proposition}[theorem]{Proposition}
\newtheorem{definition}{Definition}
\newtheorem{remark}{Remark}

\newtheorem{observation}[theorem]{Observation}

\crefname{observation}{Observation}{Observations}
\Crefname{observation}{Observation}{Observations}
\newenvironment{restatement}[1]
{\begin{trivlist}\item[\hskip\labelsep\bfseries\Cref{#1}.]\itshape}
{\end{trivlist}}

\newcommand{\F}{\mathbb{F}}
\newcommand{\Z}{\mathbb{Z}}

\newcommand{\supp}[1]{\mathrm{supp}{#1}}

\DeclareMathOperator{\wt}{wt}
\DeclareMathOperator{\wtrow}{wt_{row}}
\DeclareMathOperator{\wtcol}{wt_{col}}
\DeclareMathOperator{\Span}{span\,}
\DeclareMathOperator{\cutop}{cut}
\DeclareMathOperator{\copyop}{copy}
\newcommand{\defeq}{\coloneqq}
\newcommand{\Rinf}{\mathcal{R}_\infty}
\newcommand{\card}[1]{\#\,#1}

\newcommand{\todo}[1]{{\color{red}\bfseries[TODO: #1]}}

\begin{document}

\title{Performing fault-tolerant logical measurements with little to no qubit overhead via dissection}

\author{Keller Blackwell}
\affiliation{IBM Quantum}

\author{Parsa Bonderson}
\affiliation{IBM Quantum}

\author{Andrew W.\ Cross}
\affiliation{IBM Quantum}

\author{Bence Het\'{e}nyi}
\affiliation{IBM Quantum}

\author{Ryan~V.~Mishmash}
\affiliation{IBM Quantum}

\author{Balint Pato}
\affiliation{IBM Quantum}

\author{Emily Pritchett}
\affiliation{IBM Quantum}

\author{Theodore J.\ Yoder}
\email{ted.yoder@ibm.com}
\affiliation{IBM Quantum}

\date{\today}

\begin{abstract}
We explore an extended design space for quantum code surgery in which a target logical Pauli operator is measured by dissecting it into a product of low-weight section checks. We find explicit examples where the right dissection needs no auxiliary qubits whatsoever to guarantee a phenomenological fault-distance of surgery equal to that of memory. When combined with the mid-cycle or morphing method for check measurements, no additional qubits are introduced for measuring the sections either, leaving the qubit count required for logical Pauli measurements exactly equal to that required for memory. This broader design space of quantum code surgery includes minimally-invasive surgery in which no checks other than those of the memory and the sections need to be measured, naturally keeping check weight low and favoring fixed-connectivity architectures. We combine surgery with a custom morphing circuit scheduling framework to optimize logical measurement circuits for codes in the bivariate bicycle code family that we benchmark using Pauli circuit noise simulation. This scheduling framework can also be used to mitigate the effect of defective components. Finally, we explore some of the many tradeoffs that exist in general dissection-based surgery with examples, including how many auxiliary qubits to use, whether to perform invasive or minimally-invasive surgery, and time-overhead versus logical error rate.
\end{abstract}

\maketitle

\section{Introduction}
\label{sec:intro}


Far beyond its original proposal for surface codes \cite{horsman2012surface}, quantum code surgery has developed \cite{cohen2022low,cowtan2024css,cross2024improved,williamson2026low,ide2025fault,swaroop2026universal} into a foundational pillar of computing in fault-tolerant architectures based on high-rate quantum low-density parity check (qLDPC) stabilizer codes, e.g.~Refs.~\cite{he2025extractors,yoder2025tour,cain2026shor,webster2026pinnacle_a,lu2026modular,higgott2026low,maskara2026efficient}. At its heart, surgery is a code-altering or code-switching \cite{vuillot2019code} procedure with the goal being to fault-tolerantly measure one or more target logical Pauli operators of a qLDPC base code. Switching from the base code to a so-called deformed code achieves the goal if the target operators lie in the stabilizer group of the deformed code. Pauli measurements via surgery and magic state production with suitable factories are sufficient for universal fault-tolerant quantum computation \cite{bravyi2016trading}. Moreover, we note surgery can be generalized to handle magic state production as well \cite{hetenyi2026constant,chang2026magic}.

Part of surgery's success is undoubtedly due to its general flexibility -- in principle, just a qLDPC base code and a suitable configuration of auxiliary qubits is needed to perform any logical Pauli measurement \cite{he2025extractors}. The size of the auxiliary system is also guaranteed to be not much more than the base code \cite{yuan2026parsimonious}, and structure and symmetry may be utilized to reduce the size below the general theoretical guarantees, e.g.~Refs.~\cite{cross2024improved,blue2026full,webster2026pinnacle_b}. 

In parallel to the development of surgery, prior work has improved syndrome extraction circuits for stabilizer codes using a novel mid-cycle-out \cite{mcewen2023relaxing} or \emph{morphing} \cite{vasmer2022morphing,shaw2025lowering} design framework, generalizing traditional methods of ancilla-based syndrome extraction, which in contrast may be referred to as an end-cycle-out or \emph{static} design. In the morphing perspective, a mid-cycle code, defined on all qubits in the system, becomes the central object. Measuring mid-cycle stabilizers can be done by applying Clifford circuits to contract them onto single qubits. With only some contracted and measured together, the logical information remains protected by an end-cycle code, whose stabilizers are morphed versions of unmeasured mid-cycle stabilizers. Moreover, automated compiling tools based on integer linear programs (ILPs) can construct morphing circuits even in codes lacking symmetry, such as those resulting from qubit and coupler defects \cite{wolanski2025automated,anker2025optimized}.

Our results here span surgery, morphing, and their combination. Broadening surgery's design space, we allow the deformed code to be a subsystem stabilizer code and do not a priori assume any auxiliary qubits. If there are auxiliary qubits, they begin in a stabilizer state that is incorporated into the definition of the base code. Operating on this base code, we \emph{dissect} the target logical into a product of low-weight \emph{section} checks. For example, in a \emph{minimally-invasive} surgery, the deformed code's checks are just the base code's stabilizers and the section checks.

\begin{figure*}[t!]
    \centering
    \begin{subfigure}[b]{0.30\textwidth}
        \includegraphics[width=\textwidth]{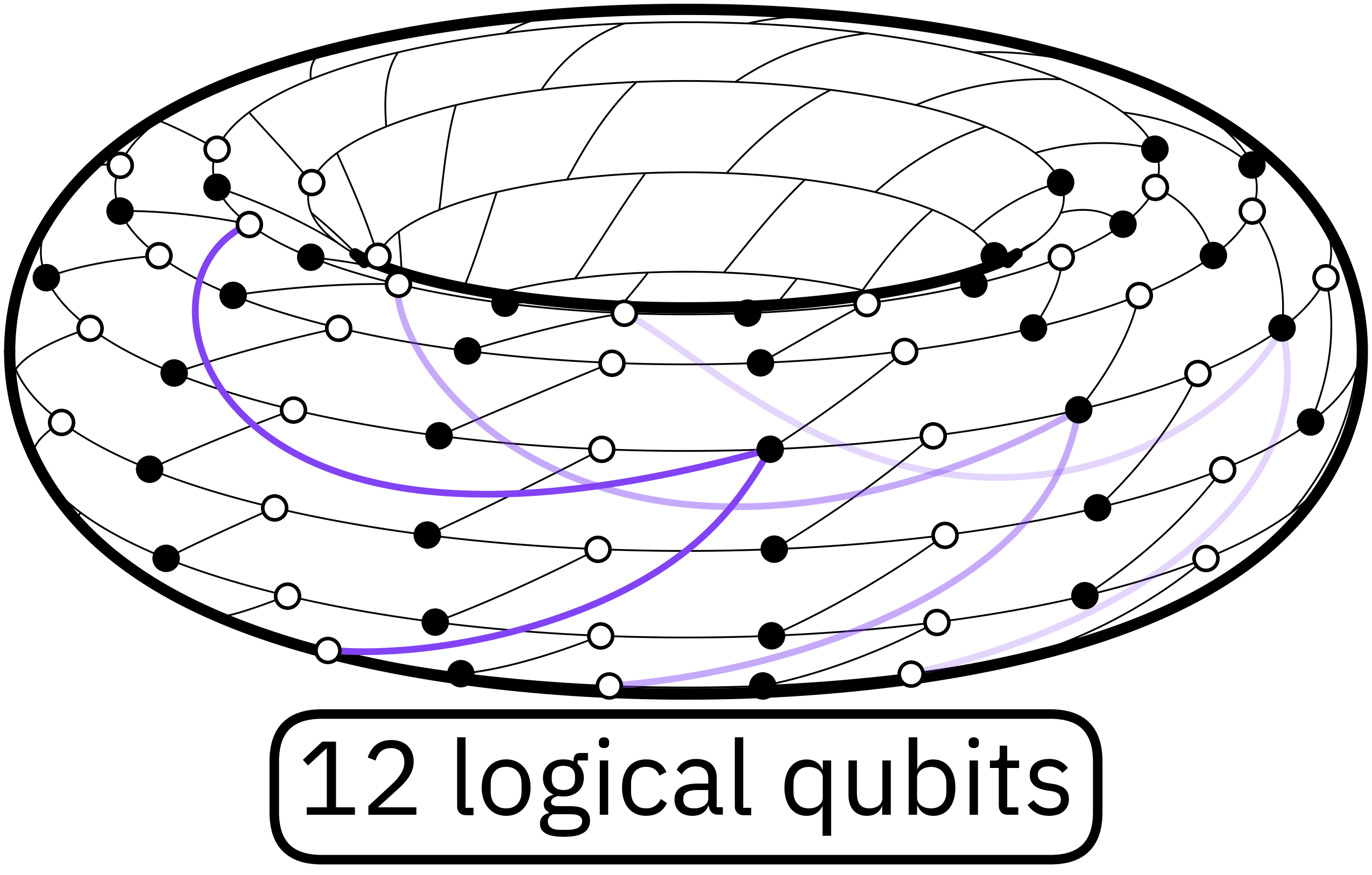}
        \vspace{10pt}
        \caption{\small BB code memory using morphing}
        \label{fig:summary_parta}
    \end{subfigure}
    \hspace{15pt}
    \vspace{15pt}
    \begin{subfigure}[b]{0.44\textwidth}
        \includegraphics[width=\textwidth]{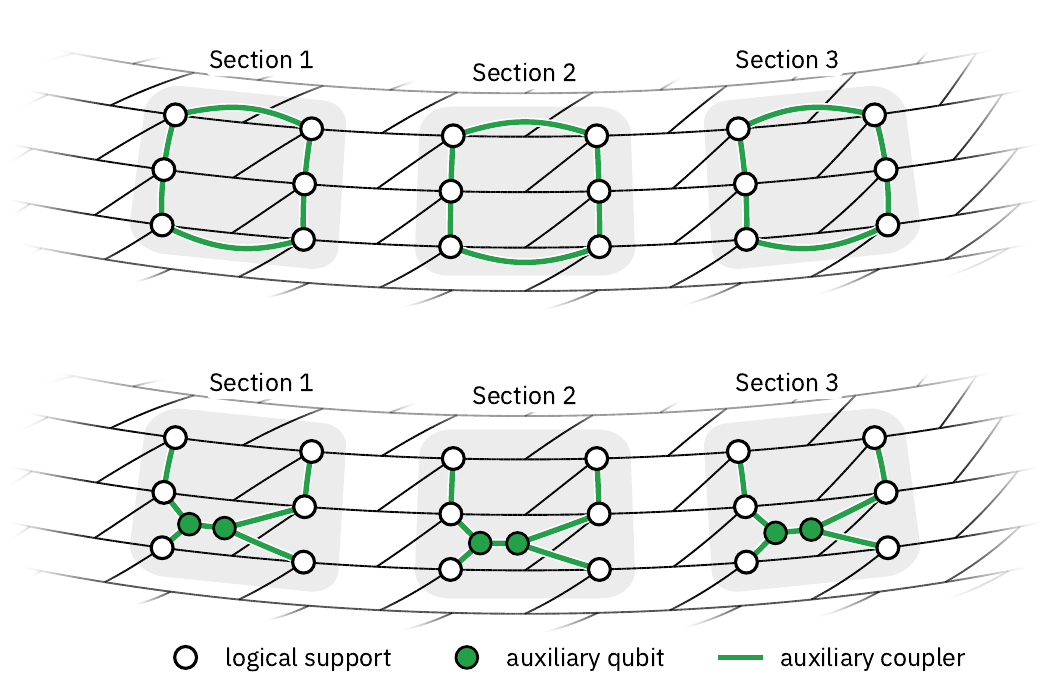}
        \caption{\small Dissecting a logical without or with auxiliary qubits}
        \label{fig:summary_partb}
    \end{subfigure}
    \hspace{5pt}
    \vspace{15pt}
    \begin{subfigure}[b]{0.8\textwidth}
        \includegraphics[width=\textwidth]{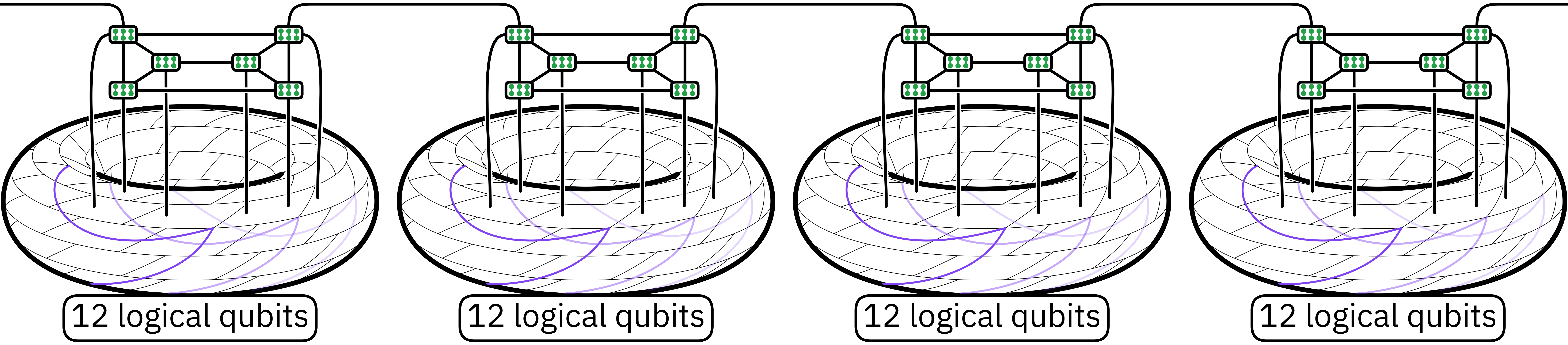}
        \caption{\small Several BB code computational modules linked together to make a fault-tolerant quantum computer}
        \label{fig:summary_partc}
    \end{subfigure}
    \caption{(a) A bivariate bicycle (BB) memory implemented with morphing and qubits of degree 5. Two long-range couplers are drawn in purple on the surface of the torus. (b) A logical operator of the code can be measured by dissecting it into low-weight section operators and measuring each of those -- the foundational idea of quantum code surgery \cite{horsman2012surface,cohen2022low}. With morphing, this measurement need not use auxiliary qubits, though some can be introduced for practical reasons, such as lowering qubit degree in fixed-connectivity architectures. (c) When equipped with dissection gadgets to access all logical qubits via code automorphisms, each BB code becomes a computational module in a fault-tolerant quantum computer.}
    \label{fig:summary}
\end{figure*}

We then generalize automated morphing compiling tools to handle codes that are not Calderbank-Shor-Steane (CSS) \cite{Calderbank1996, Steane1996} and which include surgery-specific details, like the code-switching interface and time distance. The base and deformed codes are placed at the mid-cycle, and we compile explicit morphing circuits for surgery on bivariate bicycle (BB) codes \cite{bravyi2024high}, some of which require no more qubits than a morphing memory circuit. These surgeries achieve similar or better logical error rates than previous constructions for BB codes \cite{yoder2025tour}, and optimizations can even achieve the same circuit distance as morphing memory. Automated compiling also allows us to mitigate defective components in our surgery procedures.

To outline the paper in greater detail, we proceed by describing our main results, divided into theory and constructions plus simulations. See also \cref{fig:summary} for a high-level view of the constructions. Following the results summary, \cref{sec:background} provides some necessary background in quantum error correction (QEC), surgery, and morphing circuits.

\smallskip
\noindent {\bf Theory results.}
\begin{enumerate}
\item {\bf Dissection.} (\cref{sec:background:surgery}) We provide a simplified presentation of quantum code surgery based entirely on the unifying principle of measuring a high-weight operator by breaking it into low-weight pieces and measuring those instead. We call this a \emph{dissection} of the operator.\footnote{Existing terms in the literature certainly could be used to describe this principle also, though not without risk of confusion -- ``weight reduction" is linked to measuring stabilizers \cite{hastings2021quantum} and ``gauging" to methods that always introduce auxiliary qubits \cite{williamson2026low}.}

Informally, a dissection of a Pauli operator $L_1$ is a set of Pauli operators, or \emph{sections}, $V=\{V_1,V_2,\dots,V_h\}$ whose product is $L_1$.\footnote{Prior work would call these vertex checks \cite{williamson2026low}.} 
Starting from a stabilizer base code with stabilizer generators $S$, measuring $L_1$ begins by generating a deformed code from $V$ and some subset of stabilizers $\tilde{S}\subseteq\langle S\rangle$. The deformed code is generally a subsystem code, but crucially it possesses $L_1$ as one of its stabilizers. Performing syndrome extraction in the deformed code measures $L_1$, and doing so a sufficient number of times will measure it reliably. We return to the base stabilizer code by performing its syndrome extraction without including $V$. As formulated here, surgery can be implemented with either static or morphing circuits. 

\item {\bf Fault-distance of surgery.} (\cref{sec:dissection:fault_distance}) Fault tolerance is dependent on how the dissection $V$ is chosen. This is familiar to prior surgery literature, though some may have implicitly assumed static circuits. With both static and reset-less morphing syndrome circuits, we show the fault-distance in a phenomenological noise model is related to properties at the interface between base and deformed codes \cite{vuillot2019code} and the amount of time spent in the deformed code. We also find that surgery implemented with morphing circuits using resets has the same time overhead as surgery implemented with static circuits using resets.

\item {\bf Minimally-invasive surgery and a threshold.} (\cref{sec:dissection:threshold}) Surgery is \emph{minimally-invasive} when the deformed code measures only the base stabilizers and the section checks. Jointly, the base stabilizers and section checks may be viewed as gauge checks of a subsystem code; however, such a code need not be qLDPC, so it is not immediate that an asymptotic threshold exists for a family of these surgery protocols, even when the fault distance grows. 
Nevertheless, we can prove a threshold for minimally-invasive surgery by carefully choosing a syndrome measurement schedule, similar to how the Bacon-Shor code can be endowed with a threshold \cite{gidney2023less}. This requires
a basis of \emph{persistent} stabilizers residing in the center of the gauge group in terms
of sparse products of base stabilizers; we can always provide such a basis by introducing auxiliaries as necessary \cite{williamson2026low,yuan2026parsimonious}.
This structure is familiar to a standard technique in surgery, 
where it is often interpreted as a \emph{sparse cycle basis}
of a hypergraph \cite{cross2024improved,ide2025fault,williamson2026low}. 

\item {\bf Scalable, auxiliary-free, minimally-invasive surgery.} (\cref{sec:dissection:scaling_family}) We show that there is a family of BB codes, including the gross and two-gross codes, and logical bases for these codes that can be dissected into constant-weight sections with growing fault distance; moreover, we will construct an explicit sparse basis of the aforementioned persistent stabilizers. These properties then activate the prior result, establishing that this family of surgeries on BB codes has an asymptotic threshold --- all while using no additional qubits beyond those already used for fault-tolerant memory.
\end{enumerate}

\smallskip
\noindent {\bf Constructions and simulations.}
\begin{enumerate}
\item {\bf Automated circuit scheduling.} (\cref{sec:fatcat}) Morphing syndrome extraction circuits can be constructed based on solving satisfiability problems or integer linear programming (ILPs); these have been used in prior literature to route around defects \cite{wolanski2025automated,anker2025optimized}. Here, we expand upon this idea to cover morphing circuit scheduling for the variety of deformed codes encountered when measuring many different logical operators. All following simulations use morphing circuits constructed with an ILP-based scheduling framework, which proposes novel constraints and optimization targets to improve surgery performance.

\item {\bf The design space for dissection.} (\cref{sec:simulations}) The dissection perspective enlarges the design space of surgery, introducing auxiliary-free surgery, minimally-invasive surgery; and a more standard invasive surgery in which the deformed code is a subspace code. One may also vary the number of syndrome extractions in the deformed code. We explore these options for measuring a weight-18 logical operator on the two-gross code at the mid-cycle. \cref{sec:circuit_distances} comments on circuit distance and maximization of it.

\item {\bf BB code scaling.} (\cref{sec:auxfree}) We also simulate auxiliary-free surgery using the gross code and a three-gross code at the mid-cycle, the latter demonstrating scaling potential. We remark that the three-gross mid-cycle code uses 432 qubits to achieve certifiable circuit distance of 18 for memory, which is 25\% fewer qubits than prior 576-qubit constructions that put the two-gross code at the end-cycle \cite{bravyi2024high,yoder2025tour}.\footnote{We note those prior constructions actually had circuit distance 16, below the code distance of 18 \cite{carroll2026private,crocker2026private,cheng2026certifying}. A slightly longer, distance-18 circuit for the end-cycle two-gross code is given in Ref.~\cite{cheng2026certifying}.}

\item {\bf Clifford-complete construction.} (\cref{sec:lpu_modes}) We design fixed-connectivity surgery gadgets via dissection for the two-gross mid-cycle that are sufficient to implement the entire Clifford group on 11 of 12 logical qubits. To do this while keeping the degree of connectivity of each qubit 7 or less, we use 36 total auxiliary qubits. Circuit-noise simulations indicate performance similar or better than existing BB code constructions \cite{yoder2025tour} while using significantly fewer auxiliaries.

\item {\bf Defective components.} (\cref{sec:defects}) Finally, we introduce defective components (defects) into auxiliary-free surgery, both on and off the target logical operator. Our methods can schedule circuits for these cases as well and we find performance is barely degraded.
\end{enumerate}

\section{Outlook}

\begin{table*}
    \centering
    \includegraphics[width=0.99\textwidth, keepaspectratio]{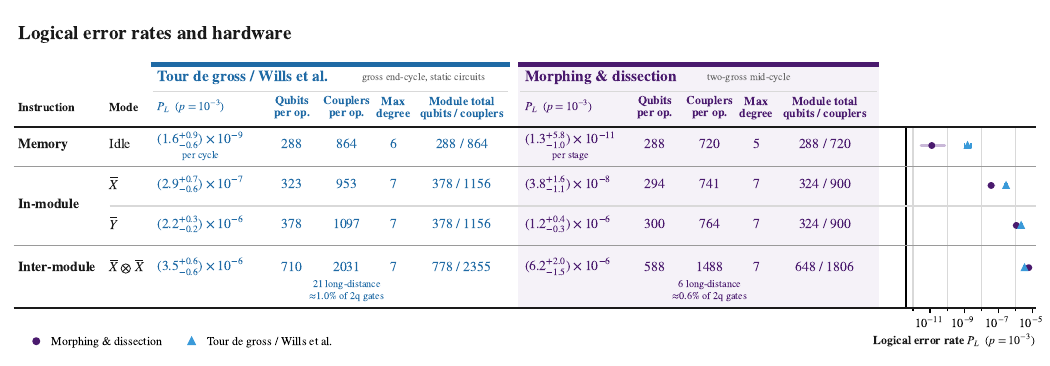}
    \vspace{-30pt}
    \caption{}
    \label{fig:TdGvDissection}
\end{table*}

Here we present a methodology to design and implement low-overhead logical measurements on qubits encoded in high-rate qLDPC codes.
Our goal is practical fault-tolerant quantum computing at scale, with designs that can be tested on hardware built in the near term~\cite{roadmap}.
Modular architectures make this possible, and modularity brings further benefits: chips of a manageable size are interchangeable, the fabrication process can be iterated quickly with little design variation, and producing many identical chips helps manage system yield.

With a limited number of qubits on each solid-state chip, modularity opens a rich design trade-space for quantum error correction codes and logical gate performance.
We do not impose a hard upper limit on qubits per module, but note that superconducting chips with $\sim$1000 physical qubits have been fabricated, with larger devices planned~\cite{roadmap}.
Within a module, qLDPC codes offer substantial coding benefits provided long-range couplers. Here, those same couplers give us the freedom to design performant dissection gadgets for surgery. In general, increasing the number of physical qubits within a code family increases the length of the couplers needed, and longer couplers require considerable hardware innovation.
With this in mind, we target modules of roughly 300 qubits.
The two-gross mid-cycle memory uses 288 qubits, and our Clifford-complete dissection block adds 36 auxiliary qubits, for 324 in total.
Dissection therefore implements and improves logical Clifford operations at a 12.5\% qubit overhead over memory, compared with the 31\% added by the logical processing unit of Ref.~\cite{yoder2025tour}.

Beyond longer couplers, high-performing qLDPC codes place other demands on hardware.
Higher qubit connectivity generally enables better codes and shallower gate circuits but is more challenging to realize in hardware.
Morphing circuits relax this constraint, reducing the qubit degree of gross-code memory from six to five and the number of memory couplers from 864 to 720 \cite{shaw2025lowering}.
That leaves room to improve logical performance within a maximum qubit degree of seven, the design constraint we impose throughout this work.
The Loon processor released by IBM in 2026 demonstrated a median two-qubit gate error of 0.3\%, comparable to planar devices of degree two to four, over longer on-chip ``c-couplers'' and with qubits of degree six~\cite{pathtostarling}.
These results promise that the logical gates studied here can be implemented on hardware in the near future.

A modular architecture requires entanglement between modules, which superconducting platforms provide through inter-module ``l-couplers''~\cite{heya2025randomized,sundaresan2026meter}.
An average two-qubit error rate of 1\% (minimum 0.7\%) has recently been demonstrated across l-couplers connecting qubits in different dilution refrigerators~\cite{sundaresan2026meter}.
This is an important benchmark for large-scale quantum computing at low temperature.
We expect l-coupler performance to keep improving, but gates over shorter distances will likely remain more accurate.
This motivates our use of high-rate codes: we accept longer on-chip c-couplers and higher qubit degree in exchange for fewer operations that must use an l-coupler.
Dissection supports this trade-off directly.
Our inter-module $\overline{X}\otimes\overline{X}$ measurement uses 6 long-distance couplers, which carry $\approx$0.6\% of its two-qubit gates, compared with 21 couplers carrying $\approx$1.0\% in Ref.~\cite{yoder2025tour}.
Focused as they are on in-module operations, our simulations here assume uniform circuit noise; modeling l-couplers with higher error rates than on-chip couplers is an important next step.

\Cref{fig:TdGvDissection} summarizes the logical error rates and hardware requirements of the dissection gadgets developed in this paper, alongside the measurements of Refs.~\cite{yoder2025tour,wills2026concatenating} and morphing memory~\cite{shaw2026optimisingquantumerrorcorrection}.
At $p = 10^{-3}$, dissection lowers the logical error rate of in-module $\overline{X}$ and $\overline{Y}$ measurements by roughly $7.6\times$ and $2\times$ respectively, and the inter-module $\overline{X} \otimes\overline{X}$ measurement performs comparably ($5.4\times10^{-6}$ versus $3.5\times10^{-6}$).
It does so with fewer qubits and couplers per operation than that of Refs.~\cite{yoder2025tour,williamson2026low}.

Several directions remain open, and the logical error rates presented here can likely be improved by further circuit optimization and decoder development.
We hope the design principles described here lead the community to solve research questions with potential to accelerate progress toward large-scale fault-tolerant quantum computing.

\newpage
\tableofcontents
\newpage

\section{Background}
\label{sec:background}

\subsection{Codes, circuits, and noise}
\label{sec:background:codes_and_circuits}

\smallskip
\noindent{\bf Codes.} We work within the $n$-qubit Pauli group $\mathcal{P}$ and employ both stabilizer subspace codes and stabilizer subsystem codes. Subspace codes are defined by a commuting set of \emph{stabilizers} $S=\{S_1,S_2,\dots,S_a\}\subseteq\mathcal{P}$. Subsystem codes are defined by a set of checks $G=\{G_1,G_2,\dots,G_b\}\subseteq\mathcal{P}$ known as \emph{gauge operators}. Such checks need not commute; nonetheless, the \emph{gauge group} $\mathcal{G}=\langle G\rangle$ has a center $\mathcal{Z}(\mathcal{G})$ whose elements commute with all gauge operators and act as stabilizers for the subsystem code. Subsystem codes strictly generalize subspace codes: a subspace code with stabilizers $S$ is a subsystem code with stabilizers $G=S$ and center $\mathcal{Z}(G)=\mathcal{Z}(S)=\langle S\rangle$. \footnote{For a set of Paulis $F$, we write $\mathcal{Z}(F)$ and $\mathcal{C}(F)$ for the center and centralizer of the group generated by $F$.}

We express checks as a set $G$ because we treat them as a privileged basis, and our circuits are designed to directly measure elements of $G$. Because $G$ can be overcomplete, this imposition holds without loss of generality.

The centralizer of the gauge group $\mathcal{G}$ is written $\mathcal{C}(\mathcal{G}) \subseteq \mathcal{P}$. Intuitively, the centralizer is generated by the center $\mathcal{Z}(\mathcal{G})$ and a logical basis $L\subseteq\mathcal{P}$ of $2k$ operators, where $k=n-(\dim\mathcal{Z}(\mathcal{G})+\dim\mathcal{G})/2$ is the number of logical qubits. For any set of Paulis $F\subseteq\mathcal{P}$, its minimum weight is $\min\wt(F):=\min_{F_i\in F}\mathrm{wt}(F_i)$. The distance of subsystem stabilizer code $\mathcal{G}$ is defined $d(\mathcal{G}):=\min\wt(\mathcal{C}(\mathcal{Z}(\mathcal{G}))\setminus\mathcal{G})$, where elements of the set $\mathcal{C}(\mathcal{Z}(\mathcal{G}))\setminus\mathcal{G}$ are commonly called \emph{dressed logicals}.

\smallskip
\noindent{\bf Bivariate bicycle codes.} Our working examples are BB codes, particularly those belonging to the gross code family~\cite{Chen2025}, which includes the $\llbracket144,12,12\rrbracket$ gross code and the $\llbracket288,12,18\rrbracket$ two-gross code \cite{bravyi2024high,yoder2025tour}.
For all $a,b\in\Z^+$ satisfying $127\nmid\gcd(a,b)$, let $\ell=6a$, $m=6b$;
and define 
\begin{equation}
 \mathcal{M}_{\ell,m}
 =\left\lbrace x^iy^j: (i,j) \in \mathbb{Z}_{\ell\times m} \right\rbrace.
\end{equation}
Data qubits are indexed by $g\in \mathcal{M}_{\ell,m}$ and a 
designation of ``left'' or ``right'', 
yielding block length $N=2\ell m$. 
Denoting
\begin{equation}
\mathcal{R}_{\ell,m}=\F_2[x,y]/(x^\ell+1,y^m+1),
\end{equation}
a set of data qubits is therefore specified by
$(P,Q)\in \mathcal{R}_{\ell,m}^2$ or, equivalently, $PL+QR$ with dummy variables $L$ and $R$ in the polynomials representing qubit types. We write
$X(PL+QR)$ and $Z(PL+QR)$ for the $X$ and $Z$-type operators 
supported on $P,Q$ in the left, right data qubits, respectively.
Define the \emph{gross polynomials}
\begin{equation}
 A=1+y+x^3y^{-1},\qquad B=1+x+x^{-1}y^{-3}.
\end{equation}
For each $g\in \mathcal{M}_{\ell,m}$, the canonical stabilizer generators are defined by
\begin{eqnarray}
    \begin{aligned}
     gX&:=X(AgL+BgR),\\ 
     gZ&:=Z(B^{-1} gL+A^{-1} gR),
     \end{aligned}
 \label{eq:2BGA_stabilizers}
\end{eqnarray}
where a power of $-1$ inverts each monomial in the polynomial termwise.
One easily verifies these generate a commutative
Pauli subgroup $S$ defining a specific member, denoted $\mathscr{G}_{a,b}$, of the gross code family.
We show the following parameters of gross codes; we believe the lower bound on the distance to be new.
\begin{theorem}\label{thm:gross-parameters}
$\mathscr{G}_{a,b}$ is a $[[N,k,d]]$ CSS code, where
\begin{equation}
 N=2\ell m=72ab,\qquad k=12,\qquad d\geq\frac23\min(\ell,m).
\end{equation}
In particular, for $\ell=m$ we have $d = \Omega(\sqrt{N})$.
\end{theorem}
\noindent See \cref{app:gross-distance} for the proof.

\smallskip
\noindent{\bf Fault-tolerant circuits.} We analyze fault-tolerance of our protocols in the standard stabilizer circuit picture in spacetime \cite{gottesman1998heisenberg,AaronsonGottesman2004sim} 
with the majority of our terminology matching \texttt{stim} detector error models \cite{Gidney2021stim}; we recap this framework briefly.
Stabilizer circuits are built from Clifford gates plus measurements and resets in Pauli bases. A measurement outputs a classical bit, i.e.~an element of $\mathbb{F}_2$. 
Assuming the maximally-mixed state as input to a stabilizer circuit, a set of measurements is said to be \emph{deterministic} if their sum is always the same upon repeated circuit runs in the absence of noise. 
Some deterministic sets of measurements are categorized as {\it observables} and represent quantities we would like to protect from noise. The remaining deterministic sets are called {\it detectors} and are used to detect faults.

Noise is represented as a set of {\it basic faults}, which are Paulis that occur stochastically and independently in the circuit. Both detectors and observables can {\it flip} away from their deterministic values when there are faults. Flipped detectors are passed to a decoder, which typically proposes a physical correction, a guess at what set of basic faults occurred. To declare success, the correction should both (1) agree with the observed flipped detectors and (2) agree with the flipped logicals. 

\begin{definition}[FT terminology]\label{def:ft_terminology}
We collect some additional terminology.
\begin{itemize}
 \item A set of basic faults is said to be {\it undetected} if it does not flip any detector. 

 \item A {\it spacetime stabilizer} is an undetected set of basic faults that also does not flip any observable.

 \item A {\it logical fault} is an undetected set of basic faults that does flip at least one observable.

 \item The {\it fault distance} is the minimum number of basic faults comprising a logical fault.
\end{itemize}
\end{definition}

\smallskip
\noindent{\bf Circuit construction.} It is common in QEC to talk about a syndrome extraction circuit, perhaps without ever defining it, or defining it through a specific example, like the common ``bare-ancilla" syndrome extraction circuit for a single check. Here, we would like to be precise with what we mean and to abstract away the details of implementation, so that we may use a single term encompassing both static and morphing circuits. 
We therefore introduce the term \emph{sweep}; we give an intuitive definition here, defering its formal
counterpart to \cref{app:sweep}.
\begin{definition}[Sweep, informal]
For set of Paulis $G$, let $\mathsf{sweep}(G)$ be a stabilizer circuit which
\begin{enumerate}[(1)]
    \item Measures only operators from $G$ and emits those measurement values as classical bits.
    \item Performs those measurements in a time order that allows the eigenvalues of all elements of $\mathcal{Z}(G)$ on the input state to be determined.
\end{enumerate}
\end{definition}

\begin{figure*}[!ht]
    \begin{subfigure}[b]{0.6\textwidth}
        \includegraphics[width=\textwidth]{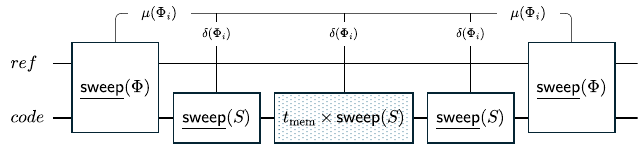}
        \caption{\small anatomy of a memory experiment}
        \label{fig:anatomy_of_memory}
    \end{subfigure}
    \vspace{2em}
    \begin{subfigure}[b]{0.9\textwidth} 
        \includegraphics[width=\textwidth]{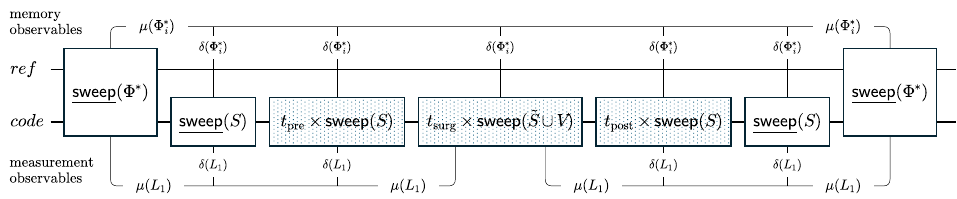}
        \caption{\small anatomy of a surgery experiment}
        \label{fig:anatomy_of_surgery}
    \end{subfigure}
    \caption{Anatomy of memory and surgery experiments using sweeps. Noisy sweeps are shaded, while noiseless sweeps are underlined. Sweeps that are repeated more than once are preceded by a multiplicative factor. By definition, a $\mathsf{sweep}(G)$ extracts the eigenvalue $\mu(P)$ of each center element $P\in\mathcal{Z}(G)$ and may impart a measurement-outcome-dependent sign $\delta(A)$ on elements of the centralizer $A\in\mathcal{C}(G)$. These eigenvalues are compared to define observables, drawn on the brackets connecting sweeps, and detectors, not shown (see \cref{app:sweep}). For bookkeeping in the surgery experiment, some observables are associated to the \emph{memory} (top bracket, running over all $\Phi^*_i\in \Phi^*$ except $L_1$) and some to the logical \emph{measurement} (bottom brackets). Measurement observable brackets terminate on a multi-sweep, but using the eigenvalue $\mu(L_1)$ from any one of them leads to equivalent definitions of the observables modulo detectors. See the text for definitions of the Paulis and Pauli sets in this diagram.}
    \label{fig:anatomy}
\end{figure*}

A memory circuit for a subspace stabilizer code with checks $S$ is drawn in terms of sweeps in \cref{fig:anatomy_of_memory}. Note the ideal sweeps placed at the start and end, which one may interpret as a literature-standard technique for modeling a decoding window. Also for modeling $X$ and $Z$ noise together, we introduce a reference system of $k$ physical noiseless qubits. These interact with the logical qubits of the code at the start and end of the circuit through noiseless, half-encoded Bell measurements. To define these, let the code's symplectic basis of logical Pauli operators be 
\begin{equation}
    L=\{L_1,\dots,L_k\}\cup\{L_1^\perp,\dots,L^\perp_k\},
\end{equation}
in which the only anticommuting pairs of operators are $L_i$ and $L_i^\perp$ for all $i$. Then, 
\begin{equation}
\Phi=\left\lbrace X^{\mathrm{ref}}_iL_i,\;Z^{\mathrm{ref}}_iL^\perp_i:i=1,2,\dots,k \right\rbrace.
\end{equation}

In \cref{app:sweep}, we formally define a sweep using Pauli flows so that it becomes a verifiable circuit ``chunk" \cite{gidney2024magic}. This allows us to describe detectors and observables resulting from static circuits and from morphing circuits in one formalism. Pauli flows also formalize the annotation seen in \cref{fig:anatomy_of_memory} -- the network of $\mu$ and $\delta$ terms expresses which measurement results emitted from which sweeps add to deterministic observables. Notably, if the $\delta$ terms are not $0$, which happens in morphing circuits that include resets for example, then observables are formed not just by comparing Bell measurements at the noiseless time boundaries, but by including noisy measurements from the bulk also.

\smallskip
\noindent{\bf Noise models.} There are two noise models we use in this paper.

\begin{itemize}
\item {\it Circuit noise of uniform strength $p$.} Assume sweeps are built from 1- and 2-qubit Clifford gates with Pauli basis measurements and resets. Follow gates (including idles) and measurements with depolarizing noise on their support of strength $p$. Follow resets with noise so that the ideal Pauli basis state after these operations is incorrect with probability $p$ (e.g.~an $X$ error with probability $p$ follows a $Z$-basis reset). Additionally, the classical outcome bit of any measurement is flipped with probability $p$. \footnote{There is no additional Pauli noise \emph{preceding} measurements (beyond what the preceding gates already create). When we use the circuit noise model, there are always resets following measurements, so noise preceding the measurement is indistinguishable from a measurement outcome fault.}

\item {\it Phenomenological noise of strength $p$.} Assume each $\mathsf{sweep}(G)$ is built from Pauli measurements that can directly measure elements of $G$. Upon entering a sweep, each qubit is hit with single-qubit depolarizing noise of strength $p$. The classical outcome bit of any measurement is also flipped with probability $p$.
\end{itemize}

Phenomenological noise is a subset of circuit noise meant to inform higher-level design principles. We use the phenomenological noise model exclusively for theoretical analysis, while circuit noise is used for all simulations. Distances under these noise models will be distinguished by appropriate subscripts, i.e.~$d_{\mathrm{circ}}$ or $d_{\mathrm{phenom}}$. When the sweep circuits are constant-depth (i.e.~not growing with code size), as they always are here, the gate layer at which phenomenological data qubit noise is inserted only changes $d_{\mathrm{phenom}}$ by constant factors. We choose the immediate start of the sweep for simplicity.

\emph{Time distance} $d_{\mathrm{time}}$ is an important metric for surgery. It is defined as the minimum number of measurement outcome faults (and only measurement outcome faults) that equate to a logical fault. In general sweeps (e.g.~those implemented with morphing), reset faults are not apparently equivalent to measurement faults, so we use the term \emph{extended time distance} $d_{\mathrm{extime}}$ to refer to the minimum number of measurement and reset faults (and no other faults) that equate to a logical fault.\footnote{For the sake of the definition of extended time distance, measurement faults include post measurement Pauli noise. However, this is irrelevant when considering the extended time distance metric, as measurements are always followed by resets.} The time distance metric is applied within phenomenological noise contexts, whereas the extended time distance is applied within circuit noise contexts.

\subsection{Surgery}
\label{sec:background:surgery}

The development of the surgery methods in this paper involved taking a step back and asking exactly what is necessary (and what is \emph{not}) for performing a logical Pauli measurement in a way that a reasonable person might still consider ``code surgery". Therefore, we now present background which has appeared previously, but do so in a manner which elucidates the entire design space. We will connect with prior work afterward.

\smallskip
\noindent{\bf Setting the stage.} We present a simple formulation of measuring a single target logical operator by surgery.
\begin{enumerate}[ 1.]
\item Start with a subspace stabilizer code, the \emph{base code} $\mathscr{Q}$, with a finite set of stabilizer generators $S=\{S_1,S_2,\dots,S_{m}\}$, possibly overcomplete. This code has a logical operator $L_1$ that we wish to measure.
\item Introduce a \emph{dissection} of logical $L_1$, which is a set of \emph{section} checks $V=\{V_1,V_2,\dots,V_h\}$ satisfying three conditions.
\begin{enumerate}[ a.]
\item The logical to be measured is a product of the section checks, $L_1=\prod_{i=1}^h V_i$.
\item No non-empty proper subset of the section checks multiplies to an element of $\mathcal{C}(S)$.
\item All section checks commute with one another.
\end{enumerate}
\item Define the \emph{interface} subsystem code with gauge group $\mathcal{G}=\langle S\cup V\rangle$. 
We define the \emph{persistent stabilizer group} as the products of elements of $S$ commuting with $V$; explicitly, for
some basis $C$ thereof, we have
\begin{equation}\label{eqn:persistent-stabilizer-definition}
    \langle C \rangle \coloneqq \langle S \rangle \cap \mathcal{C}\left( V \right).
\end{equation}
Moreover, from \cref{eqn:persistent-stabilizer-definition} and condition 2b above, it then follows that
\begin{equation}\label{eqn:gauge-group-center}
    \mathcal{Z}(\mathcal{G}) = \left\langle C \cup \left\lbrace L_1 \right\rbrace \right\rangle.
\end{equation}

\item Define a \emph{deformed} code with gauge group $\tilde{\mathcal{G}}=\langle \tilde S\cup V\rangle$ satisfying conditions
\begin{enumerate}[ a.]
\item The checks $\tilde S$ are base code stabilizers, $\tilde S\subseteq\langle S\rangle$.
\item The center of $\tilde{\mathcal{G}}$ contains the center of $\mathcal{G}$, $\mathcal{Z}(\mathcal{G})\le\mathcal{Z}(\tilde{\mathcal{G}})$. This implies the deformed code is a gauge-fixing of the interface code, as in~\cite{vuillot2019code}.
\end{enumerate}
\end{enumerate}

We remark that it is always possible to create a symplectic logical basis $L=\{L_1,\dots,L_k\}\cup\{L^\perp_1,\dots,L^\perp_k\}$ for the base code so that
\begin{equation}
\tilde L=\{L_2,\dots,L_k\}\cup\{L_2^\perp,\dots,L^\perp_k\}
\end{equation}
is a symplectic logical basis of the interface and deformed codes; e.g., see~\cite{cross2024improved}.

\smallskip
\noindent{\bf Spacetime protocol.} The surgery operation is composed of sweeps over the checks of both the base code and the deformed code. Perform, in order:
\begin{enumerate}[ A.]
\item $t_\mathrm{pre}$ sweeps over stabilizers $S$ of the base code;
\item $t_{\mathrm{surg}}$ sweeps over checks $\tilde S\cup V$ of the deformed code;
\item $t_\mathrm{post}$ sweeps over stabilizers $S$ of the base code.
\end{enumerate}
A depiction of this circuit, including noiseless sweeps at the time boundaries for modeling purposes, is provided in \cref{fig:anatomy_of_surgery}. There,
\begin{equation}
\Phi^*=\{X^{\mathrm{ref}}_iL_i,\;Z^{\mathrm{ref}}_iL^\perp_i:i>1\}\cup\{L_1\}
\end{equation}
is the set of half-encoded Bell operators for non-target logicals along with $L_1$, sans any support on the reference. 

At the logical-level, this procedure measures the logical $L_1$ with surrounding detector information to catch and correct errors. It performs the desired logical measurement because $L_1$ is in the center $\mathcal{Z}(\tilde{\mathcal{G}})$, or stabilizer group, of the deformed code. At this point, we are unconcerned with exactly how a sweep is constructed (e.g.~one ancilla per check, morphing, Steane, etc.), though such choices can affect the circuit distance. 

\smallskip
\noindent{\bf Surgery is flexible.} Given a code $\mathscr{Q}$ and logical $L_1$, there are many ways to 
measure $L_1$ within the formulation above. 
\begin{enumerate}[ I.]
\item Measuring any element of the logical coset $L_1\langle S\rangle$ will also measure $L_1$; which element should be chosen?
\item The formulation allows the introduction of auxiliary qubits comprising a separable stabilizer state that is part of the base code; how should this auxiliary state be chosen?
\item How should the dissection $V$ be chosen?
\item How should the set of deformed checks $\tilde S$ be chosen? We note two extremes.
\begin{enumerate}[ i.]
\item Subspace (standard) surgery \cite{cohen2022low,williamson2026low}: $\tilde S$ is chosen to generate only the subgroup of $S$ that commutes with $V$, so that the deformed code is a subspace code, $\tilde{\mathcal{G}}=\mathcal{Z}(\tilde{\mathcal{G}})$.
\item Minimally-invasive surgery:\footnote{Inspired by the ``circuit implementation" of gauging in Ref.~\cite{williamson2026low} and the Clifford-measurement procedure in Ref.~\cite{hetenyi2026constant}.} $\tilde S=S$, so that the base code's stabilizers are checks of the deformed code, and the deformed code equals the interface code, $\tilde{\mathcal{G}}=\mathcal{G}$.
\end{enumerate}
\end{enumerate}

\smallskip
\noindent{\bf Recovering standard surgery.} The formulation above covers standard single-target surgery -- as summarized in Ref.~\cite{he2025extractors}, Sec.~3, for example -- as a special case. Standard surgery begins with a stabilizer code with generators $S^*$ and introduces a set of auxiliary qubits, initialized in some separable state; e.g.,~all $\ket{0}$. In our formulation, this defines the base code as stabilized by $S=S^*\cup\{Z_{a_1},Z_{a_2},\dots\}$ with single-qubit $Z_{a_i}$ operators on all auxiliary qubits included as stabilizers.

Next, the support of a target logical $L_1$ is partitioned, with each part lying in a unique section check $V_i$ (often called a \emph{vertex} check in prior work). Each section check has additional support -- say, of $X$-type -- on auxiliary qubits. The auxiliary support is designed to cancel away completely in the product $\prod_{i=1}^hV_i=L_1$ and not in any product over a (non-empty) proper subset of sections.\footnote{For example, this can be arranged by putting auxiliary qubits on the edges of a graph, section checks on the vertices, and giving the section checks support on adjacent edges \cite{williamson2026low}.} 

So far, we've described a dissection satisfying conditions 2a-c above; 
the remaining choice is of stabilizers $\tilde{S}$ to create the deformed code. In standard surgery, $\tilde{S}$ commutes with $V$, so the deformed code is a subspace code, and separates into three kinds of checks -- (1) \emph{unbroken}: base checks that just happen to commute with every section as is; (2) \emph{deformed}: base checks that anticommute with some sections and so gain support on auxiliary qubits in such a way to remedy this; and (3) \emph{cycle}: $Z$-type checks supported entirely on the auxiliary qubits and so-named because of graph-based constructions of the auxiliary structure. In our formulation these are all the same in origin: namely, products of base stabilizers from $S$ generating the persistent stabilizers which commute with $V$. Notably, checks of type (2), (3) include the single-qubit stabilizers $Z_{a_i}\in S$ to accomplish this commutation.

\smallskip
\noindent{\bf Extensions of this formulation.} The conditions we imposed on $V$ above are all for convenience and simplicity in varying degrees. For instance, 2a and 2b are broken in high-rate (or parallel) surgery \cite{zhang2025time,zheng2025high,cowtan2026parallel,cowtan2026near}, where the goal is to simultaneously measure multiple target logical operators. Similarly, they can be broken in constant-time \cite{cowtan2025fast,chang2026constant} or single-shot \cite{baspin2025fast,baspin20262} surgery where the goal is generally to measure one target logical in a redundant fashion. Generalizing our conditions appropriately is no doubt possible but also beyond our current scope. 

Removing condition 2c is not something we are aware of in code surgery literature but is commonly done when ``dissecting" {\it stabilizers} into gauge checks, like in Floquet subsystem codes \cite{Hastings_2021}. This suggests an intriguing direction of Floquet surgery wherein logical measurements is built up in a similar fashion to a Floquet stabilizer.

Removing conditions 4a and 4b on the set of deformed checks $\tilde{S}$ has also not been explored as far as we know. This is perhaps because removing 4a appears actively detrimental -- detectors at the interface of base and deformed codes will be compromised. Removing 4b is also of unobvious utility -- it would mean introducing new (gauge) logical qubits \cite{vuillot2019code} freshly prepared from stabilizer degrees of freedom that have gone missing from the deformed code. There is a space overhead cost to doing this in general, e.g.~as incurred in Ref.~\cite{cohen2022low}, though code structure happenstance can make it more palatable \cite{cowtan2024ssip}. Similarly, we relax 4b only for constructions in \cref{sec:invasive} as a practical measure to reduce syndrome circuit depth.

\subsection{Static versus morphing circuits}
\label{sec:background:morphing}

Syndrome extraction using time-dynamics \cite{mcewen2023relaxing}, which we refer to as \emph{morphing}~\cite{shaw2025lowering}, is a generalization\footnote{Some might say alternative, rather than generalization, and we can understand that perspective as well. It depends on how general the definitions of static and morphing circuits are written. Generalization fits ours.} of standard ancilla-based syndrome extraction, here referred to as \emph{static} circuits. 

\begin{figure*}[!t]
    \centering
    \begin{subfigure}[t]{0.45\linewidth}
        \vspace{0pt}
        \includegraphics[width=\linewidth]{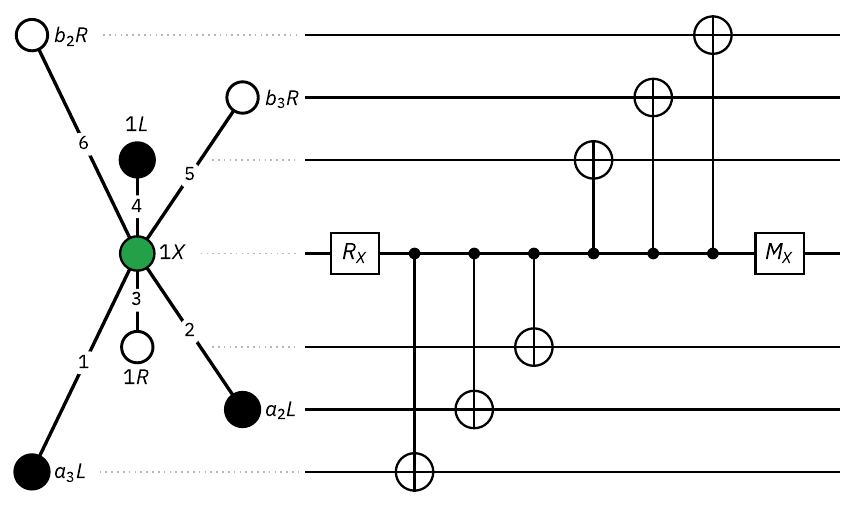}
        \vspace{13pt}
        \caption{An example static sweep}
        \label{fig:static_circuit_example}
    \end{subfigure}
    \hspace{20pt}
    \begin{subfigure}[t]{0.45\linewidth}
        \vspace{0pt}
        \includegraphics[width=\linewidth]{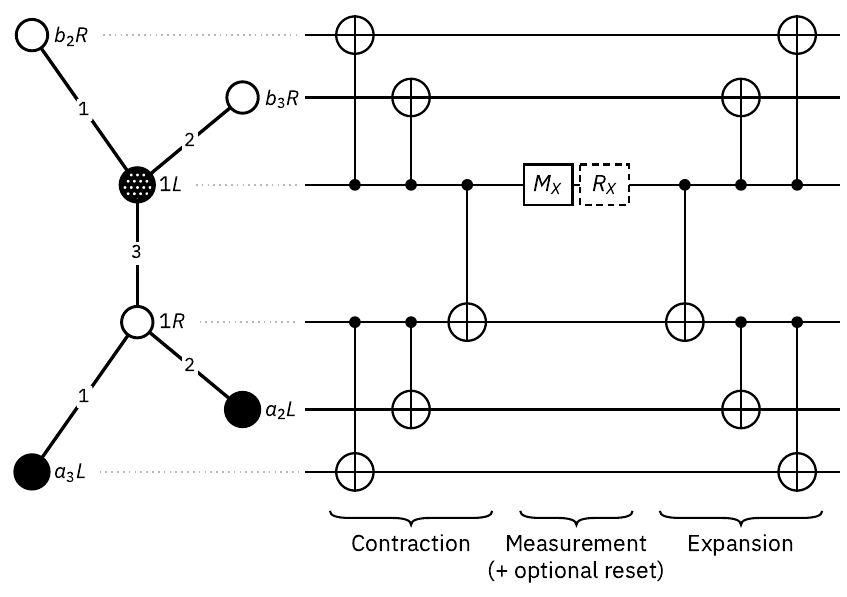}
        \caption{An example morphing stage}
        \label{fig:morphing_circuit_example}
    \end{subfigure}
    \caption{Two ways to measure a single $X$-type stabilizer of weight 6 in a gross code. The left half of each drawing on shows the qubit-coupler connectivity with $L$-type qubits filled, $R$-type unfilled, and an auxiliary qubit colored green for the static case. The morphing case has a patterned $L$ qubit, indicating that it is the qubit the check contracts onto (the \emph{root}). Couplers are labeled with the (first) times they are used in the stabilizer measurement circuits.}
    \label{fig:syndrome_extraction_circuits}
\end{figure*}

We compare the design principles of static and morphing circuits for measuring a (possibly overcomplete) set of commuting stabilizers $S$.
\begin{definition}[Static circuit design]\label{def:static_circuit}
See \cref{fig:static_circuit_example} for an example of measuring a single stabilizer. In general, introduce one auxiliary qubit for each stabilizer in $S$, and say the unitary $\Lambda_i=\frac12(I+Z_i^{\mathrm{aux}})+\frac12(I-Z_i^{\mathrm{aux}})S_i$ applies $S_i$ controlled on auxiliary $i$. Create a Clifford unitary circuit $U_{\mathrm{stat}}$ that is equal to $\prod_{i=1}^{|S|}\Lambda_i$. Then $\mathsf{sweep}(S)$ is created in three pieces:
\begin{enumerate}[(1)]
\item first, apply $X$-basis reset to all auxiliary qubits;
\item then, apply circuit $U_{\mathrm{stat}}$;
\item finally, measure all auxiliary qubits in the $X$ basis. 
\end{enumerate}
Absent noise, the measurement of $X_i^{\mathrm{aux}}$ gives the eigenvalue of $S_i$.
\end{definition}

\begin{figure*}[!t]
    \centering
    \begin{subfigure}[b]{0.98\linewidth}
        \includegraphics[width=\linewidth]{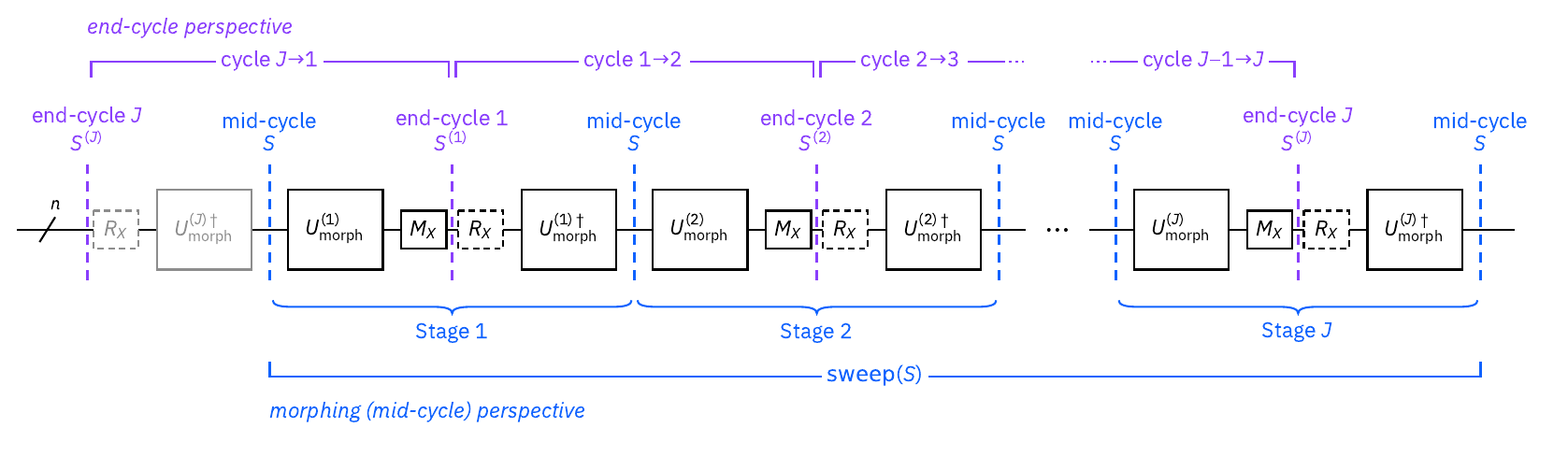}
        \caption{Illustrating a morphing sweep from \cref{def:morphing_circuit}}
        \label{fig:morphing_sweep}
        \vspace{8pt}
    \end{subfigure}
    \begin{subfigure}[b]{0.88\linewidth}
        \includegraphics[width=\linewidth]{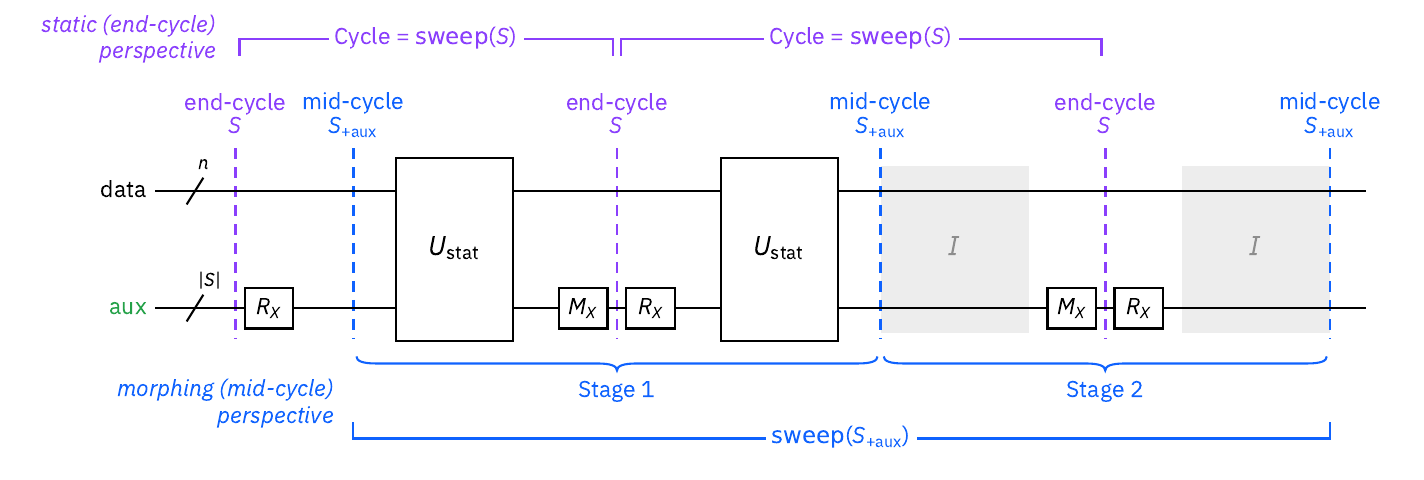}
        \caption{Static circuits are morphing circuits}
        \label{fig:reduction}
    \end{subfigure}
    \caption{(a) A full morphing sweep consists of stages that contract to different end-cycle codes. Our terminology is to say a stage starts and ends at the mid-cycle code, and a cycle starts and ends at end-cycle codes, which may be different. (b) To relate static and morphing circuits, assume we have $U_{\mathrm{stat}}$ from the static circuit definition and define the necessary stabilizer subsets and circuits for the morphing circuit definition, namely $T^{(1)}$ and $T^{(2)}$ as indicated in Eq.~\eqref{eq:morphing_sweep}, $U^{(1)}_{\mathrm{morph}}=(U^{(1)}_{\mathrm{morph}})^\dag=U_{\mathrm{stat}}$, and $U^{(2)}_{\mathrm{morph}}=(U^{(2)}_{\mathrm{morph}})^\dag=I$. The result is that the same circuit can be described by either two static sweeps or a single morphing sweep with two stages. This illustrates that morphing is a generalization of static circuits.}
    \label{fig:morphing_sweep_and_reduction}
\end{figure*}

\begin{definition}[Morphing circuit design]\label{def:morphing_circuit}
See \cref{fig:morphing_circuit_example} for an example of measuring a single stabilizer, and \cref{fig:morphing_sweep} for the general case. In general, create $J$ stabilizer subsets $T^{(j)}\subseteq S$, requiring that $S$ is contained in $\bigcup_{j=1}^JT^{(j)}$ and that each $T^{(j)}$ is a linearly independent set. For each $T^{(j)}$, create a Clifford unitary contracting circuit $U^{(j)}_{\mathrm{morph}}$ and a Clifford unitary expanding circuit $(U^{(j)}_{\mathrm{morph}})^\dag$ that are unitary inverses of one another, and such that $U^{(j)}_{\mathrm{morph}}$ maps $T_i^{(j)}$ to a weight-one Pauli (say, $X$) without loss of generality. Note any two $T_{i_1}^{(j)},T_{i_2}^{(j)}\in T^{(j)}$ contract onto distinct qubits because they are linearly independent. Then $\mathsf{sweep}(S)$ is created in $J$ sequential stages, with three pieces per stage $j$
\begin{enumerate}[(j.1)]
\item First, apply contracting circuit $U^{(j)}_{\mathrm{morph}}$, 
\item Then, measure and, optionally, reset each qubit that had a stabilizer contracted onto it in the $X$ basis, 
\item Finally, apply expanding circuit $(U^{(j)}_{\mathrm{morph}})^\dag$.
\end{enumerate}
Absent noise and resets, the measurement of the qubit $T_i^{(j)}$ contracts onto gives the eigenvalue of $T_i^{(j)}$.\footnote{With resets, other measurements may also contribute to an eigenvalue. This is the origin of the $\delta$ terms in \cref{fig:anatomy}, for example. See Ref.~\cite{wolanski2025automated} and \cref{app:sweep}.}
\end{definition}
\noindent We note that using $J=1$ morphing stages would make $U^{(1)}_{\mathrm{morph}}$ an unencoding circuit for the code, which is clearly not fault-tolerant. Thus, $J=2$ is the fewest number of stages one can hope for in fault-tolerant settings.

It can be confusing to compare the static and morphing perspectives on circuit design. Na\"ively, morphing appears to take more time: each stage appears to contain as many instructions as a single static sweep (see Fig.~\ref{fig:syndrome_extraction_circuits}), and there are multiple such stages. 
On the other hand, morphing uses no auxiliary qubits. To get on equal ground, it may be useful to view one circuit, shown and described further in \cref{fig:reduction}, in two ways -- as two sequential static $\mathsf{sweep}(S)$ circuits or as a single morphing $\mathsf{sweep}(S_{\mathrm{+aux}})$ circuit, where
\begin{equation}\label{eq:morphing_sweep}
S_{\mathrm{+aux}}=\underbrace{\{X^{\mathrm{aux}}_iS_i:S_i\in S\}}_{T^{(1)}}\cup\underbrace{\{X_i^{\mathrm{aux}}:i\in\mathbb{Z}_{|S|}\}}_{T^{(2)}},
\end{equation}
is a stabilizer set with stabilizers on the auxiliaries included. Note $S_{\mathrm{+aux}}$ is double the size of $S$ and generates it, $S\subseteq\langle S_{\mathrm{+aux}}\rangle$.\footnote{Static circuits that alternate a $\mathsf{sweep}(S)$ with its time-reversal can also be viewed as morphing circuits, see Ref.~\cite{shaw2026optimisingquantumerrorcorrection}.}

The error-corrective capability of the fixed circuit in \cref{fig:reduction} of course does not change based on whether one views it from the static or morphing perspective. What may stand out then is how a morphing sweep indeed creates about twice as many detectors as a static sweep. This is particularly relevant for surgery where the time overhead, represented by the time spent in the deformed code, matters. Shaw and Terhal analyze stability experiments with morphing in Ref.~\cite{shaw2026optimisingquantumerrorcorrection} and find the same conclusion. Because of this, we expect (and do in fact observe) that surgery can be implemented with fewer morphing sweeps than static sweeps, while achieving the same extended time distance and using the same time overhead.

\smallskip
\noindent{\bf Terminology.} A static sweep is often called a cycle (or round) in QEC literature. Meanwhile, morphing circuits (e.g., \cref{fig:morphing_sweep}) involve multiple mid-cycle and end-cycle times. The circuit going from one end-cycle to the next should also reasonably be called a cycle. Luckily, both usages are mutually consistent; see \cref{fig:morphing_sweep_and_reduction}. 
However, we still need to describe the $J$ morphing stages as a whole without 
overloading terminology
already in use within the QEC and fault-tolerance literature. 
This is our primary motivation to introduce the term \emph{sweep}. Secondarily, the technical definition of sweep in \cref{app:sweep} allows us to prove rigorous statements applicable to any circuit-level implementation, 
such as the static and morphing sweeps in \cref{def:static_circuit,def:morphing_circuit}.

For morphing circuits, we employ terminology at times differing from the nascent body of morphing literature (c.f.~\cite{mcewen2023relaxing,Debroy_2025, shaw2025lowering,wolanski2025automated,anker2025optimized,shaw2026optimisingquantumerrorcorrection}); 
this is borne of necessity, as terminology is not yet consistent across authors. Our morphing sweeps\footnote{Elsewhere called \emph{rounds} \cite{wolanski2025automated} or \emph{schedules} \cite{anker2025optimized}.} consist of \emph{stages}\footnote{Elsewhere called \emph{layers} \cite{wolanski2025automated} or \emph{rounds} \cite{anker2025optimized,shaw2026optimisingquantumerrorcorrection}.} which in turn consist of \emph{(time)steps}\footnote{Elsewhere called \emph{(time)steps} \cite{wolanski2025automated} or \emph{layers} \cite{anker2025optimized,shaw2026optimisingquantumerrorcorrection}.}.

\smallskip
\noindent{\bf Sweeps for subsystem codes.} Both static and morphing circuit designs generalize to construct a $\mathsf{sweep}(G)$ for the gauge checks $G$ of a subsystem code. Promoting $S$ to $G$ in the \cref{def:static_circuit,def:morphing_circuit} is one such generalization, up to (1) ensuring all subsets $T^{(j)}\subseteq G$ in the morphing case are commuting sets and (2) ensuring the appropriate check measurement order to extract eigenvalues of the center $\mathcal{Z}(G)$. In the static case, this is ensured by a suitable ordering of the $\Lambda_i$ circuits; whereas in the morphing case, this is ensured by populating the sets $T^{(j)}\subseteq G$ appropriately.

\smallskip
\noindent{\bf Contraction trees.} The morphing circuit in \cref{def:morphing_circuit} is significantly under-constrained, leaving open the problem of practical circuit scheduling, as we address in \cref{sec:fatcat}. Following \cite{wolanski2025automated,shaw2026optimisingquantumerrorcorrection} while generalizing to the non-CSS setting, we use \emph{contraction trees} to describe a class of contracting circuits for single checks. A contraction tree of check $T_i$ is a tree on nodes $\supp(T_i)$ with a specified root and edges labeled by integer timesteps, $1,2,\dots,n_\mathrm{steps}$, such that (1) adjacent edges are given different timesteps and (2) all edges in the subtree below an edge $e$ are given timesteps less than $e$. Example contraction trees are drawn in \cref{fig:syndrome_extraction_circuits}. 

A contracting circuit corresponding to a contraction tree is built from $P$-controlled-$Q$ gates, which generalize $\mathsf{CNOT}$ (itself a $Z$-controlled-$X$ gate). 
For Paulis $P,Q$, the $P$-controlled-$Q$ has Pauli propagations
\begin{gather}
\begin{quantikz}[align equals at=1.5]
  \lstick{$\hat{P}$} & \gate{P}\wire[d][1]{q} & \\
                     & \gate{Q}               &
\end{quantikz}
=
\begin{quantikz}[align equals at=1.5]
  & \gate{P}\wire[d][1]{q} & \rstick{$\hat{P}$} \\
  & \gate{Q}               & \rstick{$Q^{\langle \hat{P},P\rangle}$}
\end{quantikz}
\\[1ex]
\begin{quantikz}[align equals at=1.5]
                     & \gate{P}\wire[d][1]{q} & \\
  \lstick{$\hat{Q}$} & \gate{Q}               &
\end{quantikz}
=
\begin{quantikz}[align equals at=1.5]
  & \gate{P}\wire[d][1]{q} & \rstick{$P^{\langle \hat{Q},Q\rangle}$} \\
  & \gate{Q}               & \rstick{$\hat{Q}$}
\end{quantikz}
\end{gather}
where $\langle A,B\rangle=0(1)$ if the Paulis (anti)commute. The contracting circuit must map $T_i$ to a single-qubit Pauli on the tree root. We build it by applying $P$-controlled-$Q$ gates on each edge of the contraction tree in the order specified by the timestep edge labels. With $Q$ acting on the qubit on the lower end of the edge (farther from the root), it must match the Pauli support of $T_i$ on that qubit. Similarly, $P$ must be a non-identity Pauli that does {\it not} match the Pauli support of $T_i$ on the upper end. This leaves two choices for $P$. For CSS codes, it is sensible \cite{wolanski2025automated} to choose all $P$-controlled-$Q$ gates to be $\mathsf{CNOT}$, in one direction or the other, but our tools also build morphing circuits for non-CSS codes. 

To reduce the number of candidate circuits for the non-CSS case, we may (optionally) \emph{prune} the choice of $P$. Let $A(u)\subseteq\{X,Y,Z\}$ be the set of Pauli types that the checks of the mid-cycle code have on qubit $u$. We then also require $P \in A(u)$, where $u$ is the qubit on the upper end of the edge. Writing $T_i|_u$ for the Pauli of $T_i$ on $u$, this leaves $|A(u)\setminus\{T_i|_u\}|$ choices for $P$ on that edge instead of two. When every qubit carries exactly two Pauli types, as in BB codes, each edge has a single choice, so pruning reduces the number of candidate circuits for $T_i$ by a factor of $2^{|\supp(T_i)|-1}$ (a factor of $32$ for weight-6 checks). For CSS cases the candidate gates are all $\mathsf{CNOT}$s. Pruning can, however, leave an edge with no valid gate when $A(u)$ contains a single Pauli type, which happens when a single-qubit Pauli on $u$ is itself an element of the stabilizer group (e.g., weight-1 boundary checks of planar codes \cite{Debroy_2025,anker2025optimized}), so checks next to such qubits should be enumerated without pruning. We discuss how to simultaneously schedule morphing sweeps built using contraction trees in \cref{sec:fatcat}.


\smallskip
\noindent{\bf Connectivity and circuits for morphing BB codes.} Shaw and Terhal \cite{shaw2025lowering} defined a general strategy for creating circuits for BB codes (and two-block group algebra codes more generally) that we review here focusing on our use cases.

For a BB code defined over monomial group $\mathcal{M}_{\ell,m}$ by polynomials $A=a_1+a_2+a_3$ and $B=b_1+b_2+b_3$, let $f:\mathcal{M}_{\ell,m}\rightarrow\mathbb{F}_2$ be a group homomorphism. When $\ell$ and $m$ are both even, there are exactly three non-trivial such homomorphisms for BB codes:
\begin{eqnarray}
\begin{aligned}    
f_x&: x\rightarrow1,\;y\rightarrow0,\\
f_y&: x\rightarrow0,\;y\rightarrow1,\\
f_{xy}&: x\rightarrow1,\;y\rightarrow1.
\end{aligned}
\label{eq:homomorphisms}
\end{eqnarray}
Let $F_{\mathrm{diff}}$ be the set of 3-bit vectors $\mathbb{F}_2^3$ whose elements are not all the same. We say $f$ is a Shaw-Terhal homomorphism for the BB code if both $(f(a_1),f(a_2),f(a_3))$ and $(f(b_1),f(b_2),f(b_3))$ are in $F_{\mathrm{diff}}$. By convention, we reorder the polynomials so the 1-indexed terms are the differently-mapped ones, so that $f(a_1)\neq f(a_2)=f(a_3)$ and $f(b_1)\neq f(b_2)=f(b_3)$.

The Shaw-Terhal connectivity for the BB code is a result of the choice of homomorphism. It is built on $\ell m$ $L$-type qubits, labeled $qL$ for $q\in\mathcal{M}_{\ell,m}$ and $\ell m$ $R$-type qubits, labeled $q'R$ for $q'\in\mathcal{M}_{\ell,m}$. For all $g\in\mathcal{M}_{\ell,m}$, couplers connect the qubits $gR$ and $a_ib_j^{-1}gL$ for all pairs $i,j\in\{1,2,3\}$ such that $i=1$ or $j=1$. This makes every qubit degree $5$. For gross codes $\mathscr{G}_{a,b}$, any of the three homomorphisms above is a Shaw-Terhal homomorphism, though in the connectivities induced by those homomorphisms the exact couplers will differ, and the graphs need not even be isomorphic. We make specific choices for the morphing memory circuits we simulate, see \cref{tab:gross-family}.

\begin{table*}[t]
  \centering
  \begin{tabular}{ll|ccc|clcc}
    \toprule
    \multicolumn{2}{l|}{Mid-cycle code} & $n$ & $k$ & $d$ & Hom. & Polynomials & End-cycle dist. & Circuit dist. \\
    \midrule
    gross       & $\mathscr{G}_{2,1}$ & 144 & 12 & 12 & $y$  &
      \begin{tabular}{@{}l@{}}$A=1+y+x^{3}y^{-1}$\\ $B=x^{-1}y^{-3}+1+x$\end{tabular} & 6  & 6  \\[3pt]
    two-gross   & $\mathscr{G}_{2,2}$ & 288 & 12 & 18 & $y$  &
      \begin{tabular}{@{}l@{}}$A=1+y+x^{3}y^{-1}$\\ $B=x^{-1}y^{-3}+1+x$\end{tabular} & 12 & 12 \\[3pt]
    three-gross & $\mathscr{G}_{3,2}$ & 432 & 12 & 24 & $xy$ &
      \begin{tabular}{@{}l@{}}$A=y+x^{3}y^{-1}+1$\\ $B=x+x^{-1}y^{-3}+1$\end{tabular} & 18 & 18 \\
    \bottomrule
  \end{tabular}
  \caption{The three BB codes from the gross family we consider in this work. The Shaw-Terhal homomorphism and order of the polynomial terms indicates a specific memory circuit according to the recipe in Ref.~\cite{shaw2025lowering}. Circuit distances were certified exactly with \texttt{tropidist} \cite{cheng2026certifying}.}
  \label{tab:gross-family}
\end{table*}

\begin{figure}
    \centering
    \includegraphics[width=0.98\linewidth]{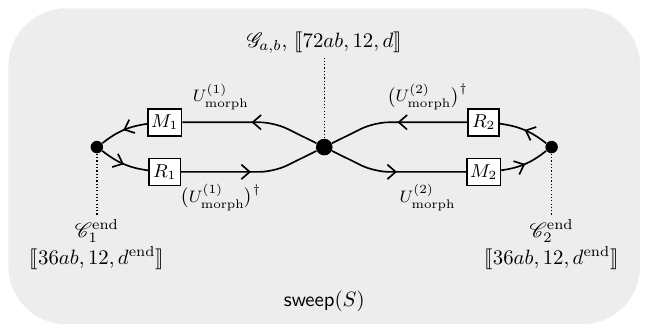}
    \caption{Two stages of contraction and expansion are alternated to complete a gross code sweep using morphing. End-cycle codes are half the size of the mid-cycle codes and, in the examples in \cref{tab:gross-family}, have worse distance $d^{\mathrm{end}}< d$. Diagram style inspired by those in Refs.~\cite{shaw2025lowering,shaw2026optimisingquantumerrorcorrection}.}
    \label{fig:gross_sweep}
\end{figure}

Given a Shaw-Terhal connectivity, the Shaw-Terhal circuit for memory can be constructed using contraction trees. Each check induces a subgraph of the connectivity that is a tree, which we refer to as a \emph{dogbone}, see \cref{fig:morphing_circuit_example}, which hosts a contracting circuit with three timesteps. With a dogbone on each check, a surprising number of distinct circuits for a 2-stage morphing sweep are possible. We detail this count in \cref{app:morphing_memory_scheduling}. The original Shaw-Terhal sweeps are the four translationally invariant circuits which can be specified by swapping the names of $a_2\longleftrightarrow a_3$ and $b_2\longleftrightarrow b_3$. Nevertheless, the connectivity is strict in one sense -- all these different implementations of a sweep must populate their two stages in the same way (up to swapping the stages),
\begin{eqnarray}
\begin{aligned}
T^{(1)} = &\{ a_1^{-1}gX : f(g)=0\}\ \cup\ \{ b_1gZ : f(g)=1\},\\
T^{(2)} = &\{ a_1^{-1}gX : f(g)=1\}\ \cup\ \{ b_1gZ : f(g)=0\},
\end{aligned}
\label{eq:ST_stabilizer_types}
\end{eqnarray}
For every stabilizer in $T^{(1)}$, there is a stabilizer in $T^{(2)}$ with which it is completely incompatible -- no pair of three-step contracting circuits on their respective dogbone graphs can be run simultaneously and contract both checks appropriately. Meanwhile, all stabilizers in the same set can be granted 3-step schedules that are compatible. See \cref{fig:gross_sweep} for a schematic.

In general settings, contracting circuit compatibility remains a fundamental constraint. Following prior work \cite{wolanski2025automated,anker2025optimized}, in \cref{sec:fatcat} we describe how to build more complicated morphing sweeps, including those for surgery, while respecting compatibility.

\section{Dissection}
\label{sec:dissection}



\subsection{Motivation}

We begin with a semi-informal sketch of why surgery, viewed through the lens of dissection, allows for fault-tolerant logical measurements even without auxiliary qubits. For simplicity, consider a CSS base code with stabilizers $S=S_X\cup S_Z$ and a target logical $L_1=\overline{X}_1$ of $X$-type. The finest dissection of $\overline{X}_1$ breaks it into single qubit operators, $V=\{X_q:q\in\supp(\overline{X}_1)\}$, where to satisfy condition 2b on the dissection we assume no other $X$-type stabilizer or logical of the base code lives inside the support of $\overline{X}_1$. \footnote{A logical with this property may be called \emph{irreducible} \cite{Dumer_2015,dumer2016distance}.} Remarkably, this \emph{bare} measurement of irreducible $\overline{X}_1$ is not completely unprotected.


\begin{proposition}\label{lem:bare-dissection-distance-bound}
    Let $\overline{X}_1$ be an irreducible $X$-type logical operator of a CSS base code with $X,Z$ distances $d_X,d_Z$;
    denote $w \coloneqq \wt(\overline{X}_1)$.
    The bare measurement of $\overline{X}_1$ results in an interface code with distances $d^{\mathrm{int}}_X,d^{\mathrm{int}}_Z$ satisfying
    \begin{equation}\label{eqn:bare-dissection-distance}
        d^{\mathrm{int}}_X\ge d_X - \left\lfloor \frac{w}{2} \right\rfloor 
    \end{equation}
    and $d^{\mathrm{int}}_Z\ge d_Z$. In particular, if $\overline{X}_1$ is a minimal weight logical operator, then $w=d_X$ and $d^{\mathrm{int}}_X\ge d_X/2$.
\end{proposition}

We show later (see \cref{thm:space_and_time_main_ver}) that the interface code distance is one term in a lower bound for the phenomenological fault distance of the entire surgery protocol\footnote{We point out the deformed code, as a gauge-fixing \cite{vuillot2019code} of the interface code, has distance no less than it.}, so the fact that we have even some protection remaining after what seems to be rather heavy-handed surgery is promising. If we investigate why the distance can be reduced at all, it is because (1) the base code and interface code share a basis of non-target $X$-type logical operators  $\overline{X}_2$, $\overline{X}_3$, \dots, $\overline{X}_k$, (2) the interface code's gauge group is $\langle S\cup V\rangle$, which allows the logicals to be dressed by not only $S$ (as they could be in the base code) but also by the single-qubit operators in $V$, and (3) the non-target operators may overlap the target operator and thus may be dressed down in weight using $V$. The bound in the proposition holds because any non-target $\overline{X}'\not\in \overline{X}_1\langle S_X\rangle$ cannot overlap $\overline{X}_1$ too much. This follows from
\begin{align}
\wt(\overline{X}_1)+\wt(\overline{X}')-2\wt(\overline{X}_1\cap\overline{X}')&=\wt(\overline{X}_1\overline{X}')\\\nonumber&\ge d_X,
\end{align}
which implies the dressed weight of $\overline{X}'$, written 
\begin{equation}
    \min\wt(\overline{X}'\langle V\rangle) \coloneqq \wt(\overline{X}')-\wt(\overline{X}_1\cap\overline{X}'),
\end{equation}
satisfies
\begin{align}
\min\wt(\overline{X}'\langle V\rangle)&\ge \frac12\left(d_X-\wt(\overline{X}_1)+\wt(\overline{X}')\right)\\\nonumber&\ge d_X-\wt(\overline{X}_1)/2
\end{align}
using $\wt(\overline{X}')\ge d_X$.\footnote{The base and interface share a $k-1$ dimensional space of $Z$-type logicals also and the fact that those cannot be dressed down in weight by the $X$-type operators $V$ is why the $Z$-distance is not reduced by bare measurement.}

It is worth noting that the lower-bound in \cref{lem:bare-dissection-distance-bound} can be exceeded depending on the logical structure of the base code. For example, consider the standard $\llbracket 2d^2,2,d\rrbracket$ toric code \cite{Kitaev_2003}, where minimal $X$-type logical operators $\overline{X}_H$ and $\overline{X}_V$ are supported entirely on horizontal and vertical edge qubits, respectively. Bare measuring one of these minimal operators provably does not dress down the support of any operator of the other coset below the base code distance $d$ because it always remains supported on at least $d$ qubits of type opposite the target.

Building on this realization of the importance of logical structure, we can move away from bare measurement to a setup where sections are larger, and thus the dressing down of overlapping non-target operators is made more difficult. One implementation of this idea is to include auxiliary qubits in the sections, so that even if they dress down the support of a logical within the code qubits, new support of sufficient weight is necessarily picked up again on the auxiliaries. Expansion \cite{cross2024improved,ide2025fault,williamson2026low} of the auxiliary system is one of the sufficient (but not necessary) conditions for this balancing act to work out.

However, we have found that auxiliary qubits are not needed to tip the balance. It is enough for non-target operators dressed by section checks to gain as much support on code qubits as they lose on other code qubits. In fact, it is not hard to show that if there are two dissections $V,V'$ of the same target $L_1$, and $V'\subseteq\langle V\rangle$ -- so the sections in $V'$ are products of the sections in $V$ -- then the interface and deformed codes resulting from $V'$ have at least the distance of those resulting from $V$ (with $S$ and $\tilde S$ held fixed). In other words, it is always at least as good to use a coarser dissection compared to a finer one. For example, $V$ might be the bare dissection above, and $V'$ any other dissection involving only qubits in $\supp(L_1)$.

It is a central result of this work that we can indeed find coarse dissections $V'$ for codes of practical interest and size such that the interface and deformed codes lose no distance relative to the base code. Our main example is the $\llbracket288,12,18\rrbracket$ two-gross code, where we have dissected representatives from all weight-18 shift-equivalence classes, see \cref{tab:twogross_dissections}. These dissections all result in an interface code with distance $18$, matching the base code.

\begin{table}[!t]
\centering
\renewcommand{\arraystretch}{1.3}
\begin{tabular}{|c|c|c|}
\hline
\multirow{3}{*}{$\overline{X}_0$} & $V_1$ & $(1 + y + y^{6} + y^{7} + x^{3}y^{5} + x^{3}y^{11})R$  \\
\cline{2-3}
                                  & $V_2$ & $(y^{2} + y^{3} + x^{3}y + x^{6}y^{2} + x^{6}y^{3} + x^{9}y)R$ \\
\cline{2-3}
                                  & $V_3$ & $(y^{4} + y^{5} + x^{3}y^{3} + x^{6}y^{10} + x^{6}y^{11} + x^{9}y^{9})R$ \\
\hline\hline
\multirow{3}{*}{$\overline{X}_1$} & $V_1$ & $(xy^{3} + xy^{9} + x^{2} + x^{2}y^{6} + x^{3} + x^{3}y^{6})L$ \\
\cline{2-3}
                                  & $V_2$ & $(1 + x + x^{5}y^{9} + x^{6} + x^{7} + x^{11}y^{9})L$ \\
\cline{2-3}
                                  & $V_3$ & $(x^{3}y^{9} + x^{4} + x^{5} + x^{9}y^{3} + x^{10}y^{6} + x^{11}y^{6})L$ \\
\hline\hline
\multirow{3}{*}{$\overline{X}_2$} & $V_1$ & $(1 + x + x^{11}y^{9})L + (x^{2}y^{11} + x^{9}y + x^{10}y^{6})R$ \\
\cline{2-3}
                                  & $V_2$ & $(x^{3}y + x^{4}y^{4} + x^{5}y^{4})L + (xy^{5} + x^{2}y^{10} + x^{6}y^{3})R$ \\
\cline{2-3}
                                  & $V_3$ & $(x^{7}y^{5} + x^{8}y^{8} + x^{9}y^{8})L + (x^{5}y^{9} + x^{6}y^{2} + x^{10}y^{7})R$ \\
\hline
\end{tabular}
\caption{\label{tab:twogross_dissections} Weight-18 logical $X$ operators of the two-gross code all fall into one of three shift-equivalence classes \cite{yoder2025tour}. Here we give dissections of the representatives $\overline{X}_0,\overline{X}_1,\overline{X}_2$, each into three size-six sections, that create distance 18 interface codes. Applying $ZX$-duality yields suitable dissections of all weight-18 logical $Z$ operators. See \cref{app:construct_lpu} for more details.}
\end{table}

In the rest of this section, we discuss the fault-tolerance of surgery via dissection in the phenomenological noise model, the time-distance of surgery when using morphing circuits, and an asymptotic threshold for surgery that can be achieved without any auxiliary qubits for a BB code family. The high-level presentation of these results here is supported by rigorous proofs in the appendices.

\subsection{Fault distance of dissection}\label{sec:dissection:fault_distance}

Recall the phenomenological noise model of \cref{sec:background:codes_and_circuits}:
with probability $p$, each qubit is subjected to a data fault prior to a noisy sweep, and each
measurement therein is subjected to a measurement fault. 
A \emph{spacetime fault} $F = D\sqcup M$ is any combination of the two; it is \emph{undetectable}
if it does not trigger any detector.
In a memory experiment, a spacetime fault is \emph{logical} if it is undetectable and the cumulative
data error introduced by $D$ is a logical of the base code, thus flipping the eigenvalue
of at least one memory observable.
In a surgery experiment, an undetectable spacetime fault may be logical if it flips either a memory observable \emph{or}
a measurement observable. 

Accordingly, we denote by $d_{\mathrm{phenom}}^{\mathrm{surg}}$ the minimal weight
of a logical fault in the surgery experiment. Moreover, let
$d_{\mathrm{space}}^{\mathrm{surg}}$ be the minimum number of solely data faults required
to effect a logical fault, and define $d_{\mathrm{time}}^{\mathrm{surg}}$
analogously for measurement faults.
Restricting to either fault type yields a straightforward analysis. 
For a collection of data faults to flip a memory observable undetected
without flipping the measurement observable,
its residual support must be a logical operator of the subsystem code;
to flip a measurement observable undetected, the cumulative data fault
must commute with all $c \in C$ while anti-commuting with $L_1$.
This implies
\begin{equation}
    d_{\mathrm{space}}^{\mathrm{surg}} \geq d' \coloneqq \min\left(d(\mathcal{G}),\mathrm{minwt}\left(\mathcal{C}(\mathcal{Z}(\mathcal{G})) L^\perp_1\right)\right)
\end{equation}
where the arguments of the final expression correspond to the aforementioned logical memory and measurement faults, respectively.
On the other hand, each of the $t_{\mathrm{surg}}$ sweeps of $V$ must observe
the measurement observable at least once, implying that
$d_{\mathrm{time}}^{\mathrm{surg}} \geq t_{\mathrm{surg}}$. 
It is natural to then ask whether a fault supported simultaneously
in both data, measurement faults can form an undetectable spacetime logical fault
with weight strictly less than $\min(d',t_{\mathrm{surg}})$.
The following result shows that this is not the case under the
condition that each sweep is implemented as a \emph{pass-through}
stabilizer circuit, for which all $\delta(\cdot) = 0$ in \cref{fig:anatomy}.

\begin{definition}\label{def:pass-through-main-ver}
Consider a stabilizer circuit $\mathsf{circ}$ and
let $P \in \mathcal{P}$ be an arbitrary Pauli representing a data fault;
denote by $\varepsilon$ the set of measurements performed by $\mathsf{circ}$
whose outcome is flipped by $P$.
We say that $\mathsf{circ}$ is \emph{pass-through} if for all input Pauli 
data faults $P$, the following set of faults is undetectable and 
logically trivial (i.e., a spacetime stabilizer):
\begin{equation}
\begin{quantikz}[column sep=8mm, row sep=6mm]
\setwiretype{n} & & \gate[style={draw=black,dashed,fill=red!20}]{\oplus\;\varepsilon} & \\
\lstick{} & \gate[style={fill=red!20}]{P}\qwbundle{} & \gate[style={minimum width=12mm,minimum height=9mm}]{\mathsf{circ}}\vcw{-1} & \gate[style={fill=red!20}]{P} & \qw
\end{quantikz}
\end{equation}
where $\cfault{\oplus \varepsilon}$ denotes measurement faults placed at
measurements in $\varepsilon$.
\end{definition}
\noindent Sweeps may be pass-through or not. That a sweep being pass-through implies $\delta(\cdot)=0$ can be verified easily with the formal definition of sweep, \cref{def:sweep}. As examples, static circuits from \cref{def:static_circuit} and morphing circuits from \cref{def:morphing_circuit} without resets are pass-through. Morphing circuits with resets, however, are not generally pass-through.

We may now state the phenomenological distances
of the memory, surgery experiments of \cref{fig:anatomy} informally, 
deferring the full statement and proof
to \cref{thm:space_and_time} in \cref{app:phenom_fault_distance}.

\begin{theorem}[Phenomenological fault distances (informal; see \cref{thm:space_and_time})]\label{thm:space_and_time_main_ver}
Suppose each sweep of \cref{fig:anatomy} is implemented as a pass-through stabilizer circuit
so that all $\delta(\cdot)=0$.
For the memory experiment of \cref{fig:anatomy_of_memory} let $d^{\mathrm{mem}}_{\mathrm{phenom}}$, $d^{\mathrm{mem}}_{\mathrm{space}}$, 
and $d^{\mathrm{mem}}_{\mathrm{time}}$ 
be the fault distance under phenomenological noise, the space distance, and the time distance, respectively. 
Then $d_{\mathrm{time}}^{\mathrm{mem}}=\infty$ and
\begin{equation}
    d^{\mathrm{mem}}_{\mathrm{phenom}}=d^{\mathrm{mem}}_{\mathrm{space}}=d(\langle S\rangle)
\end{equation}
For the surgery experiment of \cref{fig:anatomy_of_surgery} define $d^{\mathrm{surg}}_{\mathrm{phenom}}$, $d^{\mathrm{surg}}_{\mathrm{space}}$, and $d^{\mathrm{surg}}_{\mathrm{time}}$ analogously; and let
\begin{equation}
    d' \coloneqq \min\left(d(\mathcal{G}),\mathrm{minwt}\left(\mathcal{C}(\mathcal{Z}(\mathcal{G})) L^\perp_1\right)\right)
\end{equation}
denote the lesser of the interface code distance $d(\mathcal{G})$ and the minimal weight of
a Pauli operator which commutes with persistent stabilizers $C \subseteq \mathcal{Z}(\mathcal{G})$ and anti-commutes with $L_1$.
Then we have $d^{\mathrm{surg}}_{\mathrm{space}} \geq d'$, $d^{\mathrm{surg}}_{\mathrm{time}} \geq t_{\mathrm{surg}}$, and
\begin{equation}
d^{\mathrm{surg}}_{\mathrm{phenom}}\geq\min\left(d', t_{\mathrm{surg}}\right).
\end{equation}
\end{theorem}

\cref{thm:space_and_time_main_ver} can be strengthened considerably
when the sweep construction is specified as a morphing circuit \cite{shaw2025lowering,shaw2026optimisingquantumerrorcorrection}
and endowed with resets. We observe in that setting that the extended time distance $d^{\mathrm{surg}}_{\mathrm{extime}}$ (allowing measurement \emph{and} reset faults, but not more)
can be doubled over the more generic lower bound of~\cref{thm:space_and_time_main_ver}.
We give an informal statement here, referring the reader to \cref{app:timelike-distance} for full details.

\begin{observation}[Dissection with resets (informal; see \cref{thm:dissection-with-resets})]
\label{thm:dissection-with-resets-main-ver}
    Consider a morphing circuit with resets built from 
    a suitable\footnote{
    Additional constraints ensure that,
    throughout the contraction circuit, the stabilizers 
    overlap with the support of section checks so
    as to detect measurement errors of the latter. These constraints can be imposed within our ILP scheduling framework, \cref{sec:fatcat}.
    %
    } choice of contraction trees
    (\cref{sec:background:morphing}),
    and define the surgery sweep with form
    \begin{equation}
        \mathsf{sweep}\left(\tilde{S} \cup V \right) = \mathsf{sweep}(\tilde{S} ) \circ \mathsf{sweep}\left(V \right).
    \end{equation}
    Then
    \begin{equation}
        d_{\mathrm{extime}}^{\mathrm{surg}}
        \geq \min\left(d_{\mathrm{extime}}',2t_{\mathrm{surg}}\right),
    \end{equation}
    where, roughly, $d'_{\mathrm{extime}}$ captures failure mechanisms from reset errors spreading into logical faults.
\end{observation}

Crucially, we can use this observation (and similar ones) in practice to create circuits for surgery with verifiably good extended time distance, see \cref{sec:timedistance_ilp} and the simulations in \cref{sec:simulations}.

\subsection{Threshold of dissection}\label{sec:dissection:threshold}

\cref{thm:space_and_time_main_ver} establishes that, for the class of
sweep circuits satisfying \cref{def:pass-through-main-ver}, the 
minimum distance under the phenomenological noise model of 
\cref{sec:background:codes_and_circuits} is bounded below by $\min(d',t_{\mathrm{surg}})$;
\cref{thm:dissection-with-resets-main-ver} shows that,
relaxing the requirements of \cref{def:pass-through-main-ver}
while introducing resets can, subject to some other constraints, strengthen the lower bound by doubling
its time-like distance. However, increasing $d', t_{\mathrm{surg}}$ concordantly
also increases the number of spacetime fault locations. A prudent
choice of base code, dissection, and sweep schedule must
be made for the surgery experiment to admit a threshold; under
what conditions does such a choice exist?

To appreciate the non-triviality of this inquiry, consider a 
na\"ive sweep construction for minimally-invasive surgery, in which
$\tilde S = S$. Suppose that $L_1$ is a minimum weight logical operator 
we wish to measure, and
each sweep consists of
\begin{equation}
    \mathsf{sweep}\left( S \cup V \right) = \mathsf{sweep}\left(S\right) \circ \mathsf{sweep}\left(V \right).
\end{equation}
Clearly, such a construction is sufficient to learn the eigenvalues
of $C$ and $L_1 = \prod_{v \in V} v$. Recall from \cref{sec:background:surgery}
that any proper, non-empty subset of $V$ multiplies to a Pauli operator which
anticommutes with at least one element of $S$; thus, $\mathcal{C}(S) \cap \langle V \rangle = \lbrace I, L_1 \rbrace$, which implies that the corresponding 
detector is supported on at least $2 |V|$ measurement outcomes.
As the section checks must be of bounded weight, such a detector's support then grows
as $\Omega(d)$.

Thus, to establish a threshold, we must show that a sweep measures
a set of spacetime detectors in which every detector is
incident to $O(1)$ spacetime fault locations, and conversely, that
every spacetime fault location is incident to $O(1)$ detectors.
Additionally, in the circuit noise setting, the detectors should
ensure that circuit distance is reduced from its phenomenological counterpart
by at most a constant factor.
We show that this is possible given an appropriate set cover 
$S = \bigcup_{i \in [s]} \Sigma^{(i)}$, which parameterizes
the sweep construction
\begin{equation}
    \mathsf{sweep}(S\cup V)=    \prod_{i=1}^{s}\left(\mathsf{sweep}\left(\Sigma^{(i)}\right)\cdot\mathsf{sweep}(V)\right).
\end{equation}
The key idea is that measuring the section checks $V$ in alternation with 
subsets of $S$ allows us to construct constant-size detectors from small
products of section checks which commute with the upcoming subset of $S$
to be measured; concurrently, we show that detectors can be formed
from small subsets of $S$ whose product commutes with $V$. 

We now elaborate on this construction in terms of a \emph{structural hypergraph}, following standard techniques in the surgery literature
(e.g.~Refs.~\cite{cross2024improved,williamson2026low,ide2025fault} and more).

\begin{definition}[Structural hypergraph]\label{def:structural-hypergraph}
    The \emph{structural hypergraph} $\mathcal{H} \coloneqq \mathcal{H}(V,S)$ 
    has vertices $V$ and edges $S$, whose incidence relation is specified by 
    the \emph{boundary map} $\partial_1: \mathbb{F}_2^S \to \mathbb{F}_2^V$, given as
    \begin{equation}
        \partial_1  \in \mathbb{F}_2^{V \times S}, \quad \partial_1[v,g] = \langle v, g \rangle
    \end{equation}
    for all $v \in V$, $g \in S$.
    Accordingly, we denote by $\ker \partial_1$ the set of 1-cycles.
\end{definition}

Now suppose that $H \in \mathbb{F}_2^{S \times 2n}$ is the binary symplectic parity check matrix
of the base code. Observe that, by \cref{def:structural-hypergraph},
a product of base code stabilizers $x^T H$, $x \in \mathbb{F}_2^{S}$,
lies in $\langle S \rangle \cap \mathcal{C} \left( V \right)$ if and only if $x \in \ker \partial_1$.
Moreover, if $y \in \ker H^T$, 
then $y$ corresponds to a subset of base code stabilizers whose product is identity, 
whereby it is vacuously true that 
\begin{align}
    y \in \langle S \rangle \cap \mathcal{C} \left( V \right) &\implies y \in \ker\partial_1\nonumber\\
    &\implies \ker H^T \leq \ker \partial_1.
\end{align}
This proves the following lemma.

\begin{lemma}\label{lem:persistent-stabilizer-quotient}
    For $x \in \mathbb{F}_2^{S}$, define the homomorphism
    \begin{equation}
        \phi: \mathbb{F}_2^{S} \to \langle S \rangle, \quad x \mapsto \prod_{x_s = 1} s.
    \end{equation}
    Then $\ker \phi = \ker H^T$ and by the First Isomorphism Theorem, we have
    \begin{equation}
        \ker \partial_1 / \ker H^T \simeq \langle S \rangle \cap \mathcal{C} \left( V \right) = \langle C \rangle.
    \end{equation}
\end{lemma}

The significance of \cref{lem:persistent-stabilizer-quotient} is that any two 1-cycles in
$\ker \partial_1$ correspond to the same persistent stabilizer if and only if
they differ by an element of $\ker H^T$. Thus, it suffices to find a sparse
\emph{quotient basis} of $\ker \partial_1 / \ker H^T$; we give a precise definition, specialized to
our application.

\begin{definition}[Sparse quotient basis of persistent stabilizers]\label{def:sparse-quotient-basis}
    Recall \cref{lem:persistent-stabilizer-quotient}
    and fix some basis $C$ of the persistent stabilizer group.
    For each non-identity $c \in C$, let $[c] \in \ker \partial_1 / \ker H^T$ be the corresponding coset;
    fix a representative $\mathbf{c} \in [c] \subseteq \mathbb{F}_2^S$.
    Construct 
    \begin{equation}
        \mathsf{R} \in \mathbb{F}_2^{C \times S}, \quad \mathsf{R}[c,s] = \mathbf{c}_s.
    \end{equation}
    We say $C$ is a \emph{sparse quotient basis} of the persistent stabilizers if there exists for all $c \in C$ a choice of $\mathbf{c} \in [c]$ such that
    $\mathsf{R}$ has bounded row, column weight.
\end{definition}

Note from \cref{def:sparse-quotient-basis} that each row of $\mathsf{R}$ is an indicator vector on $S$, and
each row $\mathbf{c}\in \mathbb{F}_2^S$ satisfies $\phi(\mathbf{c}) = c$. Thus, the row weights of $\mathsf{R}$
count the number of base code check measurements needed to infer each element $c\in C$;
we denote by 
\begin{equation}\label{eqn:cycle-check-factor-sets}
    S_c \defeq \left\lbrace s \in S : \mathsf{R}[c,s] = 1 \right\rbrace \subseteq S
\end{equation}
the set of all such base code checks.
Similarly,
the column weights count how many times each base code check measurement across all such inferences.

For the deformed code case, we may define analogously $\tilde \partial_1$ and $\tilde{\mathsf{R}}$
given a basis $\tilde C$ satisfying
\begin{equation}
    \langle \tilde C \rangle = \langle \tilde S \rangle \cap \mathcal{C}(V).
\end{equation}
Denote by $\tilde W$ a basis of $\langle V \rangle \cap \mathcal{C}(\tilde S )$. 
The interface, deformed codes may then be described by the following chain complexes:
\begin{alignat}{2}\label{eq:interface_cc}
&\mathrm{Interface:}\;&&\mathbb{F}^C_2 \xrightarrow{\mathsf{R}^T} \mathbb{F}^S_2 \xrightarrow{\partial_1} \mathbb{F}^V_2 \xrightarrow{\mathsf{U}} \mathbb{F}^{\{L_1\}}_2,\\\label{eq:deformed_cc}
&\mathrm{Deformed:}\;&&\mathbb{F}^{\tilde C}_2 \xrightarrow{\tilde{\mathsf{R}}^T} \mathbb{F}^{\tilde S}_2 \xrightarrow{\tilde\partial_1} \mathbb{F}^V_2 \xrightarrow{\tilde{\mathsf{U}}} \mathbb{F}^{\tilde{W}}_2,
\end{alignat}
where, in the interface case\footnote{
As pointed out in prior work \cite{cowtan2024css,cross2024improved}, this implies $\partial_1$ is a check matrix of the classical repetition code on $|V|=h$ bits. 
}, $\mathsf{U} = 1^{|V|}$; 
and in the deformed case, $\tilde{\mathsf{U}}$ maps section checks to their products which reside
in $\tilde W$.
Indeed, the span of the co-cycle basis\footnote{
In standard subspace surgery, $\tilde{\partial}_1=0$ and a natural basis of co-cycles is simply $\tilde W=V$.     
} $\tilde{W}$ necessarily contains $L_1$ but also other elements of $\langle V\rangle$ that commute with $\tilde S$.

Because of the conditions imposed on $V$ and $\tilde S$ in \cref{sec:background:surgery}, we have $\langle C\rangle\le\langle\tilde S\rangle\le\langle S\rangle$ and
\begin{equation}
\langle C\rangle=\langle\tilde C\rangle=\langle S\rangle\cap\mathcal{Z}(\mathcal{G})=\langle S\rangle\cap\mathcal{Z}(\tilde{\mathcal{G}}).
\end{equation}
In both the interface and deformed codes, persistent stabilizers are comprised precisely of products of base code stabilizers 
commuting with $V$.

\begin{figure*}
    \centering
    \includegraphics[width=0.8\linewidth]{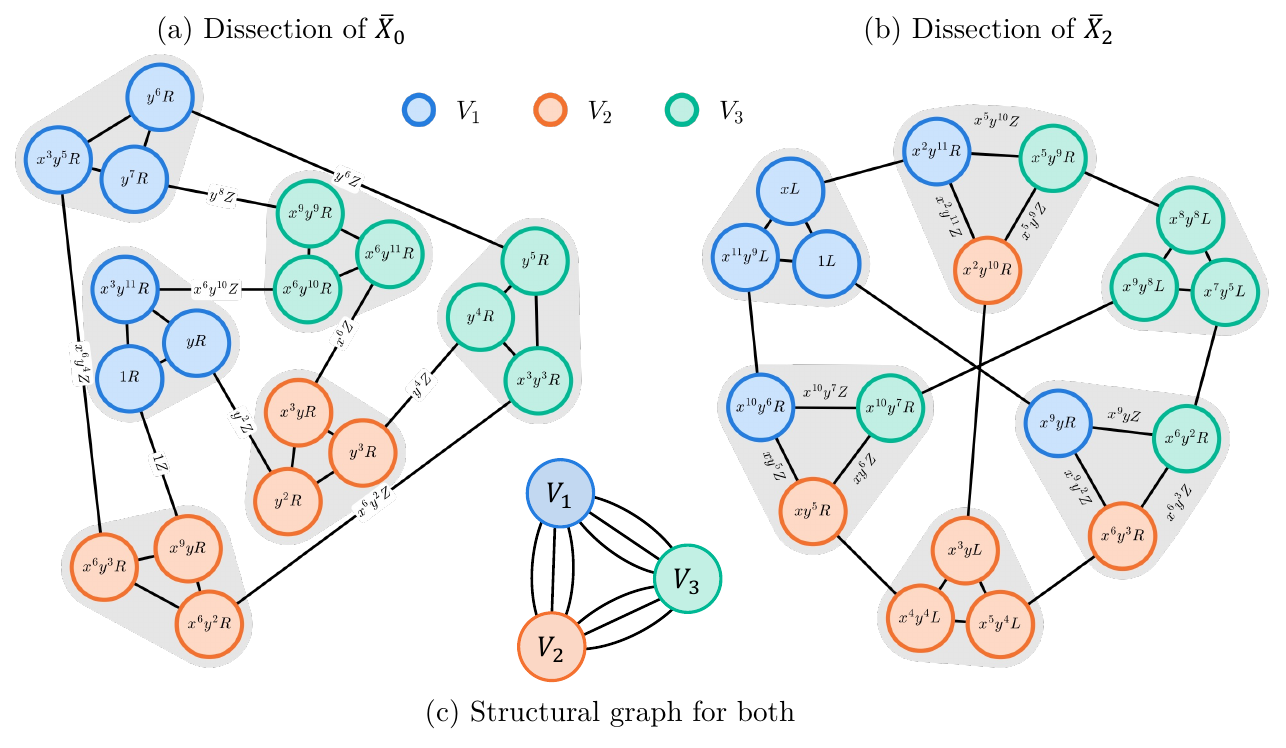}
    \caption{(a and b) Visualizing the two-gross code dissections of \cref{tab:twogross_dissections} as graphs, where nodes are the qubits of the logical support, colored according to their section, and edges (not to be confused with the physical couplers between qubits which are not drawn) represent the $Z$ checks overlapping the logical support on two qubits each. The labeled edges go between different sections, and so represent so-called broken $Z$ checks that anticommute with some sections. Broken checks individually become gauge operators in the interface code and only certain products of them are persistent stabilizers. (c) The structural hypergraph (\cref{def:structural-hypergraph}) happens to be a (multi-)graph for these examples. It results from collapsing the colored sections pictured here into single super-nodes and draws only the broken checks as edges. Note that the dissection of $\overline{X}_1$ has a graph isomorphic to the graph for $\overline{X}_0$. In fact, each section of $\overline{X}_0$ maps to the same-index section of $\overline{X}_1$ under the code and connectivity graph automorphism defined by the qubit map $\varphi(pL+qR)=\sigma(q)xy^3L+\sigma(p)x^{-3}yR$ and $\sigma(x^ay^b):=x^{-3a+2b}y^{2a+3b}$ a homomorphism on the polynomial ring.}
    \label{fig:structural_hypergraphs_of_twogross}
\end{figure*}

\begin{table}
    \centering
    \begin{tabular}{|c|c|c|c|}
        \hline
         \multirow{2}*{code} & \multirow{2}*{checks} & center & centralizer mod\\
          & & (stabilizers) & center (logicals) \\\hline\hline
         Base & $S$ & $\langle S\rangle$ & $\langle L\rangle$\\
         Interface & $S\cup V$ & $\langle C\cup \{L_1\}\rangle$ & $\langle \tilde L\rangle$\\
         Deformed & $\tilde S\cup V$ & $\langle \tilde C\cup\tilde W\rangle$ & $\langle \tilde L\rangle$\\\hline
    \end{tabular}
    \caption{Summarizing the notation used to describe the codes encountered in surgery measuring a single logical $L_1$ of the base code. The center and centralizer are those of the group generated by the checks.}
    \label{tab:alliterative_table}
\end{table}

We can now state informally the threshold result for minimally-invasive surgery,
deferring a fuller treatment to \cref{app:minimally-invasive-threshold}. 

\begin{theorem}[Threshold for minimally-invasive surgery (informal; see \cref{thm:minimally-invasive-threshold})]\label{thm:minimally-invasive-threshold-main-ver}
Consider a family of qLDPC base codes on $n$ qubits with growing
distance, and a dissection of $L_1$ for each code. Suppose the checks
in $S\cup V$ have bounded weight and each qubit participates in a
bounded number of them. If the persistent stabilizers admit a basis
$C$ for which $\mathsf{R}$ has bounded row and column weights, and
if for some constant $a>0$ independent of $n$,
\begin{equation}
    \min(d',t_{\mathrm{surg}})\geq a\log\left(n(t_{\mathrm{pre}}+t_{\mathrm{surg}}+t_{\mathrm{post}})\right),
\end{equation}
then there is a choice of minimally-invasive sweeps and decoders for
which the surgery experiment of \cref{fig:anatomy_of_surgery} admits a
threshold under local stochastic Pauli noise.
\end{theorem}



\subsection{Auxiliary-free surgery with a threshold for gross codes}\label{sec:dissection:scaling_family}

We conclude this section by
instantiating the result of \cref{thm:minimally-invasive-threshold-main-ver}. 
Concretely, we construct an explicit
auxiliary-free, minimally-invasive surgery protocol
for the infinite family of $[[N, k=12, d = \Omega(\sqrt{N})]]$ bivariate bicycle codes~\cite{bravyi2024high} known as \emph{gross codes}.
Our construction supports a complete CSS logical basis
via measurement of a set $V$ of weight-6 section checks partitioning a logical operator.
Moreover, this protocol admits a threshold: in addition
to the base codes' growing distance and the bounded section check weight,
we will prove that the deformed code $\tilde{\mathcal{G}}$ has distance at least $d/4$ and that 
the persistent stabilizers admit a basis $C$ which is also a sparse
quotient basis in the sense of \cref{def:sparse-quotient-basis}.

Recall from \cref{sec:background:codes_and_circuits} the gross
code notation $\mathscr{G}_{a,b}$ for $a, b\in \mathbb{Z}^+$
with $127\nmid\gcd(a,b)$.
\cref{thm:gross-parameters} established that the gross 
code family $\lbrace \mathscr{G}_{a,b}\rbrace$ exhibits 
growing distance, satisfying one of the key criteria delineated
in \cref{thm:minimally-invasive-threshold-main-ver}, under which a minimally-invasive
surgery protocol admits a provable threshold; \cref{thm:informal-scaling}
establishes the remaining criteria. 

\begin{theorem}[Threshold for gross code dissections (Informal; see~\cref{app:scaling-theory})]\label{thm:informal-scaling}
    Let $a,b\in\Z^+$ with $127\nmid\gcd(a,b)$ parameterize the $[[72ab, 12, d]]$ gross
    code $\mathscr{G}_{a,b}$. There exists a complete logical
    $X$, $Z$ basis of $\mathscr{G}_{a,b}$, denoted $L$, 
    satisfying the following:
    \begin{enumerate}
        \item for all $L_1 \in L$, there exists a partition
        of $\supp(L_1)$ into a set $V$ of weight-6 section checks
        such that the deformed code defined by the gauge group
        $\tilde{\mathcal{G}}=\langle \tilde{S}\cup V\rangle$
        has distance at least $d/4$; and

        \item the persistent stabilizers admit a basis $C$ whose corresponding
        representation as a sparse quotient basis $\mathsf{R}$ (\cref{def:sparse-quotient-basis})
        has row, columns weights at most 3;
        explicitly, each basis element of $C$ is a product of at most three checks in $S$,
        and each base check in $S$ appears in at most three basis elements in $C$.
    \end{enumerate}
\end{theorem}

The full details are deferred to \cref{app:scaling-theory}. 
\cref{thm:family_has_growing_dist} establishes the growing distance of the gross family, while
\cref{thm:gross-logical-basis} and \cref{thm:deformed-distance} construct a
complete logical basis and their partition into section checks which 
preserve the deformed code distance by at least a $1/4$ factor.
Finally, \cref{thm:deformed-z-basis} constructs an explicit sparse quotient basis
$\mathsf{R}$ for the persistent $Z$-type stabilizers arising from the dissections
of a complete $X$-type logical basis;
the antipode map gives the corresponding result for the $Z$-type logicals.
From these results, we hope to both 
showcase
the applicability of dissection as a framework
for surgery and to share 
techniques for constructing and analyzing dissection protocols, 
which we believe are generalizable to other families of bivariate bicycle
codes~\cite{bravyi2024high} and two-block algebra codes~\cite{lin2023quantumtwoblockgroupalgebra}.

\section{ILP-based circuit scheduling framework}
\label{sec:fatcat}

\begin{figure*}
    \centering
    \includegraphics[width=0.85\linewidth]{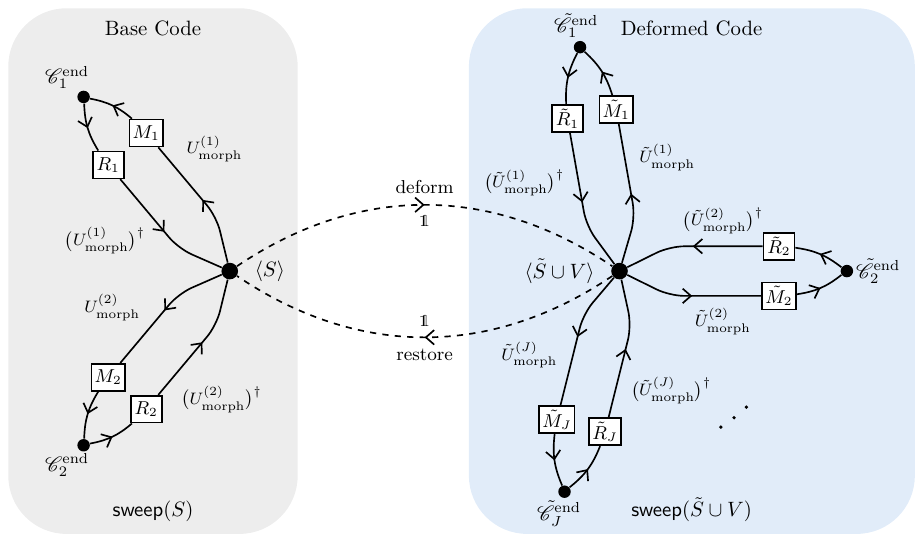}
    \caption{Surgery, \cref{fig:anatomy_of_surgery}, performed by implementing both $\mathsf{sweep}(S)$ for the base code and $\mathsf{sweep}(\tilde S\cup V)$ for the deformed code using morphing circuits, \cref{def:morphing_circuit}. This divides each sweep into stages, here two on the base code side and $J$ on the deformed code side (in practice, \cref{sec:simulations}, $J=3,4$ or $5$). Each sweep is scheduled with our ILP framework. We make two comments. First, any auxiliary qubits and auxiliary-supported stabilizers are included in the check sets $S$, $\tilde S$, and $V$. Second, the transition between base code and deformed code happens at the mid-cycle, and is viewed as simply a change in the subsequent schedule with no non-trivial physical operation. Though we don't explore it here, in certain cases \cite{shaw2025lowering,shaw2026optimisingquantumerrorcorrection}, like the surface code, circuit- and state-level details may make a transition between end-cycle codes the quicker path, e.g.~if gates can be removed due to acting trivially on a given auxiliary state \cite{shaw2026private}.}
    \label{fig:surgery_sweep_via_morphing}
\end{figure*}

In this section, we detail how to set up an integer linear program whose solution specifies a physical circuit of 2-qubit Clifford gates, measurements, and resets that implements an arbitrary sweep in the morphing framework, \cref{def:morphing_circuit}. This enables us to schedule circuits for surgery, which requires circuits for both $\mathsf{sweep}(S)$ and $\mathsf{sweep}(\tilde S\cup V)$ to be run in the sequence shown in \cref{fig:anatomy_of_surgery}. The morphing stage breakdown of a surgery experiment is shown schematically in \cref{fig:surgery_sweep_via_morphing}.

We use an automated morphing circuit scheduling framework similar to those appearing in previous works, in particular Refs.~\cite{wolanski2025automated,anker2025optimized}, in which the scheduling problem is conveniently cast as an integer-linear programming (ILP) problem. Our framework is completely general and can be applied to any protocol (e.g., logical memory or measurement) within the context of purely contracting morphing circuits~\cite{shaw2026optimisingquantumerrorcorrection}; it also accommodates circuit scheduling for non-CSS codes, such as those for a logical $\overline{Y}$ measurement. The input to the scheduling problem consists of the following: (a) a mid-cycle subsystem code definition and (b) candidate contraction circuits to contract each check of the mid-cycle subsystem code---these contraction circuits typically assume a fixed qubit connectivity. We also fix the number of stages $J$ of the morphing circuit. A scheduled circuit can be defined by the set of boolean decision variables $v(t,i,x_i)\in\{0,1\}$, which takes the value 1(0) if contraction circuit $x_i$ is used (is not used) to measure check $i$ in stage $t\in\{0,\dots,J-1\}$, where $x_i$ denotes a candidate contraction circuit for check $i$. 

We provide a minimal set of constraints defining the space of legal schedules in our ILP formulation as follows. We first require that every check be measured at least once in every sweep:
\begin{equation}
\sum_t \sum_{x_i} v(t,i,x_i) \geq \rho^{\mathrm{check}}_i \geq 1~~\forall~i, \label{eqn:check_measured_at_least_once}
\end{equation}
where $\rho^{\mathrm{check}}_i \geq 1$ is a user-defined redundancy requirement for check $i$. 
Furthermore, it is unphysical to measure a check with more than one contraction circuit in a given stage, so we require
\begin{equation}
\sum_{x_i}v(t,i,x_i) \leq 1~\forall~i,t.
\label{eqn:one_contraction_per_stage}
\end{equation}
Next, we precompute the function $C(i,x_i;j,y_j)\in\{0,1\}$ that indicates whether scheduling contraction of check $i$ with circuit $x_i$ is \emph{compatible} with scheduling contraction of check $j$ with circuit $y_j$ in the same morphing stage: compatibility [$C(i,x_i;j,y_j)=1$] means that both checks commute, that the measurement root qubits are distinct, that no gates in the contraction circuits conflict, and that the circuits otherwise correctly contract the checks when executed simultaneously (in the same stage). Then, we require
\begin{equation}
v(t,i,x_i) + v(t,j,y_j) \leq C(i,x_i;j,y_j) + 1~\forall~t, (i,x_i), (j,y_j).
\label{eqn:compat}
\end{equation}

Correctly \emph{building up} the entire stabilizer group (center) of the measured checks requires additional constraints. We now spell out an intuitive and completely general formulation which guarantees at least one correct buildup of all stabilizers (and without requiring that supercheck stabilizers be built up in subsequent stages, as is typical in the context of defective components strategies~\cite{Debroy_2025,anker2025optimized}).
To this end we introduce a new decision variable $p(t,i,s,r)\in\{0,1\}$ to indicate if measurement of check $i$ in stage $t$ will \emph{participate} in measuring stabilizer $s$. The index $r\in\{1,\dots,J-1\}$ indicates the redundancy index to allow multiple stabilizer build-ups in a sweep. We also let $I(s)$ be the set of checks whose product gives stabilizer $s$, and the constant $A(i,j)=1(0)$ to indicate whether check $i$ anti-commutes (commutes) with check $j$. Then, first defining the flag variable
\begin{equation}
f(t,i) = \sum_{x_i} v(t,i,x_i)~\forall~t,i,
\end{equation}
which indicates whether check $i$ is measured in some way in stage $t$, proper buildup is ensured by the following constraints: 
\begin{equation}
\sum_r p(t,i,s,r) \leq f(t,i)~\forall~t,i,s
\label{eqn:p_leq_f}
\end{equation}
\begin{eqnarray}
\begin{aligned}
    \sum_t p(t,i,s,r) &= q(s,r) ~\forall~s, i\in I(s),\\
    p(t,i,s,r) &= 0~\forall~t,s,r, i\notin I(s),
\end{aligned}
\label{eqn:sump_eq_1}
\end{eqnarray}
where $q(s,r)$ is a binary variable indicating the buildup of stabilizer $s$ with redundancy index $r$.
Equation~\eqref{eqn:p_leq_f} enforces that check $i$ can only participate in measuring $s$ at layer $t$ if it is measured, but participation is not required; Eq.~\eqref{eqn:sump_eq_1} enforces that each check $i\in I(s)$ should participate exactly once in building up the $r$th copy of $s$ over the $J$ stages, for each $s$. Finally,
\begin{equation}
f(t,i)\sum_{t'<t}\sum_{j\in I(s)} p(t',j,s,r) A(i,j) = {0\,\mathrm{mod} 2}~\forall~t,i,s,r.
\label{eqn:no_kickout}
\end{equation} ensures that partial measurements of $s$ are not kicked out of the ISG by intervening anti-commuting check measurements. This final constraint can be linearized through standard ``big M" methods. 

We ensure that stabilizers are built up at least $\rho^{\mathrm{stab}}_s$ times
\begin{equation}
    \sum \limits_r q(s,r)\geq \rho^{\mathrm{stab}}_s\geq 1. \label{eqn:build_up_at_least}
\end{equation}
Finally, we also forbid the contraction of stabilizers that just expanded, i.e., 
\begin{equation}
    f(t, i) + f(t+1\,\mathrm{mod}\, J,\ i) \leq 1. \label{eqn:no_subsequent}
\end{equation}

With the variables and constraints defined above we maximize the total number of stabilizer build-ups, and hence detectors using the objective term
\begin{equation}
    \max \Big[\sum \limits_{s,r} q(s,r) \Big]. \label{eqn:maximize_detectors}
\end{equation}
This objective also promotes participation, which means that there usually exist $s$ and $r$ such that $p(t,i,s,r)=f(t,i)$ if $f(t,i)=1$. Finally, the participation variables $p(t,i,s,r)$ can be used to define detectors in the circuit (see Appendix~\ref{app:ilp:detectors} for details).


\subsection{Achieving the optimal time overhead for dissection} \label{sec:timedistance_ilp}

Placing additional constraints in the ILP formulation can enable surgery implemented with morphing sweeps to match the time overhead of surface code lattice surgery \cite{horsman2012surface} and surgery implemented with static sweeps \cite{williamson2026low}, i.e. the time distance equals the number of stages. In this section, we present some necessary constraints to achieve this time overhead. These constraints also turned out to be sufficient for cases of interest, the measurement of single- and joint logicals of the two-gross code.

First, we recall that such a construction is possible in principle. Ref.~\cite{shaw2026optimisingquantumerrorcorrection} showed that the extended time distance associated to the operator $V$ is at most $2\rho^{\mathrm{stab}}_V$. 
They also provided examples where this bound is achieved for the toric code in a 2-stage morphing sweep, resulting in extended time distance of 1 per stage. 

Since the simultaneous measurement of memory and section checks requires at least 3 stages, we aim to get an extended time distance gain of 4 in a 4-stage sweep by measuring the section checks twice, i.e., $\rho^{\mathrm{check}}_{V_i}=2\ \forall i \in \{1,2,3\}$. In \cref{app:timelike-distance} we argue that subsequent measurements of section $V_i$ should be interleaved with stabilizer measurements along each support of the section, in the corresponding Pauli basis. This is to avoid a data qubit error on the support of $V_i$ misleading two subsequent measurements of that section and annihilating itself without flipping any other detector in that sweep. We impose this necessary condition in the ILP formulation, by fixing the stages in which the section checks are measured, and requiring at least one stabilizer to cover each qubit support of the sections in the stages in-between. Although we could not prove that this condition is sufficient in general, we observed no counter-examples for any of the logical measurements (and numerous variants thereof) on the two-gross code, presented in \cref{sec:lpu_modes}.

\subsection{Controlling the spacelike distance} \label{sec:spacedistance_ilp}

In some early examples of joint measurements (weight-16 sections contracted in 4 steps), we observed a counterintuitive behavior. Allowing for any 4-step contraction circuits for memory checks as well (that can be measured in 3 steps) yielded more detectors, but increased the logical error rate (using Relay-BP \cite{mullerImprovedBeliefPropagation2025} as a decoder). Suspecting a higher number of hook errors in the more relaxed setting, we made an attempt to reduce the number of low-weight circuit logicals. Bootstrapping the scheduling problem with a SAT-problem for the full circuit-distance seemed intractable for the two-gross code.

To overcome this limitation, we first checked that all weight-12 logical operators of the end-cycle code of the memory schedule \cite{shaw2025lowering} are images of the weight-18 logicals of the mid-cycle code. Having all weight-18 and weight-20 logicals of the two-gross code available ($\mathcal O (1000)$ representatives), we have set up a number of slack variables and constraints in the ILP formulation that tracked the weight of each logical representative as a function of the $v(t,i,x_i)$ variables (see Appendix~\ref{app:ilp:spacelike_distance} for details). The integer variable storing the weight of the spacelike operators in every time step, could then be used in both constraints and objectives. 

Owing to the computational cost of optimization problems involving many slack variables, we decided to bound the number of weight-12 spacelike logicals, the idea being that the number of spacelike logicals {\it (i)} is a lower-bound on the circuit logical count of that weight; {\it (ii)} implies a large number of circuit logicals with similar weight (by propagating subsets of each representative through the circuit). Despite this problem giving feasible solutions, simultaneous optimization for detector count was still out of reach. Therefore, we reduced the number of tracked logicals to those that were observed to be reduced in weight in the feasible solutions. 

Comparisons of low-$p$ logical error rates have been promising, but the correlation between the number of low-weight spacelike and low-weight circuit logicals remained unclear. The recent release of the distance certification package \texttt{tropidist} \cite{cheng2026certifying} enabled us to exactly enumerate all low-weight circuit logicals in the ILP-scheduled circuits. Interestingly, we found little-to-no correlation between the number of spacelike and circuit logicals (see \cref{sec:circuit_distances} for details). We therefore think that a more detailed study on this topic could yield better constraints and objectives.

\section{Simulations}
\label{sec:simulations}

In this section, we present the simulated logical error rates of the morphing memory circuits of the one-, two-, and three-gross codes. Compare the performance of the corresponding minimally-invasive surgery experiments, by dissecting an $\overline{X}$ logical of each code into sections of weight 6 and measuring the sections without using a single additional auxiliary qubits. Extending the connectivity of the two-gross code with auxiliary qubits, we construct and benchmark a code block with a Clifford-complete logical gate set. We compare the performance of the minimally-invasive $\overline{X}_0$ surgery with an invasive, subspace surgery scheme that has slightly higher time overhead but retains the degree-7 connectivity of the Clifford-complete construction. Finally, we study the performance of auxiliary-free $\overline{X}_0$ measurement in the presence of defective qubits both along and away from the measured logical.

The simulations presented in this section were all performed using the circuit noise model defined in \cref{sec:background}. Memory and surgery experiments are described in \cref{fig:anatomy}; the latter was simulated with $t_\text{pre} = t_\text{post} = 1$. For decoding, we used the Relay-BP decoder from Ref.~\cite{mullerImprovedBeliefPropagation2025} with 80 initial BP iterations, followed by up to 1201 legs with 60 iterations each, until 20 converged solutions were found. The memory parameters ($\gamma_\text{min},\gamma_\text{max}$) were optimized separately for each experiment, \cref{app:decoder}. The simulated circuits and data used to make the figures in this section can be found in a Zenodo repository~\cite{zenodo}.


\subsection{Memory}
\label{sec:simulations:setup}

\begin{figure*}
\centering
\begin{minipage}[t]{.47\textwidth}
    \centering
    \includegraphics[width=1\linewidth]{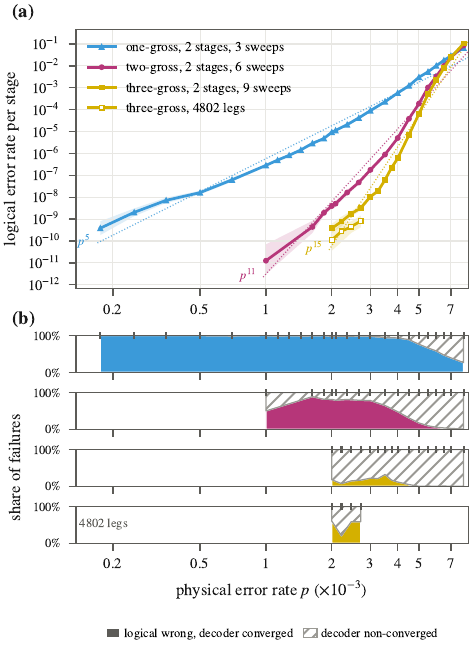}
    \caption{Logical error rate of morphing-based memory experiments. (a) Dotted lines are power-laws close to the scaling behavior in the sampled regime to guide the eye, they do not intend to predict performance. While there is a pseudo-threshold near $p=7\times10^{-3}$, this is also where Relay-BP decoder performance deteriorates due to non-convergence. (b) Non-convergence is especially severe for the three-gross code using the same 1201 Relay-BP legs as for the smaller codes. Re-decoding only the failed three-gross shots with 4802 legs rescues some of them, and the logical error rate improves.}
    \label{fig:memory}
\end{minipage}\hfill
\begin{minipage}[t]{.47\textwidth}
    \centering
    \includegraphics[width=1\linewidth]{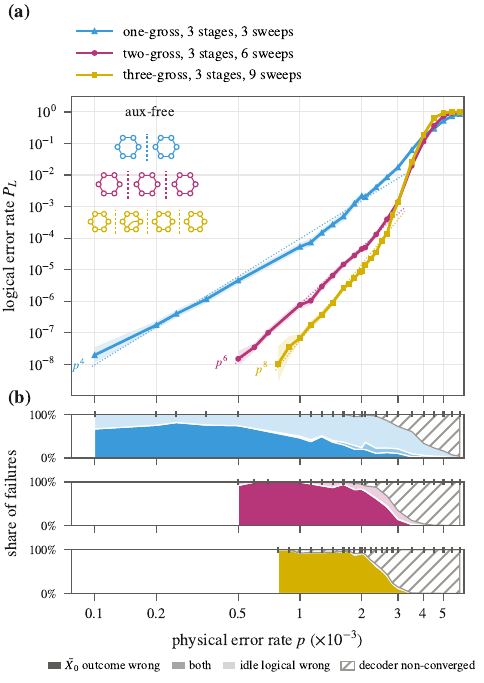}
    \caption{Logical error rate of auxiliary-free $\overline{X}_0$ measurement circuits. (a) The mid-cycle codes are one-gross, two-gross and three-gross codes, with 3, 6 and 9 sweeps respectively of 3-stage schedules. Dotted lines are power-laws close to the scaling behavior in the sampled regime to guide the eye, they do not intend to predict performance. (b) As for memory, Relay-BP decoder performance deteriorates at higher $p$ values due to non-convergence. At lower $p$ the measurement observable related errors dominate.}
    \label{fig:x0_aux_free_compare}
\end{minipage}
\end{figure*}

In this section we implement fault-tolerant memory with the gross code family. We use the connectivity described in \cref{sec:background:morphing} which is induced by a choice of Shaw-Terhal homomorphism. Any choice supports several 2-stage morphing circuits with contracting circuits three $\mathsf{CNOT}$ steps long. We summarize the circuit design freedom for these memory circuits in \cref{app:morphing_memory_scheduling}.

For each code -- one-, two-, and three-gross -- we chose a homomorphism and circuit. For the one- and two-gross codes, we used the $y$-homomorphism-induced connectivity and scheduled memory circuits with our ILP tool described in \cref{sec:fatcat}. This will arbitrarily choose one of the schedules described in 
\cref{app:morphing_memory_scheduling}, and we can verify that the result has circuit distance 6 and 12, respectively for the two codes, matching the end-cycle code distances, see \cref{tab:gross-family}. For the three-gross code, however, while we knew the end-cycle distance of the $xy$-homomorphism-induced connectivity to be 18 (the other homomorphisms give 16), circuits on that connectivity yielded circuit distances 14, 16, or 18. The only Shaw-Terhal translationally-invariant schedule with circuit distance 18 is the one indicated by \cref{tab:gross-family}, which is ultimately what we simulated.


\Cref{fig:memory} shows the logical error rate of the memory circuits for the one-, two- and three-gross codes. The performance of the two-gross code is in line with the previous values in the literature \cite{wills2026concatenating}, although here we used a different schedule with the same circuit distance.

\subsection{Auxiliary-free measurements} \label{sec:auxfree}





Next, we dissect an $X$ logical operator of each code in the gross family. In each case the $\overline{X}_0$ logical was dissected into weight-6 sections. Dissections of minimum weight logicals for the gross code and two-gross code (\cref{tab:twogross_dissections}) were found that preserved the base code distance. For the three-gross code, we could dissect a weight-36 logical while preserving the code distance of at 24. However instead, in order to keep the maximum weight of the stabilizers as low as possible, we decided to use the dissection of a minimum-weight logical (weight-24) that has a mid-cycle code distance of 22. 

\begin{figure*}[!th]
    \centering
    \includegraphics[width=0.76\linewidth]{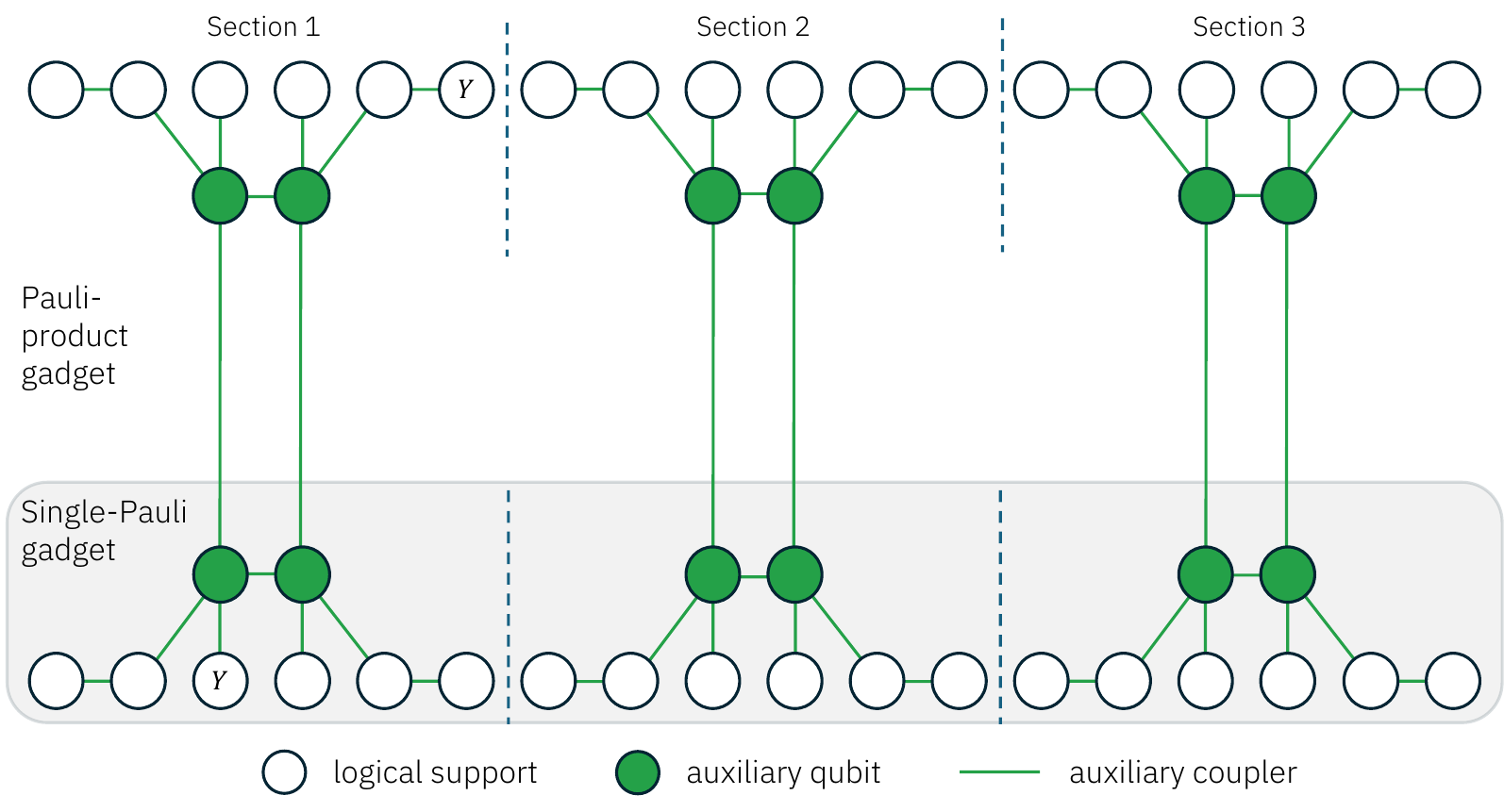}
    \caption{Dissection gadgets to create a Clifford-complete construction with fixed, low-degree connectivity. (Bottom) The gadget to measure a single, weight-18 logical Pauli operator of the two-gross code. We introduce 6 auxiliary qubits, 2 per section check, which form 3 Bell pairs at the mid-cycle. We also include additional couplers. These are generally distinct from couplers required for memory, which are not shown. Each qubit in the logical support is connected to 5 memory couplers, bringing each qubit's degree to 7 or less. (Altogether) To measure a Pauli product, two of the single-Pauli gadgets communicate through 6 additional couplers. In this case, the mid-cycle auxiliary state is a 4-qubit GHZ state. If the Pauli product is $\overline{Y}_i$ (the product of single Paulis $\overline{X}_i$ and $\overline{Z}_i$), then two nodes in this picture must be identified, e.g.~the qubit labeled $Y$. Including the 5 memory couplers, this shared qubit's degree is 7.}
    \label{fig:twogross_dissection_gadgets}
\end{figure*}

We added additional connections to each code's memory connectivity to ensure that the induced subgraph of each section is a ring. This choice is not unique, but we found several choices have the same circuit distance and so picked one arbitrarily. Note, one of the connections in each ring is not necessary for the contraction of the check.

The sweep over the deformed stabilizers consists of the two memory stages, identical to those in \cref{fig:memory}, and the $n+1$ sections of the $n$-gross code are measured in a third stage. The number of sweeps were chosen such that the extended time distance matched the distance of the memory circuit. However, the actual circuit distance of the dissection experiment on the three-gross code is reduced to 16, despite the higher memory distance.

\Cref{fig:x0_aux_free_compare}(a) shows the surgery comparison between the one-, two-, and three-gross codes. The difference in logical error rates is more pronounced between the one- and the two-gross codes than between the two- and the three-gross codes. To explain this difference, we show the contribution of different contributions to the logical error rate on \cref{fig:x0_aux_free_compare}(b). At low physical error rates, the contribution of memory errors is significant in the one-gross code, indicating that 3 sweeps is indeed sufficient to get an accurate logical measurement. On the other hand, the failures in the two- and three-gross codes are mostly due to logical measurement faults. This suggests that increasing the maximum stabilizer weight in the deformed code (i.e. the weight of the measured logical) requires a higher extended time distance than the circuit distance. Additionally, convergence failures contribute more to the larger codes, especially at higher physical error rates.

\subsection{Clifford-complete construction}
\label{sec:lpu_modes}

To construct a Clifford-complete logical processing unit for the two-gross code, we start from three weight-18 logical $\overline{X}_i$, $i \in \{0,1,2\}$, operators and the $\overline{Z}_i$ (also weight-18) that anticommutes with them. Shifting these six operators one can define a complete logical basis. To implement the full Clifford group on eleven qubits (the
twelfth logical qubit serves as the pivot qubit) it is sufficient to have means to perform $\overline{X}_i$, $\overline{Y}_i$, and $\overline{Z}_i$ single logical measurement, as well as $\overline{X}_i\overline{X}_j$ and $\overline{Z}_i\overline{Z}_j$ for all pairs of logicals for $i,j \in \{0,1,2\}$. See Appendix~\ref{app:construct_lpu} for more details.

For the construction of the connectivity graph and syndrome extraction circuits, we set objectives similar to Ref.~\cite{yoder2025tour}, namely
\begin{itemize}
\item[(i)] the maximum qubit degree in the connectivity should not exceed seven,
\item[(ii)] the time-overhead of the surgery (in number of stages) should equal the circuit distance of memory,
\item[(iii)] the contraction circuit depth is minimal, i.e., $\lceil\log_2(w)\rceil$ steps for a weight-$w$ check.
\end{itemize}

\begin{figure*}[t]
\centering
\begin{minipage}[t]{.47\textwidth}
\centering
    \includegraphics[width=1\linewidth]{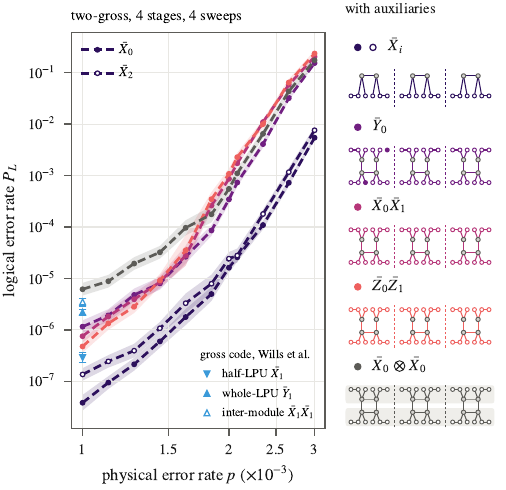}
    \caption{Logical error rates for surgeries on the two-gross mid-cycle code. All take place on a single module except the inter-module $\overline{X}_0 \otimes \overline{X}_0$ measurement, and all utilize some auxiliary qubits. Glyphs on the right show the qubit connectivities schematically. For comparison, we display the latest known surgery performance based on the tour de gross circuits \cite{yoder2025tour} at $p=10^{-3}$. Wills et al.~\cite{wills2026concatenating} found with $S=20$ (similar to our Relay-BP setting), for the $\overline{X}_1$, $\overline{Y}_1, \overline{X}_1 \otimes \overline{X}_1$ modes the logical performance at $p=10^{-3}$ to be $(2.9^{+0.7}_{-0.6}) \times 10^{-7}$, $(2.2^{+0.3}_{-0.2}) \times 10^{-6}$, and $(3.5 \pm 0.6) \times 10^{-6}$, respectively, which are close to the morphing circuits' performance.}
    \label{fig:plot3}
\end{minipage}\hfill
\begin{minipage}[t]{.47\textwidth}
\centering
    \includegraphics[width=1\linewidth]{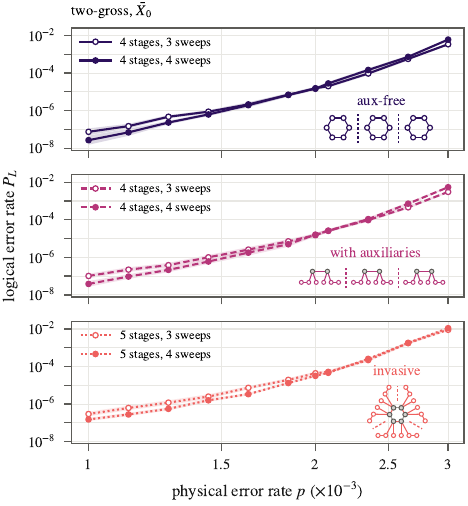}
    \caption{Logical error rate for different dissection options for measuring $\overline{X}_0$ in the two-gross mid-cycle code. The dissection connectivity for auxiliary free, auxiliary and invasive surgeries are displayed with glyphs. Except for the invasive surgery, which has five stages, four stages are sufficient to schedule the rest of the sweeps. All circuits but the invasive used space distance optimizations in their ILPs. All circuits measure the section checks twice per sweep. Using the ideas in \cref{sec:timedistance_ilp}, we get extended time distance of 12 using three sweeps. However, an extra sweep improves logical error rate at lower $p$ values.}
    \label{fig:plot1}
\end{minipage}
\end{figure*}

The connectivity used to measure the checks of the two-gross code is determined by the $f_y$ homomorphism as before. In order to measure all the required logicals while still achieving (i), we dissect the weight-18 logicals into three weight-6 sections and add two auxiliary qubits per section (36 qubits in total). Each section picks up $X$ support on its corresponding auxiliary qubits and the auxiliaries come with a set of $XX$ and $ZZ$ stabilizers for $\overline{X}$ and $\overline{Z}$ measurements. For joint measurements the ancilla pairs of corresponding section pairs have $X^{\otimes4}$ and $Z_iZ_j$ supported on them (see \cref{fig:twogross_dissection_gadgets}). This way, single $\overline{X}$ and $\overline{Z}$ logicals can be measured using 3-step contraction circuits (CX depth of 6), while $Y$ logicals and joint measurements will require alternating stages of 3- and 4-step contractions (CX depth of 7).

The 4-stage sweep condition (ii) can be fulfilled for $\overline{X}_0,\, \overline{X}_1,$ $\overline{Z}_0,\, \overline{Z}_2$ as well as $\overline{X}_0\overline{X}_1$ and $\overline{Y}_0$. Since broken checks are either all in $T^{(2)}$ (or all in $T^{(1)}$), all superchecks build up in the same stage. Furthermore, since every qubit has at least one check from both $T^{(1)}$ and $T^{(2)}$, the schedule $\mathsf{sweep}(V)\mathsf{sweep}(T^{(1)})\mathsf{sweep}(V)\mathsf{sweep}(T^{(2)})$ satisfies the necessary condition in \cref{app:timelike-distance} for circuit noise. We found that the extended time distance indeed grew by one in every stage.

For the $\overline{X}_2$ and $\overline{Z}_0\overline{Z}_1$ logicals, there are broken checks from both Shaw-Terhal memory stages, $T^{(2)}$ and $T^{(1)}$. Mixed persistent stabilizers, meaning those that are products of checks from both $T^{(1)}$ and $T^{(2)}$, cannot be measured in the 4-stage sweep above. The generating set $C$ of persistent stabilizers is therefore chosen to minimize the number of mixed stabilizers -- in these cases two are mixed -- which can then be left unmeasured. Importantly, because of the redundancy in BB code checks, it happens that dropping the two mixed stabilizers does not reduce the rank of the stabilizer group for $\overline{X}_2$ and $\overline{Z}_0\overline{Z}_1$, and the deformed codes are therefore still gauge-fixings of the interface codes (dissection condition 4b in \cref{sec:background:surgery}).

The actual circuit schedules used in the different logical measurements were obtained using the ILP scheduling tool in \cref{sec:fatcat} including the constraints for the time- and spacelike distances with an objective to maximize the number of detectors. Note that, for $\overline{X}_2$ we dropped the spacelike distance constraints.


For the data shown in \cref{fig:plot3} we used 4 sweeps, and extended time distance of 16, so the logical error rates are less limited by the time distance (while in principle, as per \cref{sec:timedistance_ilp}, 3 sweeps are sufficient for extended time distance of 12). We continue to observe the correlation between the weight of the measured logical and the logical error rate. That is, $\overline{X}$ logicals perform an order of magnitude better than $\overline{Y}$ or the joint measurements.

\subsection{Invasive surgery}\label{sec:invasive}


The invasive version of the surgery gadget for the $\overline{X}_0$ logical has the same weight-8 section checks as before, but they must be stabilizers of the deformed code. To achieve that, we modify $Z$-type memory checks so that they also pick up support on two auxiliaries, one per section they would anticommute with. Each of the three $Z$ checks that anticommuted with sections $V_i$ and $V_j$, pick up support on the same two auxiliaries. We add an $XX$ check for these two auxiliaries that belong to the two different sections. Finally, we add a $Z$-type cycle check on all six auxiliaries.

The $Z$ checks that are broken by the sections of $\overline{X}_0$ are all in $T^{(2)}$. This creates a scheduling conflict on the auxiliary qubits the three deformed $Z$ checks corresponding to $V_i$ and $V_j$ cannot be measured in the same stage because they all need to contract their support from the same auxiliary qubits. Measurement of the checks in $T^{(1)}$ needs a fourth stage, and we still want to measure all section checks twice, necessitating stages five and six. 

Nevertheless, we can drop two of the nine $Z$ deformed stabilizers to create a 5-stage schedule. This does sacrifice dissection condition 4b -- the deformed code turns out to have stabilizer rank one less than maximum. In the resulting sweep, three of the five stages only have depth-3 contraction circuits, and two of them (that include the deformed $Z$ stabilizers) have depth-4 circuits.


\cref{fig:plot1} shows a comparison between the minimally-invasive aux-free and 6-auxiliary versions, as well as the invasive surgery, all for the same logical $\overline{X}_0$. The logical error rates for the minimally-invasive versions are the same within error bars, both of them showing an improvement for increased number of sweeps (extended time distance of 16, instead of 12). The invasive surgery has slightly worse logical error rates, owing we believe to the longer 5-stage sweep, but similar improvement can be observed for the 4-sweep version. 

\subsection{Defective components} \label{sec:defects}


It is natural to use an ILP to schedule morphing circuits around defective components (hereafter referred to as defects) in QEC protocols~\cite{anker2025optimized,wolanski2025automated}. Since we are already using this machinery to schedule circuits for logical measurements via dissection in the pristine (defect-free) case, accommodating defects is especially straightforward in our framework. In this section, we present results on the auxiliary-free $\overline{X}_0$ measurement of \cref{sec:auxfree} with one defective component in four separate classes: (a) a defective qubit on one of the qubits of the logical operator being measured (here a particular representative of $\overline{X}_0$), (b) a defective qubit off the measured logical, (c) a defective coupler on the measured logical, and (d) a defective coupler off the measured logical. We show that logical measurement performance is relatively mildly degraded in all of these cases---this is consistent with previous work on logical memory which has demonstrated that morphing-based defect mitigation strategies demonstrate state-of-the-art performance~\cite{Debroy_2025,higgott2025handlingfabricationdefectshexgrid,anker2025optimized,wolanski2025automated}.

The details of the defect configurations we simulate can be found in \cref{app:defects}. To construct circuits in each case, we begin by deriving a new subsystem (deformed) code for the main measurement segment (as in \cref{sec:simulations}, we build circuits with one sweep of memory padding added before and after the measurement segment). Similar to Refs.~\cite{wolanski2025automated,Debroy_2025}, for each check, we remove defective qubits (nodes) and defective couplers (edges) from its induced (local) connectivity graph; each connected component which results from this procedure is taken as a ``surviving'' check of the newly derived deformed code. A basis for the stabilizer group (center) of this subsystem code is then obtained via minimizing the total Pauli weight of its superchecks\footnote{Other objectives can be chosen, but this one is perhaps the simplest and serves our purpose here. (See also \cref{app:ilp:superchecks} and \cref{app:defects} for related discussion.)} via greedy matroid-based optimization.

The logical operators are repaired relative to the pristine case in two steps ($\overline{X}_i$,$\overline{Z}_i$, pair by pair). First, each is multiplied by pristine checks until it no longer acts on a defective qubit. It may then still anticommute with some surviving checks. For example, a logical operator that shared two qubits with a check commutes with it, but if the defect splits that check into pieces with one of those qubits in each, it anticommutes with both pieces. Second, it is multiplied by a product of surviving checks chosen to cancel exactly those anticommutations. Being a product of checks, this changes the operator only by gauge operators and stabilizers, so it represents the same logical. Finally, we confirm that each $\overline{X}_i$,$\overline{Z}_i$ pair still anticommutes after this repair procedure. The measured logical operator is the stabilizer of the derived deformed code that represents $\overline{X}_0$, i.e., equals $\overline{X}_0$ times a product of pristine memory checks. When the defect configuration leaves the sections $V_{i=1,2,3}$ intact, we still have $\overline{X}_0 = V_1 V_2 V_3$. When a section check loses a qubit, it is a \emph{deformed} representative, which we write $\overline{X}_0'$ (see below); note that merely measuring the product of what is left of the sections in this case is not appropriate as that product anticommutes with surviving checks, so its value is randomized every sweep.

Next, we use our ILP-based circuit scheduling framework to build morphing circuits for the deformed codes derived for characteristic single-defect configurations in each of the four scenarios mentioned above. As in the pristine case, for each surviving check, we enumerate every 3-step contraction circuit on its local connectivity graph and then formulate and solve an ILP. For the defect circuits we present here, we satisfy all feasibility conditions [see Eqs.~\eqref{eqn:check_measured_at_least_once}-\eqref{eqn:no_subsequent}], except that some checks and superchecks are optional and left unmeasured (\cref{app:defects}), with a redundancy $\rho_{V_i}^\mathrm{check}=2$ [\cref{eqn:build_up_at_least}] per sweep for the section checks and also maximize detector count [Eq.~\eqref{eqn:maximize_detectors}] and protect measurement observables (as described in \cref{sec:timedistance_ilp}). For simplicity we do not use spacelike distance considerations in the ILP (see \cref{app:ilp:spacelike_distance}) for the circuits in this section as it gives relatively minor, if any, performance improvement for the pristine case; however, we find it very important to maximize detectors in these ILPs. Overall, we remark that there is likely still room for improvement in optimizing these circuits through, for example, better ILPs and/or automated searches, especially for configurations which contain multiple defects; the circuits we present here represent (a rather respectable) baseline. And while we have not explored entirely new dissections of the target logical given a defect configuration (and fixed connectivity), that is another avenue for potential improvements upon the results we present here.

The exact defect configurations we simulate are depicted in \cref{fig:defect-qubit-on,fig:defect-qubit-off,fig:defect-coupler-on,fig:defect-coupler-off} of \cref{app:defects}. For every case, we can find a 4-stage solution to the ILP with an extended time distance that we observe numerically to match that of the
pristine case ($4t_\mathrm{surg}$ for $t_\mathrm{surg}$ sweeps), which we assess with \texttt{stim}’s truncated search for an undetectable error (which gives an upper bound) as well as \texttt{tropidist} (see \cref{sec:circuit_distances}). The most interesting scenario is that when we have a defective qubit on one of the section checks of $\overline{X}_0$, where measuring all stabilizers leads to an obstruction for scheduling a 4-stage sweep, na\"ively requiring a 5-stage fallback. However, we can take advantage of \emph{redundancy} in the stabilizer group of BB codes to obtain a 4-stage schedule at nearly no cost in logical performance relative to the 5-stage circuit (see \cref{app:defects} for details). Hence, all defect-avoiding circuits we consider here use the same number of stages per sweep (four) and steps per morphing contraction (three) as their pristine counterparts.

\begin{figure}
    \centering
    \includegraphics[width=1\linewidth]{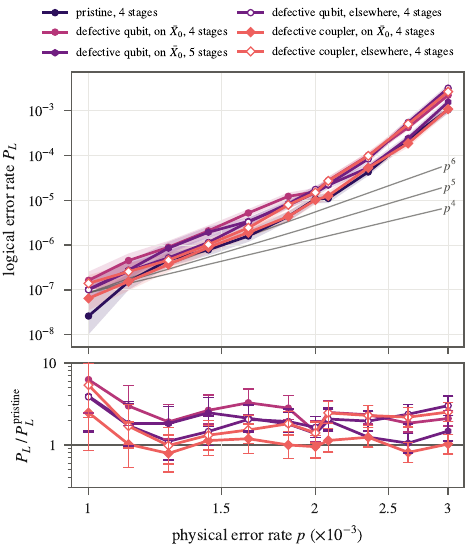}
    \caption{Logical performance data of the auxiliary-free $\overline{X}_0$ measurement for the four single-defect defective component configurations described in the main text and detailed in \cref{app:defects}. For the case of a defective qubit on one of the sections of $\overline{X}_0$, we show data for both the 4-stage and 5-stage solutions described; the circuits for the other cases have four stages per sweep. We run $t_\mathrm{surg}=3$ sweeps in each case (targeting an extended time distance of 12), with appropriate memory padding with $t_\mathrm{pre} = t_\mathrm{post} = 1$ sweep before and after (see \cref{fig:anatomy}).}
    \label{fig:defects_data}
\end{figure}

We present in \cref{fig:defects_data} logical performance data for three sweeps of the four considered single-defect configurations, as well as a reference pristine circuit. We show both the 4-stage and 5-stage circuits for the case of a defective qubit on a section check of $\overline{X}_0$ as described in detail in \cref{app:defects}. We use identical Relay-BP parameters to decode all cases (see \cref{tab:relay_params} for details). Overall, we see only very moderately decreased logical performance.

\begin{figure*}
    \centering
    \begin{subfigure}[b]{0.36\textwidth}
        \centering
        \includegraphics[width=\linewidth]{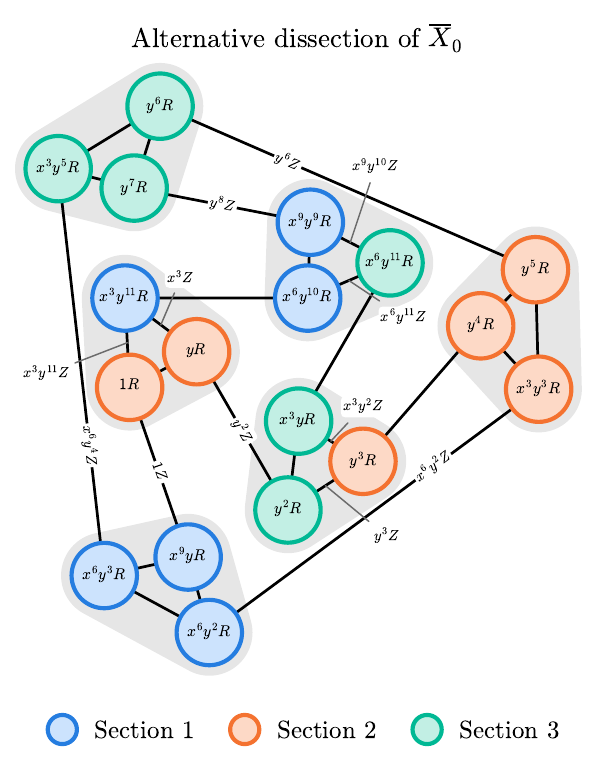}
        \caption{}
        \label{fig:alt-split-a}
    \end{subfigure}\hfill
    \begin{subfigure}[b]{0.62\textwidth}
        \centering
        \footnotesize
        \setlength{\tabcolsep}{3pt}
        \begin{tabular}{lcc}
        \toprule
         $\overline{X}_0$ dissections with auxiliaries & Baseline, \cref{fig:plot1} & Alternative \\
        \midrule
        Circuit distance & 10 & $12$ \\
        Broken checks & 9 & $\;\;\;$12$\;^{a}$ \\
        Mid-cycle code distance & 18 & 12 \\
        End-cycle code distance, memory & 12, 10 & 12, 12 \\
        End-cycle code distance, sweep & 15, 10, 12, 10 & 12, 13, 12, 13 \\
        \midrule
       LER, $p = 1.63\times10^{-3}$ & $2.6\times10^{-6}$ & $1.3\times10^{-6}$ ($0.52\times$) \\
LER, $p = 2\times10^{-3}$ & $1.5\times10^{-5}$ & $8.6\times10^{-6}$ ($0.57\times$) \\
        \midrule
        Qubits (data + auxiliary) & 288 + 6 & 288 + 6 \\
        Couplers (layout + trees) & 720 + 21 & 720 + 21 \\
        Couplers shared by both & \multicolumn{2}{c}{724 (720 + 4)} \\
        Max.\ degree, data / auxiliary & 7 / 3 & 7 / 3 \\
        Data qubits of degree 5 / 6 / 7 & 270 / 12 / 6 & 270 / 12 / 6 \\
        \bottomrule
        \end{tabular}
        \vspace{15pt}
        \caption{}
        \label{fig:alt-split-b}
    \end{subfigure}
    \caption{(a) An alternative dissection of the two-gross code operator $\overline{X}_0$ that results in circuit distance 12 for surgery.
    As in Fig.~\ref{fig:twogross_dissection_gadgets}, we can also hook up two auxiliary qubits per section for this alternative dissection.
    (b) Comparing two circuits for measuring $\overline{X}_0$ -- the ``baseline" dissection from Fig.~\ref{fig:structural_hypergraphs_of_twogross} with simulation results in Fig.~\ref{fig:plot1}(middle panel) and the alternative from part (a) of this figure, both with auxiliary qubits added, $t_{\mathrm{surg}}=3$ sweeps, and four stages per sweep. We note the alternative dissection has better circuit distance and logical error rates despite having a lower mid-cycle subsytem code distance of 12 instead of 18 and breaking more $Z$ checks.
    $^{a}$Using check redundancy of the two-gross code, three of the 12 broken checks are not measured during the sweeps.}
    \label{fig:alt-split}
\end{figure*}



When originally constructing these particular circuits, we found upper bounds on their space and extended time distances using \texttt{stim}, and this analysis indicated only at most a drop by one in space distance (for only the defective qubit on $\overline{X}_0$ case) and no drop in the extended time distance; however, with the release of \texttt{tropidist} \cite{cheng2026certifying} we later realized that the circuit distance is more reduced than expected due to the appearance of spurious hook errors (these are more ``spacelike'' in that they affect the ``memory'' observables of the annotated circuit, while the extended time distance is maintained at $4t_\mathrm{surg}$ --- see \cref{sec:circuit_distances} for a more extensive discussion of our \texttt{tropidist} findings)\footnote{Even the pristine circuit we simulated for this study is different from a similar one in \cref{fig:plot1}, in that it uses a different ILP (see details above). The circuit in \cref{fig:plot1} has a circuit distance of 10, while this one has a circuit distance of 9; however, the logical error rates are nearly identical, with the latter circuit having even slightly better performance at these physical error rates.}. For reference, we show power-law guides to the eye in the top panel of \cref{fig:defects_data} for $p^{x=4,5,6}$: at these physical error rates the scaling of the logical error rates is seemingly consistent with circuit distance 12 for all of these circuits, and this is even using a heuristic decoder (Relay-BP) with not-fully-optimized parameters. Of course, rare but lower-distance undetected circuit logicals (due to hook errors) can meaningfully change the situation at still lower $p$.

Overall, though, the logical error rates we observe for these circuits with defects are rather impressive throughout the scan of physical error rates considered: they are only a relatively benign factor above the corresponding pristine case (see bottom panel of \cref{fig:defects_data}), and, as we have noted, the circuits/decoders are still not fully optimized. Finally, we note that while we have here focused on single defects for the auxiliary-free $\overline{X}_0$ dissection, the methodology we employ extends straightforwardly to systems with multiple defects and/or other dissections, such as those we have presented earlier.

\subsection{Circuit distances}\label{sec:circuit_distances}

We briefly elaborate on the circuit distance of our circuits. These can be evaluated quickly, at least in CSS cases, using \texttt{tropidist} \cite{cheng2026certifying}, and are tabulated in \cref{tab:circuit-distances}. \texttt{tropidist} also enables the enumeration of circuit logicals of each weight; see \cref{app:tropidist} for a quick description of how that works. We make two observations from the data:
\begin{enumerate}
\item The circuit distances of our surgeries fall short of the circuit distances of memory, and 
\item the counts of low-weight circuit logicals in the deformed code are low enough that their contribution to the logical error rate is small at $p=10^{-3}$, assuming a minimum-weight decoder.
\end{enumerate}
The latter observation, coupled with the logical error rates we see in simulations, suggest that circuit distance is not a dominant limiter on our designs at physical error rates of interest. The main limitations are therefore expected to be decoder performance and logical measurement faults.

Nevertheless, one may ask if anything can be done to improve the circuit distances. The answer is affirmative, and we have examples. In order to describe the fixes, we begin by investigating why the distance reduction happens at all. It is well-known that hook errors \cite{dennis2002topological} in static circuits can be a source of low-weight circuit logicals, and similar error propagation occurs for morphing circuits \cite{mcewen2023relaxing,shaw2026optimisingquantumerrorcorrection}. For example, as the check expansion circuits are happening, single faults can be expanded to cover subtrees of the scheduling circuit. This will place correlated errors, that are nevertheless size-bounded by check weight, onto the mid-cycle code post-expansion. We will simply refer to these correlated errors as hooks like their static circuit counterparts. Due to hooks, different BB morphing memory circuits have different circuit distances, even on the same fixed connectivity, see \cref{app:morphing_memory_scheduling}.

Now, there are two error mechanisms unique to surgery that we would like to highlight. First, hooks also result from the new section checks that we've added, which can contribute to a reduced circuit distance compared to memory. Second, even if the mid-cycle deformed code $\langle\tilde S\cup V\rangle$ has code distance matching the base mid-cycle code $S$, the deformed code can have more low-weight logical operators than the base code, and these new logicals may be vulnerable to hooks that were {\it already} present in the memory circuits. When memory-like morphing stages are interleaved with section measurement stages, hooks from just the memory-like stages can now cause logical faults that would not have been logical in the base code.

The first mechanism can be fixed by changing the circuit schedules or connectivity for the sections. The second mechanism, on the other hand, cannot be fixed in those ways. Instead, we might change the schedules in the memory-like stages or change the dissection itself.

As an example, we've seen the second mechanism at work in our auxiliary-free circuit to measure $\overline{X}_0$ in the two-gross code and found a fix -- namely, there is an alternative dissection of $\overline{X}_0$ that admits surgery with circuit distance 12, see \cref{fig:alt-split}. This was created using guided agentic discovery and uses some further circuit-level changes, chiefly measuring about three quarters of the code
checks twice per sweep and measuring the Bell-pair $Z$ checks in every stage. The result is a reduction in logical error
rate by factors $0.52$ and $0.57$ at $p=1.63\times10^{-3}$
and $p=2\times10^{-3}$, respectively. Interestingly, this alternative dissection takes the mid-cycle distance down to 12, and so is far from satisfying the mid-cycle distance-preservation criterion we imposed on dissections in \cref{app:construct_lpu}.

Further work is needed to understand how to design dissections achieving good circuit distances, and it is possible that such details must be studied on a code-by-code basis. It is also worth thinking about how to apply circuit optimization routines, like those discussed in Refs.~\cite{viszlai2026prophunt,strikis2026high} for example, to morphing circuits for qLDPC memory and surgery.


\begin{acknowledgments}

We are grateful for inspiring conversations with Sunny He, Mackenzie Shaw, Adam Wills, and Stasiu Wolanski. We'd also like to thank our colleagues at IBM Quantum, especially Michael Beverland, Mariana Bernagozzi, Ben Brown, Sebastian Brandhofer, Malcolm Carroll, Oliver Dial, Dionysios Diamantopoulos, Jay Gambetta, Nicole Gillett, Ramesh Gopinath, Christoph Hagleitner, Jim Harrington, Chris Kang, Ani Krishna, Kevin Krsulich, David Lokken-Toyli, Thilo Maurer, Tristan M\"uller, Roman Pletka, Patrick Rall, Eddie Schoute, Shraddha Singh, Vikesh Siddhu, George Stehlik, Helena Zhang, and Guanyu Zhu. K.B.~thanks Anqi Gong and Sam Tan for helpful discussions regarding toric algebras. E.J.P. thanks Dom Williamson and Tomas Jochym-O'Connor for discussions about surgery.  T.J.Y.~thanks Siddhartha Jain, Esha Swaroop, Qian Xu, and Harry Zhou for discussions at FOCS 2026.
\end{acknowledgments}

\section*{AI disclosure}
The authors conceptualized all aspects of this project and wrote all the text in the manuscript initially. Claude was used to make figures and compile data for tables at the authors' direction. Claude was employed as a reviewer a few times in the writing process to check and modify arguments, revise grammar, ensure notation uniformity, and rewrite parts of the decoder appendix material. IBM Bob (versions 1.0.3 to 2.3.0) and Claude Code (Opus 4.8 to 5.5) were used extensively for software development. The authors take full responsibility for the content of the manuscript.


\bibliography{references}

\newpage
\appendix

\renewcommand{\thesubsection}{A\arabic{subsection}}%
\crefalias{subsection}{appendix} 


\section*{Appendices}
\label{app:appendix}
\makeatletter
\addtocontents{toc}{\protect\let\protect\l@subsubsection\protect\@gobbletwo}
\makeatother



\subsection{A technical definition of \texorpdfstring{$\mathsf{sweep}$}{sweep}}\label{app:sweep}
\begin{figure}[t]
    \centering
    \includegraphics[width=0.6\linewidth]{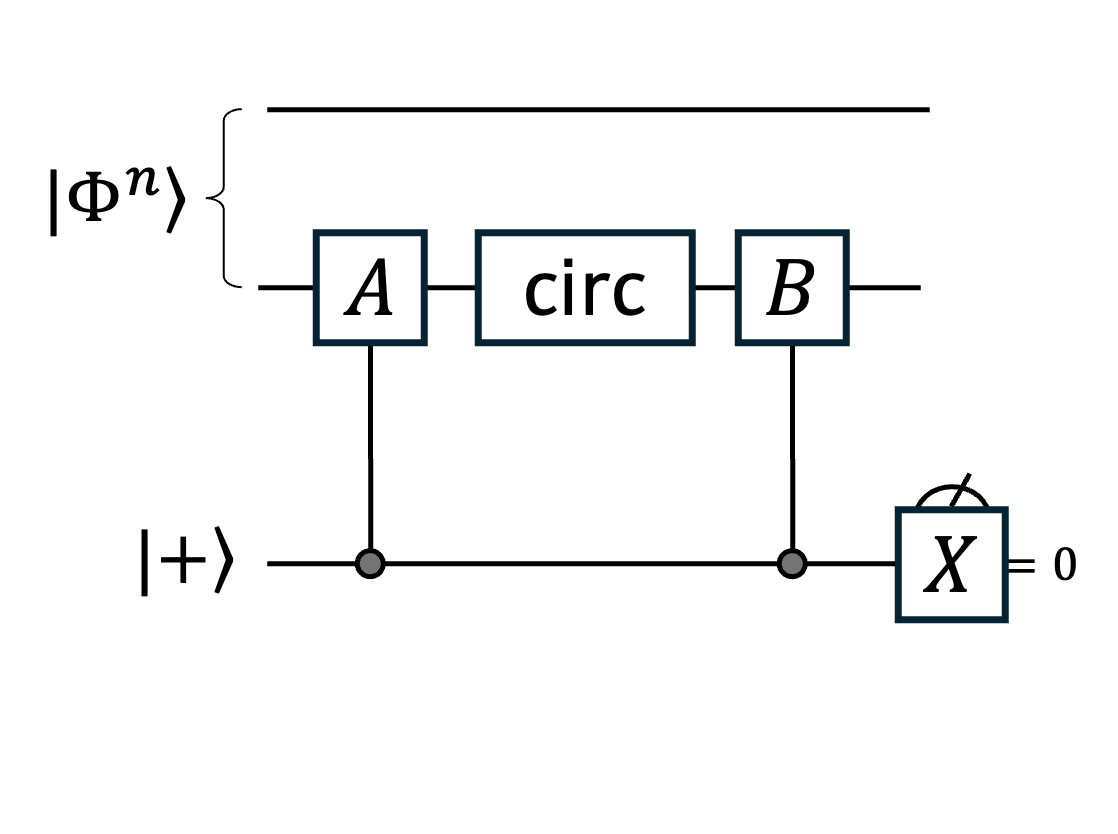}
    \vspace{-30pt}
    \caption{Definition of stabilizer flow $A\xrightarrow{\mathsf{circ}}B$ using $n$ Bell states as input.}
    \label{fig:stabilizer_flow}
\end{figure}

\begin{definition}\cite{mcewen2023relaxing}\label{def:stabilizer-flow}
A stabilizer circuit $\mathsf{circ}$ is said to have stabilizer flow $A\xrightarrow{\mathsf{circ}}B$ if the circuit in \cref{fig:stabilizer_flow} always measures 0. We write $A\xRightarrow{\mathsf{circ}}B$ to mean that $\mathsf{circ}$ has flow $A\xrightarrow{\mathsf{circ}}(-1)^\mu B$ for some bit $\mu$ possibly dependent on measurement results in $\mathsf{circ}$. 

We note that here we exclusively consider the case where $A$ and $B$ are Hermitian Pauli operators on the input and output Hilbert spaces of $\mathsf{circ}$, respectively (so for example $B=B^{-1}$, c.f.~Ref.~\cite{mcewen2023relaxing}).
\end{definition}


\begin{lemma}\label{lem:identity-stabilizer-flow}
For any stabilizer circuit $\mathsf{circ}$, we have $I\xrightarrow{\mathsf{circ}}(-1)^{\rho}I$ (with $\rho$ possibly depending on measurements performed within $\mathsf{circ}$) if and only if $\rho=0$.
\end{lemma}
\begin{proof}
\cref{fig:stabilizer_flow} for this flow is equivalent to the circuit $\mathsf{circ}\otimes Z^\rho$. The measurement is 0 if and only if $\rho=0$.
\end{proof}

We note that Ref.~\cite{mcewen2023relaxing}, Lemma A.8, shows that stabilizer flows of a circuit form a group with multiplication operation, 
\begin{equation}\label{eqn:stabilizer-flow-multiplication}
(A\xrightarrow{\mathsf{circ}}B)\times(C\xrightarrow{\mathsf{circ}}D)=(AC\xrightarrow{\mathsf{circ}}DB),
\end{equation}
the group identity $I\xrightarrow{\mathsf{circ}}I$, and group inverse $(A\xrightarrow{\mathsf{circ}}B)^{-1}=(A^{-1}\xrightarrow{\mathsf{circ}}B^{-1})$. There, it is also noted how to compose flows
\begin{equation}\label{eqn:stabilizer-flow-composition-transitivity}
(A\xrightarrow{\mathsf{circ_1}}B)\;\&\;(B\xrightarrow{\mathsf{circ_2}}C)\;\Rightarrow\;(A\xrightarrow{\mathsf{circ_1}\circ\mathsf{circ_2}}C)
\end{equation}
with circuit composition $\mathsf{circ_1}\circ\mathsf{circ_2}$ meaning first do $\mathsf{circ_1}$ and then $\mathsf{circ_2}$.


\begin{definition}[Frame, measurement maps]\label{def:mu's-and-delta's}
    Fix some stabilizer circuit $\mathsf{circ}$ which measures a set
    of gauge checks $G$.
    Let $M$ denote the set of formal measurement outcomes
    and write $\mathbb{F}_2[M]$ for binary linear combinations thereof.
    A \emph{frame map} $\delta: \mathcal{C}(G) \to \mathbb{F}_2[M]$ 
    is defined by 
    \begin{equation}
        \delta(A) = b \quad \iff \quad A \xrightarrow{\mathsf{circ}} (-1)^b A
    \end{equation}
    for all $A \in \mathcal{C}(G)$. 
    Given some subset $S \subseteq \mathcal{Z}(G)$,
    a \emph{measurement map} $\mu^{(S)}: S \to \mathbb{F}_2[M]$ 
    is defined, for all $P \in S$, by 
    \begin{equation}
        \mu^{(S)}(P) = b \quad \iff \quad P \xrightarrow{\mathsf{circ}} (-1)^b I.
    \end{equation}
    Where $S$ is understood from context, we will omit the corresponding superscript for readability.
\end{definition}

With \cref{def:mu's-and-delta's} we recall how detectors, observables
are derived from stabilizer flows~\cite{mcewen2023relaxing}. 
As an illustration,
let $t \in \mathbb{Z}^+$ and
suppose $\mathsf{circ}_{t}$ and $\mathsf{circ}_{t+1}$ are identical 
syndrome extraction circuits
which consecutively measure $P \in \mathcal{Z}(G)$, satisfying
\begin{align}
    P &\xrightarrow{\mathsf{circ}_t} (-1)^{\mu_t(P)} I\\
    P &\xrightarrow{\mathsf{circ}_t} (-1)^{\delta_t(P)} P\\
    P &\xrightarrow{\mathsf{circ}_{t+1}} (-1)^{\mu_{t+1}(P)} I.
\end{align}
Multiplying the first two flows by \cref{eqn:stabilizer-flow-multiplication}
and composing its product with the third flow by \cref{eqn:stabilizer-flow-composition-transitivity} yields
\begin{equation}
    I \mapsto (-1)^{\mu_t(P)+\delta_t(P)+\mu_{t+1}(P)} I
\end{equation}
which by \cref{lem:identity-stabilizer-flow} implies that,
in the absence of noise, it must hold that
\begin{equation}
    \pi_t(P) \coloneqq \mu_t(P)+\delta_t(P)+\mu_{t+1}(P) = 0.
\end{equation}
This is a classical parity on the set of measurement bits $M$ emitted
by $\mathsf{circ}_t \circ \mathsf{circ}_{t+1}$. 
More generally, we have the following informal definition;
see Appendix A of~\cite{kliuchnikov2026composingdetectorerrormodels} for 
a fuller treatment.

\begin{definition}[Detectors, observables]
    Let $M$ be the set of measurement bits emitted by some 
    stabilizer circuit $\mathsf{circ}$. 
    A classical parity on the entries of $M$ is alternately called a \emph{detector}
    or an \emph{observable} dependent, respectively, upon whether the corresponding
    stabilizer flow is associated to stabilizer or logical operator.
\end{definition}

\begin{definition}[Sweep]
\label{def:sweep}
Suppose a stabilizer circuit emits a set of measurement bits $M$, and $\mathbb{F}_2[M]$ is the set of linear combinations of those bits. We say the circuit is a sweep over check set $G$, written $\mathsf{sweep}(G)$, if there exists 
a pair of maps $\mu:\mathcal{Z}\rightarrow\mathbb{F}_2[M]$ and
$\delta:\mathcal{C}\rightarrow\mathbb{F}_2[M]$ such that
\begin{alignat}{1}
\shortintertext{1. measures all of the center at least once}
\;\;&\forall P\in\mathcal{Z}(G),\;\;P\xrightarrow{\mathsf{sweep}(G)}(-1)^{\mu(P)}I,\\
\shortintertext{2. preserves centralizer eigenvalues up to a known frame}
\;\;&\forall A\in\mathcal{C}(G),\;\;A\xrightarrow{\mathsf{sweep}(G)} (-1)^{\delta(A)}A,\\\nonumber
\end{alignat} 

\end{definition}

We note that the explicit circuit construction of $\mathsf{sweep}(G)$ is not uniquely specified by just the stabilizer flow properties in the definition. This leaves freedom to implement a sweep in different ways, which include the introduction of ancilla qubits or several stages of contracting circuits; see \cref{fig:syndrome_extraction_circuits} and \cref{def:static_circuit,def:morphing_circuit}.

We also have the following fact, which gives some assurance in the definition.
\begin{proposition}
We have
\begin{alignat}{1}
&\text{If}\;I\xRightarrow{\mathsf{sweep}(G)}Q,\;\text{then}\;Q\in\langle G\rangle,
\end{alignat}
which means that $\mathsf{sweep}(G)$ measures and resets only elements of $\langle G\rangle$.
\end{proposition}
\begin{proof}
By \cref{def:sweep}, $A\xrightarrow{\mathsf{sweep}(G)}(-1)^{\delta(A)}A$ for all $A\in\mathcal{C}(G)$. Using the circuit in \cref{fig:stabilizer_flow}, this is equivalent to saying the circuit's output is stabilized by $A^*\otimes A$ (up to phase). Given the stabilizer flow assumed in this proposition, the circuit's output is also stabilized, up to phase, by $I\otimes Q$. Simultaneous stabilizers of a state must commute, so $A$ and $Q$ must commute. This places $Q$ in $\mathcal{C}(\mathcal{C}(G))=\langle G\rangle$.
\end{proof}

\begin{remark}
\cref{def:sweep} does not exclude the possibility of stabilizer flows $I\xrightarrow{\mathsf{sweep}(G)}(-1)^{\rho}I$ for some sum of measurements $\rho$. As in \cref{lem:identity-stabilizer-flow}, these flows indicate that $\rho$ is a deterministic combination of measurements local to a single $\mathsf{sweep}(G)$. In Ref.~\cite{shaw2026optimisingquantumerrorcorrection} these are called meta-detectors and sometimes are promoted to logical stability observables. Similarly, allowing redundant measurements of checks and stabilizers in our ILP formulation, \cref{sec:fatcat}, lead to meta-detectors in our circuits and simulations. This can happen implicitly by instantiating the ILP with an over-complete set of checks, (e.g.~as is standard for BB codes, \cref{eq:2BGA_stabilizers}) or explicitly by setting redundancies $\rho^{\mathrm{stab}}_s$ or $\rho^{\mathrm{check}}_i$ larger than one (e.g.~as in our 4-stage solutions).
\end{remark}

\subsubsection{Pass-through sweeps}
Building upon \cref{def:sweep},
we now construct \emph{pass-through sweeps}
as given by \cref{def:pass-through-main-ver}, 
for which $\delta(A)=0$
for all $A\in\mathcal{C}(\mathcal{G})$. 
We first give the check measurements comprising such a sweep
in terms of the stabilizer flows introduced by \cref{def:stabilizer-flow}.

\begin{definition}\label{def:measp}
    For a Pauli $P$, let $\mathsf{meas}_P$ denote a stabilizer circuit
    emitting a bit $b$ with stabilizer flows
    \begin{align}
        P &\xrightarrow{\mathsf{meas}_P} (-1)^b I,\\
        Q &\xrightarrow{\mathsf{meas}_P} Q
        \qquad \forall Q\in\mathcal{C}(P).
    \end{align}
\end{definition}

Ancilla-based static circuits, Fig.~\ref{fig:static_circuit_example}, as well as staged morphing
(without resets), Fig.~\ref{fig:morphing_circuit_example}, are examples of $\mathsf{meas}_P$.
The stabilizer flows of~\cref{def:measp} characterize the ideal action
of $\mathsf{meas}_P$ independent of the circuit realizing it.

\begin{lemma}\label{lem:measp-pass-through}
    For arbitrary $Q \in \mathcal{P}$, the circuits $Q\circ\mathsf{meas}_P$
    with reported bit $b$ and $\mathsf{meas}_P\circ Q$ with
    reported bit $b+\langle P,Q\rangle$
    are equivalent. In particular, $\mathsf{meas}_P$ is pass-through (\cref{def:pass-through-main-ver}).
\end{lemma}
\begin{proof}
    Recall \cref{fig:stabilizer_flow}
    and apply $\mathsf{meas}_P$ to the $n$ data wires, one from each
    of the $n$ Bell pairs.
    Denote by $\rho_b$ the output state of the reference and data
    wires conditioned on measurement bit $b$.
    Since applying $Q$ to the data wires is equivalent to applying
    $Q^\ast$ on the reference wires, it suffices to show that
    \begin{equation}\label{eqn:measp-pass-through-criterion}
        (Q^\ast\otimes Q)\rho_b(Q^\ast\otimes Q) = \rho_{b+\langle P,Q\rangle}.
    \end{equation}
    By \cref{def:measp}, $\rho_b$ is stabilized by
    \begin{equation}
        (-1)^b P^\ast \otimes I,\qquad R^\ast \otimes R
        \quad \forall R\in\mathcal{C}(P),
    \end{equation}
    which give $2n$ independent stabilizers uniquely specifying $\rho_b$.
    On the other hand, conjugation by $Q^\ast \otimes Q$ gives 
    $(-1)^b P^\ast \otimes I$ an additional phase factor
    $(-1)^{\langle P,Q\rangle}$ while leaving the $R^\ast \otimes R$ unperturbed;
    \cref{eqn:measp-pass-through-criterion} follows immediately.
\end{proof}

Now consider a sequence of check measurements $F(i)$, $i \in \mathbb{Z}_\tau$,
where we call $F:\mathbb{Z}_\tau \to G$ a \emph{selector function}.
We say the sequence $\mathsf{meas}_{F(i)}$ with measurement outcomes $b_i\in\mathbb{F}_2$
\emph{builds up} a Pauli $P\in\mathcal{Z}(G)$ if there exists
a set of \emph{buildup times} $T\subseteq\mathbb{Z}_\tau$
such that $P=\prod_{i\in T}F(i)$ and, for all $j \in \mathbb{Z}_\tau$, we have
\begin{equation}\label{eqn:partial-buildup-commutes-with-gauges}
    \left\langle F(j),\prod_{\substack{i\in T\\i<j}}F(i)\right\rangle=0.
\end{equation}

\begin{lemma}\label{lem:passthrough_sweep_delta0}
    Let $F:\mathbb{Z}_\tau \to G$ be a selector function 
    such that the sequence of $\mathsf{meas}_{F(i)}$, $i \in \mathbb{Z}_\tau$, 
    builds up a generating set of $\mathcal{Z}(G)$. Then
    \begin{equation}
        \mathsf{psweep}(G)=\mathsf{meas}_{F(0)}\circ\cdots\circ
        \mathsf{meas}_{F(\tau-1)}
    \end{equation}
    is a pass-through sweep with $\delta(A)=0$ for all
    $A\in\mathcal{C}(G)$.
\end{lemma}
\begin{proof}

We first argue properties (1), (2) of \cref{def:sweep}. Fix an arbitrary generator $P$ with buildup times $T$.
Let $b_i \in \mathbb{F}_2$ denote the measurement
outcome of $\mathsf{meas}_{F(i)}$ and define, for all $t \in \mathbb{Z}$,
\begin{equation}
    P_t = P \cdot \prod_{\substack{i\in T\\i<t}} F(i)
\end{equation}
so that, in particular, $P_0 = P$ and $P_\tau = I$.
For all $t \not \in T$, it follows from~\cref{eqn:partial-buildup-commutes-with-gauges}
that $P_t$ commutes with $F(t)$; hence for $t\not\in T$, $P_t \xrightarrow{\mathsf{meas}_{F(t)}} P_{t+1}$ is a trivial flow.
On the other hand, if $t \in T$, then
\begin{equation}\label{eqn:buildup-measurement-outcome-unit-flow}
    P_t \xrightarrow{\mathsf{meas}_{F(t)}} (-1)^{b_t} P_{t+1}.
\end{equation}
Invoking~\cref{eqn:stabilizer-flow-composition-transitivity} on the composition
of~\cref{eqn:buildup-measurement-outcome-unit-flow} over all $0 \leq t \leq \tau-1$
gives
\begin{equation}
    P = P_0 \xrightarrow{\mathsf{psweep(G)}} (-1)^{\sum b_i} P_\tau = (-1)^{\sum b_i} I,
\end{equation}
establishing property (1).
Property (2) follows from noting that $A \in \mathcal{C}(G)$ implies
that $\langle A, F(i) \rangle = 0$ for all $i \in \mathbb{Z}_\tau$; by 
\cref{def:measp}, it follows that $\delta(A) = 0$.

It remains only to argue that $\mathsf{psweep}$ is pass-through. 
Iteratively applying \cref{lem:measp-pass-through} to each
$\mathsf{meas}_{F(i)}$ of $\mathsf{psweep(G)}$ implies that
$Q\circ\mathsf{psweep}(G)$ is equivalent to
$\mathsf{psweep}(G)\circ Q$ with each measurement bit $b_i$ replaced by
$b_i+\langle F(i),Q\rangle$. Since
\begin{equation}
    \sum_{i\in T}\langle F(i),Q\rangle=\langle P,Q\rangle,
\end{equation}
applying $Q$ on the input, output wires and adding $\langle F(i),Q\rangle$ to each $b_i$, $i \in \mathbb{Z}_\tau$
results in an undetectable and logically trivial spacetime fault, satisfying \cref{def:pass-through-main-ver}.
\end{proof}

\subsection{Phenomenological fault distances}\label{app:phenom_fault_distance}
In this section, we consider the phenomenological noise model described in \cref{sec:background:codes_and_circuits} applied to the circuits in \cref{fig:anatomy}. In the phenomenological noise model applied to surgery, it is possible to decouple a notion of space distance from the time distance, as shown in Ref.~\cite{williamson2026low}. We review this argument now with our notation.

\begin{definition}
In a phenomenological noise model, there are two categories of basic faults, {\it data faults} resulting from qubit depolarizing noise as they enter sweeps and {\it measurement faults} resulting from corrupted measurement outcomes.

Define the {\it space distance} $d_{\mathrm{space}}$ to be the minimum number of data faults comprising a logical fault without any measurement faults.

Define the {\it time distance} $d_{\mathrm{time}}$ to be the minimum number of measurement faults comprising a logical fault without any data faults.
\end{definition}

Space and time distances clearly upper bound the phenomenological distance because they regard subsets of the full phenomenological noise.

\begin{theorem}[Phenomenological fault distances]\label{thm:space_and_time}
Consider the experiments of \cref{fig:anatomy} implemented with pass-through sweeps constructed by \cref{lem:passthrough_sweep_delta0} (so that the $\delta(\cdot)$ terms are all 0). We noted there that this includes ancilla-based syndrome measurement as well as morphing without resets.

For the memory experiment of \cref{fig:anatomy_of_memory} let $d^{\mathrm{mem}}_{\mathrm{phenom}}$, $d^{\mathrm{mem}}_{\mathrm{space}}$, 
and $d^{\mathrm{mem}}_{\mathrm{time}}$ 
be the fault distance under phenomenological noise, the space distance, and the time distance, respectively. 
Then $d_{\mathrm{time}}^{\mathrm{mem}}=\infty$ and
\begin{equation}
    d^{\mathrm{mem}}_{\mathrm{phenom}}=d^{\mathrm{mem}}_{\mathrm{space}}=d(\langle S\rangle)
\end{equation}
For the surgery experiment of \cref{fig:anatomy_of_surgery} define $d^{\mathrm{surg}}_{\mathrm{phenom}}$, $d^{\mathrm{surg}}_{\mathrm{space}}$, and $d^{\mathrm{surg}}_{\mathrm{time}}$ analogously; and let
\begin{equation}\label{eqn:original-surgery-exp-space-distance}
    d' \coloneqq \min\left(d(\mathcal{G}),\mathrm{minwt}\left(\mathcal{C}(\mathcal{Z}(\mathcal{G})) L^\perp_1\right)\right)
\end{equation}
denote the lesser of the interface code distance $d(\mathcal{G})$ and the minimal weight of
a Pauli operator which commutes with persistent stabilizers $C \subseteq \mathcal{Z}(\mathcal{G})$  and anti-commutes with $L_1$.
Then we have $d^{\mathrm{surg}}_{\mathrm{space}} \geq d'$, $d^{\mathrm{surg}}_{\mathrm{time}} \geq t_{\mathrm{surg}}$, and
\begin{equation}\label{eq:d_surg_t_larger_t}
d^{\mathrm{surg}}_{\mathrm{phenom}}\geq\min\left(d', t_{\mathrm{surg}}\right).
\end{equation}
\end{theorem}

Before proving~\cref{thm:space_and_time}, we first remark upon conditions under which
a stronger statement may be made.

\begin{remark}\label{remark:single-shot-time-distance}
    We note that, under certain conditions, $d^{\mathrm{surg}}_{\mathrm{time}}$ may be bounded away from $t_{\mathrm{surg}}$.
    Indeed, consider the following example:
    suppose $\lbrace S_1, S_2 \rbrace \subsetneq S$ are persistent stabilizers which are directly measured,
    and let the section checks $V = \lbrace L_1 \rbrace$ consist of the logical operator itself.
    Let $t_\mathsf{pre} = t_{\mathrm{surg}} = t_\mathsf{post} = 1$ and consider the surgery experiment
    \begin{equation}
        \mathsf{psweep}(S) \circ \mathsf{psweep}(S \cup V) \circ \mathsf{psweep}(S)
    \end{equation}
    where 
    \begin{align}
        \mathsf{psweep}(S) &= \mathsf{meas}_{S_1} \circ \mathsf{meas}_{S_2} \circ \cdots\\
        \mathsf{psweep}(S\cup V)&= \mathsf{meas}_{V_1 S_1} \circ \mathsf{meas}_{V_1 S_2} \circ \mathsf{meas}_{V_1 S_1 S_2} \circ \cdots
    \end{align}
    and $\cdots$ suppresses the precise instantiation measuring the remainder of $S$. Observe that
    \begin{align}
        \mu(V_1) &= \mu(V_1 S_1) + \mu(V_1 S_2) + \mu(V_1 S_1 S_2)\\
        \mu(S_1) &= \mu(V_1 S_2) + \mu(V_1 S_1 S_2)\\
        \mu(S_2) &= \mu(V_1 S_1) + \mu(V_1 S_1 S_2)
    \end{align}
    and note that, in the absence of fault, the latter two relations must yield $0$, thus forming
    classical parities on the first relation, corresponding to the $[3,1,3]$ repetition code.
    An undetectable, time-like measurement fault which 
    flips the measurement observable $V_1$ must then have weight equal to $3 > t_{\mathrm{surg}} = 1$.
    Generalizing this construction, we note the classical parities 
    define a classical linear code, and the time-like distance equals the minimum distance of the 
    classical code. 
    This example is highly related to and inspired by single-shot quantum codes~\cite{Bombin_OG_singleshot}
    and quantum data-syndrome codes~\cite{ashikhmin2020}.
\end{remark}

\begin{proof}[Proof of \cref{thm:space_and_time}]
We first establish some notational conventions.
 Let $F=D\sqcup M$ be an undetectable logical fault, with $D$ and $M$ its
data and measurement faults, respectively. Index the noisy sweeps of
\cref{fig:anatomy} in time order, starting at 1; for any contiguous 
interval $T$ thereof, we write $F_T=D_T\sqcup M_T$
for the restriction of $F$ to $T$, with $D_T, M_T$ defined analogously.
We will abuse notation notation slightly, denoting by
$\prod D_T\coloneqq\prod_{q\in D_T}q$ the cumulative data fault
over sweeps in $T$; if $D_T = \varnothing$, we set $\prod D_T = I$
to represent the absence of data fault. Data faults throughout the circuit can be accumulated like this at the start of a single sweep without changing the detector and observable values due to the pass-through property of the sweeps, which provides spacetime stabilizers as in \cref{def:pass-through-main-ver}.
Let $\mu_{\text{init}}$ and $\mu_{\text{final}}$ denote the readouts
at the two pristine time boundaries
and take as detectors the deterministic parities on measurement
outcomes from all pairs of consecutive sweeps.
Note that we may rewrite \cref{eqn:original-surgery-exp-space-distance} as
$d' = \min\wt\left( \mathcal{C}(C) \setminus \mathcal{G} \right)$
whose form is more conducive to the ensuing arguments.

\smallskip\noindent
\textbf{Memory experiment.} 
We first show that
\begin{equation}\label{eqn:memory-experiment-phenom-dist}
    d^{\mathrm{mem}}_{\mathrm{phenom}}=d^{\mathrm{mem}}_{\mathrm{space}}=d(\langle S\rangle).
\end{equation}
Consider that any
minimum-weight logical operator inserted
as a data fault before any sweep 
is trivially an undetectable logical failure;
it is then immediate that
\begin{equation}
    d^{\mathrm{mem}}_{\mathrm{phenom}}\leq d^{\mathrm{mem}}_{\mathrm{space}}
    \leq d(\langle S\rangle);
\end{equation}
hence to prove~\cref{eqn:memory-experiment-phenom-dist} it suffices to show that
$d(\langle S\rangle) \leq d^{\mathrm{mem}}_{\mathrm{phenom}}$.
Let $T = [t_{\mathrm{mem}}]$ and $L_i \in L$
be the memory observable
corresponding to the Bell measurement $\Phi_i \in \Phi$.
A single data fault $q$ flips $\mu(\Phi_i)$ if and only if
$\langle L_i, q \rangle = 1$, and thus
\begin{equation}
\mu_{\text{init}}(\Phi_i)+\mu_{\text{final}}(\Phi_i)
=\sum_{q\in D_T}\langle L_i,q\rangle
=\left\langle L_i,\prod D_T\right\rangle.
\end{equation}
Since $F$ is an undetectable logical fault only if there exists some $L_i \in L$ such that
\begin{equation}\label{eqn:memory-experiment-undetectable-logical-fault-def}
    \left\langle L_i, \prod D_T \right\rangle = 1 
    \quad\text{and}\quad
    \left\langle s, \prod D_T \right\rangle = 0
\end{equation}
for all $s \in S$, 
this implies $\prod D_T \in \mathcal{C}(S)\setminus \langle S \rangle$,
in turn requiring that
\begin{equation}
    \wt(F) \geq \wt(D_T) \geq \wt\left( \prod D_T \right) \geq d\left( \langle S \rangle \right).
\end{equation}
Since $F$ was arbitrary, \cref{eqn:memory-experiment-phenom-dist} is proven. 
It remains to argue that $d_{\mathrm{time}}^{\mathrm{mem}}=\infty$; this follows
trivially from the observation that if $F = M_T$ carries no
data fault component $D_T = \varnothing$, then $\prod D_T = I$ and
\cref{eqn:memory-experiment-undetectable-logical-fault-def} is
unsatisfiable.

\smallskip\noindent
\textbf{Surgery experiment.} 
We first show that $d^{\mathrm{surg}}_{\mathrm{space}} \geq d'$:
let $F = D$ be a spacetime fault operator supported solely in data faults,
and consider that a logical failure may be incurred as either
a flip of a memory or a measurement observable. 
In the memory observable case, let $T = [t_{\text{pre}}  + t_{\mathrm{surg}} + t_{\text{post}}]$, 
and let $P \in \tilde L$ be the support of some operator in $\Phi^\ast$ supported
on the code qubits.
Then for all $c \in C$, we have
\begin{equation}\label{eqn:surgery-experiment-memory-flip}
    \left\langle P, \prod D_T \right\rangle = 1 
    \quad\text{and}\quad
    \left\langle c, \prod D_T \right\rangle = 0.
\end{equation}
It follows that $\prod D_T \in \mathcal{C}(C) \setminus \mathcal{G}$,
so that
\begin{align}
    \wt(F) &\geq \wt(D_T) \nonumber\\ 
    &\geq \wt\left(\prod D_T \right) \nonumber\\
    &\geq \min\wt \left( \mathcal{C}(C) \setminus \mathcal{G} \right)= d',\label{eqn:surgery-experiment-spatial-distance}
\end{align}
as desired. 
For the measurement observable case,
let $\mu_j(\Theta)$, $j \in [t_{\mathrm{surg}}]$ denote the observed
outcome of some measured operator $\Theta$ in the $j$th sweep.
Note that the measurement 
observable $L_1$ gives a detector $\mu_j(L_1) + \mu_{j+1}(L_1)$
for all $1 \leq j \leq t_{\mathrm{surg}}-1$;
since $F$ is undetectable, all $t_{\mathrm{surg}}$ such detectors must be equal
while $\mu_j(L_1) \neq \mu_{\text{init}}(L_1)$ or $\mu_j(L_1) \neq \mu_{\text{final}}(L_1)$.
Fix any $j \in [t_{\mathrm{surg}}]$;
for the former case, we have simultaneously
\begin{align}
    \mu_\text{init}(L_1) + \mu_j(L_1) &= \sum_{q \in D_T} \left\langle L_1, q \right\rangle =\left\langle L_1, \prod D_T \right\rangle = 1,\\
    \mu_\text{init}(c) + \mu_j(c) &= \sum_{q \in D_T} \left\langle c, q \right\rangle
    = \left\langle c, \prod D_T \right\rangle = 0
\end{align}
for all $c \in C$.
Similar arguments apply to the latter case, taking $T$ as the closed interval
of time steps between $t_\mathsf{pre} + j +1$ and $t_\mathsf{pre} + t_{\mathrm{surg}} + t_\mathsf{post}$.
In both cases, we establish an analogous condition as
in~\cref{eqn:surgery-experiment-memory-flip}.
Moreover, since $L_1 \in \mathcal{C}(\mathcal{G})$, identical arguments
complete the proof of $d^{\mathrm{surg}}_{\mathrm{space}} \geq d'$.

Next, we argue that $d^{\mathrm{surg}}_{\mathrm{time}} \geq t_{\mathrm{surg}}$; as in
the memory experiment case, this follows trivially from the
observation that $F = M$ 
cannot flip a memory observable; and 
flips a measurement observable only if
all $t_{\mathrm{surg}}$ measurements of $L_1$ are flipped.
This requires each surgery sweep to contain at least one measurement fault, so that
$\wt(F) = \wt(M) \geq t_{\mathrm{surg}}$.

Finally, we argue $d^{\mathrm{surg}}_{\mathrm{phenom}} \geq \min(d',t_{\mathrm{surg}})$.
If $\wt(M) \geq t_{\mathrm{surg}}$, then $\wt(F) \geq t_{\mathrm{surg}} \geq \min(d',t_{\mathrm{surg}})$ and we are done.
Hence, assume $\wt(M)<t_{\mathrm{surg}}$ so that there exists at least one
$j \in [t_{\mathrm{surg}}]$ such that $M_{t_\mathsf{pre} + j} = \varnothing$;
that is, surgery sweep $j$ faithfully reports the eigenvalues of 
$L_1$ and all $c \in C$.
If a memory observable is flipped, set $T= [t_\mathsf{pre} + t_{\mathrm{surg}} + t_\mathsf{post}]$; 
then~\cref{eqn:surgery-experiment-memory-flip} must hold.
If on the other hand a measurement observable is flipped,
we again may consider separately the cases of $\mu_j(L_1) \neq \mu_{\text{init}}(L_1)$ 
and $\mu_j(L_1) \neq \mu_{\text{final}}(L_1)$.
The former case is analogous to the arguments presented above; for the 
latter case, we may set $T$ as the closed interval
of time steps between $t_\mathsf{pre} + j +1$ and $t_\mathsf{pre} + t_{\mathrm{surg}} + t_\mathsf{post}$,
and note that
\begin{align}
     \mu_j(L_1) + \mu_\text{final}(L_1) &= \sum_{q \in D_T} \left\langle L_1, q \right\rangle =\left\langle L_1, \prod D_T \right\rangle = 1,\\
    \mu_j(c) + \mu_\text{final}(c) &= \sum_{q \in D_T} \left\langle c, q \right\rangle
    = \left\langle c, \prod D_T \right\rangle = 0.
\end{align}
In both cases, we have $\prod D_T \in \mathcal{C}(C) \setminus \mathcal{G}$, implying~\cref{eqn:surgery-experiment-spatial-distance} and 
completing the proof.
\end{proof}

\begin{remark}
In surgery, data faults can create both logical memory faults and logical measurement faults. Following the proof, these cases correspond to the two cases of flipping either a memory or measurement observable
considered in the proof of~\cref{thm:space_and_time}. 
However, strictly measurement faults can only cause logical failures
in the measurement observable.
\end{remark}


\begin{remark}
Because the deformed code is a gauge-fixing of the interface code, $d(\tilde{\mathcal{G}})\ge d(\mathcal{G})$. We have equality $d(\tilde{\mathcal{G}})=d(\mathcal{G})$ if and only if there is a min-weight logical operator of the interface code that commutes with all $\tilde{W}$. This is because that operator would then also be a logical of the deformed code. If equality is to hold for {\it all} choices of deformed codes, then the interface code should have a min-weight logical that commutes with all sections $V$. Though not guaranteed, this is pretty commonly the case in single-target surgery on qLDPC codes because measuring one min-weight logical typically can be done via sections commuting with some other min-weight logical, which then can serve as the desired logical of the interface code. If it is the case, then one gets to calculate the distance $d(\tilde{\mathcal{G}})$ instead of $d(\mathcal{G})$ when evaluating~\cref{eqn:original-surgery-exp-space-distance}, which is likely easier. 
\end{remark}

\subsection{Extended time distance of surgery implemented with morphing}\label{app:timelike-distance}

\begin{figure*}
    \centering
    \includegraphics[width=.85\linewidth]{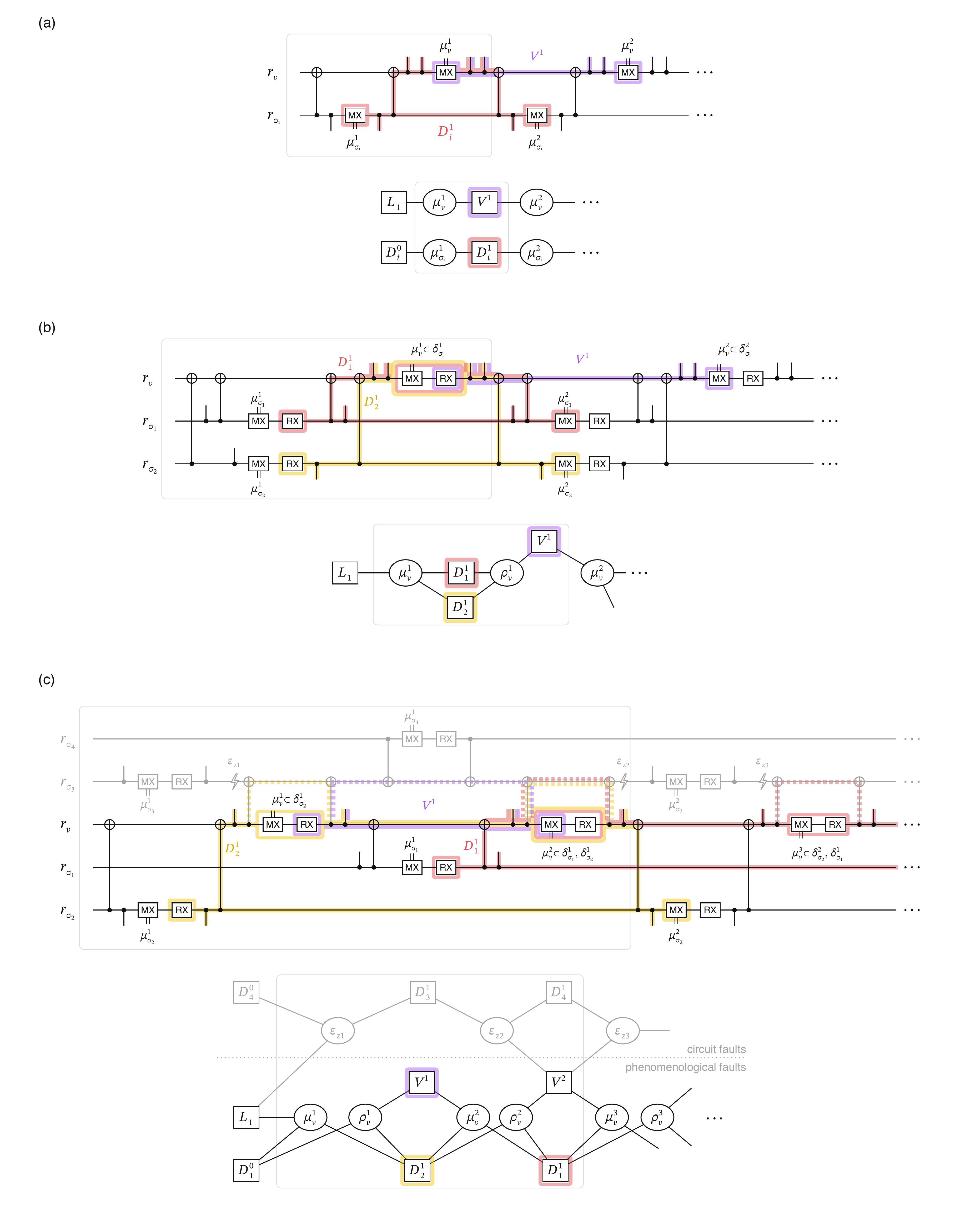}
    \caption{Morphing circuits and reduced Tanner graphs illustrating extended time distance. Highlights represent the detecting regions of some detectors, gray box indicates the circuit/subgraph that is being repeated, and $\mu$ ($\rho$) labels on Tanner graph nodes indicate measurement (reset) errors.
    (a) morphing circuit without resets ($d_{\mathrm{extime}}^{\mathrm{surg}} = d_{\mathrm{time}}^{\mathrm{surg}} = t_{\mathrm{surg}}$). Detecting regions can pass through commuting measurements ($\delta=0$) (b) morphing circuit with resets ($d_{\mathrm{extime}}^{\mathrm{surg}}= 2t_{\mathrm{surg}}$). Measurements along the support of the detecting region of $\sigma$ must be included in $\delta_\sigma$. (c) redundant section measurements ($d_{\mathrm{extime}}^{\mathrm{surg}}= 4t_{\mathrm{surg}}$). Under circuit level noise, considering the root of the sections ($r_v$) is not sufficient to increase the lower bound on the extended time distance. 
    }
    \label{fig:timelike_distance_morphing}
\end{figure*}

For context, in Section 6.3 of Ref.~\cite{shaw2026optimisingquantumerrorcorrection}, the authors construct logical faults in stability experiments implemented with morphing circuits from just measurement \emph{and} reset faults. This served as an upper bound on the circuit distance of these experiments. 

Here we want to lay out some conditions for which this upper bound is saturated, when there are \emph{only} measurement and reset faults, which, we emphasize, extends the time distance results in the previous section by including reset faults. The main quantity of interest is the extended time distance of surgery, denoted $d^{\mathrm{surg}}_{\mathrm{extime}}$.



Reset faults may propagate through expanding circuits, causing what are effectively correlated errors on the mid-cycle code. We thus have to be aware that reset faults introduce new ways to create memory and measurement faults in the surgery over only a constant number of sweeps. 
While we are largely uninterested in bounding these mechanisms here, we denote by $d'_{\mathrm{extime}}$ the minimum weight of a logical fault composed of measurement and reset faults that is localized in time, i.e., whose weight does not grow with the number of surgery sweeps $t_{\mathrm{surg}}$. This quantity (analogously to $d'$ in \cref{thm:space_and_time}) captures the spacelike failure mechanisms introduced by reset faults, including those localized near the temporal boundaries of surgery.

\cref{thm:space_and_time} shows that, in the usual timelike noise model with only measurement faults, $d^{\mathrm{surg}}_{\mathrm{time}}\ge t_{\mathrm{surg}}$. In this section, our main result is a rough doubling of this bound, even allowing the greater number of fault mechanisms in the extended timelike model.
\begin{equation}
d^{\mathrm{surg}}_{\mathrm{extime}}\ge\min\left(d'_{\mathrm{extime}},2t_{\mathrm{surg}}\right)
\end{equation}
Showing this of course requires some assumptions about the construction of the morphing circuits. 

For example, we need the following extension of the definition of a purely contracting circuit from Ref.~\cite{shaw2026optimisingquantumerrorcorrection}.
\begin{definition}[Root-preserving contraction circuit]
A root-preserving contraction circuit contains steps of P–Q gates such that each check contracting in that stage 
\begin{itemize}
    \item[(i)] does not increase its support at any step,
    \item[(ii)] does not change its Pauli type on the remaining support (e.g. XYZ → XYI → XII),
    \item[(iii)] has P-Q gates acting with the same P (or Q) on its root qubit at every step in which a gate acts on it.
\end{itemize}
\end{definition}

\begin{lemma}
    A root-preserving circuit does not change the number of stabilizers with $\hat P$-support on a $\hat P$-type root. 
\label{lem:root_preserving}
\end{lemma}
\begin{proof}
    Let us consider the root qubit $r$ of $\sigma_r$ that has $\hat P$ Pauli support on said check. The contraction of $\sigma_r$ cannot change the Pauli support of the root due to {\it (ii)}. Furthermore, {\it (iii)} ensures that all P-Q gates acting on the root use the same $P$ (or $Q$), which must anticommute with $\hat P$, otherwise $\sigma_r$ could not contract onto its root. Thus, the Pauli support of any stabilizer on $r$ can only change by multiplication with this fixed Pauli. Since all stabilizers commute with $\sigma_r$, upon completion of the contraction their Pauli support on $r$ must be either $I$ or $\hat P$. Consequently, their original Pauli support on $r$ is recovered.
\end{proof}

We then have the following observations.
\begin{observation}[Surgery with resets]\label{thm:dissection-with-resets}
Surgery implementing $\mathsf{sweep}(\tilde S\cup V)$ by repeating $\mathsf{sweep}(\tilde S)\circ\mathsf{sweep}(V)$ $t_{\mathrm{surg}}$ times has extended time distance $d_{\mathrm{extime}}^{\mathrm{surg}} \geq \min(d'_{\mathrm{extime}},2t_{\mathrm{surg}})$ if the circuit is root-preserving and, on the root qubit of each section check, has at least two stabilizers of the mid-cycle code with matching Pauli support that yield independent detectors in every sweep.
\end{observation}

{\it Motivation.} Without loss of generality, consider a mid-cycle code where each section root is $X$-type and has $m_X \geq 2$ stabilizers with $X$ support. If the contraction circuit is root-preserving, the number of checks with $X$ support on the root after the contraction is still $m_X$ (see \cref{lem:root_preserving}). Measuring and resetting the root qubit includes the measurement outcome in the $m_X$ stabilizers with $X$ support  (see circuit in \cref{fig:timelike_distance_morphing}(b)). Hence, if a section measurement flips, so do the detectors of those $m_X$ stabilizers. If $m_X \geq 2$ the lowest-weight error that satisfies all these detectors takes at least one additional fault, a reset error on the root that also flips the section measurement of the following sweep (see Tanner graph \cref{fig:timelike_distance_morphing}(b)). Therefore, the shortest undetectable timelike fault contains at least two faults in every $\mathsf{sweep}(\tilde S)\circ\mathsf{sweep}(V)$, leading to $d_{\mathrm{extime}}^{\mathrm{surg}} \geq \min(d'_{\mathrm{extime}},2t_{\mathrm{surg}})$.

Although we were unable to prove \cref{thm:dissection-with-resets} for an arbitrary combination of reset and measurement errors, we have not observed a violation of this statement numerically, nor are we aware of any AI-generated counterexamples.

{\it Redundant section measurements.}
A natural way to increase the extended time distance further, is to measure each
section more than once per sweep, decomposing $\tilde{S}$ into $A$ subsets
$T^{(1)},\dots, T^{(A)}$, such that $\bigcup_{a=1}^A T^{(a)} = \tilde S$, and repeating
$\prod_{a=1}^{A}\mathrm{sweep}(T^{(a)})\circ\mathrm{sweep}(V)$
$t$ times. Ref.~\cite{shaw2026optimisingquantumerrorcorrection} shows that there is an upper bound for the extended time distance given by $d_{\mathrm{extime}}^{\mathrm{surg}} \leq 2At_{\mathrm{surg}}$. The error string that has weight $2At_{\mathrm{surg}}$ contains a measurement and a reset error during each contraction of a section $V_i$. It is straightforward to show, that the weight of this error can be reduced by two in each sweep if $T^{(a)}$ does not contain a stabilizer that covers the support $r_v$ with the same Pauli type as $V_i$. Hence, it is necessary that each $T^{(a)}$ contains at least one stabilizer with matching Pauli support on the root of each section.


Fig.~\ref{fig:timelike_distance_morphing}(c) shows an example where this is also sufficient for $A=2$ to achieve $d_{\mathrm{extime}}^{\mathrm{surg}} = \min(d'_{\mathrm{extime}}, 4t_{\mathrm{surg}})$. Every section measurement is bracketed by measurements of stabilizers with matching support on $r_i$, $\sigma_3\in  T^{(1)}$ and $\sigma_4\in  T^{(2)}$. Their detectors $D_3^t$ and $D_4^t$ detect each $\mu/\rho$ error pair unless it is continued at the subsequent section measurement. A logical fault must therefore use a $\mu/\rho$ pair at every section measurement, giving $d^{\mathrm{surg}}_{\mathrm{extime}}=4t_{\mathrm{surg}}$ for this circuit.

Under circuit-level noise the same argument applies to errors $\varepsilon_{z}$ on \emph{any} qubit of the section, not only its root (see the extensions to Fig.~\ref{fig:timelike_distance_morphing}(c)). So every $  T^{(a)}$ must contain a stabilizer with matching Pauli support on every qubit of each section if 
$d_{\mathrm{circ}}^{\mathrm{surg}} =  4t_{\mathrm{surg}}$ is to hold for some finite $t_{\mathrm{surg}}$.
Although this condition is only necessary (surface codes with weight-1 sections and $d\leq5$ are known counterexamples), the above conditions turned out to be sufficient for the two-gross code in every dissection we tested (see \cref{tab:circuit-distances}).

\subsection{A threshold for minimally-invasive surgery}\label{app:minimally-invasive-threshold}
We now prove that any qLDPC family
with sufficiently large, monotonically growing distance 
possesses a minimally-invasive logical
measurement circuit admitting an asymptotic threshold;
under the condition that
its interface code is also qLDPC
and satisfies certain sparsity conditions
developed below.
Throughout,
we will say that a sequence $\lbrace c_n\rbrace$ 
indexed by 
$n \in \mathbb{Z}_{\geq 0}$ 
is \emph{bounded} if there exists a constant $c$ such that
$c_n \leq c$ for all $n \in \mathbb{Z}_{\geq 0}$.
For a set of objects $W$, we will abuse notation by
$\prod W\coloneqq \prod_{w \in W} w$. 
We first recall the following standard notion.

\begin{definition}\label{def:local-stochastic-noise}
    Consider a quantum circuit $\mathcal{W}$ with finitely many spacetime fault locations,
    and let $F$ be a random set of locations that suffer a fault.
    We say that a noise model is \emph{local stochastic with noise parameter}
    $p \in [0,1]$ if, for every set $A$ of fault locations,
    \begin{equation}
        \Pr\left[ A \subseteq F \right] \leq p^{|A|}.
    \end{equation}
    We say that a family of surgery experiments $\lbrace\mathcal{W}_n\rbrace$ as in~\cref{fig:anatomy_of_surgery}
    with growing circuit size $n$
    admits a \emph{threshold} $p_0 \in (0,1]$ 
    if there is a decoder for each circuit such that,
    for all $0 \leq p < p_0$
    and $\varepsilon >0$, 
    there exists some $n_0$ 
    such that for all $n \geq n_0$, the probability that $\mathcal{W}_n$
    suffers a logical fault is at most $\varepsilon$
    under every local stochastic Pauli noise model with noise parameter $p$.
\end{definition}

We may now give a formal statement of this
section's main result.

\begin{theorem}\label{thm:minimally-invasive-threshold}
Let $\lbrace \mathcal{Q}_n \rbrace$ denote a $[[n, k_n, d_n]]$ qLDPC family
with $d_n \to \infty$ monotonically increasing.
Denote by $S$ the stabilizer generators of $\mathcal{Q}_n$ 
and let $V$ be the section checks of a logical operator 
$L_1 \in L$. 
Suppose both the check support and qubit degrees 
in $S\cup V$ are bounded and that
the persistent stabilizers admit a sparse quotient basis $C$ (\cref{def:sparse-quotient-basis}). 
Recalling the notation of~\cref{thm:space_and_time,fig:anatomy},
suppose further that for some constant $a>0$,
\begin{equation}\label{eqn:threshold-distance-premise}
    \min(d',t_{\mathrm{surg}})\geq a\log\left(n(t_{\mathrm{pre}}+t_{\mathrm{surg}}+t_{\mathrm{post}})\right).
\end{equation}
Then there exists a choice of sweep circuits for which
the surgery experiment of \cref{fig:anatomy_of_surgery} admits a
threshold under local stochastic Pauli noise.
\end{theorem}

We give an overview of the proof, which is presented in full in
\cref{app:surgery-threshold-proof}. 
Fixing an interface code defined by $\mathcal{G}=\langle S\cup V\rangle$, 
we construct a circuit $\mathsf{sweep}(S\cup V)$ with the following properties:
\begin{enumerate}[(1)]
\item the measurement outcomes infer the eigenvalues of every element of
$\mathcal{Z}(\mathcal{G})=\langle C\cup\{L_1\}\rangle$, and
\item detectors constructed from successively inferred measurements of $c \in C$ and $L_1$, 
as in \cref{thm:space_and_time}, satisfy the conditions that
each detector is incident to $O(1)$ fault locations, and each fault
location is incident to $O(1)$ detectors.
\end{enumerate}
Recall that (1) is inherent to~\cref{def:sweep}. 
(2) allows us apply the arguments of~\cite{kovalev2013fault,gottesman2013fault}.
Recalling the notation of \cref{eqn:cycle-check-factor-sets},
we obtain this property by 
choosing $\Sigma^{(i)} \subseteq S$, $i \in [s]$,
so that for all $c \in C$, there exists some $i \in [s]$
such that $S_c \subseteq \Sigma^{(i)}$;
and perform
\begin{equation}\label{eqn:subsweep-partition-product}
    \mathsf{sweep}(S\cup V)=    \prod_{i=1}^{s}\left(\mathsf{sweep}\left(\Sigma^{(i)}\right)\cdot\mathsf{sweep}(V)\right)
\end{equation}
where $s$ is bounded.

To motivate this approach, consider first the na\"ive instantiation
$\mathsf{sweep}(S\cup V)=\mathsf{sweep}(S)\cdot\mathsf{sweep}(V)$.
This choice satisfies (1) but fails (2), as it 
does not create constant size detectors when we repeat $\mathsf{sweep}(S\cup V)$.
Indeed, by~\cref{sec:background:surgery},
the only non-empty product of sections checks which
commutes with every element of $S$ is $L_1 = \prod V$;
the associated detector is then necessarily constructed from $2|V| = \Omega(d)$ measurement
outcomes.

\begin{figure}
    \centering
    \includegraphics[width=0.99\linewidth]{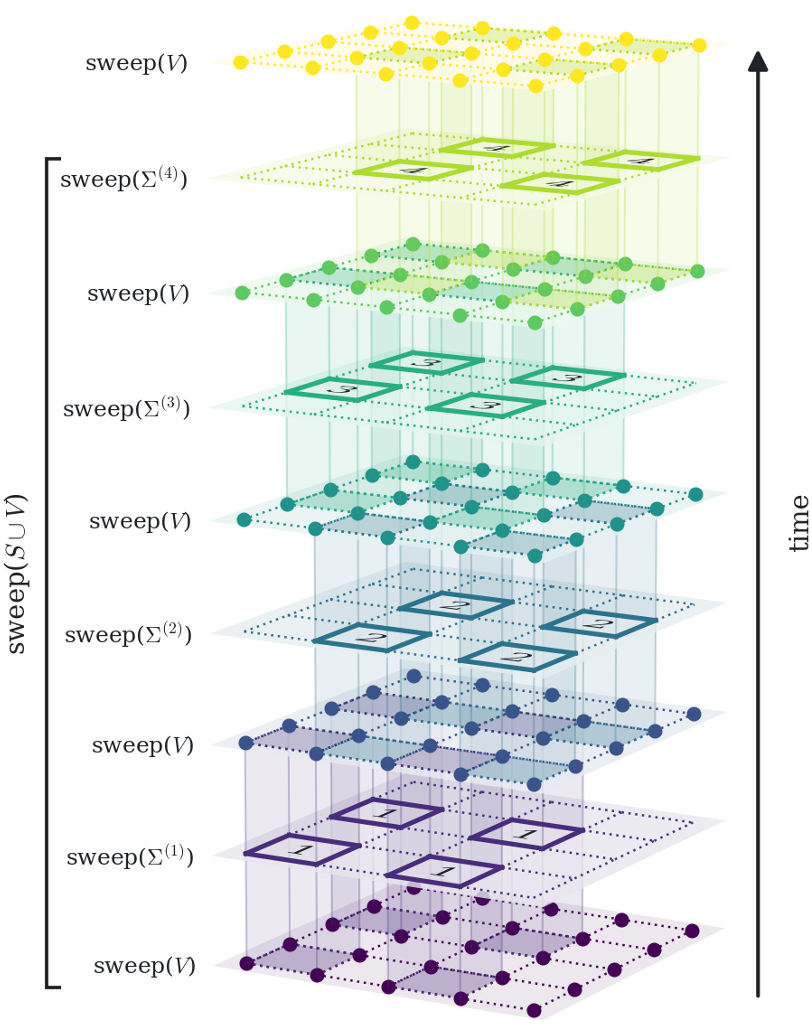}
    \caption{An example of the $\mathsf{sweep}(S\cup V)$ construction in which the structural graph is a $5\times5$ square lattice. Sections (vertices) are measured every other sweep with measurements of some base stabilizers (edges) in between. By measuring only the stabilizers on solid edges in the $\Sigma^{(i)}$ sweeps, products of sections around faces form detectors (drawn as 3D prisms) between subsequent sweeps of $V$. Not shown are other detectors that form between subsequent isolated section measurements, i.e.~ those not adjacent to an edge that is measured in between. Also, all base code stabilizers are measured at some point, and in such a way that products over cycles in the graph will form detectors with the next $\mathsf{sweep}(S\cup V)$. We remark, that this construction generalizes to larger square lattices using the same 8 sub-sweep pattern for $\mathsf{sweep}(S\cup V)$.}
    \label{fig:threshold_stack}
\end{figure}

Our strategy is instead to construct minimally-invasive surgery circuits
whose spacetime code is comprised of 
detecting regions with constant spacetime volume.
We consider the structural hypergraph (\cref{def:structural-hypergraph}) whose vertices
will correspond to $V$ and whose edges correspond to 
elements of $S$; see~\cref{fig:threshold_stack} for a helpful
visualization.

Note that an edge $s \in S$ is incident to a vertex $v \in V$
if and only if $\langle s,v\rangle = 1$.
Suppose a 1-cycle traverses edges
corresponding to $\Sigma \subseteq S$;
this yields two views:
\begin{itemize}
    \item on the one hand, its traversed edges form
a product of canonical stabilizers in $S$ which lies
in $\mathcal{C}(V)$; i.e., commutes with
all vertex checks;

\item on the other hand, its visited nodes form a product
of section checks in $V$ which lies in $\mathcal{C}(\Sigma)$;
i.e., commutes with all checks in $\Sigma$.
\end{itemize}
Each $S_c$ corresponds to the edges lying on a 1-cycle, 
and we partition such cycles so that those measured in a particular subsweep
visit disjoint sets of nodes.
In this way, performing
\begin{equation}
    \mathsf{sweep}(V)\cdot\mathsf{sweep}(\Sigma^{(i)})\cdot\mathsf{sweep}(V)
\end{equation}
guarantees that we can construct detectors from 
bounded products of elements of $S,V$. 
Extending this construction to~\cref{eqn:subsweep-partition-product}
will then allow us to satisfy (1) and (2),
whereupon~\cite{kovalev2013fault,gottesman2013fault}
completes our threshold argument.

\subsubsection{\texorpdfstring{Proof of~\cref{thm:minimally-invasive-threshold}}{Proof of Theorem \ref*{thm:minimally-invasive-threshold}}}
\label{app:surgery-threshold-proof}

\begin{remark}
A basis of the persistent stabilizers with sparse representatives
may be generally constructed
by adding an auxiliary stabilizer state to the base code and 
modifying the dissection \cite{williamson2026low,yuan2026parsimonious}. 
The auxiliary state introduces at most $d\log(d) = O(n\log(n))$ qubits \cite{yuan2026parsimonious} 
and hence incurs an at most log factor overhead on the base code size.
Moreover, for certain code families and choices of logical dissection,
these sparse representatives arise naturally from a sparse quotient basis (\cref{def:sparse-quotient-basis}); 
we show this
in~\cref{app:scaling-theory} for the gross code family and a dissection
for a complete logical $X,Z$ basis.
\end{remark}

\begin{proof}[Proof of \cref{thm:minimally-invasive-threshold}]
Our arguments will proceed in three parts, which we briefly overview.
We first construct a sweep which measures each $c\in C$ and $L_1$
in a bounded number of subsweeps. 
Next, we show detector locality
by showing those used in the proof of~\cref{thm:space_and_time}
have bounded support; and that any spacetime fault location
has also participation in a bounded number of detectors. 
Finally, we note that
these detectors preserve the distance bound of
\cref{thm:space_and_time} in the circuit noise setting up to a constant factor.
Standard counting arguments \cite{kovalev2013fault,gottesman2013fault}
then complete the proof; we omit these for brevity.

\textbf{Sweep construction.}
We first establish some notation.
Recall from~\cref{def:sparse-quotient-basis} and \cref{eqn:cycle-check-factor-sets}
that each row
$\mathbf{c}$ of $\mathsf{R}$ is a $1$-cycle of the structural
hypergraph (\cref{def:structural-hypergraph}) supported on
$S_c\subseteq S$, such that $c=\prod S_c$. Let $\alpha,\beta$ bound 
the row and column weights of $\mathsf{R}$, respectively.
Let $\mathcal{I}=\lbrace g\in S:\partial_1 g=0\rbrace$ be the intact checks;
i.e., canonical stabilizer generators of the base code 
commuting with $V$.
Note that if $g \in \mathcal{I}$ appears in $\lbrace g\rbrace \subsetneq S_c$ for some 
$1$-cycle $c \in \ker \partial_1$, then $cg \in \ker\partial_1$ also;
that is, we may assume without loss of generality that
each $1$-cycle is supported solely on the broken checks; i.e., those 
anticommuting with at least one element of $V$.
Explicitly, we have
\begin{equation}
    c \gets \prod\left(S_c\cap\mathcal{I}\right)
    \prod\left(S_c\setminus\mathcal{I}\right),
\end{equation}
which preserves the row, column weight bounds by $\alpha, \beta$,
respectively.
Taking a maximal independent
subset of intact checks and $1$-cycles, we may thus assume that each $S_c$
is either $\{g\}$ for some $g\in\mathcal{I}$ or is a product of
broken checks. 
We then denote by
$\mathcal{B} \coloneqq \lbrace S_c : |S_c| > 1 \rbrace$
the cycles supported on broken checks.
For $\sigma\subseteq S$, write
$V(\sigma)=\bigcup_{g\in\sigma}\supp(\partial_1 g)$ for the
set of vertices incident to the edges in $\sigma$.

We now assign the cycles in $\mathcal{B}$ to the $\Sigma^{(i)}$ such that
any distinct $\sigma, \sigma' \in \Sigma^{(i)}$ satisfy the
\emph{disjointness condition}
$V(\sigma) \cap V(\sigma') = \varnothing$; that is, $1$-cycles
assigned to the same $\Sigma^{(i)}$ visit distinct section checks in $V$.
Since intact checks correspond to empty edges in the structural hypergraph,
we have
$V(\lbrace g \rbrace)=\varnothing$ for $g\in\mathcal{I}$, 
and thus
we may add each $g \in \mathcal{I}$ to arbitrary $\Sigma^{(i)}$; for concreteness
we will simply append all of $\mathcal{I}$ to $\Sigma^{(1)}$.

\begin{algorithm}[tb]
    \DontPrintSemicolon
    \caption{Greedy construction of $\Sigma^{(i)}$}\label[algorithm]{alg:sweep-partition-sigmas}
    \For{$j \in [s]$}{
        $\Sigma^{(j)}\gets\varnothing$\;
    }
    \For{$\sigma \in \mathcal{B}$}{
        $i\gets\min\{j\in[s]:V(\sigma)\cap V(\Sigma^{(j)})=\varnothing\}$\;
        $\Sigma^{(i)}\gets\Sigma^{(i)}\cup\sigma$\;
    }
    $\Sigma^{(1)}\gets\Sigma^{(1)}\cup\mathcal{I}$\;
\end{algorithm}

Let $\gamma,\delta$ bound the check
weights, qubit degrees in $S\cup V$, respectively. 
\begin{itemize}
    \item On the one hand, each $\sigma' \in\mathcal{B}$ is supported on at most $\alpha$ checks $g\in S$,
    and each such check
    $g \in S$ is a hyperedge in the structural hypergraph 
    which is incident to at most $\gamma\delta$ vertices, corresponding to section checks in $V$.
    
    \item On the other hand, any $v\in V$ anticommutes with at most
    $\gamma\delta$ checks $g\in S$, and each such check appears in at most $\beta$
    cycles $\sigma \in \mathcal{B}$.
\end{itemize}
Respectively, we have thus shown
\begin{align}
    |V(\sigma')| &\leq \alpha\gamma\delta, \label{eqn:sigma-prime-support}\\
    |\{\sigma \in\mathcal{B}:v\in V(\sigma)\}| &\leq \beta\gamma\delta. \label{eqn:sigma-exclusion}
\end{align}
Now construct the $\Sigma^{(i)}$ as in~\cref{alg:sweep-partition-sigmas};
we argue that it satisfies the aforementioned disjointness condition.
Consider the na\"ive greedy assignment strategy employed by 
the second \texttt{for} loop; 
given some $\sigma \in \mathcal{B}$,
an assignment to $\Sigma^{(j)}$ is excluded whenever
there already exists some $\sigma' \in \Sigma^{(j)}$ such that 
$V(\sigma) \cap V(\sigma') \neq \varnothing$.
By \cref{eqn:sigma-prime-support},
any $\sigma'$ is supported on at most $\alpha \gamma \delta$ vertices,
and by \cref{eqn:sigma-exclusion}, each of the $\alpha \gamma \delta$ vertices is visited 
by at most $\beta \gamma \delta$ cycles. 
Therefore, each $\sigma'$ 
excludes at most $\alpha\beta(\gamma\delta)^2$ choices
of $\Sigma^{(j)}$ to which $\sigma \in \mathcal{B}$ may be assigned.
Thus,
taking $s=1+\alpha\beta(\gamma\delta)^2$ guarantees that 
a valid assignment always exists.
Moreover, since each $S_c \subseteq \Sigma^{(i)}$ for some $i \in [s]$,
and since each subsweep of~\cref{eqn:subsweep-partition-product} 
also measures $L_1 = \prod V$, it follows that~\cref{eqn:subsweep-partition-product} 
measures all of $\mathcal{Z}(\mathcal{G})$.

\textbf{Detector locality.}
Since every $c \in C$ commutes with $\mathcal{G}$, we may form 
detectors by comparing the measurement outcomes $\mu_j(c)$
and $\mu_{j+1}(c)$ from the 
between consecutive memory, surgery sweeps.
For $c \in C$,
the bounded row, column weights of $\mathsf{R}$ imply that
detectors constructed thusly 
are each supported on at most $2\alpha$ measurement outcomes of base
stabilizers;
while each such measurement outcome participates in at most $2\beta$ 
such detectors.

For the detectors arising from section checks $v \in V$,
consider a pair of consecutive measurements of $V$ separated by
$\mathsf{sweep}(\Sigma^{(i)})$. 
For each $\sigma \in \mathcal{B}$ such that $\sigma \subseteq \Sigma^{(i)}$, 
observe that $\prod V(\sigma)$ is a product of section checks which 
commutes with all the base checks to be measured in $\mathsf{sweep}(\Sigma^{(i)})$.
By \cref{eqn:sigma-prime-support}, any such product is supported
on at most $\alpha \gamma \delta$ section checks.
Hence, the corresponding detector 
\begin{equation}
    \sum_{v\in V(\sigma)}\left(\mu_{i-1}(v)+\mu_{i}(v)\right)=0,
\end{equation}
is supported on at most $2\alpha \gamma \delta$ section
check measurement outcomes; and each such measurement outcome 
participates in at most two detectors. 
Moreover, the claim obviously holds for any $v \in V$ such that
$v \in \mathcal{C}(\Sigma^{(i)})$; such a section check is a detector on
only its own repeated measurement. Finally,
summing all section check detectors gives a (non-local) detector on the 
measurement observable $L_1  = \prod V$ by 
$\mu_{i-1}(L_1) + \mu_{i}(L_1) = 0$. 

\textbf{Fault distance and threshold.}
For completeness, we argue briefly that the detectors constructed above
preserve the bound of \cref{thm:space_and_time} up to a constant factor $\lambda > 0$
in the circuit noise setting. 
Indeed, suppose a
phenomenological fault $F$ with $\wt(F)<t_{\mathrm{surg}}$ 
triggers none of these detectors while anticommuting with at least one observable.
Applying
similar arguments as in the proof of \cref{thm:space_and_time}
to the above detectors gives
$\wt(F)\geq d'$.
Since the circuit is pass-through (\cref{def:pass-through-main-ver}),
we may propagate circuit faults to the end of each sweep;
and since the circuit has bounded depth, we may conclude
that each circuit fault gives only a bounded number 
of data, measurement faults. 
Thus any set of circuit faults flipping an observable and none of our detectors
has weight at least $\lambda\min(d',t_{\mathrm{surg}})$ for some constant $\lambda>0$.
There are $O\left(n(t_{\mathrm{pre}}+t_{\mathrm{surg}}+t_{\mathrm{post}})\right)$
fault locations, and by \cref{eqn:threshold-distance-premise},
$\lambda\min(d',t_{\mathrm{surg}})$ grows at least logarithmically in the number of fault locations.
The standard counting arguments
of~\cite{kovalev2013fault,gottesman2013fault} then completes the proof.
\end{proof}

\subsection{Scalable auxiliary-free gross dissections}\label{app:scaling-theory}
We now construct auxiliary-free surgery protocols
for the gross family of bivariate bicycle codes.
Our construction supports measurement of a complete
$X$, $Z$ logical basis.
To further obtain a threshold, we need to establish two key premises:
the code family exhibits growing distance, and the construction satisfies
the sufficient criteria argued in
\cref{app:minimally-invasive-threshold}.
The code parameters and the dissection result are informally stated in
\cref{thm:gross-parameters,thm:informal-scaling}, respectively;
\cref{app:scaling-theory} now gives these claims a full treatment,
which we outline as follows.
\begin{itemize}
\item \cref{app:gross-family-sections}, \cref{thm:gross-logical-basis}
constructs a complete logical basis
for the gross family
and decomposes each logical operator into a product of
pairwise disjoint,
weight-six section checks.

\item \cref{app:gross-deformed-distance} shows that measuring these sections
preserves distance up to a constant factor.
Precisely,
for minimally-invasive surgery, the deformed and interface code distances
coincide; \cref{thm:deformed-distance} gives a lower bound of $d/4$
on both.

\item \cref{app:gross-cycle-basis,app:deformed-z-basis-proof}
construct a sparse quotient basis $C$ of the persistent stabilizers
as in \cref{def:sparse-quotient-basis}.
It suffices to use intact checks and products of broken checks
corresponding to $1$-cycles of length two or three.
In particular, the long horizontal cycle is equivalent modulo $\ker H^T$
to a product of intact checks.
By \cref{thm:deformed-z-basis}, each row and column of $\mathsf{R}$
has weight at most three.

\item \cref{app:gross-distance}, \cref{thm:family_has_growing_dist} proves that
the gross family has minimum distance underbounded as
$d\geq\frac23\min(\ell,m)$;
thus $d=\Omega(\sqrt{N})$ when $\ell=m$.
\end{itemize}

\subsubsection{Gross code family and sections}\label{app:gross-family-sections}

Recall the gross code family $\lbrace \mathscr{G}_{a,b} \rbrace$
and accompanying notation of
\cref{sec:background:codes_and_circuits}.
Denote
\begin{align}
 \mathcal{R}_\infty&=\F_2[x^{\pm1},y^{\pm1}],\\
 \mathcal{R}_{\ell,m}&=\mathcal{R}_\infty/(x^\ell+1,y^m+1).
\end{align}
For $f\in\mathcal{R}_\infty$, let $[f]_{\ell,m}$ denote its reduction
modulo $(x^\ell+1,y^m+1)$
whose constant term is given by
$[f]_{\ell,m}(\mathbf{0})$.
For $P\in \mathcal{R}_{\ell,m}$, let $\wt P$
be the number of its nonzero coefficients, so that
$\wt(P,Q)=\wt P+\wt Q$.
The \emph{commutation relation} of an $X$-type and a $Z$-type operator
is $0$ if they commute and $1$ otherwise.

\begin{definition}\label{def:commutation-relation}
The commutation relation of $X(P,Q)$ and a $Z(R,S)$ is defined as
\begin{equation}
 \left\langle(P,Q),(R,S)\right\rangle_{\ell,m}
 \defeq\left[PR^{-1}+QS^{-1}\right]_{\ell,m}(\mathbf{0}).
\end{equation}
\end{definition}
Without loss of generality,
we specialize our treatment to the case of the $X$ logical basis
due to the weight-preserving
\emph{antipode} map
$\iota(P,Q)=(Q^{-1},P^{-1})$ which exchanges the CSS sectors,
whence it follows that $d=d_X=d_Z$.
Let the $X$ stabilizer group and the normalizer of the
$Z$ stabilizer group be respectively denoted
\begin{align}
    \mathcal{S}_X^{a,b}&=\{(Ag,Bg):g\in \mathcal{R}_{6a, 6b}\},\\
    \mathcal{N}_X^{a,b}&=\{(P,Q)\in \mathcal{R}_{6a, 6b}^2:BP+AQ=0\}.
\end{align}
The $X$ logical classes are thus the cosets of
$\mathcal{L}^{a,b}_X=\mathcal{N}_X^{a,b}/\mathcal{S}_X^{a,b}$,
with $\mathcal{L}^{a,b}_Z$ defined analogously.
Accordingly, define
$d_X=\min\{\wt{\Theta}:\Theta\in\mathcal{L}^{a,b}_X\setminus\{0\}\}$,
where $\wt{\Theta}$ is the minimum weight of a representative of $\Theta$.

We first show that the distance grows with $\min(a,b)$.
In particular, we give the following lower bound,
deferring its proof to \cref{app:gross-distance}.
\begin{theorem}\label{thm:family_has_growing_dist}
$\mathscr{G}_{a,b}$ satisfies
$d=d_X \geq 4 \cdot \min(a,b)$.
\end{theorem}

We now define the operators that will comprise a generic basis
for the gross family.
\begin{definition}\label{def:gross-arcs-and-loops}
Define $\mathbb{H}, \mathbb{V} \in \mathcal{R}_{\ell,m}^2$ as $\mathbb{H}=(P_H,Q_H)$ and
$\mathbb{V}=(P_V,Q_V)$, where
\begin{align}
 P_H&=1+x^2+(x+x^5)y,\notag\\
 Q_H&=1+x+x^2+x^5+(x^3+x^5)y^{-1}+(x^2+x^4)y^{-2},\notag\\
 P_V&=1+y+y^2+y^3+x(1+y^2)+x^2(1+y^4),\notag\\
 Q_V&=x^{-1}(y^3+y^5)+y+y^5.
 \label{eqn:gross-arcs}
\end{align}
We refer to $\mathbb{H}, \mathbb{V}$ as the horizontal, vertical \emph{arcs}, respectively.
Translated copies of the arcs form the horizontal and vertical \emph{loops}
of weight $12a$ and $12b$, respectively; given by
\begin{equation}
 \mathbb{H}^{(a)}=\sum_{r=0}^{a-1}x^{6r}\mathbb{H},
 \qquad
 \mathbb{V}^{(b)}=\sum_{s=0}^{b-1}y^{6s}\mathbb{V}.
\end{equation}
\end{definition}

\begin{theorem}\label{thm:gross-logical-basis}
$\dim\mathcal{L}^{a,b}_X=12$, and
\begin{equation}
 \left\lbrace\left[\mu\mathbb{H}^{(a)}\right],
 \left[\mu\mathbb{V}^{(b)}\right]:\mu\in \mathcal{M}_{3,2}\right\rbrace
\end{equation}
is a basis of $\mathcal{L}^{a,b}_X$, with
\begin{equation}
 \dim\left\langle\left[\mu\mathbb{H}^{(a)}\right]\right\rangle
 =\dim\left\langle\left[\mu\mathbb{V}^{(b)}\right]\right\rangle=6
\end{equation}
and
\begin{equation}
 \left\langle\left[\mu\mathbb{H}^{(a)}\right]\right\rangle
 \cap\left\langle\left[\mu\mathbb{V}^{(b)}\right]\right\rangle=\{0\}.
\end{equation}
\end{theorem}

\begin{proof}
    Deferred to \cref{app:logical-basis-proof}.
\end{proof}

Thus, the $X$ logical operators $\mathbb{H}^{(a)}$ and $\mathbb{V}^{(b)}$
have translations spanning two disjoint six-dimensional logical subspaces;
by the antipode map, the same holds for the $Z$ logical operators.
The following is an immediate consequence of
\cref{thm:family_has_growing_dist,thm:gross-logical-basis}.
\begin{corollary}
The code $\mathscr{G}_{a,b}$ satisfies
$4\cdot \min(a,b)\leq d\leq12 \cdot \min(a,b)$.
\end{corollary}

The basis in \cref{def:gross-arcs-and-loops} is most intuitively understood
as an induction with the half-gross code as a base case.
Indeed, for $\mathscr{G}_{1,1}$, one may easily verify the following.

\begin{observation}\label[observation]{obs:half-gross-basis}
$\dim\mathcal{L}^{1,1}_X = 12$; moreover,
\begin{equation}
 \mathcal{L}^{1,1}_X
 =\left\langle\left[\mu\mathbb{H}\right]\right\rangle
 \oplus\left\langle\left[\mu\mathbb{V}\right]\right\rangle.
\end{equation}
\end{observation}

Thus, a logical basis for all $\mathcal{L}^{a,b}_X$ can be derived by repeating the arcs in
the basis of $\mathcal{L}^{1,1}_X$ given in \cref{obs:half-gross-basis}.
The proof of \cref{thm:gross-logical-basis}
amounts to constructing an isomorphism between $\mathcal{L}^{a,b}_X$ and $\mathcal{L}^{1,1}_X$;
see \cref{app:logical-basis-proof}.

Finally, we define the \emph{section checks} by first partitioning
the arcs of \cref{def:gross-arcs-and-loops},
$\mathbb{H}=\mathbb{H}_0 \sqcup \mathbb{H}_1$
and $\mathbb{V}=\mathbb{V}_0 \sqcup \mathbb{V}_1$
into \emph{half-arcs} of weight 6:
\begin{align}
 \mathbb{H}_0&=\left(1+x^5y,\;1+x+x^3y^{-1}+x^4y^{-2}\right),\\
 \mathbb{H}_1&=\left(x^2+xy,\;x^2+x^5+x^5y^{-1}+x^2y^{-2}\right),\\
 \mathbb{V}_0&=\left(1+y+y^2+y^3,\;y+y^5\right),\\
 \mathbb{V}_1&=\left(x(1+y^2)+x^2(1+y^4),\;x^{-1}(y^3+y^5)\right).
\end{align}
The \emph{section checks} are then
\begin{align}
 \widehat{\mathbb{H}}&\defeq\left\lbrace x^{6i}\mathbb{H}_j:i\in\Z_a,\ j\in\{0,1\}\right\rbrace,\\
 \widehat{\mathbb{V}}&\defeq\left\lbrace y^{6i}\mathbb{V}_j:i\in\Z_b,\ j\in\{0,1\}\right\rbrace.
\end{align}

\begin{definition}\label{def:deformed-gross-code}
For $\mathbb{L}\in\{\mathbb{H},\mathbb{V}\}$, the subspace-deformed gross code
$\mathscr{G}_{a,b}(\mathbb{L})$ is the CSS code defined by stabilizer groups
\begin{align}
 \mathcal{S}_X^{a,b}(\mathbb{L})&\defeq\mathcal{S}_X^{a,b} \oplus \Span\widehat{\mathbb{L}},\\
 \mathcal{S}_Z^{a,b}(\mathbb{L})&\defeq\mathcal{S}_Z^{a,b}\cap\widehat{\mathbb{L}}^\perp.
\end{align}
\end{definition}
We define the normalizer groups $\mathcal{N}_{X,Z}^{a,b}(\mathbb{L})$,
logical groups $\mathcal{L}^{a,b}_{X,Z}(\mathbb{L})$,
and CSS distances $d_{X,Z}(\mathbb{L})$ in the obvious way.
The following is immediate.
\begin{observation}
For $\mathbb{L}\in\{\mathbb{H},\mathbb{V}\}$,
$\mathscr{G}_{a,b}(\mathbb{L})$ satisfies
$d_Z(\mathbb{L})\geq d_Z=d$.
\end{observation}

\subsubsection{Bounding deformed distance}\label{app:gross-deformed-distance}

Our goal in this section is to show that the deformed codes
exhibit deformed $X$ distance preserving the
undeformed distance up to an explicit constant factor.

\begin{theorem}\label{thm:deformed-distance}
For $\mathbb{L}\in\{\mathbb{H},\mathbb{V}\}$, $d_X(\mathbb{L}) \geq d/4$.
The interface code induced by the corresponding section checks
also has distance at least $d/4$.
\end{theorem}

The $X$-distance bound in \cref{thm:deformed-distance} follows immediately from
\cref{lem:distance-from-detectors,lem:gross-section-detectors} below.
We give an overview of our proof techniques,
inspired by~\cite{JochymOConnor2018}.
Indeed, consider that every nontrivial $Z$ logical of the
interface code is a $Z$ logical of the base code
and must have weight at least $d$. On the other hand,
every non-trivial $X$ logical $\Theta$ of $\mathscr{G}_{a,b}(\mathbb{L})$,
$\mathbb{L} \in \lbrace \mathbb{H}, \mathbb{V} \rbrace$
may be written as the sum of (1) an $X$ logical of $\mathscr{G}_{a,b}$
and (2) section checks.
We construct for each section check $\rho\in\widehat{\mathbb{L}}$ two
\emph{section detectors}, denoted
$D_0(\rho),D_1(\rho)\in\mathcal{L}^{a,b}_Z\setminus\{0\}$,
which have pairwise disjoint support and are
constructed
so as to anticommute solely with $\rho$.
We may thus regard $\Theta$ as having two ``syndromes'' relative
to $D_0$, $D_1$, respectively.
We construct $\Theta_0$ and
$\Theta_1$ by ``correcting'' $\Theta$ via dressing by
the appropriate section
check.
We will show that $\Theta_0, \Theta_1 \in \mathcal{L}_X^{a,b}$ so that
$\wt(\Theta_0) + \wt(\Theta_1)\geq 2\cdot d_X$;
on the other hand, we will also show
$\wt(\Theta_0) + \wt(\Theta_1) \leq 8 \cdot \wt(\Theta)$.
Combining the two inequalities yields the desired result.
The case of mixed-type logicals follows immediately from
recalling that any such operator may be expressed as the product
of an $X$ and $Z$ type operator, at least one of which must be
logically non-trivial.

Towards this end, we adopt the generic notation
$(\mathbb{L},z,p)\in\left\lbrace(\mathbb{H},x,a),(\mathbb{V},y,b)\right\rbrace$.
We first show that, assuming the appropriately constructed
section detectors, that $d_X(\mathbb{L}) \geq d_X/4$.

\begin{lemma}\label[lemma]{lem:distance-from-detectors}
Suppose for all $(\rho,r)\in\widehat{\mathbb{L}}\times\Z_2$
there exists $D_r(\rho)\in\mathcal{N}_Z^{a,b}$ such that, for all
$\rho,\sigma\in\widehat{\mathbb{L}}$ and $r,s\in\Z_2$, we have
\begin{align}
 \left\langle\sigma,D_r(\rho)\right\rangle
 &=\mathbf{1}\left[\sigma=\rho\right],
 \label{eqn:detector-section-response}\\
 D_r(\rho)+D_r(\sigma)&\in\mathcal{S}_Z^{a,b},
 \label{eqn:detector-stabilizer-equivalence}
\end{align}
and, for all $\left((\rho,r)\ne(\sigma,s)\right)$,
\begin{equation}\label{eqn:detector-disjointness}
   \supp{D_r(\rho)}\cap\supp{D_s(\sigma)}=\varnothing.
\end{equation}
Then $d_X(\mathbb{L})\geq d_X/4$.
\end{lemma}

\begin{proof}
Observe that $\mathcal{N}_X^{a,b}(\mathbb{L})
=\mathcal{N}_X^{a,b}+\Span\widehat{\mathbb{L}}$.
Let $\Theta$ represent a nonzero class in $\mathcal{L}^{a,b}_X(\mathbb{L})$ and write
\begin{equation}
 \Theta=\Theta'+\sum_{\rho\in\widehat{\mathbb{L}}}\lambda_\rho\rho,
\end{equation}
where $\Theta'$ represents a class in $\mathcal{L}^{a,b}_X$
and $\lambda_\rho\in\F_2$.
Recalling \cref{def:commutation-relation}, for
$\rho\in\widehat{\mathbb{L}}$ and $r\in\{0,1\}$ denote
\begin{equation}
 \mu_r\defeq\left\langle \Theta',D_r(\rho)\right\rangle\in\F_2.
\end{equation}
Note that $\mu_r$ is independent of $\rho \in \hat{\mathbb{L}}$,
which follows from \cref{eqn:detector-stabilizer-equivalence}.
Thus,
\begin{equation}
 \left\langle \Theta,D_r(\rho)\right\rangle
 =\lambda_\rho+\mu_r.
\end{equation}
For $r\in\{0,1\}$, define the ``corrected'' operator $\Theta_r$
by dressing $\Theta$ with the section
checks $\rho \in \widehat{\mathbb{L}}$ whose section detectors $D_r(\rho)$ anticommute with $\Theta$.
Formally,
\begin{equation}\label{eqn:corrected-logical}
 \Theta_r\defeq\Theta+
 \sum_{\substack{\rho\in\widehat{\mathbb{L}}\\
 \langle\Theta,D_r(\rho)\rangle=1}}\rho
 =\Theta'+\mu_r\mathbb{L}^{(p)}.
\end{equation}
Each $\Theta_r$ is a base $X$ logical and represents the same nonzero
deformed logical class as $\Theta$. Thus it is nontrivial in
$\mathcal{L}^{a,b}_X$, and $\wt{\Theta_r}\geq d_X$.
By \eqref{eqn:detector-disjointness},
\begin{equation}
 \sum_{r=0}^1\#\left\lbrace\rho\in\widehat{\mathbb{L}}:
 \left\langle \Theta,D_r(\rho)\right\rangle=1\right\rbrace
 \leq\wt \Theta.
\end{equation}
The triangle inequality applied to \eqref{eqn:corrected-logical} gives
\begin{align}
 \wt{\Theta_r}
 &\leq\wt{\Theta}+
 \sum_{\substack{\rho\in\widehat{\mathbb{L}}\\
 \langle\Theta,D_r(\rho)\rangle=1}}\wt{\rho}\nonumber\\
 &=\wt{\Theta}+6\cdot\#\left\lbrace\rho\in\widehat{\mathbb{L}}:
 \left\langle\Theta,D_r(\rho)\right\rangle=1\right\rbrace.
\end{align}
Finally, $2d_X\leq\wt{\Theta_0}+\wt{\Theta_1}\leq8\wt{\Theta}$.
Since $\Theta \in \mathcal{L}^{a,b}_X(\mathbb{L})$ was arbitrary, we are done.
\end{proof}

To prove \cref{thm:deformed-distance}, by \cref{lem:distance-from-detectors}
it remains only to construct the section detectors satisfying
\cref{eqn:detector-section-response,eqn:detector-stabilizer-equivalence,eqn:detector-disjointness}.

\begin{definition}\label{def:section-detectors}
For $r\in\Z_2$, define
\begin{align}
 U_r^{\mathbb{H}}&\defeq x^r(x^3y^2+x^4)\iota\left(\mathbb{V}^{(b)}\right),\\
 U_r^{\mathbb{V}}&\defeq y^{-5r}(x^2y^3+x^3y^4)\iota\left(\mathbb{H}^{(a)}\right).
\end{align}
For $j,r\in\Z_2$, define the \emph{section detectors}
\begin{align}
 D_r\left(x^{6i}\mathbb{H}_j\right)
 &\defeq x^{6i}\left(U_r^{\mathbb{H}}+(B^{-1},A^{-1})
 \sum_{h=0}^{b-1}y^{6h}\sigma_r(\mathbb{H}_j)\right),\\
 D_r\left(y^{6i}\mathbb{V}_j\right)
 &\defeq y^{6i}\left(U_r^{\mathbb{V}}+(B^{-1},A^{-1})
 \sum_{h=0}^{a-1}x^{6h}\sigma_r(\mathbb{V}_j)\right),
\end{align}
with $i\in\Z_a$ and $i\in\Z_b$, respectively, and coefficients
$\sigma_r(\mathbb{L}_j)$ listed in
\cref{tab:detector-stabilizer-coefficients}.
\end{definition}
By construction,
$D_r(\mathbb{L}_j) \in\left[U_r^{\mathbb{L}}\right]$ and
\begin{equation}
 D_r\left(z^{6i}\mathbb{L}_j\right)=z^{6i}D_r(\mathbb{L}_j).
\end{equation}
\begin{figure*}[t]
\centering
\renewcommand{\arraystretch}{1.4}
\setlength{\tabcolsep}{8pt}
\begin{tabular}{|c|c|l|}
\hline
$\mathbb{L}_j$ & $r$ & $\sigma_r(\mathbb{L}_j)$\\
\hline
$\mathbb{H}_0$ & $0$ & $x^4(y+y^3)+x^6(1+y^3)$\\
$\mathbb{H}_0$ & $1$ & $x^4y^2(1+y^3)+x^5(1+y)$\\
\hline
$\mathbb{H}_1$ & $0$ & $x^3(1+y^3)+x^4(1+y^4)$\\
$\mathbb{H}_1$ & $1$ & $x^5(y+y^3)+(1+y^3)\left(x^7(1+y+y^2)+x^8\right)$\\
\hline
$\mathbb{V}_0$ & $0$ & $y^3(x+x^3)+y^4(1+x)(1+x^3)$\\
$\mathbb{V}_0$ & $1$ & $y^{-2}(1+x)(1+x+x^4)$\\
\hline
$\mathbb{V}_1$ & $0$ & $y^3(1+x^4)$\\
$\mathbb{V}_1$ & $1$ & $xy^{-2}(1+x^2)+(1+x^3)\left(y^{-1}(1+x)+x^2y\right)$\\
\hline
\end{tabular}
\caption{Stabilizer dressing coefficients $\sigma_r(\mathbb{L}_j)$; see \cref{def:section-detectors}.}
\label{tab:detector-stabilizer-coefficients}
\end{figure*}

Before showing that the section detectors thus defined satisfy the premise of
\cref{lem:distance-from-detectors}, we give a short technical lemma.

\begin{lemma}\label[lemma]{lem:repetition-constant-coefficient}
For all $f\in \mathcal{R}_\infty$,
\begin{equation}
 \left[\sum_{(r,s)\in\mathbb{Z}_{a\times b}}x^{6r}y^{6s}f\right]_{6a,6b}
 (\mathbf{0})=\left[f\right]_{6,6}(\mathbf{0}).
\end{equation}
\end{lemma}
\begin{proof}
By linearity, it suffices to consider $f=x^uy^v$ for $u,v\in \mathbb{Z}$;
observe that any summand of
\begin{equation}
 \sum_{(r,s)\in\mathbb{Z}_{a\times b}}x^{6r}y^{6s}f
 =\sum_{(r,s)\in\mathbb{Z}_{a\times b}}x^{6r+u}y^{6s+v}
\end{equation}
contributes
to the constant term modulo $(x^{6a}+1, y^{6b}+1)$ precisely when
its exponents simultaneously satisfy
\begin{align}
 6r+u&\equiv0\pmod{6a},\notag\\
 6s+v&\equiv0\pmod{6b}.
 \label{eqn:modulus_constant_term_system}
\end{align}
We now consider two cases. First, suppose that at least one of
$u, v$ is not divisible by $6$.
Then
since $0\leq r<a$, $0\leq s<b$, there does not exist a solution $(r,s)$
to \cref{eqn:modulus_constant_term_system}; therefore
$\left[x^uy^v\right]_{6,6}(\mathbf{0})=0$.
On the other hand, if both $u,v$ are divisible by $6$,
then there exists a unique solution $(r',s')\in\mathbb{Z}_{a\times b}$
to \cref{eqn:modulus_constant_term_system}, and
$\left[x^uy^v\right]_{6,6}(\mathbf{0})=1$.
\end{proof}

\begin{lemma}\label[lemma]{lem:gross-section-detectors}
The section detectors in \cref{def:section-detectors}
satisfy \cref{eqn:detector-section-response,eqn:detector-stabilizer-equivalence,eqn:detector-disjointness}.
\end{lemma}

\begin{proof}
The disjointness condition of \eqref{eqn:detector-disjointness} follows from construction.
Moreover, as there are but two section checks and four section detectors up to translation by $z^{6i}$,
it is easily computed that, for $i\in\Z_p$ and $j,j',r\in\Z_2$,
\begin{equation}
 \left\langle z^{6i}\mathbb{L}_{j'},D_r(\mathbb{L}_j)\right\rangle
 =\mathbf{1}\left[i=0\text{ and }j'=j\right],
\end{equation}
giving the commutation condition of \eqref{eqn:detector-section-response}.
We now argue the stabilizer equivalence condition of
\eqref{eqn:detector-stabilizer-equivalence}.
It will suffice to show that
\begin{align}
 (1+x^6)\cdot \iota\left(\mathbb{V}^{(b)}\right)&\in\mathcal{S}_Z^{a,b},\notag\\
 (1+y^6)\cdot \iota\left(\mathbb{H}^{(a)}\right)&\in\mathcal{S}_Z^{a,b}.
 \label{eqn:transverse-loop-differences}
\end{align}
\cref{eqn:transverse-loop-differences} implies
$(1+z^6)U_r^{\mathbb{L}}\in\mathcal{S}_Z^{a,b}$ and
$\left[z^6U_r^{\mathbb{L}}\right]=\left[U_r^{\mathbb{L}}\right]$,
so that, by \cref{def:section-detectors}, for
$i\in\Z_p$ and $j\in\Z_2$ we have
\begin{equation}
 \left[D_r\left(z^{6i}\mathbb{L}_j\right)\right]
 =\left[z^{6i}U_r^{\mathbb{L}}\right]
 =\left[U_r^{\mathbb{L}}\right],
\end{equation}
which establishes \cref{eqn:detector-stabilizer-equivalence} as desired.

It remains only to show \cref{eqn:transverse-loop-differences};
we show that $(1+x^6)\iota\left(\mathbb{V}^{(b)}\right)$ and
$(1+y^6)\iota\left(\mathbb{H}^{(a)}\right)$ commute with
$\mathcal{L}^{a,b}_X$,
every coset of which admits a representative
$f\mathbb{H}^{(a)}+g\mathbb{V}^{(b)}$ for some $f,g\in\mathcal{R}_{\ell,m}$.
Now observe that the $g\mathbb{V}^{(b)}$ term vanishes since
$P_VQ_V+Q_VP_V=0$. Hence
\begin{align}
 &\left\langle f\mathbb{H}^{(a)}+g\mathbb{V}^{(b)},
 (1+x^6)\iota\left(\mathbb{V}^{(b)}\right)\right\rangle\nonumber\\
 &=\left[\sum_{\mathbb{Z}_{a\times b}}
 x^{6i}y^{6j}f(1+x^{-6})(P_HQ_V+Q_HP_V)\right]_{\ell,m}(\mathbf{0})\nonumber\\
 &=\left[f(1+x^{-6})(P_HQ_V+Q_HP_V)\right]_{6,6}(\mathbf{0})=0,
\end{align}
since $x^{-6}=1$ in $\mathcal{R}_{6,6}$.
The same calculation for $(1+y^6)\iota\left(\mathbb{H}^{(a)}\right)$
completes the proof of \cref{eqn:transverse-loop-differences}.
\end{proof}

\subsubsection{Sparse quotient basis of deformed stabilizers}\label{app:gross-cycle-basis}

We now construct a sparse quotient basis of the persistent stabilizers.
Let $S$ be the set of canonical checks of $\mathscr{G}_{a,b}$ and
$V=\widehat{\mathbb{L}}$ for $\mathbb{L}\in\{\mathbb{H},\mathbb{V}\}$.
Every base code $X$ check commutes with all of $V$ and is hence intact, so
\cref{eqn:persistent-stabilizer-definition,def:deformed-gross-code} give
\begin{equation}
 \langle C\rangle=\mathcal{S}_X^{a,b}\oplus\mathcal{S}_Z^{a,b}(\mathbb{L}).
\end{equation}
We note that a basis may be given as set of $X$ and $Z$ type generators.
For those of $X$ type, take a maximal independent subset of the base
$X$ checks;
the corresponding rows of $\mathsf{R}$ have weight 1.

It remains to construct the $Z$ type generators in $C$.
For $g\in \mathcal{M}_{\ell,m}$, let $Z(g)=(B^{-1} g,A^{-1} g)$
denote a canonical $Z$ stabilizer generator.
For $f\in\mathcal{R}_{\ell,m}$, define
\begin{equation}
 Z(f)\defeq\prod_{g\in\supp(f)}Z(g).
\end{equation}
Recall from \cref{eqn:cycle-check-factor-sets} that
for each $c\in C$ of $Z$ type, a choice of $f$ with $c=Z(f)$
gives the support of the corresponding row of $\mathsf{R}$;
we may rewrite \cref{eqn:cycle-check-factor-sets} as
\begin{equation}
 S_c=\left\lbrace Z(g):g\in\supp(f)\right\rbrace.
\end{equation}
Write $\wtrow$ and $\wtcol$ for the maximum row and column weights, respectively.

\begin{theorem}\label{thm:deformed-z-basis}
For $\mathbb{L}\in\{\mathbb{H},\mathbb{V}\}$,
the persistent stabilizers for $V=\widehat{\mathbb{L}}$
admit a sparse quotient basis $C$ whose matrix $\mathsf{R}$
in \cref{def:sparse-quotient-basis} satisfies
\begin{equation}
 \wtrow\mathsf{R}\leq3,\qquad\wtcol\mathsf{R}\leq3.
\end{equation}
\end{theorem}

In particular, since every canonical check has weight six,
$\wt{c}\leq18$ for all $c\in C$.
Translation and the antipode preserve these bounds and the distance bounds.
For $\ell=m$, taking $t_{\mathrm{pre}}=t_{\mathrm{surg}}=t_{\mathrm{post}}=d$
gives $\min(d',t_{\mathrm{surg}})\geq d/4=\Omega(\sqrt{N})$, as required by
\eqref{eqn:threshold-distance-premise}.
We defer the proof to \cref{app:deformed-z-basis-proof}, first
overviewing our techniques.
We classify the canonical generators of
$\mathcal{S}_Z^{a,b}$ according to their commutation with the section checks.

\begin{definition}
The set of canonical $Z$ checks $\lbrace Z(g) : g \in \mathcal{M}_{\ell,m}\rbrace$
admits a partition into \emph{broken} or \emph{intact} checks, given respectively by
\begin{align}
 \mathcal{B}(\mathbb{L})
 &\defeq\left\lbrace g\in \mathcal{M}_{\ell,m}:
 Z(g)\notin\widehat{\mathbb{L}}^\perp\right\rbrace,\\
 \mathcal{U}(\mathbb{L})&\defeq \mathcal{M}_{\ell,m}\setminus\mathcal{B}(\mathbb{L}).
\end{align}
\end{definition}

At a high level, the proof of \cref{thm:deformed-z-basis} defines
a cell complex $\mathcal{C}$ whose vertices, edges correspond to section checks,
broken checks, respectively.
Each broken check anticommutes with precisely two
section checks; this anticommutation
defines both the edge incidences and boundary map in the natural way.
A $1$-cycle of $\mathcal{C}$ therefore corresponds
to a \emph{supercheck}: a product of broken checks commuting with every
section check.
Write $\psi_2$ and $\psi_3$ for the collections of $1$-cycles of lengths
$2$ and $3$ specified below, respectively.
We attach the \emph{faces} of $\mathcal{C}$ along these cycles.
A standard approach is then to determine a constant-weight
cycle basis
of $\mathcal{C}$.
For a loop logical operator (\cref{def:gross-arcs-and-loops}) comprised
of at least two arcs, we have $H_1(\mathcal{C};\F_2)\simeq\F_2$.
The key insight is to choose a representative of this non-zero homology class
whose physical
operator is generated by intact checks;
note this is an algebraic property of $\mathscr{G}_{a,b}$
rather than a topological one of $\mathcal{C}$.
This strategy exploits the linear dependencies
among the canonical generators,
arising from the inherent toric symmetries~\cite{Haah2021}.
Thus,
we show that $\mathcal{S}_Z^{a,b}(\mathbb{L})$
is generated by the superchecks associated with $\psi_2$ and $\psi_3$,
along with the intact checks $\mathcal{U}(\mathbb{L})$.
Finally, the column weight bound in \cref{thm:deformed-z-basis}
follows from
an explicit selection of a maximal independent subset thereof.

\subsubsection{\texorpdfstring{Proof of \cref{thm:deformed-z-basis}}{Proof of Theorem \ref*{thm:deformed-z-basis}}}\label{app:deformed-z-basis-proof}

Recall the weight-twelve arcs $\mathbb{H},\mathbb{V}$ from
\cref{eqn:gross-arcs}. Define the polynomial syndrome map by
\begin{equation}
 \partial(P,Q)=\partial_Z(P,Q)\defeq BP+AQ.
\end{equation}
The following identity follows by direct computation.
\begin{lemma}
Suppose $a,b\geq2$, and let
\begin{align}
 \mathcal{E}_{\mathbb{H}}&=x^6y+(x^6+x^8)y^{-2}+(x^5+x^7)y^{-3}+x^8y^{-1},\\
 \mathcal{E}_{\mathbb{V}}&=y^6+y^3+y^5+xy^3+x^{-1}(y^3+y^4+y^5+y^6).
\end{align}
Then\footnote{
    We will abuse notation and allow polynomials to be
    also regarded as sets over their monomial support.
}
\begin{equation}\label{eqn:arc-boundary-sets}
 \partial\mathbb{H}=x^{-6}\mathcal{E}_{\mathbb{H}}\sqcup\mathcal{E}_{\mathbb{H}},
 \qquad
 \partial\mathbb{V}=y^{-6}\mathcal{E}_{\mathbb{V}}\sqcup\mathcal{E}_{\mathbb{V}}.
\end{equation}
\end{lemma}

\begin{definition}
For $a,b\geq2$, the \emph{inbound} and \emph{outbound} broken checks of the translated arcs
are, respectively,
\begin{align}
 x^{6i}\mathbb{H}:&\quad x^{6(i-1)}\mathcal{E}_{\mathbb{H}},\quad
 x^{6i}\mathcal{E}_{\mathbb{H}},\qquad i\in\Z_a,\\
 y^{6i}\mathbb{V}:&\quad y^{6(i-1)}\mathcal{E}_{\mathbb{V}},\quad
 y^{6i}\mathcal{E}_{\mathbb{V}},\qquad i\in\Z_b.
\end{align}
\end{definition}

\cref{fig:arc-syndrome-cycle} (left) illustrates the horizontal case with four arcs.

The section checks are the half-arcs $\mathbb{H}_0,\mathbb{H}_1$ and
$\mathbb{V}_0,\mathbb{V}_1$, translated by powers of $x^6$ and $y^6$,
respectively.
The syndromes of $x^{6i}\mathbb{H}_0$ and
$x^{6i}\mathbb{H}_1$ sum to the syndrome of $x^{6i}\mathbb{H}$ in
\cref{eqn:arc-boundary-sets}; likewise for the vertical arcs.
However, taken individually, each section check
carries additional syndrome support which does not lie in $\mathcal{E}_{\mathbb{L}}$,
called the
\emph{interstitial syndrome}.

\begin{definition}\label{def:interstitial-syndrome}
For $\mathbb{L}\in\{\mathbb{H},\mathbb{V}\}$, the
\emph{interstitial syndrome} is
\begin{equation}
 \mathcal{I}_{\mathbb{L}}\defeq\partial\mathbb{L}_0\cap\partial\mathbb{L}_1.
\end{equation}
\end{definition}

For the remainder of this section,
we now specialize to the horizontal section checks, writing
$\mathcal{E}=\mathcal{E}_{\mathbb{H}}$ and
$\mathcal{I}=\mathcal{I}_{\mathbb{H}}$.
The vertical case follows from an extremely similar computation.
Moreover, when $a = 1$, there are only two
section checks; consecutive pairs of broken checks, together with the
intact checks, give both bounds in \cref{thm:deformed-z-basis};
to ensure that the problem is non-trivial,
we focus on the setting where $a \geq2$.
For $j,k\in\{0,1\}$, let
\begin{equation}
 \mathcal{E}(j,k)\defeq\left\lbrace g\in\mathcal{E}:
 g\in\partial\mathbb{H}_j\cap\partial(x^6\mathbb{H}_k)
 \right\rbrace.
\end{equation}
Accordingly, $x^{6i}\mathcal{E}(j,k)$ consists of the broken checks
anticommuting with both of
$x^{6i}\mathbb{H}_j$ and $x^{6(i+1)}\mathbb{H}_k$.
Due to this periodicity, we may easily
enumerate $\mathcal{E}(j,k)$ for all $(j,k) \in \mathbb{Z}_2^2$,
given in
\cref{tab:horizontal-broken-checks}.

\begin{figure}[tbp]
\centering
\renewcommand{\arraystretch}{1.6}
\setlength{\tabcolsep}{12pt}
\begin{tabular}{|c|l|}
\hline
Partition & Broken checks \\ \hline
$\mathcal{I}$ & $\left\lbrace x^3,xy,x^5y\right\rbrace$ \\ \hline
$\mathcal{E}(0,0)$ & $\left\lbrace x^6y\right\rbrace$ \\ \hline
$\mathcal{E}(0,1)$ & $\left\lbrace x^7y^{-3},x^6y^{-2}\right\rbrace$ \\ \hline
$\mathcal{E}(1,0)$ & $\left\lbrace x^5y^{-3}\right\rbrace$ \\ \hline
$\mathcal{E}(1,1)$ & $\left\lbrace x^8y^{-2},x^8y^{-1}\right\rbrace$ \\ \hline
\end{tabular}
\caption{The interstitial and outbound broken checks of one horizontal
arc, specified by their canonical check labels. Multiplication by $x^{6i}$
gives the checks at arc $i$.}
\label{tab:horizontal-broken-checks}
\end{figure}

Hence, for all $i\in\Z_a$ and $j\in\{0,1\}$, the section check syndrome
$\partial(x^{6i}\mathbb{H}_j)$ is the disjoint union of
\begin{equation}
 x^{6i}\mathcal{I},\qquad
 x^{6i}\bigsqcup_{k=0}^1\mathcal{E}(j,k),\qquad
 x^{6(i-1)}\bigsqcup_{k=0}^1\mathcal{E}(k,j),
\end{equation}
which, in words, are respectively
\begin{itemize}
    \item the interstitial syndrome shared with $x^{6i}\mathbb{H}_{j+1}$;
    \item the outbound checks in the syndrome of $x^{6i}\mathbb{H}_j$;
    \item the inbound checks in the syndrome of $x^{6i}\mathbb{H}_j$.
\end{itemize}

We now construct the chain complex $\mathcal{C}$ formally.
To each section check $x^{6i}\mathbb{H}_j$,
associate a vertex $v_{i,j} \in \mathcal{C}_0$;
and to each broken check $Z(g)$, $g\in\mathcal{B}(\mathbb{H})$, we associate
an edge joining its two incident section checks.
An illustrative example for $a=4$ is shown in \cref{fig:section-check-cycle} (right).
We attach faces along the cycles in $\psi_2$ and $\psi_3$, specified below.

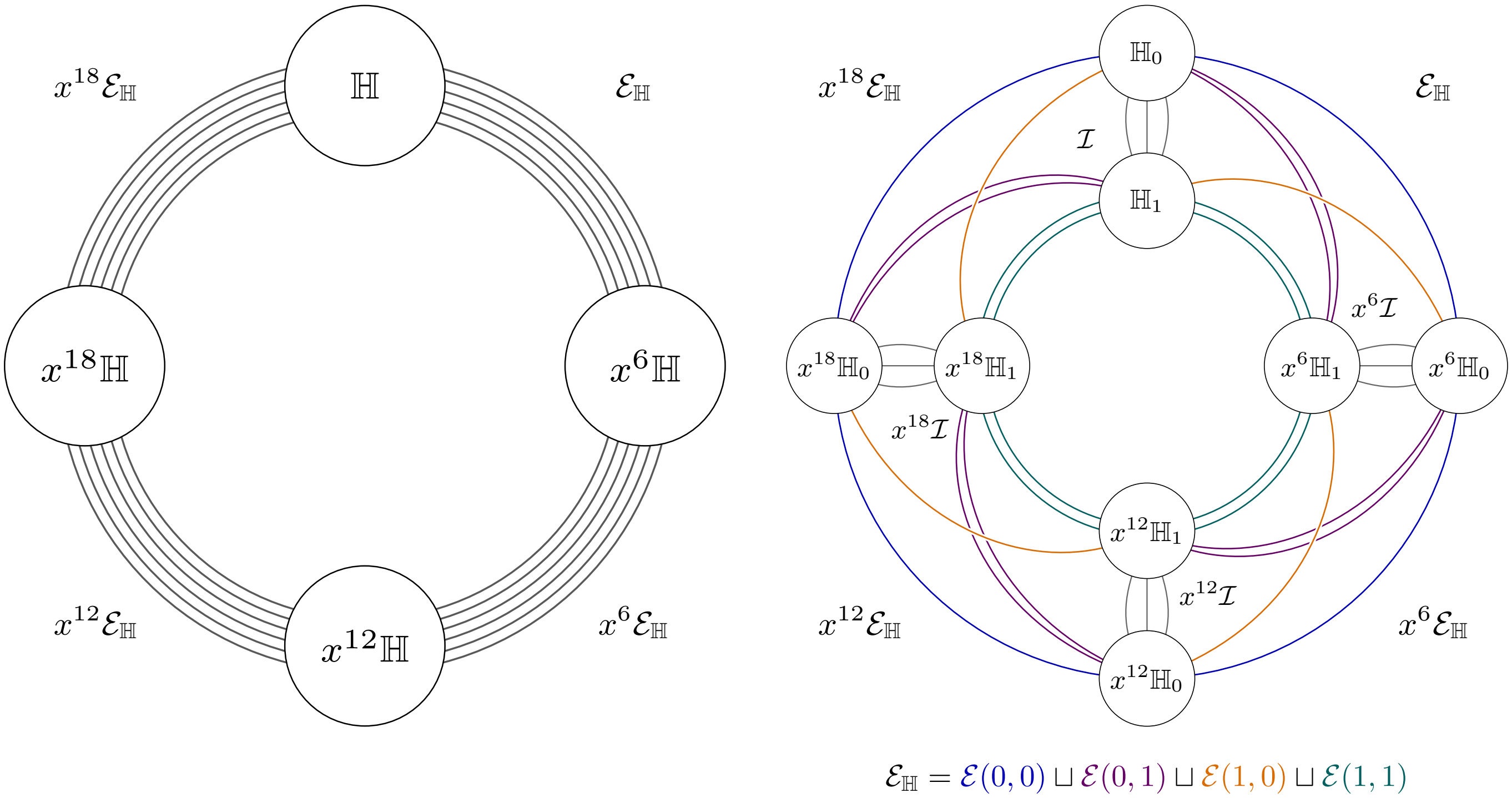
\begin{figure*}[t]
\centering
\resizebox{0.48\textwidth}{!}{\begin{tikzpicture}[baseline=(current bounding box.north),scale=1.35,transform shape,font=\small,line cap=round,line join=round]
  \foreach \r in {1.90,1.98,2.06,2.14,2.22,2.30} {
    \draw[black!65,line width=0.55pt] (0,0) circle[radius=\r];
  }
  \node[draw,circle,fill=white,minimum size=12mm,inner sep=1pt,font=\footnotesize]
    at (90:2.10) {$\mathbb{H}$};
  \node[draw,circle,fill=white,minimum size=12mm,inner sep=1pt,font=\footnotesize]
    at (0:2.10) {$x^6\mathbb{H}$};
  \node[draw,circle,fill=white,minimum size=12mm,inner sep=1pt,font=\footnotesize]
    at (-90:2.10) {$x^{12}\mathbb{H}$};
  \node[draw,circle,fill=white,minimum size=12mm,inner sep=1pt,font=\footnotesize]
    at (-180:2.10) {$x^{18}\mathbb{H}$};
  \node[fill=white,inner sep=2pt,scale=0.78124,anchor=base] at (45:2.85) {$\mathcal{E}_{\mathbb{H}}$};
  \node[fill=white,inner sep=2pt,scale=0.78124,anchor=base] at (-45:2.85) {$x^6\mathcal{E}_{\mathbb{H}}$};
  \node[fill=white,inner sep=2pt,scale=0.78124,anchor=base] at (-135:2.85) {$x^{12}\mathcal{E}_{\mathbb{H}}$};
  \node[fill=white,inner sep=2pt,scale=0.78124,anchor=base] at (-225:2.85) {$x^{18}\mathcal{E}_{\mathbb{H}}$};
\end{tikzpicture}}\hfill
\resizebox{0.48\textwidth}{!}{\begin{tikzpicture}[baseline=(current bounding box.north),scale=1.35,transform shape,font=\small,line cap=round,line join=round]
  \foreach \a in {90,0,-90,-180} {
    \pgfmathsetmacro{\b}{\a-90}
    \draw[blue!70!black,line width=0.65pt]
      (\a:3.60) arc[start angle=\a,end angle=\b,radius=3.60];
    \foreach \r in {1.84,1.96} {
      \draw[teal!75!black,line width=0.65pt]
        (\a:\r) arc[start angle=\a,end angle=\b,radius=\r];
    }
    \foreach \d in {-0.065,0.065} {
      \draw[violet!80!black,line width=0.65pt]
        plot[domain=0:1,samples=41,variable=\s]
        ({(3.60-1.70*\s+\d*sin(180*\s))*cos(\a-90*\s)},
         {(3.60-1.70*\s+\d*sin(180*\s))*sin(\a-90*\s)});
    }
    \draw[orange!85!black,line width=0.65pt,
          preaction={draw=white,line width=2.2pt}]
      plot[domain=0:1,samples=41,variable=\s]
      ({(1.90+1.70*\s)*cos(\a-90*\s)},
       {(1.90+1.70*\s)*sin(\a-90*\s)});
    \foreach \d in {-5,0,5} {
      \draw[black!60,line width=0.55pt]
        plot[domain=0:1,samples=25,variable=\s]
        ({(1.90+1.70*\s)*cos(\a+\d*sin(180*\s))},
         {(1.90+1.70*\s)*sin(\a+\d*sin(180*\s))});
    }
  }
  \foreach \a/\p in {90/{},0/{x^6},-90/{x^{12}},-180/{x^{18}}} {
    \node[draw,circle,fill=white,minimum size=11mm,inner sep=1pt]
      at (\a:3.60) {$\p\mathbb{H}_0$};
    \node[draw,circle,fill=white,minimum size=11mm,inner sep=1pt]
      at (\a:1.90) {$\p\mathbb{H}_1$};
  }
  \node[fill=white,inner sep=1.5pt,xshift=1.5mm] at (108:2.75) {$\mathcal{I}$};
  \node[fill=white,inner sep=1.5pt,yshift=-1.5mm] at (18:2.75) {$x^6\mathcal{I}$};
  \node[fill=white,inner sep=1.5pt,xshift=-1.5mm] at (-72:2.75) {$x^{12}\mathcal{I}$};
  \node[fill=white,inner sep=1.5pt,yshift=1.5mm] at (-162:2.75) {$x^{18}\mathcal{I}$};
  \node[fill=white,inner sep=2pt,scale=1.2,anchor=base] at (3.3,3.09548) {$\mathcal{E}_{\mathbb{H}}$};
  \node[fill=white,inner sep=2pt,scale=1.2,anchor=base] at (3.3,-3.09548) {$x^6\mathcal{E}_{\mathbb{H}}$};
  \node[fill=white,inner sep=2pt,scale=1.2,anchor=base] at (-3.3,-3.09548) {$x^{12}\mathcal{E}_{\mathbb{H}}$};
  \node[fill=white,inner sep=2pt,scale=1.2,anchor=base] at (-3.3,3.09548) {$x^{18}\mathcal{E}_{\mathbb{H}}$};
  \node[font=\normalsize] at (0,-4.75) {
    $\mathcal{E}_{\mathbb{H}}=
    \textcolor{blue!70!black}{\mathcal{E}(0,0)}\sqcup
    \textcolor{violet!80!black}{\mathcal{E}(0,1)}\sqcup
    \textcolor{orange!85!black}{\mathcal{E}(1,0)}\sqcup
    \textcolor{teal!75!black}{\mathcal{E}(1,1)}$};
\end{tikzpicture}}
\caption{\textbf{Left:} The four horizontal arcs $x^{6i} \mathbb{H}$, $i \in \mathbb{Z}_4$,
comprising $\mathbb{H}^{(a)}$ when $a=4$.
Each edge corresponds to a canonical $Z$ stabilizer generator
anticommuting with its two
incident arc vertices.
Each set of six checks between consecutive arcs are
the six monomial supports of
$\mathcal{E}_{\mathbb{H}}$, $x^6\mathcal{E}_{\mathbb{H}}$,
$x^{12}\mathcal{E}_{\mathbb{H}}$, and $x^{18}\mathcal{E}_{\mathbb{H}}$, respectively.
Inbound and outbound checks are those
``entering'' and ``leaving'' an arc vertex
under a clockwise orientation.
\textbf{Right:} The chain complex $\mathcal{C}$ induced by subdividing the four arcs
in the left panel into their
component section checks, shown here as vertices.
The interstitial syndrome shared by
a pair of section checks are represented by
three edges joining the halves of one arc;
these are simply translations of $\mathcal{I}$, given in
\cref{def:interstitial-syndrome}.
The six
edges between adjacent arcs carry over their labels
from the left panel but are now more
finely subdivided
into the four displayed classes, corresponding
to the latter four rows of
\cref{tab:horizontal-broken-checks}.
The faces of $\mathcal{C}$ are attached along the specified
$1$-cycles of lengths $2$ and $3$.}
\label{fig:arc-syndrome-cycle}
\label{fig:section-check-cycle}
\end{figure*}

\begin{figure*}[t]
\centering
\resizebox{0.48\textwidth}{!}{\begin{tikzpicture}[baseline=(current bounding box.north),scale=0.9,transform shape,font=\normalsize,line cap=round,line join=round,
  highlighted/.style={line width=1.6pt,
    preaction={draw=white,line width=7pt},
    preaction={draw=yellow!35,line width=5pt},
    postaction={decorate},
    decoration={markings,mark=at position 0.32 with {\arrow{stealth}}}}]
  \foreach \a in {90,0,-90,-180} {
    \pgfmathsetmacro{\b}{\a-90}
    \draw[blue!70!black,opacity=0.4,line width=1pt]
      (\a:3.60) arc[start angle=\a,end angle=\b,radius=3.60];
    \draw[teal!75!black,opacity=0.4,line width=1pt]
      (\a:1.90) arc[start angle=\a,end angle=\b,radius=1.90];
    \draw[violet!80!black,opacity=0.4,line width=1pt]
      plot[domain=0:1,samples=41,variable=\s]
      ({(3.60-1.70*\s)*cos(\a-90*\s)},
       {(3.60-1.70*\s)*sin(\a-90*\s)});
    \draw[orange!85!black,opacity=0.4,line width=1pt,
      preaction={draw=white,opacity=1,line width=3pt}]
      plot[domain=0:1,samples=41,variable=\s]
      ({(1.90+1.70*\s)*cos(\a-90*\s)},
       {(1.90+1.70*\s)*sin(\a-90*\s)});
    \draw[black!60,opacity=0.4,line width=1pt] (\a:1.90)--(\a:3.60);
  }
  \draw[black!65,highlighted,
    decoration={markings,mark=at position 0.55 with {\arrow{stealth}}}]
    (-90:3.60)--(-90:1.90);
  \draw[blue!70!black,highlighted]
    (-180:3.60) arc[start angle=-180,end angle=-90,radius=3.60];
  \draw[teal!75!black,highlighted]
    (-90:1.90) arc[start angle=-90,end angle=-180,radius=1.90];
  \draw[violet!80!black,highlighted]
    plot[domain=0:1,samples=41,variable=\s]
    ({(1.90+1.70*\s)*cos(-180+90*\s)},
     {(1.90+1.70*\s)*sin(-180+90*\s)});
  \draw[teal!75!black,highlighted]
    (-90:1.90) arc[start angle=-90,end angle=0,radius=1.90];
  \draw[orange!85!black,highlighted]
    plot[domain=0:1,samples=41,variable=\s]
    ({(1.90+1.70*\s)*cos(-90-90*\s)},
     {(1.90+1.70*\s)*sin(-90-90*\s)});
  \draw[orange!85!black,highlighted]
    plot[domain=0:1,samples=41,variable=\s]
    ({(1.90+1.70*\s)*cos(-90*\s)},
     {(1.90+1.70*\s)*sin(-90*\s)});
  \foreach \a/\p in {90/{},0/{x^6},-90/{x^{12}},-180/{x^{18}}} {
    \node[draw,circle,fill=white,minimum size=11mm,inner sep=1pt]
      at (\a:3.60) {$\p\mathbb{H}_0$};
    \node[draw,circle,fill=white,minimum size=11mm,inner sep=1pt]
      at (\a:1.90) {$\p\mathbb{H}_1$};
  }
\end{tikzpicture}}
\hfill
\resizebox{0.48\textwidth}{!}{\begin{tikzpicture}[baseline=(current bounding box.north),scale=0.9,transform shape,font=\normalsize,line cap=round,line join=round,
  highlighted/.style={line width=1.6pt,
    preaction={draw=white,line width=7pt},
    preaction={draw=yellow!35,line width=5pt}}]
  \foreach \a in {90,0,-90,-180} {
    \pgfmathsetmacro{\b}{\a-90}
    \draw[blue!70!black,opacity=0.4,line width=1pt]
      (\a:3.60) arc[start angle=\a,end angle=\b,radius=3.60];
    \draw[teal!75!black,opacity=0.4,line width=1pt]
      (\a:1.90) arc[start angle=\a,end angle=\b,radius=1.90];
    \draw[violet!80!black,opacity=0.4,line width=1pt]
      plot[domain=0:1,samples=41,variable=\s]
      ({(3.60-1.70*\s)*cos(\a-90*\s)},
       {(3.60-1.70*\s)*sin(\a-90*\s)});
    \draw[orange!85!black,opacity=0.4,line width=1pt,
      preaction={draw=white,opacity=1,line width=3pt}]
      plot[domain=0:1,samples=41,variable=\s]
      ({(1.90+1.70*\s)*cos(\a-90*\s)},
       {(1.90+1.70*\s)*sin(\a-90*\s)});
    \draw[black!60,opacity=0.4,line width=1pt] (\a:1.90)--(\a:3.60);
  }
  \foreach \a in {90,0,-90,-180} {
    \draw[black!65,highlighted]
      (\a:3.60)--(\a:1.90);
    \draw[violet!80!black,highlighted]
      plot[domain=0:1,samples=41,variable=\s]
      ({(1.90+1.70*\s)*cos(\a+90*\s)},
       {(1.90+1.70*\s)*sin(\a+90*\s)});
  }
  \foreach \a/\p in {90/{},0/{x^6},-90/{x^{12}},-180/{x^{18}}} {
    \node[draw,circle,fill=white,minimum size=11mm,inner sep=1pt]
      at (\a:3.60) {$\p\mathbb{H}_0$};
    \node[draw,circle,fill=white,minimum size=11mm,inner sep=1pt]
      at (\a:1.90) {$\p\mathbb{H}_1$};
  }
  \node[font=\normalsize] at (0,-4.75) {
    $\mathcal{E}_{\mathbb{H}}=
    \textcolor{blue!70!black}{\mathcal{E}(0,0)}\sqcup
    \textcolor{violet!80!black}{\mathcal{E}(0,1)}\sqcup
    \textcolor{orange!85!black}{\mathcal{E}(1,0)}\sqcup
    \textcolor{teal!75!black}{\mathcal{E}(1,1)}$};
\end{tikzpicture}}
\caption{The parallel edges in \cref{fig:section-check-cycle} (right) are here
collapsed to a single edge
representing its class in \cref{tab:horizontal-broken-checks}.
\textbf{Left:} the highlighted arrows trace the
representatives of the three classes of $1$-cycles of length $3$.
Starting at $x^{12}\mathbb{H}_0$, each traverses
the interstitial edge to $x^{12}\mathbb{H}_1$.
They then visit vertices
$x^{18}\mathbb{H}_0$, $x^{18}\mathbb{H}_1$, and $x^6\mathbb{H}_1$,
respectively.
\textbf{Right:}
The right panel
highlights a representative
of the single non-trivial homology class that remains
after attaching faces along the specified $1$-cycles of lengths $2$ and $3$;
this representative is denoted
$\psi$ in the proof of \cref{thm:deformed-z-basis}.
This cycle has length $2a$ and satisfies
the property that it lies within a single toric symmetry of the
gross code.
}
\label{fig:section-check-triangles}
\end{figure*}
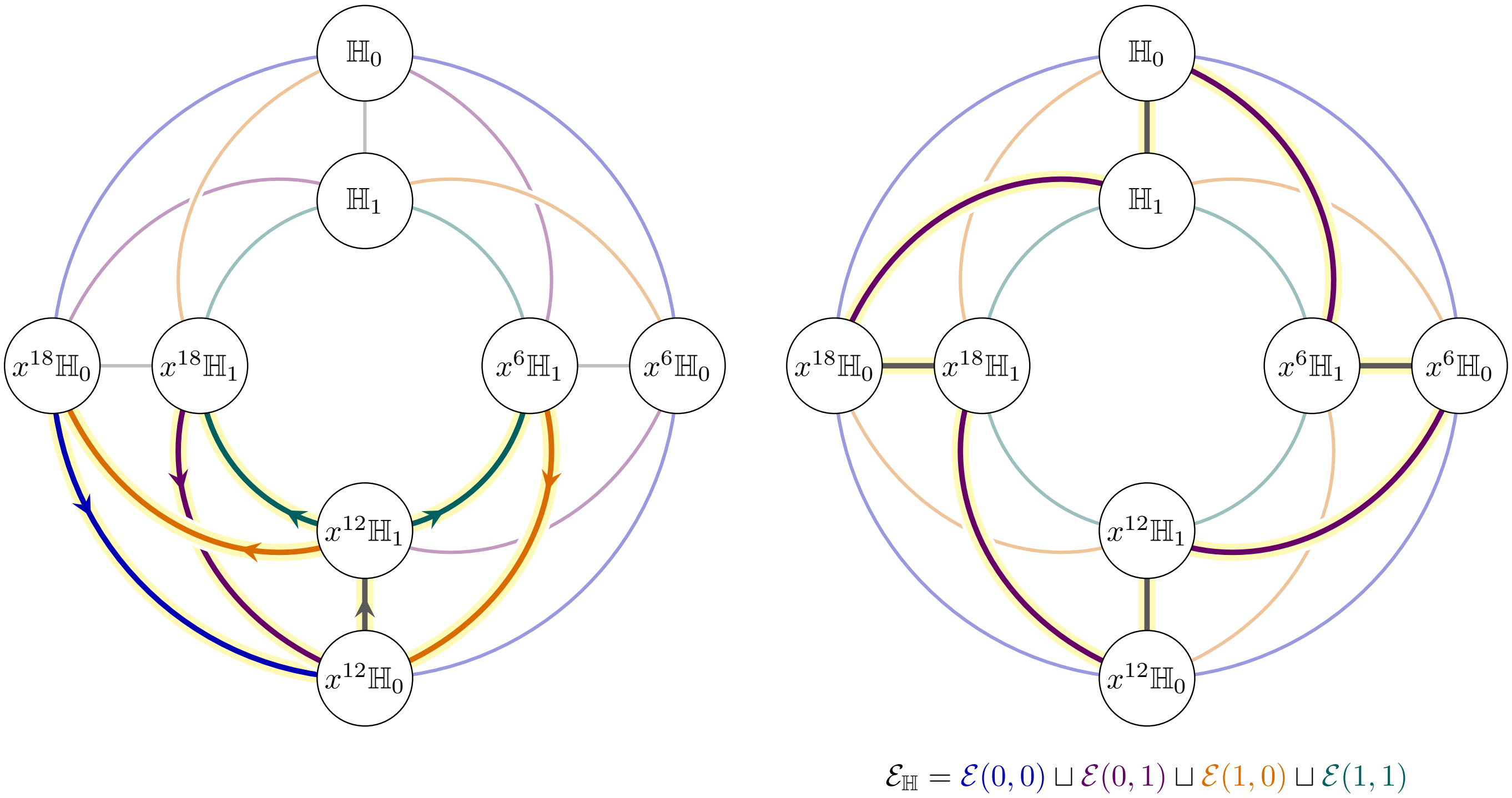

\begin{proof}[Proof of \cref{thm:deformed-z-basis}]
As stated previously, we argue the horizontal case in full;
the vertical case follows from an exceedingly similar computation, and for the sake
of brevity, we only comment on its minor differences.
Consider all intact checks $Z(g)$, $g\in\mathcal{U}(\mathbb{H})$,
and the superchecks associated with the cycles in $\psi_2$ and $\psi_3$.
First, $\psi_2$ consists of the cycles contained in a single translate
of $\mathcal{I}$, $\mathcal{E}(0,1)$, or $\mathcal{E}(1,1)$ in
\cref{tab:horizontal-broken-checks}.
Attaching faces along them gives boundaries spanning a space of dimension
\begin{equation}
 a\left((3-1)+(2-1)+(2-1)\right)=4a.
\end{equation}

Next, $\psi_3$ consists of the three classes
illustrated in \cref{fig:section-check-triangles} (left), for each $i\in\Z_a$.
We attach faces along these cycles, each consisting
of an interstitial edge and one edge from each of
\begin{equation}\label{eqn:local-three-cycle-classes}
\begin{aligned}
 &\left(x^{6i}\mathcal{E}(0,0),x^{6i}\mathcal{E}(1,0)\right),\\
 &\left(x^{6i}\mathcal{E}(0,1),x^{6i}\mathcal{E}(1,1)\right),\\
 &\left(x^{6i}\mathcal{E}(1,0),x^{6i}\mathcal{E}(1,1)\right).
\end{aligned}
\end{equation}
The interstitial edge lies in $x^{6i}\mathcal{I}$ for the first two
classes and in $x^{6(i+1)}\mathcal{I}$ for the third.
Modulo the span of $\psi_2$, these contribute $3a$ independent
classes, as seen by inspecting the coefficients in
$x^{6i}\mathcal{E}(0,0)$, then $x^{6i}\mathcal{E}(0,1)$, and then
$x^{6i}\mathcal{E}(1,1)$.
Recall that product of broken checks lies in $\mathcal{S}_Z^{a,b}(\mathbb{H})$
precisely when its associated $1$-chain lies
in $\ker\partial_1$.
The graph has $2a$ vertices and $9a$ edges,
and the preceding arguments establish $\dim\mathrm{im}\;\partial_2=7a$;
thus,
\begin{equation}
 \dim H_1
 =\dim\ker\partial_1-\dim\mathrm{im}\partial_2
 =9a-(2a-1)-7a=1.
\end{equation}
Its nonzero class admits a representative
\begin{equation}
 \psi=\sum_{i\in\Z_a}x^{6i}\left(x^3+x^7y^{-3}\right),
\end{equation}
which is depicted in \cref{fig:section-check-triangles} (right).
Indeed, for each $i\in\Z_a$,
$\psi\cap x^{6i}\mathcal{E}=\left\lbrace x^{6i+7}y^{-3}\right\rbrace$,
whereas every face boundary intersects $x^{6i}\mathcal{E}$ in zero or two edges.
It remains only to show that the associated supercheck operator $Z(\psi)$
is generated by the intact checks
$Z(g)$, $g\in\mathcal{U}(\mathbb{H})$.
Define
\begin{equation}
 q(x,y)=(1+x)(1+y^2)\sum_{u=0}^{2a-1}\sum_{v=0}^{2b-1}x^{3u}y^{3v}.
\end{equation}
An elementary manipulation shows that $B^{-1} q = A^{-1} q = 0$.
Thus $Z(q)=0$, and \cref{tab:horizontal-broken-checks} gives
$q\cap\mathcal{B}(\mathbb{H})=\psi$. Therefore,
\begin{equation}
 Z(\psi)=\prod_{g\in q\;\cap\;\mathcal{U}(\mathbb{H})}Z(g).
\end{equation}
Equivalently, extending the indicator of $q$ by zero on the
$X$ checks gives an element of $\ker H^T$. Thus $\psi$ and
$q\cap\mathcal{U}(\mathbb{H})$ represent the same coset in
$\ker\partial_1/\ker H^T$ of~\cref{lem:persistent-stabilizer-quotient}.
Thus the intact checks and the superchecks associated with $\psi_2$ and $\psi_3$
generate $\mathcal{S}_Z^{a,b}(\mathbb{H})$.
We now select cycles from $\psi_2$ and $\psi_3$ so that each broken check
appears in at most three of them.
Each intact check occurs at most once.
For each broken check, the number of selected cycles containing it
bounds the weight of its column in $\mathsf{R}$.

\par\smallskip
\noindent\textbf{Contributions from $\psi_2$.}
From \cref{tab:horizontal-broken-checks}, recall that
$\#\mathcal{E}(0,0)=\#\mathcal{E}(1,0)=1$; hence, every cycle in $\psi_2$ resides
in precisely one of the other three edge classes.
These have sizes $\#\mathcal{I}=3$ and
$\#\mathcal{E}(0,1)=\#\mathcal{E}(1,1)=2$.
Hence, each of the classes $\mathcal{E}(0,1)$ and $\mathcal{E}(1,1)$
contains only one cycle in $\psi_2$, namely $x^7y^{-3}+x^6y^{-2}$ and
$x^8y^{-2}+x^8y^{-1}$, respectively.
For the class $\mathcal{I}$, any pair generates all $\binom{3}{2}=3$ cycles in $\psi_2$.
We choose $x^3+xy$ and $xy+x^5y$; their sum is the remaining cycle $x^3+x^5y$.
For each $i\in\Z_a$, select the cycles $x^{6i}p\in\psi_2$ and include their superchecks $Z(x^{6i}p)$, with
\begin{equation}\label{eqn:chosen-two-cycles}
 p\in\left\lbrace\begin{aligned}
 &x^3+xy,\quad xy+x^5y,\\
 &x^7y^{-3}+x^6y^{-2},\quad x^8y^{-2}+x^8y^{-1}
 \end{aligned}\right\rbrace.
\end{equation}
Their contributions to the column weight bounds are given in
\cref{fig:two-cycle-basis-degrees}.
\begin{figure}[tbp]
\centering
\renewcommand{\arraystretch}{1.4}
\setlength{\tabcolsep}{9pt}
\begin{tabular}{|c|c|c|}
\hline
Class & Checks & $\psi_2$ cont. \\ \hline
$\mathcal{I}$ & $(x^3,xy,x^5y)$ & $(1,2,1)$ \\ \hline
$\mathcal{E}(0,0)$ & $x^6y$ & $(0)$ \\ \hline
$\mathcal{E}(0,1)$ & $(x^7y^{-3},x^6y^{-2})$ & $(1,1)$ \\ \hline
$\mathcal{E}(1,0)$ & $x^5y^{-3}$ & $(0)$ \\ \hline
$\mathcal{E}(1,1)$ & $(x^8y^{-2},x^8y^{-1})$ & $(1,1)$ \\ \hline
\end{tabular}
\caption{Contributions to the column weight bounds from the selected cycles in $\psi_2$,
given in \cref{eqn:chosen-two-cycles}.
Translations of these cycles by $x^{6i}$, $i\in\Z_a$
are disjoint, so these counts are strictly local.
The tuple entries follow the shown order of the class elements;
each entry counts the selected cycles containing the corresponding broken check.}
\label{fig:two-cycle-basis-degrees}
\end{figure}

\par\smallskip
\noindent\textbf{Contributions from $\psi_3$.}
For each of the three classes in \cref{eqn:local-three-cycle-classes},
select the cycles $x^{6i}p\in\psi_3$ and include their superchecks $Z(x^{6i}p)$,
with respectively
\begin{equation}\label{eqn:chosen-three-cycles}
 p\in\left\lbrace\begin{aligned}
 &x^3+x^6y+x^5y^{-3},\\
 &xy+x^7y^{-3}+x^8y^{-2},\\
 &x^{11}y+x^5y^{-3}+x^8y^{-1}
 \end{aligned}\right\rbrace.
\end{equation}
All the selected cycles at $i$ use labels lying in the union of
$x^{6i}\mathcal{E}$, $x^{6i}\mathcal{I}$, and $x^{6(i+1)}\mathcal{I}$.
Consequently, any canonical check occurs only in cycles traversing
edges incident to its own
arc and the preceding arc, giving a bound independent of $a,b$.
The resulting contributions from \cref{eqn:chosen-three-cycles} are given in
\cref{fig:three-cycle-basis-degrees}.
\begin{figure}[tbp]
\centering
\renewcommand{\arraystretch}{1.4}
\setlength{\tabcolsep}{9pt}
\begin{tabular}{|c|c|c|}
\hline
Class & Checks & $\psi_3$ cont. \\ \hline
$\mathcal{I}$ & $(x^3,xy,x^5y)$ & $(1,1,1)$ \\ \hline
$\mathcal{E}(0,0)$ & $x^6y$ & $(1)$ \\ \hline
$\mathcal{E}(0,1)$ & $(x^7y^{-3},x^6y^{-2})$ & $(1,0)$ \\ \hline
$\mathcal{E}(1,0)$ & $x^5y^{-3}$ & $(2)$ \\ \hline
$\mathcal{E}(1,1)$ & $(x^8y^{-2},x^8y^{-1})$ & $(1,1)$ \\ \hline
\end{tabular}
\caption{Contributions to the column weight bounds from the selected cycles in $\psi_3$,
given in \cref{eqn:chosen-three-cycles}.
Tuple notation is analogous to that in \cref{fig:two-cycle-basis-degrees}.}
\label{fig:three-cycle-basis-degrees}
\end{figure}

Finally, replacing an edge of a cycle in $\psi_3$ by another within the same
edge class changes it by a cycle in $\psi_2$. Thus the selected cycles generate
$\operatorname{im}\partial_2$.
Hence, by the generation argument above,
the cycles selected in \cref{eqn:chosen-two-cycles,eqn:chosen-three-cycles}
and their translations, along with the intact checks, generate all of
$\mathcal{S}_Z^{a,b}(\mathbb{H})$.
Summing the counts in
\cref{fig:two-cycle-basis-degrees,fig:three-cycle-basis-degrees} gives
the totals in \cref{fig:total-basis-degrees}, all at most three.
Choose a maximal independent subset of these stabilizers
for the $Z$-type generators of $C$.
For each intact check $c$ so chosen, take $S_c=\left\lbrace c\right\rbrace$.
For each supercheck $c=Z(f)$, take
$S_c=\left\lbrace Z(g):g\in\supp(f)\right\rbrace$ for the selected cycle $f$.
Thus $\#S_c\leq3$ and each canonical check belongs to at most three sets $S_c$.
Hence $\wtrow\mathsf{R}\leq3$ and $\wtcol\mathsf{R}\leq3$.
\begin{figure}[tbp]
\centering
\renewcommand{\arraystretch}{1.4}
\setlength{\tabcolsep}{9pt}
\begin{tabular}{|c|c|c|c|}
\hline
Class & $\psi_2$ & $\psi_3$ & Total \\ \hline
$\mathcal{I}$ & $(1,2,1)$ & $(1,1,1)$ & $(2,3,2)$ \\ \hline
$\mathcal{E}(0,0)$ & $(0)$ & $(1)$ & $(1)$ \\ \hline
$\mathcal{E}(0,1)$ & $(1,1)$ & $(1,0)$ & $(2,1)$ \\ \hline
$\mathcal{E}(1,0)$ & $(0)$ & $(2)$ & $(2)$ \\ \hline
$\mathcal{E}(1,1)$ & $(1,1)$ & $(1,1)$ & $(2,2)$ \\ \hline
\end{tabular}
\caption{Column weight bounds from the selected cycles in
$\psi_2$ and $\psi_3$, given in \cref{eqn:chosen-two-cycles,eqn:chosen-three-cycles};
in particular, every tuple entry in the rightmost column is at most 3.}
\label{fig:total-basis-degrees}
\end{figure}

The vertical case is analogous. Taking $\mathbb{V},y,b$
in place of $\mathbb{H},x,a$,
the classes $\mathcal{I}_{\mathbb{V}}$,
$\mathcal{E}(0,0)$, $\mathcal{E}(0,1)$, $\mathcal{E}(1,0)$,
$\mathcal{E}(1,1)$ have sizes $5,1,3,4,$ and $0$, respectively.
As in the horizontal case, we construct the $Z$-type generators of $C$ by
taking consecutive pairs of edges within each class forming length-2 cycles;
and appending the two triangles traversing distinct interstitial edges per arc which
pair $\mathcal{E}(0,0)$ with $\mathcal{E}(1,0)$ and $\mathcal{E}(0,1)$,
forming the length-3 cycles.
The cycle $\left(x^2y^2q\right)\cap\mathcal{B}(\mathbb{V})$
contains three outbound edges per arc and plays the role of $\psi$.
\end{proof}

\subsubsection{\texorpdfstring{Proof of \cref{thm:family_has_growing_dist}}{Proof of Theorem \ref*{thm:family_has_growing_dist}}}\label{app:gross-distance}

This section proves \cref{thm:family_has_growing_dist}, restated here
for convenience.

\begin{restatement}{thm:family_has_growing_dist}
The code $\mathscr{G}_{a,b}$ satisfies
$d=d_X \geq 4 \cdot \min(a,b)$.
\end{restatement}

Before giving the proof of \cref{thm:family_has_growing_dist}, we establish
several technical lemmas.
\cref{lem:finite_support_implies_stabilizer,lem:shift_to_finite_support}
are two well-known identities~\cite{Liang2025,Chen2025,WangPryadko2026};
we give proofs for completeness.

\begin{lemma}\label[lemma]{lem:finite_support_implies_stabilizer}
For $P,Q\in\Rinf$, $BP+AQ=0$ if and only if
\begin{equation}
 (P,Q)=(Ag,Bg)
\end{equation}
for some $g\in\Rinf$.
\end{lemma}
\begin{proof}
The reverse direction is trivial. In the forward direction,
observe $A,B$ are coprime; hence if $BP+AQ=0$,
then $A\mid BP$ so that $A\mid P$.
Thus $P=Ag$ for some $g\in\Rinf$, and
\begin{equation}
      BAg = ABg = AQ \iff Q = Bg
\end{equation}
as desired.
\end{proof}

Denote by $\rho:\Rinf\to \mathcal{R}_{\ell,m}$ the reduction modulo
$(x^\ell+1,y^m+1)$. It is clear that
\begin{equation}
 BP+AQ=0\quad\implies\quad\rho(BP+AQ)=0.
\end{equation}
The converse is generally false, but holds under an additional constraint as follows.

\begin{lemma}\label[lemma]{lem:shift_to_finite_support}

Let $P,Q\in\Rinf$ satisfy $\rho(BP+AQ)=0$.
Denote
\begin{equation}
 \Omega=\{0,\ldots,\ell-1\}\times\{0,\ldots,m-1\}
\end{equation}
and suppose that for some $r,s\in\Z$,
\begin{equation}
 \supp{\left(x^r y^s (BP+AQ)\right)}\subseteq\Omega.
\end{equation}
Then $(P,Q)=(Ag,Bg)$ for some $g\in\Rinf$.
\end{lemma}
\begin{proof}
Observe that
\begin{align}
 x^r y^s \cdot (BP+AQ)
 &=\rho\left( x^r y^s\cdot  (BP+AQ)\right)\nonumber\\
 &=\rho\left( x^r y^s \right) \cdot \rho\left(BP+AQ\right)\nonumber\\
 &=0.
\end{align}
Since $x^r y^s$ is invertible, $BP+AQ=0$;
by \cref{lem:finite_support_implies_stabilizer} it follows $(P,Q)=(Ag,Bg)$
for some $g\in\Rinf$ as desired.
\end{proof}

We require one more lemma, given in \cite{Yaakobi2016} but adapted here to our regime.

\begin{lemma}\label[lemma]{lem:cyclic-coeffient-count}
Let $n\geq6$ and let $P_i,Q_i\in\F_2[y]$ for $i\in\Z_n$.
Suppose, with equality in $\F_2$,
\begin{equation}\label{eqn:parity}
 Q_{i-2}(1)=P_i(1)+P_{i+1}(1)+P_{i+2}(1).
\end{equation}
Then
\begin{equation}\label{eqn:count}
 \begin{aligned}
 &\card{\{i:(P_i,P_{i+1},Q_{i-2},Q_{i-1},Q_i)\ne\mathbf{0}\}}\\
 &\qquad\leq\frac32\sum_i(\wt P_i+\wt Q_i).
 \end{aligned}
\end{equation}
\end{lemma}
The proof is deferred to \cref{app:cyclic-coefficient-count-proof}.

\begin{proof}[Proof of \cref{thm:family_has_growing_dist}]
Suppose $(P,Q)\in\mathcal{N}_X$ has weight
\begin{equation}
 W=\wt P+\wt Q<\frac23\min(\ell,m)=4\min(a,b).
\end{equation}
It suffices to show any such $(P,Q)$ must be a stabilizer.
We may rewrite $P,Q$ by grouping monomials by their degree in $x$:
\begin{equation}
 P=\sum_{i=0}^{\ell-1}x^iP_i(y),\qquad
 Q=\sum_{i=0}^{\ell-1}x^iQ_i(y),
\end{equation}
where $P_i,Q_i\in\mathbb{F}_2[y]_{\deg<m}$.
Accordingly, observe that $W=\sum_i(\wt P_i+\wt Q_i)$.
Evaluating $BP+AQ=0$ in $\mathcal{R}_{\ell,m}$ at $y=1$ gives,
in $\F_2[x]/(x^\ell+1)$,
\begin{align}
 0&= (BP + AQ) \mid_{y=1}\nonumber\\
 &= (1 + x + x^{-1})\cdot P(x,1) + (x^3) \cdot Q(x,1)\nonumber\\
  &=\sum_{i=0}^{\ell-1}x^{i+1}
       \left(\sum_{j\in\Z_3}P_{i+j}(1)+Q_{i-2}(1)\right)
\end{align}
where coefficient indices are taken modulo $\ell$.
Equating the powers of $x$ gives
\begin{equation}
 Q_{i-2}(1)=P_i(1)+P_{i+1}(1)+P_{i+2}(1).
\end{equation}
Applying \cref{lem:cyclic-coeffient-count} with $n=\ell$ gives
\begin{align}
 &\card{\left\lbrace i\in\Z_\ell:(P_i,P_{i+1},Q_{i-2},Q_{i-1},Q_i)\ne\mathbf{0}\right\rbrace}\nonumber\\
 &\leq\frac32 \sum_i(\wt P_i+\wt Q_i).
\end{align}
The right-hand side equals $\frac32 W<\min(\ell,m)$.
It follows that there exists some $c\in\Z_\ell$ such that
\begin{equation}\label{eqn:vanishing_x_degrees}
      P_c = P_{c+1} = Q_{c-2} = Q_{c-1} = Q_c =0.
\end{equation}
Choose $r=-c-1$. After translating by $x^r$ and taking reduced representatives,
\cref{eqn:vanishing_x_degrees}
gives zero coefficients of $x^0,x^{\ell-1}$ in $P$ and of
$x^{\ell-3},x^{\ell-2},x^{\ell-1}$ in $Q$.
Applying the same argument with $x=1$, the roles of $P,Q$ interchanged,
and coefficients indexed by powers of $y^{-1}$, we may independently
translate in $y$ so that $P$ has no terms of $y$-degree $0,1,2$
and $Q$ has none of degree $0,m-1$.

For the translated pair $(P,Q)$, every term of $BP+AQ$ lies in $\Omega$;
by \cref{lem:shift_to_finite_support},
we have $(P,Q) \in \mathcal{S}_X$ as desired.
\end{proof}

\subsubsection{\texorpdfstring{Proof of \cref{thm:gross-logical-basis}}{Proof of Theorem \ref*{thm:gross-logical-basis}}}\label{app:logical-basis-proof}

We now prove \cref{thm:gross-logical-basis}, restated below.

\begin{restatement}{thm:gross-logical-basis}
$\dim\mathcal{L}^{a,b}_X=12$, and
\begin{equation}
 \left\lbrace\left[\mu\mathbb{H}^{(a)}\right],
 \left[\mu\mathbb{V}^{(b)}\right]:\mu\in \mathcal{M}_{3,2}\right\rbrace
\end{equation}
is a basis of $\mathcal{L}^{a,b}_X$, with
\begin{equation}
 \dim\left\langle\left[\mu\mathbb{H}^{(a)}\right]\right\rangle
 =\dim\left\langle\left[\mu\mathbb{V}^{(b)}\right]\right\rangle=6
\end{equation}
and
\begin{equation}
 \left\langle\left[\mu\mathbb{H}^{(a)}\right]\right\rangle
 \cap\left\langle\left[\mu\mathbb{V}^{(b)}\right]\right\rangle=\{0\}.
\end{equation}
\end{restatement}

The proof of \cref{thm:gross-logical-basis} follows from
\cref{lem:gross-logical-dimension,thm:arc-repetition-isomorphism} below.
We first show that every code $\mathscr{G}_{a,b}$ in the gross family admits 12 logical qubits.

Let $\sigma_{a,b}$ be the nullspace\footnote{We remark that these
stabilizer symmetries correspond to the gross codes'
Clifford-equivalence to copies of the toric code \cite{Haah2021}.}
of the
canonical $X$-stabilizer generators:
\begin{equation}
 \sigma_{a,b}=\{g\in\mathcal{R}_{6a,6b}:Ag=Bg=0\}.
\end{equation}
Observe that
\begin{align}
    \dim\mathcal{L}^{a,b}_X
 &=2(6a)(6b)-\left(\dim\mathcal{S}_X^{a,b}+\dim\mathcal{S}_Z^{a,b}\right)\nonumber\\
 &=72ab-2\dim\mathcal{S}_X^{a,b}\nonumber\\
 &=2\dim\sigma_{a,b}.
\end{align}
Thus, the remainder of this section shows that
$\dim \sigma_{a,b} = 6$ and, at a high level, does so by
constructing an isomorphism $\sigma_{a,b} \simeq \sigma_{1,1}$, whereupon
$\dim \sigma_{1,1} = 6$ may be easily verified by an elementary computation.
We will require the following lemma, which shows $x^6$, $y^6$ fix every stabilizer symmetry.

\begin{lemma}\label[lemma]{lem:gross-relation-periodicity}
For $g\in\sigma_{a,b}$, $(1+x^6)g=(1+y^6)g=0$.
\end{lemma}
\begin{proof}
  See \cref{app:gross-relation-periodicity-proof}.
\end{proof}

\begin{lemma}\label[lemma]{lem:gross-logical-dimension}
$\dim\mathcal{L}^{a,b}_X=12$.
\end{lemma}
\begin{proof}
We construct the isomorphism $\sigma_{a,b}\simeq \sigma_{1,1}$.
Denote $g=\sum_{i,j}g_{i,j}x^iy^j \in \mathcal{R}_{\ell,m}$ so that
\begin{align}
 Ag&=\sum_{(i,j)\in \mathbb{Z}_{\ell\times m}}\left(g_{i,j}+g_{i,j-1}+g_{i-3,j+1}\right)x^iy^j\\
 Bg&=\sum_{(i,j)\in \mathbb{Z}_{\ell\times m}}\left(g_{i,j}+g_{i-1,j}+g_{i+1,j+3}\right)x^iy^j.
\end{align}
Thus, $g \in \sigma_{a,b}$ and $Ag = Bg = 0$
if and only if for all $(i,j)\in \mathbb{Z}_{\ell\times m}$,
\begin{align}
 g_{i,j}+g_{i,j-1}+g_{i-3,j+1}&=0,\\
 g_{i,j}+g_{i-1,j}+g_{i+1,j+3}&=0.
\end{align}
Define
\begin{align}
 \cutop_{a,b}:\sigma_{a,b}&\longrightarrow\mathcal{R}_{6,6},\\
 g&\longmapsto h=\sum_{(i,j)\in\Z_6^2}g_{i,j}x^iy^j.
\end{align}
By \cref{lem:gross-relation-periodicity}, $g_{i+6,j}=g_{i,j}=g_{i,j+6}$
for all $(i,j)\in\mathbb{Z}_{\ell\times m}$.
Thus, the coefficients of $h, g$ satisfy the relation
\begin{equation}
 h_{i,j}
 =g_{i\bmod6,j\bmod6}
 =g_{i\bmod\ell,j\bmod m}.
\end{equation}
and we observe that
\begin{align}\label{eqn:symmetry-modulus}
 Ah&=\sum_{(i,j)\in\Z_6^2}\left(h_{i,j}+h_{i,j-1}+h_{i-3,j+1}\right)x^iy^j\\ \nonumber
 &=\sum_{(i,j)\in\Z_6^2}\left(g_{i,j}+g_{i,j-1}+g_{i-3,j+1}\right)x^iy^j=0,\\ \nonumber
 Bh&=\sum_{(i,j)\in\Z_6^2}\left(h_{i,j}+h_{i-1,j}+h_{i+1,j+3}\right)x^iy^j\\ \nonumber
 &=\sum_{(i,j)\in\Z_6^2}\left(g_{i,j}+g_{i-1,j}+g_{i+1,j+3}\right)x^iy^j=0. \nonumber
\end{align}
Hence $\cutop_{a,b}(\sigma_{a,b})\subseteq\sigma_{1,1}$.
Conversely, suppose $h \in \sigma_{1,1}$ and define
\begin{align}
 \copyop_{a,b}:\sigma_{1,1}&\longrightarrow\mathcal{R}_{6a,6b},\\
 h&\longmapsto\sum_{(r,s)\in\mathbb{Z}_{a\times b}}x^{6r}y^{6s}h.
\end{align}
The coefficients of $\copyop_{a,b}(h)$ satisfy
\begin{equation}
 \left(\copyop_{a,b}(h) \right)_{i,j}=h_{i\bmod6,j\bmod6}.
\end{equation}
Analogous arguments as in \cref{eqn:symmetry-modulus} show that
$\copyop_{a,b}(\sigma_{1,1})\subseteq\sigma_{a,b}$. Both maps are linear
and are mutual inverses;
therefore $\sigma_{1,1} \simeq \sigma_{a,b}$, and $\dim\sigma_{a,b} = \dim \sigma_{1,1} = 6$,
with the latter equality directly verified numerically within the
half-gross code.
\end{proof}

We now proceed to show that the basis given by \cref{thm:gross-logical-basis}
spans the entirety of $\mathcal{L}^{a,b}_X$.
Recall from \cref{eqn:gross-arcs} that $\mathbb{H}=(P_H,Q_H)$ and
$\mathbb{V}=(P_V,Q_V)$.

\begin{corollary}\label[corollary]{cor:half-gross-expansion}
Every logical coset in $\mathcal{L}^{1,1}_X$ admits a unique coset representative of the form
\begin{equation}
 U=\sum_{\mu\in \mathcal{M}_{3,2}}\alpha_\mu\mu\mathbb{H}
   +\sum_{\mu\in \mathcal{M}_{3,2}}\beta_\mu\mu\mathbb{V},
\end{equation}
where $\alpha_\mu,\beta_\mu\in\F_2$.
\end{corollary}
\begin{proof}
  Immediate from \cref{obs:half-gross-basis}.
\end{proof}

Define $\Phi_{a,b}:\mathcal{L}^{1,1}_X\to\mathcal{L}^{a,b}_X$ by
$\Phi_{a,b}\left[U\right]\defeq\left[U^{(a,b)}\right]$, where
\begin{equation}\label{eqn:arc-repetition-map}
 U^{(a,b)}\defeq\sum_{\mu\in \mathcal{M}_{3,2}}\alpha_\mu\mu\mathbb{H}^{(a)}
  +\sum_{\mu\in \mathcal{M}_{3,2}}\beta_\mu\mu\mathbb{V}^{(b)}.
\end{equation}
We now show that $\Phi_{a,b}$ is an isomorphism; together with
\cref{lem:gross-logical-dimension}, this completes the proof
of \cref{thm:gross-logical-basis}.

\begin{theorem}\label{thm:arc-repetition-isomorphism}
$\Phi_{a,b}:\mathcal{L}^{1,1}_X\to\mathcal{L}^{a,b}_X$ is an
$\F_2$-linear isomorphism respecting the commutation relation; explicitly,
for $[U],[V] \in \mathcal{L}^{1,1}_X$,
\begin{align}\label{eqn:arc-repetition-preserves-commutation}
 &\left\langle U,\iota(V)\right\rangle_{6,6}\notag\\
 &\quad=\left\langle\Phi_{a,b}\left[U\right],\iota(\Phi_{a,b}\left[V\right])\right\rangle_{\ell,m}\notag\\
 &\quad=\left\langle U^{(a,b)},\iota(V^{(a,b)})\right\rangle_{\ell,m}.
\end{align}
\end{theorem}

\begin{proof}[Proof of \cref{thm:arc-repetition-isomorphism}]
The map $\Phi \defeq \Phi_{a,b}$ is $\F_2$-linear by definition. An elementary computation
shows $U^{(a,b)}\in\mathcal{N}_X^{a,b}$, so $\Phi$ is well-defined.
We first show preservation of the commutation relation.
Let $U=(P,Q)$ and $V=(R,S)$ be representatives as in
\cref{cor:half-gross-expansion}. The terms pairing two
horizontal or two vertical arcs vanish since
$P_HQ_H+Q_HP_H=P_VQ_V+Q_VP_V=0$.
Expanding \eqref{eqn:arc-repetition-map}
and applying
\cref{lem:repetition-constant-coefficient} gives
\begin{align}
\left\langle\Phi\left[U\right],\iota(\Phi\left[V\right])\right\rangle
 &\quad=\left[\sum_{r=0}^{a-1}\sum_{s=0}^{b-1}x^{6r}y^{6s}(PS+QR)\right]_{\ell,m}(\mathbf{0})\nonumber\\
 &\quad=\left[PS+QR\right]_{6,6}(\mathbf{0})\nonumber\\
 &\quad=\left\langle U,\iota(V)\right\rangle_{6,6}.
\end{align}
This proves \eqref{eqn:arc-repetition-preserves-commutation}.

Now let $\left[U\right]\in\ker\Phi$. For every
$V\in\mathcal{N}_X^{1,1}$, the preserved commutation relation gives
\begin{align}
 \left\langle U,\iota(V)\right\rangle_{6,6} &=\left\langle\Phi\left[U\right],\iota(\Phi\left[V\right])\right\rangle_{\ell,m}=0.
\end{align}
Moreover, since $\iota(\mathcal{N}_X^{1,1})=\left(\mathcal{S}_X^{1,1}\right)^\perp$,
\begin{align}
 U&\in\left(\iota(\mathcal{N}_X^{1,1})\right)^\perp =\left(\left(\mathcal{S}_X^{1,1}\right)^\perp\right)^\perp
 =\mathcal{S}_X^{1,1}.
\end{align}
Thus $\left[U\right]=\left[0\right]$ and
$\ker\Phi=\left\lbrace\left[0\right]\right\rbrace$.
By \cref{lem:gross-logical-dimension},
\begin{align}
 \dim\mathrm{im}\,\Phi
 &=\dim\mathcal{L}^{1,1}_X-\dim\ker\Phi =12=\dim\mathcal{L}^{a,b}_X.
\end{align}
Thus $\Phi$ is also surjective, completing the proof.
\end{proof}

\subsubsection{\texorpdfstring{Proof of \cref{lem:cyclic-coeffient-count}}{Proof of Lemma \ref*{lem:cyclic-coeffient-count}}}\label{app:cyclic-coefficient-count-proof}
\begin{proof}[Proof of \cref{lem:cyclic-coeffient-count}]
Throughout, we evaluate polynomials in $\mathbb{F}_2[y]$ over
$\mathbb{F}_2$, but all subsequent arithmetic on the
evaluation result
is over
$\mathbb{Z}$.
For every $P\in\F_2[y]$, observe that
\begin{equation}\label{eqn:weight-evaluation}
 0\leq\mathbf{1}\left[P\ne0\right]-P(1)
 \leq\frac12\left(\wt P-P(1)\right).
\end{equation}
Indeed, $\wt P\equiv P(1)\bmod2$.
If $P=0$, all three expressions are zero.
If $\wt P$ is odd, then $P(1)=1$ and the middle expression is zero.
Otherwise $P\ne0$ has even weight, so $P(1)=0$ and
$\mathbf{1}\left[P\ne0\right]-P(1)=1\leq\wt P/2$.

Now define
\begin{align}
 \nu&=\card{\{i:(P_i,P_{i+1},Q_{i-2},Q_{i-1},Q_i)\ne\mathbf{0}\}},
 \label{eqn:nu}\\
 \nu'&=\card{\{i:(P_i,P_{i+1},Q_{i-2},Q_{i-1},Q_i)(1)
                  \ne\mathbf{0}\}}.\label{eqn:nu-prime}
\end{align}
Substituting \eqref{eqn:parity} into \eqref{eqn:nu-prime} and
reindexing by $i\mapsto i-1$ in $\Z_n$ gives
\begin{align}\label{eqn:five-count}
 \nu'&=\card{\left\lbrace i:\sum_{j=-1}^3 P_{i+j}(1)>0\right\rbrace} \\
 &=\sum_i\mathbf{1}\left[\sum_{j=-1}^3P_{i+j}(1)>0\right].\notag
\end{align}

For all $i \in \mathbb{Z}_n$, we have
\begin{equation}\label{eqn:five-window-bound}
\begin{aligned}
 &\mathbf{1}\left[\sum_{j=-1}^3P_{i+j}(1)>0\right]\\
 &\quad\leq\mathbf{1}\left[\sum_{j=0}^2P_{i+j}(1)>0\right]\\
 &\quad+\mathbf{1}\left[(P_{i-1},P_i,P_{i+1})(1)=(1,0,0)\right]\\
 &\quad+\mathbf{1}\left[(P_{i+1},P_{i+2},P_{i+3})(1)=(0,0,1)\right].
\end{aligned}
\end{equation}
Substituting \eqref{eqn:five-window-bound} into \eqref{eqn:five-count}
yields
\begin{equation}\label{eqn:triple-count}
\begin{aligned}
 \nu'
 &=\sum_i\mathbf{1}\left[\sum_{j=-1}^3P_{i+j}(1)>0\right]\\
 &\leq\sum_i\mathbf{1}\left[\sum_{j=0}^2P_{i+j}(1)>0\right]\\
 &\quad+\sum_i
 \mathbf{1}\left[(P_i,P_{i+1},P_{i+2})(1)
                 \in\{(1,0,0),(0,0,1)\}\right]\\
 &\leq\sum_i\mathbf{1}\left[\sum_{j=0}^2P_{i+j}(1)>0\right]\\
 &\quad+\sum_i\mathbf{1}\left[\sum_{j=0}^2P_{i+j}(1)=1\right].
\end{aligned}
\end{equation}
By \eqref{eqn:parity}, for each $i$,
\begin{align}
 &\sum_{j=0}^2P_{i+j}(1)+3Q_{i-2}(1)\nonumber\\
 &\quad\geq2\cdot\mathbf{1}\left[\sum_{j=0}^2P_{i+j}(1)>0\right]\nonumber\\
 &\quad\quad +2\cdot\mathbf{1}\left[\sum_{j=0}^2P_{i+j}(1)=1\right].
\end{align}
Multiplying \eqref{eqn:triple-count} by $2$ and applying the preceding
inequality termwise gives
\begin{align}
 2\nu'
 &\leq\sum_i2\cdot\mathbf{1}\left[\sum_{j=0}^2P_{i+j}(1)>0\right]\nonumber\\
 &\quad+\sum_i2\cdot\mathbf{1}\left[\sum_{j=0}^2P_{i+j}(1)=1\right]\nonumber\\
 &\leq\sum_i\left(\sum_{j=0}^2P_{i+j}(1)+3Q_{i-2}(1)\right).
\end{align}
Since each translation permutes $\Z_n$,
\begin{align}
 &\sum_i\sum_{j=0}^2P_{i+j}(1)\nonumber\\
 &\quad=\sum_iP_i(1)+\sum_iP_{i+1}(1)+\sum_iP_{i+2}(1)\nonumber\\
 &\quad=3\sum_iP_i(1)
\end{align}
and
\begin{align}
      \sum_iQ_{i-2}(1)=\sum_iQ_i(1).
\end{align}
Consequently,
\begin{equation}\label{eqn:binary-bound}
 2\nu'\leq3\sum_i\left(P_i(1)+Q_i(1)\right).
\end{equation}

The union bound applied to \eqref{eqn:nu}--\eqref{eqn:nu-prime} gives
\begin{align}
 \nu-\nu'
 &\leq\sum_i\sum_{j=0}^1
       \left(\mathbf{1}\left[P_{i+j}\ne0\right]-P_{i+j}(1)\right)\nonumber\\
 &\quad+\sum_i\sum_{j=-2}^0
       \left(\mathbf{1}\left[Q_{i+j}\ne0\right]-Q_{i+j}(1)\right)\nonumber\\
 &=2\sum_i\left(\mathbf{1}\left[P_i\ne0\right]-P_i(1)\right)\nonumber\\
 &\quad+3\sum_i\left(\mathbf{1}\left[Q_i\ne0\right]-Q_i(1)\right)\nonumber\\
 &\leq\frac32\sum_i
       \left(\wt P_i-P_i(1)+\wt Q_i-Q_i(1)\right).
\end{align}
The last inequality
follows from \cref{eqn:weight-evaluation} for $P_i$ and $Q_i$.
Using \eqref{eqn:binary-bound}, we obtain \cref{eqn:count}:
\begin{align}
 \nu&=\nu'+(\nu-\nu')\nonumber\\
 &\leq\frac32\sum_i\left(P_i(1)+Q_i(1)\right)\nonumber\\
 &\quad+\frac32\sum_i
       \left(\wt P_i-P_i(1)+\wt Q_i-Q_i(1)\right)\nonumber\\
 &=\frac32\sum_i(\wt P_i+\wt Q_i).
\end{align}
\end{proof}

\subsubsection{\texorpdfstring{Proof of \cref{lem:gross-relation-periodicity}}{Proof of Lemma \ref*{lem:gross-relation-periodicity}}}\label{app:gross-relation-periodicity-proof}
\begin{proof}[Proof of \cref{lem:gross-relation-periodicity}]
Let $g\in\sigma_{a,b}$.
Set
\begin{align}
 q&=y^2+y+1,\\
 r&=y^7+y^6+y^5+y^4+y^2+y+1.
\end{align}
The equations $Ag=Bg=0$ imply
\begin{equation}\label{eqn:gross-generator-equations}
 x^3g=(y^2+y)g,\qquad x^2g=(x+y^{-3})g.
\end{equation}
Multiplying the second equation by $x$, substituting both equations,
and multiplying by $y^3$ gives
\begin{align}\label{eqn:gross-elimination-first}
 0&=\left((y^3+1)x+y^5+y^4+1\right)g\notag\\
 &=q\left((y+1)x+y^3+y+1\right)g.
\end{align}
Multiplying by $x$ and substituting \eqref{eqn:gross-generator-equations} gives
\begin{align}
 q\left(y^3x+(y+1)y^{-3}\right)g&=0,\\
 q(y^6x+y+1)g&=0.
\end{align}
Adding $y^6$ times \eqref{eqn:gross-elimination-first} to $(y+1)$
times the last equation yields
\begin{equation}
 q(y^9+y^7+y^6+y^2+1)g=q^2rg=0.
\end{equation}
For $h=(1+x^6)g=q^2g$, these identities give
\begin{align}\label{eqn:gross-difference-annihilators}
 rh&=0,\notag\\
 xy^6h&=(y+1)h,\notag\\
 (1+y^6)g&=(y+1)^2h.
\end{align}

The polynomial $r$ is irreducible: $r(0)=r(1)=1$ and
\begin{align}
 r&\equiv y\pmod{y^2+y+1},\\
 r&\equiv y\pmod{y^3+y+1},\\
 r&\equiv y^2\pmod{y^3+y^2+1}.
\end{align}
These exclude every irreducible factor of degree at most three,
which any reducible polynomial of degree seven must have.
If $h\ne0$, B\'ezout's identity gives
\begin{equation}
 f(y)h=0\quad\Longleftrightarrow\quad r\mid f
 \qquad(f\in\F_2[y]).
\end{equation}
Hence, \eqref{eqn:gross-difference-annihilators}
implies that, in $\F_2[y]/(r)$,
\begin{align}
 y^{6b}&=1,\\
 ((y+1)y^{-6})^{6a}&=1.
\end{align}
As $r\nmid y^6+y+1$, it follows that
$y, (y+1)y^{-6} \neq 0, 1$.
Finally, since $\mathbb{F}_{128}^\ast$ has prime order 127, we have
\begin{equation}
 127\mid6a,\quad127\mid6b
 \quad\Longrightarrow\quad127\mid\gcd(a,b),
\end{equation}
which is a contradiction: hence $h=0$, and it follows from
\eqref{eqn:gross-difference-annihilators}
that $(1+x^6)g=(1+y^6)g=0$.
\end{proof}

\subsection{Two-gross surgery constructions}\label{app:construct_lpu}
Here, we summarize a recipe to construct a complete set of dissection-based measurements for the two-gross code. One might follow prior literature and refer to the set of additional qubits and couplers this recipe adds to the memory as a Logical Processing Unit (LPU) \cite{yoder2025tour} or an Extractor \cite{he2025extractors} for the code. The recipe we present is mainly meant to communicate what we did for the construction studied here with the hope that it has some utility elsewhere, but we by no means claim that it will.

We envision the recipe to proceed roughly in four steps.
\begin{enumerate}[S1.]
\item Enumerate equivalence classes of logical operators modulo fault-tolerantly implementable code symmetries (e.g.~shift symmetries in BB codes). Select classes that together span all logical dimensions.
\item Dissect a representative from each class, subject to some desired set of constraints. 
\item Create the surgery protocols, i.e.~the auxiliary states and deformed codes, which can be used to measure single-Pauli logicals and desired sets of two-Pauli-product logicals. For fixed-connectivity architectures, this step also involves creating \emph{gadgets}, sets of qubits and fixed couplers between them, that can support the specified protocols while respecting hardware constraints.
\item Choose precise representatives from each class which will be measurable. Particularly for fixed-connectivity, this step allows the choice of a limited set of gadgets to not overwhelm hardware constraints. 
\end{enumerate}

In what follows, we detail the recipe above for the two-gross bivariate bicycle code. While it is nice to have analytical insights during the design process, this code is also small enough to perform a decent amount of brute-force constrained search. Although we describe a constrained search approach to step 2, this yields aesthetically appealing dissections, \cref{fig:structural_hypergraphs_of_twogross}. In addition to the connectivity constraints of superconducting hardware, certain details of syndrome circuit construction and fault propagation influence the qubit connectivity in step 3. We also follow a constrained search approach to step 4 informed by both hardware and logical compiling constraints.

\smallskip\noindent
{\bf S1. Enumerate equivalence classes.} The two-gross code is a $\llbracket 288,12,18\rrbracket$ bivariate bicycle code defined by polynomials
\begin{align}
A&=1+y+x^3y^{-1},\\
B&=1+x+x^{-1}y^{-3}
\end{align}
from the quotient ring $\mathbb{F}_2[x,y] / \left( x^{12} + 1, \; y^{12} + 1 \right)$. Any non-trivial weight-18 logical $X$ operator is equivalent, up to a shift (i.e.~multiplication by a monomial), to one of three $X$ operators,
\begin{widetext}
\begin{align}
\overline{X}_0 =& \big(1+y+y^2+y^3+y^4+y^5+y^6+y^7+x^3(y+y^3+y^5+y^{11})\\\nonumber&+x^6(y^2+y^3+y^{10}+y^{11})+x^9(y+y^9)\big)R,\\
\overline{X}_1 =& \big(1+x+x^2+x^3+x^4+x^5+x^6+x^7+(x+x^9)y^3\\\nonumber&+(x^2+x^3+x^{10}+x^{11})y^6+(x+x^3+x^5+x^{11})y^9\big)L,\\
\overline{X}_2 =& \left(1 + x^4 y^4 + x^8 y^8\right)\left(\left(1 + x + x^3 y\right)L+x y^5\left(1 + x y^5 + x y^6\right)R\right),
\end{align}
\end{widetext}
where we've included $L$ and $R$ dummy variables to indicate whether the support is on left or right code qubits. One may note that $\overline{X}_0$ is purely $R$-type, $\overline{X}_1$ is purely $L$-type, and $\overline{X}_2$ is equally $L$- and $R$-type (9 qubits of each). Going forward, we denote the shift-equivalence class of a logical operator $P$ by $[P]$.

Non-trivial logical $Z$ operators also come in three shift-equivalence classes with representatives $\overline{Z}_0$, $\overline{Z}_1$ and $\overline{Z}_2$. These can be derived from the $X$ operators by $ZX$-duality, i.e.~$\overline{X}=pL+qR$ is a logical $X$ operator if and only if $\overline{X}^*=\overline{Z}=q^{-1}L+p^{-1}R$ is a logical $Z$, subject to one subtlety we discuss next.

We'd like to index the $\overline{Z}_i$ representatives so that, for all $i$, there exist some operators $P_X\in[\overline{X}_i]$ and $P_Z\in[\overline{Z}_i]$ that anticommute. However, $\overline{X}$ and $\overline{Z}=g\overline{X}^*$ always commute for any monomial $g$. Thus, we must re-index $\overline{Z}_i$ by a cyclic permutation compared with $\overline{X}_i^*$ operators. We select one of the two options for that permutation:
\begin{equation}
\overline{Z}_0=\overline{X}_1^*,\quad\overline{Z}_1=\overline{X}_2^*,\quad\overline{Z}_2=\overline{X}_0^*.
\end{equation}
This means $\overline{Z}_0$ is purely $R$-type (paired with pure $R$-type $\overline{X}_0$), $\overline{Z}_1$ is half $L$- and half $R$-type (paired with pure $L$-type $\overline{X}_1$), and $\overline{Z}_2$ is pure $L$-type (paired with the half $L$-, half $R$-type $\overline{X}_2$).

\smallskip\noindent
{\bf S2. Dissect a representative from each equivalence class.} We choose dissections of each $\overline{X}_i$ according to six criteria, the first five encouraging various notions of symmetry and the last regarding the interface code distance. Largely these criteria serve to reduce the search space for dissections, with some criteria also appearing reasonable for practical performance, although we do not claim any are necessary or sufficient for that.
\smallskip
\\{Dissection criteria for the two-gross code:}\vspace{-3pt}\begin{enumerate}
\item There are 3 sections of 6 qubits each.
\item The ratio of $L$ and $R$ qubits in each section matches the ratio for the entire logical.
\item The Shaw-Terhal homomorphism is a map from monomials to $\mathbb{F}_2:=\{E,O\}$ and serves to define the morphing memory connectivity and circuit schedule. We require the ratio of $E$ and $O$ qubits in each section matches the ratio for the entire logical.
\item If there are couplers required for Shaw-Terhal memory contained within the logical, those couplers do not cross between sections and each section hosts an equal number of such couplers. (Note: neither $\overline{X}_0$ and $\overline{X}_1$ contain such couplers, while $\overline{X}_2$ has 3 couplers within it, which will thus be distributed one per section.)
\item A two-gross code check is \emph{broken} if it anticommutes with some section. Since there are three sections, broken checks will always anticommute with exactly two sections. For all pairs of sections, we want the same number $\Delta$ of broken checks, and to minimize this number subject to the other constraints.
\item The code distance of the interface subsystem code has distance 18, matching that of the original two-gross code.
\end{enumerate}
While we find dissections of each logical satisfying criteria 1-5 with just $\Delta=2$, or a total of 6 broken checks, none of those dissections satisfy criterion 6. To do that, we must explore cases with $\Delta=3$, or 9 broken checks, where we find unique dissections for $\overline{X}_0$ and $\overline{X}_1$, and two dissections for $\overline{X}_2$, see \cref{tab:dissection_count}. Each of these dissections has appealing symmetry with respect to the structure of adjacent $Z$ checks, depicted in \cref{fig:structural_hypergraphs_of_twogross}, and the two options for $\overline{X}_2$ are also symmetrically related, though we must break the symmetry by choosing one of them. As polynomials, the dissections are listed in \cref{tab:twogross_dissections}. 

\begin{table}[thbp]
\centering
\begin{tabular}{|w{c}{1.2cm}|w{c}{1.2cm}w{c}{1.2cm}w{c}{1.2cm}|}
\hline
 \multicolumn{4}{|c|}{Dissection count from criteria 1-5 (or 1-6)} \\
\cline{1-4}
 \rule{0pt}{10pt}& $\Delta=2$ & $\Delta=3$ & $\Delta=4$ \\
\hline\hline
\rule{0pt}{11pt}$\overline{X}_0$ & 4 (0) & 34 (1) & 1001 \\
$\overline{X}_1$ & 4 (0) & 34 (1) & 1001 \\
$\overline{X}_2$ & 1 (0) & 28 (2) & 22 \\\hline
\end{tabular}
\caption{\label{tab:dissection_count} Counting dissections satisfying the first five criteria and all six criteria. Only up to $\Delta=4$ is shown though dissections with larger values exist. To avoid excessive distance calculation, we stop at $\Delta=3$ for evaluating criterion 6.}
\end{table}

Criteria-satisfying dissections for all operators in the shift-equivalence classes $[\overline{X}_i]$ can be obtained by simply shifting the dissections for the representatives $\overline{X}_i$. Criteria-satisfying dissections for all operators in the shift-equivalence classes $[\overline{Z}_i]$ can be obtained by applying $ZX$-duality and shifts to the dissections of $\overline{X}_i$ (Technically, $\overline{Z}_1=\overline{X}_2^*$, like $\overline{X}_2$, also has two choices of dissection. So its dissection need not be the $ZX$-dual of our chosen $\overline{X}_2$ dissection in \cref{tab:twogross_dissections}, but we nevertheless choose it to be the $ZX$-dual).

\smallskip\noindent
{\bf S3. Create surgery protocols and gadgets.}
In designing fixed-connectivity gadgets for dissection, we respect the constraints of modular superconducting hardware \cite{yoder2025tour}. For our purposes, this amounts to the condition that each qubit should be connected to no more than 7 couplers.


Even with the degree-7 constraint, we can construct sufficiently many gadgets to measure a logical representative from each shift-equivalence class and sufficient two-Pauli-product measurements to enable the full Clifford group of logical gates on 11 of 12 logical qubits (sacrificing one logical qubit as scratch space for measurement-based compiling). In this complete construction, all measurements are performed via minimally-invasive surgery. See \cref{fig:twogross_dissection_gadgets}.

However, to explore some of the rest of the compelling design space for dissection, we also design single-Pauli measurements of two other flavors, auxiliary-free surgery and an invasive surgery that makes the deformed code a subspace code.

{\it Clifford-complete construction.} As mentioned above, each of these protocols is minimally-invasive, i.e.~the deformed code simply adds section checks into the base code's check set. Each protocol is then specified just by the section checks and initial auxiliary state which we describe next. Gadgets for both single-Pauli and Pauli-product cases are specified by a qubit connectivity, which we describe in \cref{fig:twogross_dissection_gadgets}.

\begin{itemize}
\item Measurement of shift-equivalence class $[\overline{X}_i]$ (or $[\overline{Z}_i]$). We provided dissections of these weight-18 operators in \cref{tab:twogross_dissections}. For each section, we introduce two auxiliary qubits initialized in a Bell pair. Each section check is actually an 8-qubit operator, the product of a 6-qubit section and the $XX$ (or $ZZ$) Pauli operator on the auxiliary qubits associated to that section.
\item Measurement of a two-Pauli-product operator from $[\overline{X}_i]\times [\overline{X}_j]$, $i\neq j$. The section checks are now \emph{joint sections}, 16-qubit operators that are the product of one 8-qubit section check from each single-Pauli case $[\overline{X}_i]$ and $[\overline{X}_j]$. Assuming the single-Pauli operators are disjoint, the three 8-qubit sections from each side can be matched arbitrarily to one another to form these joint sections. The initial state of the auxiliary qubits, four per joint section, should be a 4-qubit GHZ state. We note the construction works similarly for measuring $[\overline{Z}_i]\times [\overline{Z}_j]$ with $i\neq j$ and for $[\overline{X}_i]\times [\overline{Z}_j]$. In the latter case, when $i=j$, the product being measured is a $\overline{Y}_i$ operator. Because the support of $\overline{X}_i$ necessarily overlaps that of $\overline{Z}_i$, one must take care to create joint sections which commute with one another. If the overlap is on just one qubit, this is easily done, see \cref{fig:twogross_dissection_gadgets}.
\end{itemize}

We remark that the two-Pauli-product measurement gadget applies equally well to in-module and inter-module measurements, i.e.~the two logical Paulis involved might reside in the same code block or separate blocks. In the latter case, the couplers between the gadgets would be an inter-module coupler (e.g.~an \emph{l-coupler} \cite{yoder2025tour,sundaresan2026meter}), which may realistically have a larger noise rate than on-chip couplers, though for simplicity of presentation such an inhomogeneous noise model is not part of simulations we do here.

\begin{figure}
    \centering
    \includegraphics[width=0.9\linewidth]{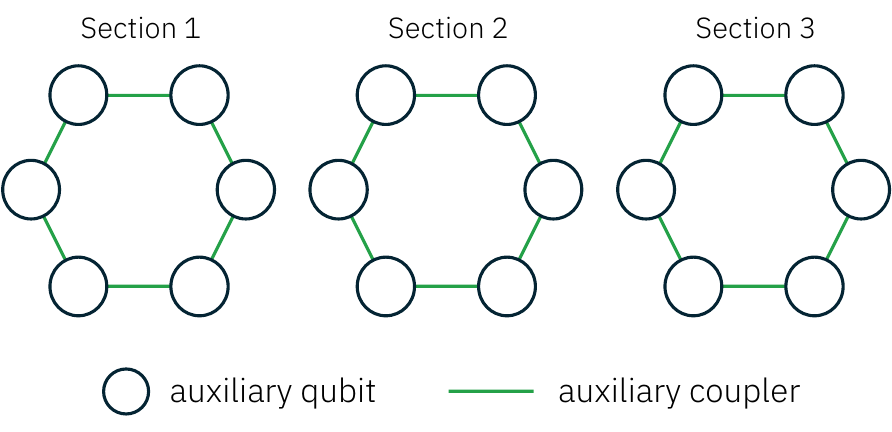}
    \caption{Auxiliary-free surgery of a two-gross operator using a ring connectivity on each section.}
    \label{fig:auxfree_surgery}
\end{figure}

{\it Auxiliary-free surgery.} To measure single logicals $\overline{X}_i$ and $\overline{Z}_i$, we use the same dissections from \cref{tab:twogross_dissections}, but with no auxiliary qubits. On each section, we must build a connected graph. There are two somewhat natural options -- (1) a dogbone, \cref{fig:morphing_circuit_example}, that matches how checks are connected in Shaw \& Terhal's degree-5 BB memory \cite{shaw2025lowering} and (2) a ring, \cref{fig:auxfree_surgery}, that matches how checks are connected in Wolanski's degree-6 BB memory \cite{wolanski2025automated}. Here, we choose option (2), the ring, because adding the required edges for measuring a single operator to the Shaw-Terhal memory connectivity will never increase any qubit's degree beyond $7$.\footnote{We do note that a dogbone connectivity for $\overline{X}_2$ can in principle be created without increasing any qubit's degree beyond 7 by reusing the existing Shaw-Terhal memory couplers, one per section, that we remarked upon above.} To design a Clifford-complete set of logical measurements without auxiliaries seems difficult to do while maintaining qubit degree at most 7 and some reasonable circuit distances, though it's worth further study that we do not attempt here.

\begin{figure}
    \centering
    \includegraphics[width=0.9\linewidth]{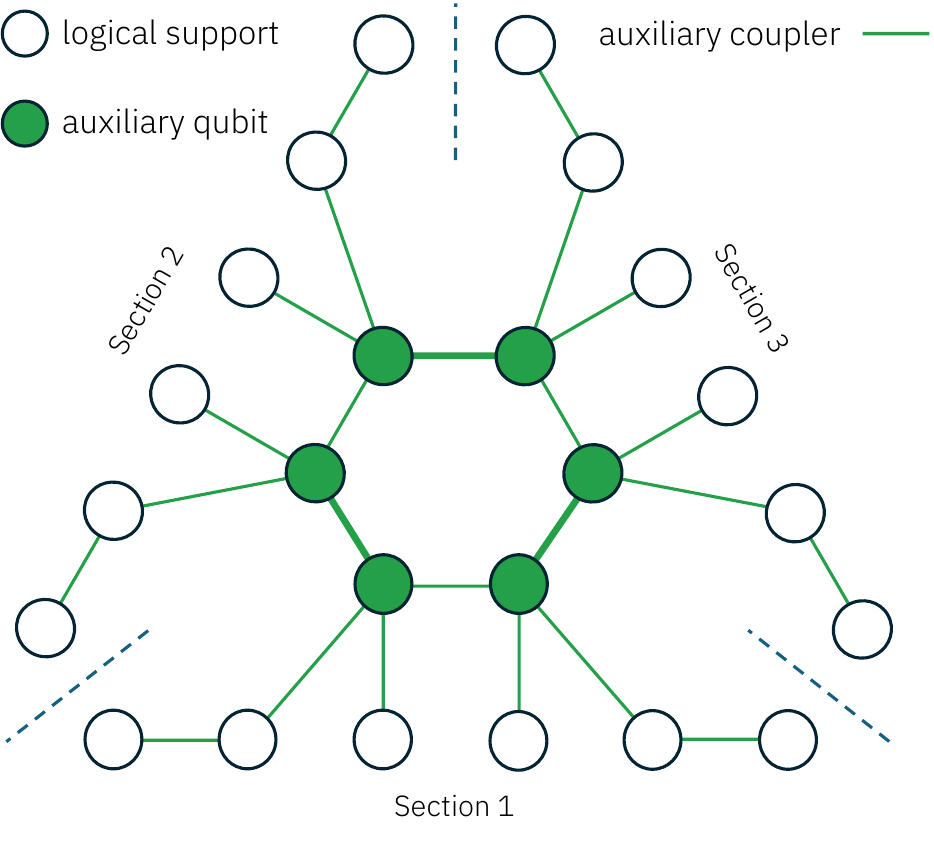}
    \caption{Connectivity for invasive (subspace) surgery of a two-gross operator. This figure elides some additional auxiliary couplers between auxiliary qubits and qubits off the logical support, which enable measurement of the deformed stabilizers, see text.}
    \label{fig:invasive_connectivity}
\end{figure}

{\it Invasive (subspace) surgery.} 
The connectivity required for the invasive surgery gadget, \cref{fig:invasive_connectivity}, is an extended graph of the 6-auxiliary version shown in \cref{fig:twogross_dissection_gadgets}(bottom) to which we add three edges between the auxiliary qubits (drawn as thicker edges in \cref{fig:invasive_connectivity}) such that their induced subgraph is a ring. The base code state of the auxiliary qubits is three Bell pairs on the thicker edges. In the deformed code, the auxiliaries support three $XX$ stabilizers on the thicker edges, and a weight-6 Z stabilizer.

Further connections are added between data and auxiliary qubits depending on the logicals that we are dissecting. For $\overline{X}_0$ we choose six broken checks, i.e., two that anticommute with $V_i$ and $V_j$ for every $i\neq j\in \{1,2,3\}$. It turns out that one may choose a seventh broken check and still be able to measure all checks in five stages, while sections are measured twice each.

For a given broken check $Z_{V_1V_2}$ that anticommutes with $V_1$ and $V_2$ we choose an auxiliary qubit $a_1\in V_1$ and $a_2\in V_2$ such that the edge $(a_1,a_2)$ is part of the auxiliary subgraph. To promote $Z_{V_1V_2}$ to the stabilizer group, we extend its $Z$ support to $a_1$ and $a_2$. We add a coupler between a root qubit of the dogbone subgraph of $Z_{V_1V_2}$ and either $a_1$ or $a_2$ such that the maximum qubit degree remains 7. This connectivity supports a depth-4 contracting circuit for $Z_{V_1V_2}$.\footnote{As a weight 8 check, $Z_{V_1V_2}$ might be measured with a depth-3 contracting circuit, provided a suitable qubit connectivity. However, we found no such connectivity that is compatible with both the constraint on the maximum qubit degree and the 5-stage schedule.} The complete connectivity graph can be deduced from the stim circuits in our Zenodo repository \cite{zenodo}.

\smallskip\noindent
{\bf S4. Choose precise representatives from each class.}
The single-measurement gadgets in \cref{fig:twogross_dissection_gadgets} are designed to be attached to any shift-equivalent logical representative, and the joint-measurement construction in the same figure can connect any two single-measurement gadgets. This final step of the design resolves these final freedoms in two parts:
\begin{enumerate}[(A)]
\item Choosing shifts, i.e.~six monomials $s_0,s_1,s_2$ and $t_0,t_1,t_2$, so that we attach the gadgets from step S3 to operators $s_0\overline{X}_0$, $s_1\overline{X}_1$, $s_2\overline{X}_2$, and $t_0\overline{Z}_0$, $t_1\overline{Z}_1$, $t_2\overline{Z}_2$, (we'll abbreviate these operators $\overline{X}_i'$ and $\overline{Z}_i'$).
\item Choosing the corresponding Pauli-product measurements that we are allowed to make using the Pauli-product gadget, \cref{fig:twogross_dissection_gadgets}.
\end{enumerate}

In general, there is a lot of freedom in this final choice of representatives, which we attempt to narrow down with various seemingly reasonable constraints. We briefly list and discuss these with the understanding that we believe more work should be done to assess the true importance of each.

\noindent{\it Constraint 1.} First, to address choice (B), the desire for each qubit to have degree at most 7 and the structure of gadgets in \cref{fig:twogross_dissection_gadgets} dictate how many two-Pauli product measurements we are allowed. With auxiliary qubit degree 3 from single-Pauli gadgets alone, each product measurement we include increases auxiliary qubit degree by 1 for those auxiliaries involved. If we prescribe that we would also like an inter-module measurement gadget to be connected to each, this leaves at most 3 in-module product measurements involving each single-Pauli operator. There are two measurement sets that seem reasonable with this constraint in mind. First, one could allow 
\begin{align}\nonumber
&\overline{Y}_i'\propto\overline{X}_i'\overline{Z}_i',\;\mathrm{ for }\;i=0,1,2,\\\label{eq:joint_meas_choice}
&\overline{X}_i'\overline{X}_j', \;\mathrm{ for }\; i\neq j,\\\nonumber
&\overline{Z}_i'\overline{Z}_j',\;\mathrm{ for }\; i\neq j,
\end{align}
a total of 9 two-Pauli product measurements. Alternatively, one could allow $\overline{X}_i'\overline{Z}_j'$ for all $i,j$, another total of 9 two-Pauli product measurements. Since the former option, Eq.~\eqref{eq:joint_meas_choice}, consists of more CSS-type operations (and we find it allows a greater number of native measurements, explained two points below), we decide to focus on it. 

Either choice, when combined with morphing circuit implementations of BB code shift automorphisms \cite{shaw2025lowering}, gives a native set of Pauli measurements that can be used to compile any Clifford gate on 11 of the 12 logical qubits as in Refs.~\cite{cross2024improved,yoder2025tour}.

\noindent{\it Constraint 2.} To address choice (A), we first impose natural overlap constraints on the operators $\overline{X}_i'$ and $\overline{Z}_i'$. Specifically, we would like $\overline{X}_i'$ to not overlap $\overline{X}_j'$ when $i\neq j$, $\overline{Z}_i'$ to not overlap $\overline{Z}_j'$ when $i\neq j$, $\overline{X}_i'$ to overlap $\overline{Z}_j'$ if and only if $i=j$ and if they do overlap, it is just on one qubit. Not only do these constraints make it easier to do simultaneous measurements of different operators, but it means placing couplers can be done for each gadget in isolation (modulo some care in the $\overline{Y}_i'$ case which we commented on in step S3).

\noindent{\it Constraint 3.} Next, we consider the set of native two-Pauli-product logical measurements we can perform. This set consists of 
the two-Pauli product measurements in Eq.~\eqref{eq:joint_meas_choice} and, importantly, all monomial shifts of those measurements, since we can implement shift-automorphisms fault-tolerantly also, even in morphing circuits \cite{shaw2025lowering}. We can count the total number of native product measurements for all choices of the five shifts $\{s_0,s_1,t_0,t_1,t_2\}s_2^{-1}$. Larger counts are better. The maximum native product measurement count is found to be 324. We remark that the set of native single-Pauli logical measurements is always the same size regardless of the shifts $s_i,t_j$.


For the constructions in \cref{sec:lpu_modes} the following set of shifts was chosen:
\begin{equation}
\begin{array}{lll}
s_0 = x^4y^4,& s_1 = xy^6,& s_2 = y^4,\\
t_0 = x^4y^4, & t_1 = x^3, & t_2 = x^8y^3,
\end{array}
\end{equation}
This is one choice that satisfies constraints 1 and 2 and maximizes the set of native two-Pauli product measurements in constraint 3.

\smallskip\noindent
{\bf Changing the construction.} First, even within the rigid steps of S1, S2, S3, S4, we made specific choices for the two-gross code example that could be changed. These include the choice to measure minimum weight logicals and their products only, the choice to dissect into size-6 sections, and the choice to include auxiliary qubits where and how we did. We do not claim to have a complete, or even good, picture of how these choices affect the physical-level compilation of syndrome circuits, the decoding of those circuits, and the logical-level compilation of algorithms. We are however optimistic that morphing and dissection are flexible enough to find a point in the design space acceptable to these and similar co-design problems.

Going beyond the steps Si, it's tempting for instance to attach even more surgery gadgets to the code so that more logicals are addressable without having to perform automorphisms, approaching something like a full extractor \cite{he2025extractors}. This may also enable more simultaneous measurements. In some limit of this idea, we might imagine a translationally symmetric augmentation of the degree-5 BB memory into a bounded-degree BB computation module. Ideally this would introduce so much connectivity redundancy that yield defects are also much less of a problem.

\subsection{More ILPs for circuit scheduling}\label{app:ilp}
\subsubsection{Tracking the support of the mid-cycle logicals}
\label{app:ilp:spacelike_distance}

Since there is a large number of circuits that satisfy the conditions in \cref{sec:fatcat} the question arises: How should we pick one of them? Since the circuit distance search can be formulated as an ILP problem, it seems natural to {\it (i)} maximize the circuit distance {\it (ii)} minimize the number of minimum-weight circuit-logicals to achieve the asymptotically optimal logical error rate. However, the manageability of the ILP problem size requires some simplifying assumptions.

The two-gross code has a low number of minimum-weight logical representatives, which can be obtained from 3 independent generators using automorphisms. Out of the 864 logicals generated this way, only 336 are non-identical for both X and Z type logicals. Furthermore, it can be shown that the all the weight-12 representatives of the end-cycle code in the Shaw-Terhal \cite{shaw2025lowering} construction are the weight-18 logicals of the mid-cycle code that propagate through contraction circuit.

In the following we present the ILP formulation for tracking the support of the minimum-weight logical representatives of the mid-cycle code through the circuit. By storing the weight of the logical at each CX step in each stage, we can ensure that the spacelike circuit distance is high.

First we introduce the binary variables of interest $w (a,t,\tau, q)$ that indicate that logical representative $a$ has $X$ support on qubit $q$ in stage $t$ and step $\tau$. Initially, in every stage before the first step, the support is given by
\begin{eqnarray}
    w (a,t,\tau=0, q) = A_{aq},
\end{eqnarray}
where $A_{aq}$ is the matrix storing the tracked representatives in binary form (akin to the logical action matrix). Note that any CSS or mixed logical can be tracked by treating $q$ as a symplectic index ($q\in\{0,\dots, 2n-1\}$). For simplicity we stick to the example of a pure $X$ logical that propagates through $CX$ gates.

Let us introduce a binary variable $\tilde p$ that indicates whether qubit $q$ receives $X$ support from qubit $q'$ in step $\tau$ at stage $t$
\begin{eqnarray}
    \tilde p (t,\tau, q', q) = \sum \limits_{i\in G} \sum \limits_{x\in C_i}P(i,x,\tau,q',q)v(t,i,x)>0,
\end{eqnarray}
where $G$ is the gauge group, $C_i$ is the set of circuits that measure check $i$ and $P(i,x,\tau,q',q)$ is a precomputed binary (constant) that indicates the propagation of the $X$ support from $q'$ to $q$ under the circuit $x\in C_i$\footnote{The number of auxiliary variables $\tilde p$ can be reduced substantially by either considering the active qubits in each step for a given logical representative (i.e., every step can only involve the nearest neighbors of the qubits in the current support), or by noting that $\tilde p$ is apriori independent of the logical representative. The second approach may be more efficient when a large number of representatives are tracked.}. $P(i,x,\tau_\text{max}+1,q,q)$ can be used to eliminate the support on qubit $q$ if it is measured at the end of the contraction circuit. This is important to correctly count the support in the end-cycle code.

The second binary auxiliary variable $\delta w$ indicates if qubit $q$ actually receives support from $q'$, i.e., whether $q'$ had an $X$ support after the previous step,
\begin{eqnarray}
    \delta w (a, t,\tau, q', q) = w (a,t,\tau, q')\cdot \tilde p (t,\tau, q', q).
\end{eqnarray}
The bilinear multiplication above can be linearized using auxiliary constraints.

Finally the updated support of the tracked logical representative can be written as a constraint
\begin{eqnarray}
\begin{aligned}
    w (a, t,\tau+1, q) = &w (a,t,\tau, q) \\ &+\sum \limits_{q' \in \partial q} \delta w (a, t,\tau, q', q) \mod 2,
\end{aligned}
\end{eqnarray}
where $\partial q$ is the set of nearest neighbors of $q$ and the mod 2 operation can be linearized using slack variables.

Calculating the weight of each logical is straightforward using the support variables $w (a, t,\tau, q)$, though additional slack variables are required to handle the $Y$ support in the symplectic formulation. Since these variables do not introduce any implicit constraint on $v(t,i,x)$, the weight of the tracked logicals (or multiplicity for a given weight) can be used in explicit constraints or the objective function.

Tracking hundreds of logicals is challenging even in a resource-efficient implementation. Therefore we followed a strategy, where only the fragile logicals of the mid-cycle code are tracked. I.e., those that map to weight-12 logicals (48 representatives each for X and Z) under the Shaw-Terhal contraction circuit. Afterwards, the ILP solution was verified using every weight-18 and every weight-20 logicals of the two-gross code.

\subsubsection{Choice of the superchecks} 
\label{app:ilp:superchecks}
While the choice of stabilizer generators does not affect an ideal decoder, it might influence the runtime or even logical error rate of heuristic decoders, such as relay-BP. Therefore, we chose to minimize the number of constituents in each stabilizer generator. For example,
\begin{eqnarray}
    &&S = \{G_1G_2,\, G_2G_3G_4,\, G_2G_3G_5\}\ \text{and}\\
    && S'= \{G_1G_2,\, G_4G_5,\, G_2G_3G_5\}
\end{eqnarray}
are equivalent sets of generators, but $S'$ is a lower-weight generating set.

Another consideration is compatibility with the 4-stage sweep. If a stabilizer consists of checks that are not simultaneously contractable, e.g., $A_i\in T^{(1)}$ and $B_j\in T^{(2)}$, then the build-up of this stabilizer must take at least two stages, each of which will be incompatible with the section checks. For example, let us consider the set of $Z$ checks in the $\overline{X}_2$ surgery
\begin{eqnarray}
\begin{aligned}
    G = &\{A_1,\, A_2,\, A_3,\\ &\ A_4,\, A_5,\, A_6,\\ &\  B_1,\, B_2,\, B_3 \},
\end{aligned}
\end{eqnarray}
where some of the $A$-type checks are incompatible with some of the $B$-type checks. There are several equivalent generating sets, e.g.,
\begin{eqnarray}
\begin{aligned}
    S = &\{A_1A_2,\, A_3A_4,\,  A_1B_1,\, A_3B_2,\, A_5B_3,\, A_6B_3,\, \\ 
    &\ A_1A_4B_3\} ,
\end{aligned}
\\
\begin{aligned}
    S'= &\{A_1A_2,\, A_3A_4,\, A_5A_6,\, A_1A_3A_5,\, B_1B_2B_3,\, \\
    & \ A_1B_1,\, A_3B_2\}.
\end{aligned}
\end{eqnarray}
While $S$ has lower weight generators, it has 5 incompatible $A_iB_j$ combinations. $S'$ on the other hand, only has 2 $A_iB_j$ terms. In this case one might choose $S'$ and drop two generators, to make the set compatible with a 4-stage sweep. Such a reduced set of generators can still preserve the stabilizer rank owing to the redundancies in the two-gross code.

\subsubsection{Additional circuits constraints}
\label{app:ilp:circuits}
{\it Depth of the sweep.} Every check of the two-gross code can be measured in three CX steps. This is also true for the section checks of the logical $X$ and $Z$. This is not the case for the $Y$, $XX$, and $ZZ$ or the intermodule surgery. They all require depth-4 contraction circuits to measure the weight-16 (and one weight-15 for the $Y$ surgery) section checks. In the 4-stage sweep, however, two of the stages are not containing section checks, so the available circuits can be restricted to those that have a depth of three. This allows one to shave off in total four CX steps in the 4-stage sweep.


\subsubsection{Detectors}
\label{app:ilp:detectors}
Detectors are constructed using the participation variables of the ILP solution. Let us consider the example the build-up of stabilizer $s$. We get two complete participations $p(t_i,i,s,r)=1\ \forall i\in I(s)$ and $p(t_i',i,s,r')=1\ \forall i\in I(s)$, where $t_i, t_i'$ are the stages in which check $i$ was measured, and $t_i \neq t_i'$ is ensured by Eq.~\eqref{eqn:p_leq_f}. Since redundancy indices are completely arbitrary in the ILP model, we introduce a time-ordering using the objective term $\sum_{t,i,s,r}(t-r)^2p(t,i,s,r)$. Note that due to arbitrariness of $r$, this objective is independent of other objective terms.

Having the time-ordered participations $p(t_i,i,s,r)$, we construct intra-sweep detectors (``meta-detectors" in Ref.~\cite{shaw2026optimisingquantumerrorcorrection}) by taking the $(t_i,i)$ pairs for a given stabilizer $s$ and redundancy index $r$. For each index pair, the contraction circuit variables $v(t_i,i,x_{t,i})$ are uniquely determined by Eq.~\eqref{eqn:one_contraction_per_stage}. Starting from the root of each circuit, we propagate the Pauli support backward (or equivalently, forward) and record every measurement it terminates on. Similarly we determine the measurement supports of the checks in the next participation variable $p(t_i'>t_i,i,s,r'>r)$ of the same stabilizer $s$, and construct the detectors from the measurements that are included only in the stabilizer flow of $p(t_i,i,s,r)$.

The construction is similar for inter-sweep detectors, where we propagate the last participation $p(t_i'>t_i,i,s,r'>r)$ forward, until the end of the last stage, and the first participation $p(t_i,i,s,r)$ backward, until the beginning of the first stage. In this case all measurements in the support of both stabilizer flows are included.

Finally, there are incidental detectors that come from two participations in-between which no anticommuting gauges were measured. Notably, in the 4-stage sweep, where all the broken checks are compatible, and say are measured in stage $t=2$, we can measure the section checks in stages $t\in\{1,3\}$ and form inter-sweep detectors for each section check, as opposed to a single high-weight intra-sweep detector that is formed between stages $t=1$ and $t=3$.



\subsection{Scheduling freedom for BB code memory}\label{app:morphing_memory_scheduling}

Our morphing circuit scheduling tool is not fully constrained in the circuit schedules it can create even given a fixed connectivity for a BB code from Shaw-Terhal \cite{shaw2025lowering}, \cref{sec:background:morphing}. Here we count how many 2-stage morphing schedules exist for memory with specific focus on those that can differ in circuit distance.

\begin{figure}
    \centering
    \includegraphics[width=0.85\linewidth]{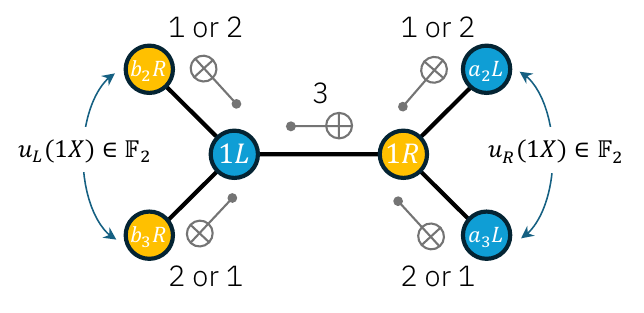}
    \caption{Shaw-Terhal connectivity on a single BB code check and the scheduling freedom.}
    \label{fig:dogbone_memory_counting}
\end{figure}

The dogbone connectivity of Shaw-Terhal for each check leaves only a few options for 3-step contraction in 2-stages. At the stage-level there is only one compatible way to populate the two stages with all checks, up to a permutation of the stages. At the gate-level, the first two steps of gates must be done so as to remove the check support from the leaves and the last gate must be done between the two core qubits, with only the direction of the gate, and thus the root of the contraction, being a choice. It can be checked that, under academic circuit noise, the direction of the last gate is not relevant to the circuit distance and, even more strongly, is not relevant to what fault mechanisms are present in the detector error model. 

dThis leaves the freedom in the first two steps. This can be codified in two binary variables $u_L(S_i)$ and $u_R(S_i)$ per check $S_i$, which say which leaf qubits connected to the $L$-type and $R$-type core qubits, respectively, get the first gates in some canonical ordering, see \cref{fig:dogbone_memory_counting}.\footnote{Note these variables are distinct from any binary variables in our ILP scheduling formulation, and constitute a different way of describing the scheduling problem bespoke to Shaw-Terhal connectivity and BB code memory.} Fixing all the binary variables is equivalent to fixing the memory schedule up to the direction of the core-core $\mathsf{CNOT}$s and swapping the two stages, differences we have argued do not affect the set of fault mechanisms or circuit distance. We will count circuits modulo those differences.

\begin{figure}
    \centering
    \includegraphics[width=0.85\linewidth]{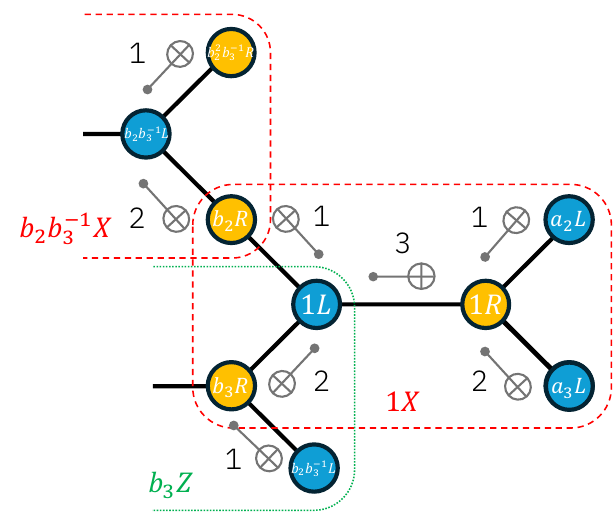}
    \caption{The only two ways, up to symmetries, that stage-compatible checks can overlap in a Shaw-Terhal connectivity. We assume $a_1=b_1=1$ for this drawing with the acknowledgment that the appropriate factors of $a_1,b_1$, and their inverses can always be multiplied in unambiguously. Two compatible checks of the same type, here $1X$ and $b_2b_3^{-1}X$, overlap on their leaf qubits which forces the core-leaf gates to be scheduled in different steps. Two compatible checks of opposite type, here $1X$ and $b_3Z$, share a leaf and core qubit, with the roles interchanged, which forces the core-leaf gate to be shared.}
    \label{fig:dogbone_memory_constraints}
\end{figure}

Like in our ILP scheduling formulation, the variables $u_L(S_i)$ and $u_R(S_i)$ are forced to satisfy compatibility constraints which ensure checks sharing a morphing stage can be simultaneously measured. A \emph{component} is a set of variables such that fixing the value of any one variable forces the value of all the variables in the component via the constraints.

The constraints can be derived from \cref{fig:dogbone_memory_constraints}. For example, we see that $u_L(1X)$ and $u_L(b_2b_3^{-1}X)$ must belong to the same component, because fixing either one fixes the other. Similarly, $u_L\left((b_2b_3^{-1})^rX\right)$ for any integer $r$ belongs to the same component. Thus, for $g$ and an element of the bivariate monomial group $\mathcal{M}$, we say
\begin{equation}
K^X_L(g)=\{u_L\left((b_2b_3^{-1})^rgX\right):r\in\mathbb{Z}\}
\end{equation}
is an $XL$ component. Each $XL$ component has size $\mathrm{ord}(b_2b_3^{-1})$. Likewise, by symmetries swapping check types and swapping qubit handedness, there are $XR$, $ZL$, and $ZR$ components
\begin{align}
K^X_R(g)&=\{u_R\left((a_2a_3^{-1})^rgX\right):r\in\mathbb{Z}\},\\
K^Z_L(g)&=\{u_L\left((a_2a_3^{-1})^rgZ\right):r\in\mathbb{Z}\},\\
K^Z_R(g)&=\{u_R\left((b_2b_3^{-1})^rgZ\right):r\in\mathbb{Z}\}.
\end{align}
Lagrange's theorem says there are $|\mathcal{M}/\langle a_2a_3^{-1}\rangle|=\ell m/\mathrm{ord}(a_2a_3^{-1})$ disjoint $XR$ and $ZL$ components, and there are $|\mathcal{M}/\langle b_2b_3^{-1}\rangle|=\ell m/\mathrm{ord}(b_2b_3^{-1})$ disjoint $XL$ and $ZR$ components.

We also see from the figure that every time we fix $u_L(gX)$ we also fix $u_R(b_3gZ)$ (and, by symmetry, $u_R(b_2gZ)$). This ties an $XL$ and a $ZR$ component together:
\begin{equation}
K_B(g):=K^X_L(g)\cup K^Z_R(b_3g),
\end{equation}
where again fixing any variable in $K_B(g)$ fixes them all (and note the fact that $K^Z_R(b_3g)=K^Z_R(b_2g)$ nicely accounts for the symmetry). Left-right symmetry leads to the components
\begin{equation}
K_A(g):=K^X_R(g)\cup K^Z_L(a_3g).
\end{equation}
No further scheduling constraints on the binary variables remain. With the component counting noted above, this shows that there are 
\begin{equation}
\kappa=\ell m\left(\frac{1}{\mathrm{ord}(a_2a_3^{-1})}+\frac{1}{\mathrm{ord}(b_2b_3^{-1})}\right)
\end{equation}
binary degrees of freedom in scheduling memory circuits on the Shaw-Terhal connectivity for a total of $2^\kappa$ distinct circuits, where we emphasize again that this count is modulo the stage-swap symmetry and the directions of the final $\mathsf{CNOT}$s of all contracting circuits.

\begin{table*}[t]
  \centering
  \setlength{\tabcolsep}{10pt}
  \begin{tabular}{llrrr}
    \toprule
    Code & Homomorphism & Components $\kappa$ & Total circuits & Classes mod shifts \\
    \midrule
    gross      & $y$, $xy$       & 12 & 4,096                   & 296 \\
    gross      & $x$             & 24 & 16,777,216              & 245,008 \\
    two-gross   & $y$, $x$, $xy$  & 24 & 16,777,216              & 245,008 \\
    three-gross & $x$, $xy$       & 24 & 16,777,216              & 349,848 \\
    three-gross & $y$             & 48 & 281,474,976,710,656     & 1,336,217,309,120 \\
    \bottomrule
  \end{tabular}
  \caption{Number of components $\kappa$, number of two-stage morphing memory schedules $2^\kappa$ (modulo core-core $\mathsf{CNOT}$ direction and stage swap), and number of schedules up to monomial shifts, for each code and homomorphism $f$.}
  \label{tab:schedule_count}
\end{table*}

Many of these $2^\kappa$ circuits are the same up to a shift automorphism of the monomial labels $g\rightarrow tg$. The count of shift-equivalence classes of circuits can be done using Burnside's lemma. For a shift by $t$, a cycle of $K_A(g)$ components is created by repeated application of the shift, $K_A(g)\rightarrow K_A(tg)\rightarrow K_A(t^2g)\rightarrow\dots\rightarrow K_A(g)$. There are $\kappa_A(t) =|\mathcal{M}/\langle t,a_2a_3^{-1}\rangle|$ disjoint cycles of the $K_A(g)$ components and $\kappa_B(t)=|\mathcal{M}/\langle t,b_2b_3^{-1}\rangle|$ disjoint cycles of the $K_B(g)$ components. For the circuit to be the same after shift $t$, all variables in the components belonging to the same cycle must be fixed together (perhaps ``super-component" is a better term in this context than cycle), so there are $2^{\kappa_A(t)+\kappa_B(t)}$ schedules fixed by $t$. Burnside's lemma says the number of shift-equivalence classes of circuits equals the average number of invariant circuits.
\begin{align}\label{eq:shift-equivalence_classes_of_memory_circuits}
\frac{1}{|\mathcal{M}|}\sum_{t\in\mathcal{M}}2^{|\mathcal{M}/\langle t,a_2a_3^{-1}\rangle|+|\mathcal{M}/\langle t,b_2b_3^{-1}\rangle|}.
\end{align}
These counts are tabulated in \cref{tab:schedule_count} for the BB codes simulated in this paper. 

Similarly, it's possible to also count circuits equivalent modulo shifts {\it and} ZX-duality, which roughly halves the equivalence class count compared to Eq.~\eqref{eq:shift-equivalence_classes_of_memory_circuits}.

Finally, we remark that the standard Shaw-Terhal schedules from Ref.~\cite{shaw2025lowering} are completely translationally invariant ones. Demanding translation invariance ties all variables in all $K_A(g)$ components together into one large $K_A$ super-component and, likewise, all the $K_B(g)$ into one large $K_B$ super-component. The result is just $2^2=4$ schedules. Another way of viewing these four options is in the two bits of freedom allowed in swapping (relabeling) $a_2\leftrightarrow a_3$ and $b_2\leftrightarrow b_3$ when following the Shaw-Terhal scheduling recipe.

\subsection{Circuit distance certification}\label{app:tropidist}
\begin{table*}[t]
\setlength{\tabcolsep}{8pt}
  \centering
  \small
  \begin{tabular}{@{}llccc@{}}
    \toprule
    circuit & sweeps & $X$ sector & $Z$ sector & distance \\
    \midrule
    \multicolumn{5}{@{}l}{\emph{Dissections}} \\
    $\overline{X}_0$ aux-free, 3 stages                   & 6       & $\geq 12$ & 8          & 8 \\
    $\overline{X}_0$ aux-free, 4 stages                   & 3, 4    & $\geq 12$ & 10         & 10 \\
    $\overline{X}_0$ invasive, 5 stages                   & 3       & $\geq 12$ & 9          & 9 \\
    $\overline{X}_0$ with auxiliary                       & 3, 4    & $\geq 12$ & 10         & 10 \\
    $\overline{X}_2$ with auxiliary                       & 3, 4    & $\geq 12$ & 11         & 11 \\
    $\overline{X}_0\overline{X}_1$                                   & 3, 4, 5 & $\geq 12$ & 8          & 8 \\
    $\overline{Z}_0\overline{Z}_1$                                   & 3, 4, 5 & 11        & $\geq 12$  & 11 \\
    $\overline{Y}_0$                                      & 3, 4, 5 & \multicolumn{2}{c}{$\geq 6$ (one model)} & $\geq 6$ \\
    $\overline{X}_0\overline{X}_0$ intermodule, 4 stages             & 3, 4    & $\geq 12$ & 9          & 9 \\
    \midrule
    \multicolumn{5}{@{}l}{\emph{Defective components} ($\overline{X}_0$ aux-free)} \\
    no defect, 4 stages$^\dagger$                        & 3       & $\geq 12$ & 9          & 9 \\
    defective qubit on the logical, 5 stages        & 3       & $\geq 12$ & 7          & 7 \\
    defective qubit on the logical, 4 stages  & 3       & $\geq 12$ & 7          & 7 \\
    defective qubit off the logical, 4 stages       & 3       & $\geq 12$ & 9          & 9 \\
    defective coupler on the logical, 4 stages      & 3       & $\geq 12$ & 8          & 8 \\
    defective coupler off the logical, 4 stages     & 3       & $\geq 12$ & 8          & 8 \\
    \bottomrule
  \end{tabular}
  \caption{Circuit distance of the two-gross circuits as simulated in \cref{sec:simulations}: padded, with the observables of
    the measured logical. Each sector's distance is the weight of the lightest undetected fault set
    that flips an observable of that sector; the circuit distance is the smaller of the two. A value
    $\geq 12$ means that no lighter logical exists. The other values are exact: a fault set of that
    weight was found and checked. Changing the number of sweeps to the values indicated never changed a distance. The
    $\overline{X}_0$, $\overline{X}_2$ and $\overline{X}_0\overline{X}_0$ intermodule rows hold for both schedule versions where two exist. For
    $\overline{Y}_0$ the search over the whole model stopped at its 24-hour limit with a lower bound of 6.  $^\dagger$This circuit is nominally identical to the ``$\overline{X}_0$ aux-free, 4 stages'' circuit in the first part of the table, albeit with slightly different ILP settings and solved schedules (see \cref{sec:defects}).}
  \label{tab:circuit-distances}
\end{table*}

\begin{table*}[t]
\setlength{\tabcolsep}{8pt}
\centering
\begin{tabular}{l c rrrr r@{\,}l || r@{\,}l}
\toprule
 & & \multicolumn{6}{c||}{circuit logicals} & \multicolumn{2}{c}{spacelike} \\
circuit & bases & $w=8$ & $9$ & $10$ & $11$ & \multicolumn{2}{c||}{$12$} & \multicolumn{2}{c}{$12$} \\
\midrule
memory                   & X (Z) & 0 (0) & 0 (0)   & 0 (0)      & 0 (0)         & 18,480      & (18,480)  & $\ge960$ & (960) \\
$\overline{X}_0$          & Z (X) & 0 (0) & 0 (0)   & 9 (0)      & 4,115 (0)     & 522,260     & (102,503) & $\ge2$   & (16)  \\
$\overline{X}_2$          & Z (X) & 0 (0) & 0 (0)   & 0 (0)      & 0 (0)         & 181,589     & (75,774)  & $\ge656$ & (780) \\
$\overline{X}_0\overline{X}_1$      & Z (X) & 1 (0) & 463 (0) & 35,325 (0) & 1,739,165 (0) & 164,201,891 & (135)     & $\ge2$   & (42)  \\
$\overline{Z}_0\overline{Z}_1$      & X (Z) & 0 (0) & 0 (0)   & 0 (0)      & 11 (0)        & 74,138,270  & (7,688)   & $\ge0$   & (64)  \\
$\overline{Y}_0$          & XZ    & 0     & --      & --         & --            & \multicolumn{2}{c||}{--} & $\ge2$   & (0)   \\
$\overline{X}_0$ invasive & Z (X) & 0 (0) & 16 (0)  & 1,280 (0)  & 55,871 (0)    & 1,887,051   & (2,537)   & $\ge198$ & (594) \\
\bottomrule
\end{tabular}
\caption{Number of irreducible logicals of weight $w$ calculated for $t_{\mathrm{surg}}=1$ sweep that flip a memory observable. 
For $\overline{Y}_0$ (not CSS) only $d \ge 9$ is verified.
Spacelike logicals of weight 12 are lower bounds calculated from the propagation of weight-18 and weight-20 mid-cycle logicals (there are none below weight 12).
}
\label{tab:logical-counts}
\end{table*}

\begin{table*}[t]
\setlength{\tabcolsep}{8pt}
\centering
\begin{tabular}{l ccc c}
\toprule
circuit & $B_4(p = 10^{-3})$ & $B_5(p = 10^{-3})$ & $B_6(p = 10^{-3})$ & $P_L^{\leq 12} (p = 10^{-3})$ \\
\midrule
memory                   & 0 & 0 & $6.1\times10^{-14}$ & $\le 6.1\times10^{-14}$ \\
$\overline{X}_0$          & 0 & $5.0\times10^{-12}$ & $1.9\times10^{-11}$ & $\le 2.4\times10^{-11}$ \\
$\overline{X}_2$          & 0 & 0 & $3.9\times10^{-12}$ & $\le 3.9\times10^{-12}$ \\
$\overline{X}_0\overline{X}_1$      & $8.9\times10^{-11}$ & $2.4\times10^{-9}$ & $\le 9.7\times10^{-9\,*}$ & $\le 1.2\times10^{-8\,*}$ \\
$\overline{Z}_0\overline{Z}_1$      & 0 & 0 & $\le 9.3\times10^{-10\,*}$ & $\le 9.3\times10^{-10\,*}$ \\
$\overline{Y}_0$          & 0 & -- & -- & -- \\
$\overline{X}_0$ invasive & 0 & $7.5\times10^{-12}$ & $1.6\times10^{-11}$ & $\le 2.4\times10^{-11}$ \\
\bottomrule
\end{tabular}
\caption{Contributions $B_t$ of the logicals of \cref{tab:logical-counts}
(weights $2t-1$ or $2t$) to the logical error rate of the deformed code (1 sweep) at $p = 10^{-3}$, and the bound
$P_L^{\leq 12}$, for a minimum-weight decoder with ties counted
as failures, summed over both bases.
* Upper bound on $B_t$ as in Eq.~\eqref{eq:Bt_sector_bound}.
}
\label{tab:logical-bounds}
\end{table*}

\begin{table*}[t]
\setlength{\tabcolsep}{8pt}
\centering
\begin{tabular}{l c rrr r@{\,}l}
\toprule
 & & \multicolumn{5}{c}{circuit logicals} \\
circuit & bases & $w=8$ & $9$ & $10$ & \multicolumn{2}{c}{$11$} \\
\midrule
$\overline{X}_0$                     & Z (X) & 0 (0) & 0 (0)     & 13.7 (0)     & 8,624.3     & (0) \\
$\overline{X}_2$                     & Z (X) & 0 (0) & 0 (0)     & 0 (0)        & {\bf 106.7}       & (0) \\
$\overline{X}_0\overline{X}_1$      & Z (X) & 1 (0) & 464.3 (0) & 37,594.3 (0) & 2,003,007.7 & (0) \\
$\overline{Z}_0\overline{Z}_1$      & X (Z) & 0 (0) & 0 (0)     & 0 (0)        & 18.3        & (0) \\
$\overline{X}_0$ invasive            & Z (X) & 0 (0) & 16 (0)    & 1,301.3 (0)  & 58,930.3    & (0) \\
\bottomrule
\end{tabular}
\caption{Number of irreducible logicals of weight $w$ per sweep (over $t_{\mathrm{surg}}=3$ sweeps) that flip a memory observable. All weights
$w \le 11$ were searched exhaustively.}
\label{tab:logical-counts-3sweep}
\end{table*}

Shortly before publishing our manuscript, Ref.~\cite{cheng2026certifying} released a tool (\texttt{tropidist}) which efficiently certifies circuit distances. \texttt{tropidist} finds lower bounds by exhaustively searching for low-weight logicals in a reduced problem in which all undetectable logical errors correspond to logical errors of the same weight in the original problem. However, they may be detectable in the latter. If a low-weight solution in the reduced problem is found, \texttt{tropidist} enumerates all possible circuit logicals that map onto this reduced logical (a process they call lifting), to see if there is indeed an undetectable circuit logical of that weight. If such a logical is found, the process terminates. Otherwise the lower bound can be raised after all logicals are lifted or an upper bound of the same weight is found.

In this work we used \texttt{tropidist} in two ways. First, we obtained the certified circuit distances for most of our circuits in \cref{tab:circuit-distances}, and then we enumerated the low-weight logicals of the circuits for the Clifford-complete construction to bound their contribution at $p=10^{-3}$ circuit level noise. The latter process is described below.

We write the logical error rate per shot as a power series in the physical error rate as
\begin{equation}
  P_L = \sum_{t} a_t\, p^{t}.
\end{equation}
A logical is a set $Q$ of mechanisms with zero syndrome that flips an observable. Let us assume a minimum-weight decoder, with ties counted as failures. 
Every failure of this decoder contains at least $\lceil w/2\rceil$ mechanisms of some irreducible logical of weight $w$ that flips the observable. In particular, the logicals of weight $2t-1$ and $2t$ witness failures at order $p^t$. For each order $t$, let $\mathcal{W}_t$ contain all distinct $t$-element subsets of the enumerated irreducible logicals of weight $2t-1$ and $2t$ that contain no such subset of a lower order.

The probability of an error set $S$ is $\prod_{j \in S} p_j$ where $p_j(p) = c_j\, p + O(p^2)$ is the probability of the $j$th merged error mechanism. At different orders of $p$ the union bound gives
\begin{equation}
  P_L^{\leq w} \;\le\; \sum_{t \le \lceil w/2 \rceil} B_t ,
  \qquad
  B_t(p) = \sum_{S \in \mathcal{W}_t} \; \prod_{j \in S} p_j(p),
\end{equation}
where $P_L^{\leq w}$ is the probability of a failure witnessed by an enumerated logical of
weight at most $w$.

When there are too many subsets to make distinct, they are distinguished only
within each group of logicals with the same sector image $O$, and the groups are added:
\begin{equation}
  B_{t} \;\le\; \sum_{O} \; \sum_{S \in \mathcal{W}_{t}(O)} \; \prod_{j \in S} p_j ,
  \label{eq:Bt_sector_bound}
\end{equation}
where $\mathcal{W}_t(O)$ are the distinct $t$-subsets of the lifts of $O$, again without those
containing a lower-weight witness. A set shared by several groups is overcounted.

The X and Z observables are decoded separately, so the bound for the circuit is the sum of the two
bases,
\begin{equation}
  P_L^{\leq w} \;\le\; \sum_{t \le \lceil w/2\rceil} \bigl( B_t^{X} + B_t^{Z} \bigr).
\end{equation}

We show the number of low-weight logicals in a single sweep of the deformed code (with no timelike observable) in \cref{tab:logical-counts}. Comparing these values to the number of spacelike logicals, obtained by propagating all the weight-18 and weight-20 logical representatives of the two-gross code (which was controlled in the ILP except for $\overline{X}_2$ and the $\overline{X}_0$ invasive), we see very little correlation between the number of spacelike and circuit logicals. 

The contribution of these low-weight circuit logicals ($w\leq12$) to the logical error rate (multiplied by the number of sweeps) is at least an order of magnitude and often several orders of magnitude below the observed logical error rates, see \cref{tab:logical-bounds}. This indicates that the logical error rate is not limited by the circuit distance of the deformed code at $p=10^{-3}$. The orders of magnitude gap in logical performance can therefore be attributed to higher-weight errors, the decoder performance, and timelike logical errors.

We also note that there are circuit logicals that span across multiple sweeps and therefore are missed by \cref{tab:logical-counts,tab:logical-bounds}. E.g., the same analysis with 3 sweeps for $\overline{X}_2$ finds $320$ $Z$-type circuit logicals of weight 11, in line with the certified circuit distance in \cref{tab:circuit-distances}. The 3-sweep logical counts are summarized in \cref{tab:logical-counts-3sweep}. The contribution of these additional $w<12$ logicals is negligible at $p=10^{-3}$.

\subsection{Scheduling around defective components}\label{app:defects}
\begin{figure*}
  \centering
  \includegraphics[width=0.9\textwidth]{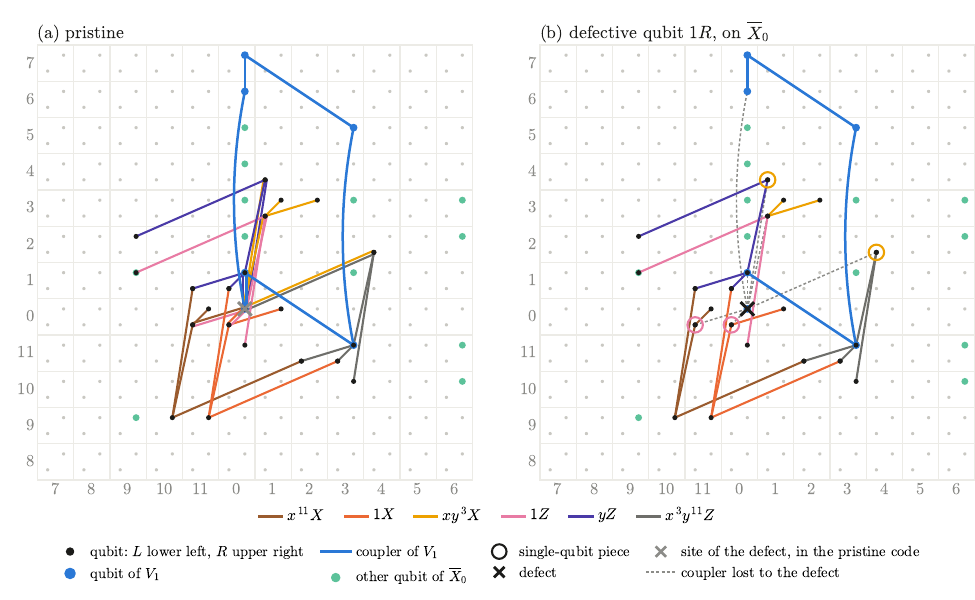}
  \caption{Defective qubit $\qb{R}{1}$, on $\overline{X}_0$. We show (a) the checks which involve it in the pristine (defect-free) situation and (b) the affect of the defect on those checks, drawn on a representation of the mid-cycle two-gross code on the $12\times12$ torus with $L$ ($R$) qubits in the lower-left (upper-right) of each unit cell. 
  }
  \label{fig:defect-qubit-on}
\end{figure*}

\begin{figure*}
  \centering
  \includegraphics[width=0.9\textwidth]{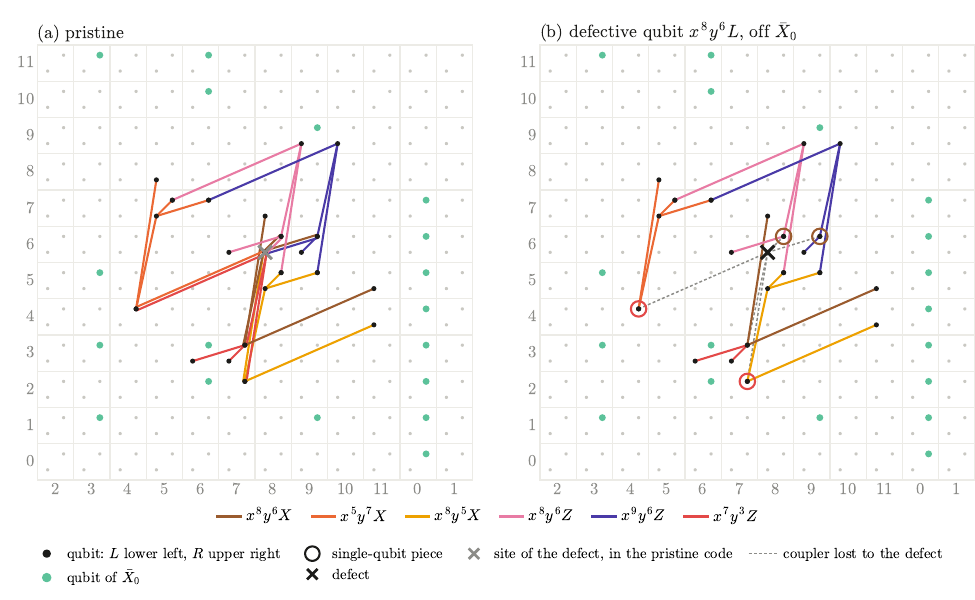}
  \caption{Defective qubit $\qb{L}{x^8y^6}$, off $\overline{X}_0$, drawn as in \cref{fig:defect-qubit-on}. The defect splits $\ck{X}{x^8y^6}$ and $\ck{Z}{x^7y^3}$ in three and shrinks four checks.}
  \label{fig:defect-qubit-off}
\end{figure*}

\begin{figure*}
  \centering
  \includegraphics[width=0.9\textwidth]{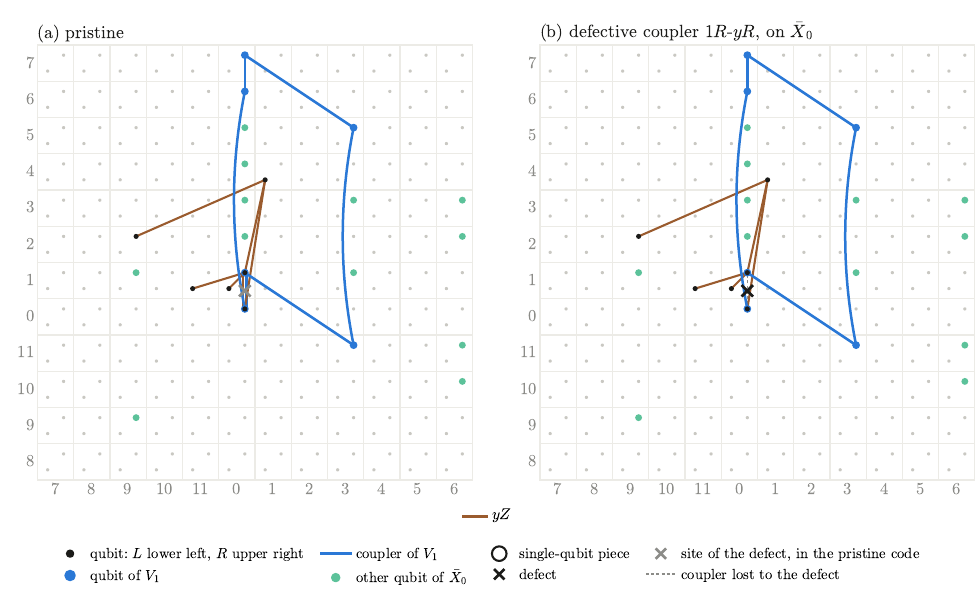}
  \caption{Defective coupler $\qb{R}{1}$-$\qb{R}{y}$ of the section $V_1$, on $\overline{X}_0$, drawn as in \cref{fig:defect-qubit-on}. Every check stays connected, and the scheduling problem is nearly identical to the pristine case, though with one less coupler to facilitate contractions; hence, this is a very benign type of defect for a given dissection.}
  \label{fig:defect-coupler-on}
\end{figure*}

\begin{figure*}
  \centering
  \includegraphics[width=0.9\textwidth]{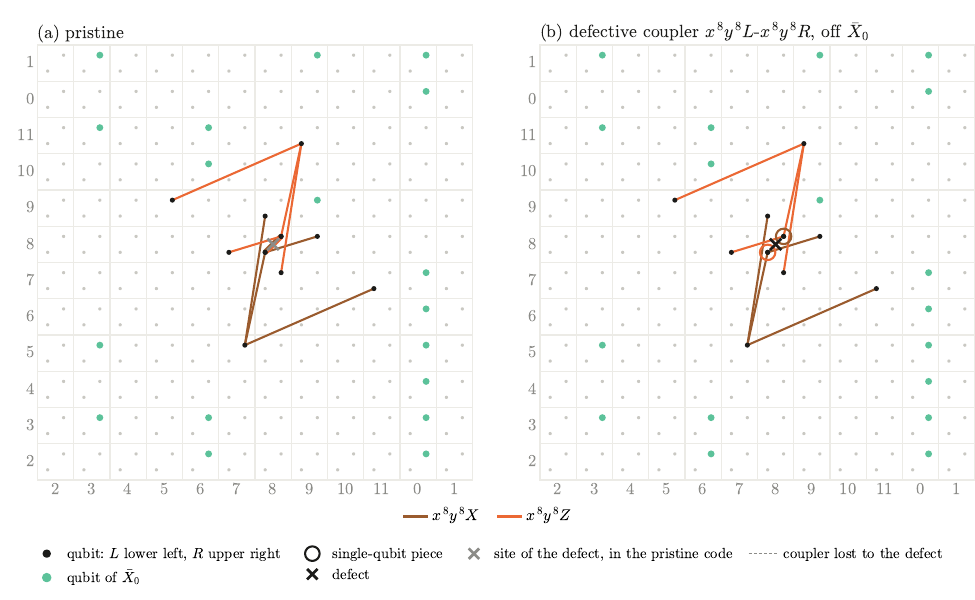}
  \caption{Defective coupler $\qb{L}{x^8y^8}$-$\qb{R}{x^8y^8}$, off $\overline{X}_0$, drawn as in \cref{fig:defect-qubit-on}. The defect splits $\ck{X}{x^8y^8}$ and $\ck{Z}{x^8y^8}$ in two.}
  \label{fig:defect-coupler-off}
\end{figure*}

\begin{figure*}
  \centering
  \includegraphics[width=\textwidth]{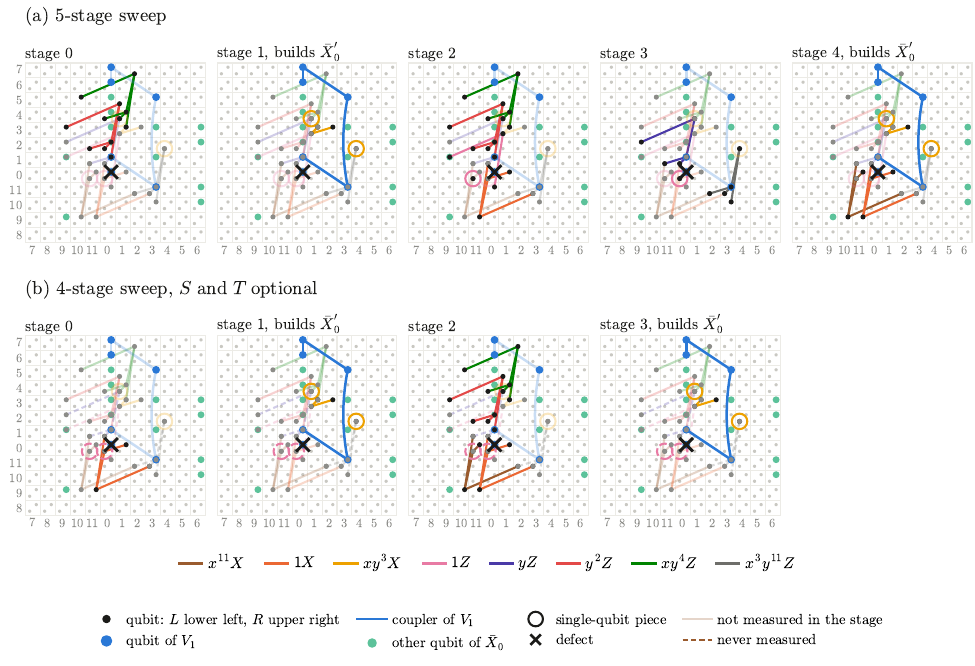}
  \caption{Defective qubit $\qb{R}{1}$, shown stage by stage, for (a)~the 5-stage sweep and (b)~the 4-stage sweep with $S$ and $T$ optional (and ultimately not measured in the final circuit). The torus is drawn as in \cref{fig:defect-qubit-on}(b), with the same colors, and adds the constituents $\ck{Z}{y^2}$ and $\ck{Z}{xy^4}$ of $S$ away from the defect. A check measured in the stage is drawn in full color, with the other checks pale; checks never measured by the sweep (allowed by redundancy considerations, see \cref{sec:defects}) are dashed. The section $V_1$ and the pieces of $\ck{X}{xy^3}$ [which contribute to $\overline{X}_0'$, see Eq.~\eqref{eqn:X0prime}] are measured in the two build-up stages of $\overline{X}_0'$.}
  \label{fig:defective-qubit-on-logical}
\end{figure*}

In this appendix, we present further details of the defective-components-avoiding circuits simulated in \cref{sec:defects} for the auxiliary-free $\overline{X}_0$ dissection. In \cref{fig:defect-qubit-on,fig:defect-qubit-off,fig:defect-coupler-on,fig:defect-coupler-off} we show the checks in the vicinity of the defects for the circuits simulated in \cref{fig:defects_data}, and in \cref{fig:defective-qubit-on-logical}, we show details of both the 5- and 4-stage schedules for the case when there is a defective qubit on one of the section checks of the measured logical $\overline{X}_0$.

As this last case is perhaps the most interesting and difficult to mitigate, we now describe its circuit constructions in some detail. We take qubit $\qb{R}{1}$---part of section check $V_1$---to be defective. We first move the logical representative off of $\qb{R}{1}$ and measure the following weight-22 representative:
\begin{align}
  \overline{X}_0' &= \overline{X}_0 \cdot (\ck{X}{xy^3}) \label{eqn:X0prime} \\
  &= V_1 V_2 V_3\cdot (\pc{X}{xy^3}{0})\cdot (\pc{X}{xy^3}{1})\cdot (\pc{X}{xy^3}{2}), \nonumber
\end{align}
where the last three factors are the ``pieces'' of $\ck{X}{xy^3}$\footnote{We denote ``piece'' $p$ of a broken check as \texttt{check}.$p$, where \texttt{check} is the parent (pristine) check name.}. The two factors $X$ on $\qb{R}{1}$ cancel, $V_1$ is shrunk to five qubits, and $\ck{X}{xy^3}$, which had $\qb{R}{1}$ as a ``hub'', splits into $\pc{X}{xy^3}{0}$ on $\{\qb{L}{xy^3}, \qb{R}{xy^3}, \qb{R}{x^2y^3}\}$, $\pc{X}{xy^3}{1}$ on $\qb{L}{xy^4}$ and $\pc{X}{xy^3}{2}$ on $\qb{L}{x^4y^2}$. There are three memory $X$ checks which contain $\qb{R}{1}$, but only $\ck{X}{xy^3}$ gives a product that commutes with every piece of the split check $\ck{Z}{1}$. (See \cref{fig:defect-qubit-on} for a pictorial representation of the situation.)

As derived per the procedure described in \cref{sec:defects}, the stabilizer generators of the deformed code with the defect are overcomplete: they satisfy 12 independent relations, as many as the pristine deformed code, and all stabilizer generators can (but do not necessarily need to) be used to form a build-up and help correct errors. Among the superchecks carrying these relations, four mix the two \emph{Shaw-Terhal types} with respect to the $y$ homomorphism we use for these circuits (the parity of $y$ in the checks' labels, which indicates in which of its two stages the morphing circuit contracts a memory check, see \cref{sec:background:morphing}; we say that a piece of a broken check has the same type as that of the pristine check it came from):
\begin{align}
  S &= \pc{Z}{1}{0}\cdot \pc{Z}{1}{1}\cdot \pc{Z}{1}{2}\cdot \ck{Z}{y}\cdot \ck{Z}{y^2}\cdot \ck{Z}{xy^4}, \\
  T &= \ck{Z}{y}\cdot \ck{Z}{xy^4}\cdot \ck{Z}{x^3y^{11}}\cdot \ck{Z}{x^4y^2}, \\
  U &= \ck{X}{x^8y}\cdot \ck{X}{x^{11}}\cdot \pc{X}{xy^3}{0}\cdot \pc{X}{xy^3}{1}\cdot \pc{X}{xy^3}{2}, \\
  W &= \ck{X}{x^9y}\cdot \ck{X}{1}\cdot \pc{X}{xy^3}{0}\cdot \pc{X}{xy^3}{1}\cdot \pc{X}{xy^3}{2}.
\end{align}
If we want to measure all stabilizer generators, including all four of these mixed-type redundant ones, the fully timelike-distance-protected 4-stage sweep ILP is infeasible, for the following independent reasons:
\begin{itemize}
  \item Two constituents of $S$, $\ck{Z}{y}$ and $\ck{Z}{y^2}$, anticommute with the shrunk section $V_1$, so neither can be measured in a stage with $V_1$. In a 4-stage sweep, $V_1$ is measured in, say, stages 1 and 3, which leaves stages 0 and 2 for $\ck{Z}{y}$ and $\ck{Z}{y^2}$. These constituents also cannot share a stage, which is basically dictated by their difference in Shaw-Terhal type for the $y$ homomorphism. With $\qb{R}{1}$ removed, the local connectivity graph of $\ck{Z}{y}$ is a tree in which three of its four couplers meet at $\qb{R}{y}$. A 3-step contraction uses each coupler once, and a qubit takes part in at most one gate per step, so $\qb{R}{y}$ is in a gate of $\ck{Z}{y}$'s circuit in every step. $\ck{Z}{y^2}$ also contains $\qb{R}{y}$, and its contraction needs a gate on it in some step, so any two circuits of the two checks act on $\qb{R}{y}$ with different gates in the same step, which the compatibility constraint \eqref{eqn:compat} forbids. So, one checks is measured in stage 0 and the other in stage 2. Whichever comes first, a measurement of $V_1$ falls between them, while the build-up of $S$ contains only one of the two: an odd number of measured constituents that anticommute with $V_1$, which constraint \eqref{eqn:no_kickout} forbids.
  \item A 4-stage sweep also cannot ``protect'' $\overline{X}_0'$ between its two build-ups, say in stages 1 and 3, in the sense described at the end of \cref{sec:timedistance_ilp}. That constraint requires, in each of stages 0 and 2, every qubit of $\overline{X}_0'$ to be acted on with $X$ by a measured check that is not one of its constituents, so that a $Z$ error on it between the build-ups is detected.
  In this particular case, the solver finds no 4-stage schedule that protects $\qb{L}{xy^4}$ in stage 0 and $\qb{L}{x^4y^2}$ in stage 2, even without constraint \eqref{eqn:no_kickout}.\end{itemize}

A 5-stage sweep with the build-ups of $\overline{X}_0'$ in stages 1 and 4 removes both obstructions. It leaves the two stages 2 and 3 for $S$'s constituents between the measurements of $V_1$. Between consecutive build-ups, in stages 2 and 3 and in stage 0 across the sweep boundary, every qubit of $\overline{X}_0'$ is acted on with $X$ by a measured check that is not one of its constituents. Everything else goes through unscathed.

We can however obtain a 4-stage circuit as follows (similar considerations are discussed in a more general context in \cref{app:ilp:superchecks}). Since $S$, $T$, $U$ and $W$ are not needed to generate the stabilizer group (due to redundancy), a schedule may in principle leave some of them unbuilt. In our ILP formulation for this case, we make the two $Z$-type redundant mixed-type superchecks, $S$ and $T$, \emph{optional}, required zero times per sweep. A check then needs measuring only as often as the largest requirement among the stabilizer generators that contain it; hence, a check that is present in only optional stabilizers may go unmeasured. We keep the two $X$-type operators, $U$ and $W$, required: they are the only stabilizer generators besides $\overline{X}_0'$ that contain the pieces of $\ck{X}{xy^3}$, and without their associated detectors two faults on $\qb{L}{xy^3}$, one per build-up of $\overline{X}_0'$, flipping a logical measurement observable undetected. Furthermore, we take timelike-distance-protection ``coverage'' in the sense of \cref{sec:timedistance_ilp} to become a soft constraint. Specifically, our formulation asks, in each of stages 0 and 2, that every one of the 22 qubits of $\overline{X}_0'$ be acted on with $X$ by a measured check that is not one of its constituents, 44 requirements in all. We first maximize how many hold, which gives 43 of 44 (all but $\qb{L}{xy^3}$ in stage 0). We then impose those 43 as hard constraints and maximize the number of detectors. The optimal schedule builds neither $S$ nor $T$ (we already know that measuring $S$ is obstructed at four stages, but formulating the ILP as such with certain stabilizers as optional is natural). This leaves $\pc{Z}{1}{0}$, $\pc{Z}{1}{1}$, $\pc{Z}{1}{2}$, $\ck{Z}{y}$ and $\ck{Z}{x^3y^{11}}$ unmeasured, the checks that only $S$ and $T$ contain. \Cref{fig:defective-qubit-on-logical} compares the two schedules we have described above around the defect in question.

In our strategy here, we choose by hand which stabilizers to take as optional, guided by their Shaw-Terhal type. Specifically, running the greedy deformed code derivation described above but with homogeneous (same-type) products first, and admitting a mixed supercheck only when the group cannot be spanned without it, gives a basis of the same group without any of the four mixed superchecks $S$, $T$, $U$ and $W$, so these are the candidates we choose. Of them we take $S$ and $T$ as optional and keep the two mixed $X$-type superchecks $U$ and $W$ to be required, for the reason stated above. We actually use the purely homogeneous basis for the memory padding of this 4-stage circuit in our simulations: the damaged memory code then fits a 2-stage sweep again, one type per stage, whereas the plain greedy basis (without consideration of Shaw-Terhal type) needs three stages (similar to Ref.~\cite{wolanski2025automated}). Note that for the memory padding of the other defect circuits we consider, we used the plain greedy basis: two stages for the pristine code and the defective coupler on $\overline{X}_0$ (whose memory code is pristine---the defective coupler is one of the extra couplers added for the section measurements) and three stages for the remaining three.

Neither obstruction to a 4-stage solution arises for the other three single-defect configurations: since they don't remove a qubit of a section, they deform neither $\overline{X}_0$ nor the set of checks that anticommute with the sections (the nine pristine $Z$ checks that meet two sections), and the seven $Z$ superchecks over those checks stay the same as the pristine ones (whose constituents fit in a single stage). On the other hand, removing $\qb{R}{1}$ leaves $\ck{Z}{y}$ and $\ck{Z}{x^3y^{11}}$ sharing one qubit with $V_1$ instead of two, which is what brings in $S$ and $T$.

\subsection{Decoder parameters and statistics}\label{app:decoder}
\begin{figure*}
\begin{minipage}[t]{\columnwidth}
\vspace{0pt}

\setlength{\tabcolsep}{4pt}
\newcommand{\unknownp}{\textcolor{pink}{?}}
\begin{tabular}{@{}lcccrr@{}}
\toprule
Circuit & Stages & Sweeps & $p$ & $\gamma_{\min}$ & $\gamma_{\max}$ \\
\midrule
\multicolumn{6}{@{}l}{\textit{Memory}} \\
one-gross & 2 & 3 & 4 & $-0.136$ & $0.489$ \\
two-gross & 2 & 6 & 5 & $-0.076$ & $0.655$ \\
three-gross$^\dagger$ & 2 & 9 & 5 & $-0.044$ & $0.658$ \\
\midrule
\multicolumn{6}{@{}l}{\textit{$\overline{X}_0$ dissection, aux-free}} \\
one-gross & 3 & 3 & 2 & $-0.139$ & $0.478$ \\
two-gross & 3 & 6 & 3 & $-0.077$ & $0.637$ \\
three-gross & 3 & 9 & 3 & $-0.059$ & $0.677$ \\
\midrule
\multicolumn{6}{@{}l}{\textit{Two-gross $\overline{X}_0$ constructions}} \\
aux-free & 4 & 3, 4 & 2 & $-0.080$ & $0.632$ \\
with auxiliaries & 4 & 3, 4 & 2 & $-0.078$ & $0.614$ \\
invasive & 5 & 3 & 3 & $-0.063$ & $0.648$ \\
\midrule
\multicolumn{6}{@{}l}{\textit{Two-gross $\overline{X}_0$, aux-free, one defect}} \\
no defect & 4 & 3 & -- & $-0.077$ & $0.637$ \\
defective qubit on $\overline{X}_0$ & 5 & 3 & -- & $-0.077$ & $0.637$ \\
defective qubit on $\overline{X}_0$ & 4 & 3 & -- & $-0.077$ & $0.637$ \\
defective qubit elsewhere & 4 & 3 & -- & $-0.077$ & $0.637$ \\
defective coupler on $\overline{X}_0$ & 4 & 3 & -- & $-0.077$ & $0.637$ \\
defective coupler elsewhere & 4 & 3 & -- & $-0.077$ & $0.637$ \\
\midrule
\multicolumn{6}{@{}l}{\textit{Two-gross measurements, with auxiliaries}} \\
$\overline{X}_0$ & 4 & 4 & 2 & $-0.078$ & $0.614$ \\
$\overline{X}_2$ & 4 & 4 & 2.2 & $-0.065$ & $0.603$ \\
$\overline{Y}_0$ & 4 & 4 & 2 & $-0.062$ & $0.631$ \\
$\overline{X}_0 \overline{X}_1$ & 4 & 4 & 2 & $-0.039$ & $0.513$ \\
$\overline{Z}_0 \overline{Z}_1$ & 4 & 4 & 2 & $-0.064$ & $0.600$ \\
$\overline{X}_0 \otimes \overline{X}_0$ & 4 & 4 & 2.2 & $-0.050$ & $0.590$ \\
\bottomrule

\end{tabular}
\captionof{table}{Relay-BP parameters of every circuit in the figures. Every decode ran 80 initial BP
iterations with memory strength $\gamma_0 = 0.1$, followed by up to 1200 legs with 60 iterations
each, until 20 converged solutions were found; each leg draws its memory strengths uniformly
from $[\gamma_{\min}, \gamma_{\max}]$. The column $p$ gives the physical error rate, in units of
$10^{-3}$, at which the interval was optimized: by a scan as in \cref{fig:relay}, or, for the
two-gross aux-free and with-auxiliaries $\overline{X}_0$, $\overline{Y}_0$ and $\overline{X}_0 \overline{X}_1$, by a
search over a $31\times31$ grid of intervals with up to $10^5$ shots per point. The defect
circuits use the interval of the two-gross $\overline{X}_0$ dissection, without an optimization of
their own (--). The two three-gross intervals were checked afterwards by
scans at $p = 5.5\times10^{-3}$ (memory) and $3.25\times10^{-3}$ (dissection), whose optima,
$(-0.053, 0.667)$ and $(-0.053, 0.655)$, lie within one standard error of them. Where two sweep
counts are listed, both circuits use the same parameters; $\overline{X}_0 \otimes \overline{X}_0$ measures
$\overline{X}_0$ on each of two modules.
$^\dagger$Its failed shots were decoded again with up to 4802 legs, everything else unchanged.}
\label{tab:relay_params}

\end{minipage}\hfill
\begin{minipage}[t]{0.95\columnwidth}
\vspace{0pt}
    \centering
    \includegraphics[width=\linewidth]{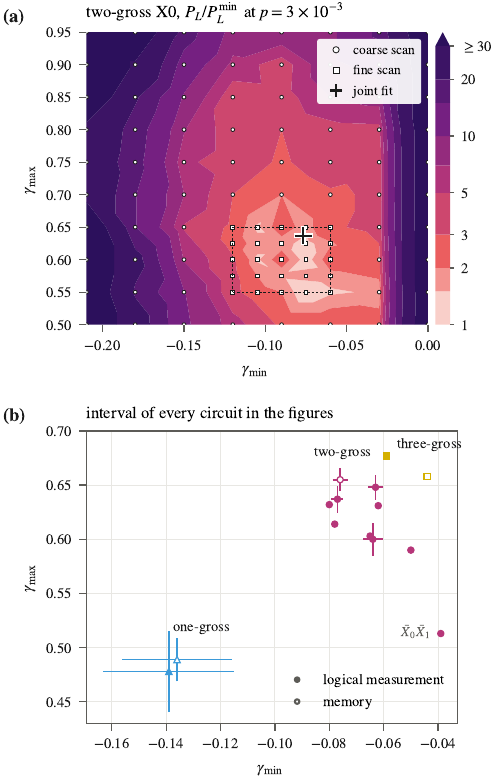}
    \caption{Choosing the interval $[\gamma_{\min}, \gamma_{\max}]$ from which each Relay-BP leg
    draws its memory strengths.
    (a)~Scan for the two-gross $\overline{X}_0$ dissection (aux-free, 3 stages, 6 sweeps) at
    $p = 3\times10^{-3}$, colored by $P_L$ relative to the lowest measured value. Every point
    decodes the same shots with a lighter decoder (300 legs, stopping at 5 converged solutions).
    An $8\times10$ coarse grid (circles) locates the minimum, with points more than 3 standard
    deviations worse than the best stopped early (250 to 2000 shots per point); a $5\times5$ fine
    grid around it (squares, dashed box, 3000 to 4000 shots per point) refines it. A paraboloid
    fitted to both grids gives the optimum (cross, with its standard errors)
    $(-0.077, 0.637)$.
    (b)~The interval of every circuit in the figures (\cref{tab:relay_params}) by code; hollow
    marks are memory circuits. Error bars are the standard errors of the scan fit where the
    interval comes from one of these scans; the other intervals come from the grid search or have
    no recorded optimization (\cref{tab:relay_params}).}
    \label{fig:relay}
\end{minipage}
\end{figure*}

\begin{figure*}
\begin{minipage}[t]{\columnwidth}
\vspace{0pt}

    \centering
    \includegraphics[width=\linewidth]{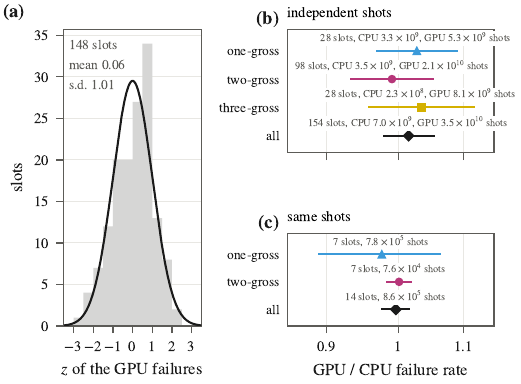}
    
\caption{CPU and GPU Relay-BP decoding agree. A slot is one circuit at one $p$.
(a)~For each slot with at least 10 failures, the deviation of the GPU failure count from its
expectation under equal failure rates, in standard deviations, against a standard normal.
(b)~GPU/CPU failure-rate ratio with 95\% confidence interval, pooled over slots, where CPU and
GPU decoded different shots.
(c)~The same, on shots decoded by both; sharing the shots makes the interval narrower with far
fewer shots.
All intervals contain 1: on the same shots, the GPU failure rate lies within $-2.3\%$ and
$+1.5\%$ of the CPU's (95\% confidence).}
    \label{fig:gpu-vs-cpu}

\end{minipage}\hfill
\begin{minipage}[t]{\columnwidth}
\vspace{0pt}

    \centering
    \includegraphics[width=\linewidth]{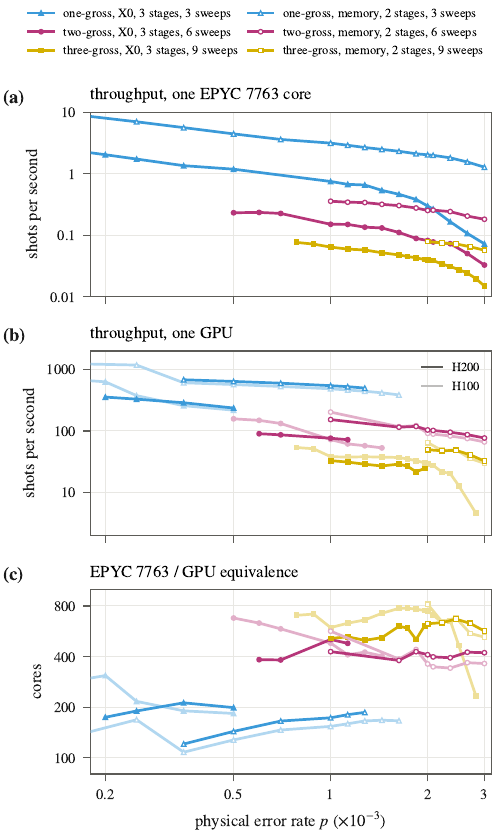}
    \caption{Throughput of the CPU and GPU Relay-BP implementations on the memory and
    $\overline{X}_0$ dissection circuits of the three codes, with the parameters of
    \cref{tab:relay_params}; shots per second include sampling them.
    (a)~One AMD EPYC 7763 core running the CPU decoder single-threaded.
    (b)~One GPU running the GPU decoder, NVIDIA H200 (dark) and H100 (light), over whole
    batches of shots (throughput, not the latency of one decode).
    (c)~The number of EPYC 7763 cores one GPU matches, (b) over (a): about 108–308 on the
    one-gross circuits and 234–818 on the two- and three-gross circuits.
    Every point averages at least 20 batches.}
    \label{fig:decoder-throughput}

\end{minipage}
\end{figure*}

The decoder used for simulations is the Relay-BP decoder \cite{mullerImprovedBeliefPropagation2025} whose parameters benefit from optimization for each decoding problem. We display the parameters for each circuit used in \cref{tab:relay_params} and display on \cref{fig:relay}. We used two implementations of Relay-BP for this paper, the Rust-based CPU-decoder\footnote{\url{https://github.com/trmue/relay}} and the Triton library \cite{tillet2019triton}-based, recently released Pelagos decoder \cite{pelagos2026} for high-throughput GPU decoding \footnote{\url{https://github.com/quantum-supercomputing/pelagos}}. We found that the two decoder implementations are statistically indistinguishable (see \cref{fig:gpu-vs-cpu}). However, the GPU throughput is significantly larger compared to CPUs, up to a factor $\approx 820\times$, and we observe the speedup to be larger for the higher distance circuits.   \cref{fig:decoder-throughput}.

\begin{figure*}
    \centering
    \includegraphics[width=.88\linewidth]{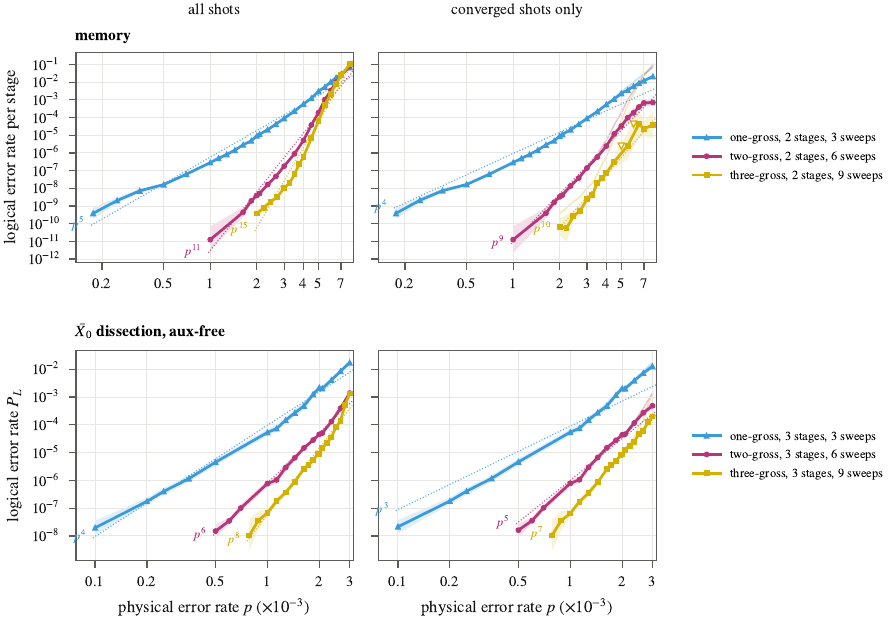}
    \caption{The contribution of non-converged decodes to the logical error rate curves. Each row
    repeats the curves of one simulation figure of the memory and the auxiliary-free $\overline{X}_0$ dissection. Left: $P_L$ over all shots, as in those
    figures, where every non-converged decode counts as a failure. Right: $P_L$ over the shots
    whose decode converged, with the all-shots curve faint behind. Where only part of a point's
    failed shots were recorded, the converged share of the recorded ones is applied to all its
    failures; open triangles are 95\% upper limits where no converged failure was seen. Dotted
    lines are guides $c\,p^n$, with $n$ the integer part of the fitted slope. Non-converged
    decodes dominate the failures at high $p$, so removing them lowers the curves most there and
    flattens them (e.g.\ two-gross memory from $p^{11}$ to $p^{9}$); towards low $p$ the gap
    narrows.}
    \label{fig:postselect}
\end{figure*}

The slope guides in \cref{fig:memory,fig:x0_aux_free_compare} are least-squares fits over the
whole sampled range of $p$, and for every circuit whose circuit distance $D$ we know they lie well
above $\lceil D/2 \rceil$, the exponent expected at small $p$. Two effects steepen them. The first
is that the number of faults in a shot grows with $p$, and with it the probability of fault
configurations that the decoder cannot correct. If each fault mechanism $i$ occurs independently
with probability $q_i \propto p$, then for a decoder held fixed the local slope of $P_L$ is
\begin{equation}
  \frac{\mathrm{d} \ln P_L}{\mathrm{d} \ln p}
  = \Big\langle \sum_i \frac{x_i - q_i}{1 - q_i} \Big\rangle_{\mathrm{fail}}
  \approx \langle w \rangle_{\mathrm{fail}} - \langle w \rangle ,
\end{equation}
where $x_i \in \{0, 1\}$ records whether mechanism $i$ occurred, $w = \sum_i x_i$ is the number of
faults in a shot, and $\langle \cdot \rangle$ and $\langle \cdot \rangle_{\mathrm{fail}}$ average
over all shots and over the failed ones. The slope thus counts how many more faults a failed shot
carries than a typical one. As $p \to 0$, the failures of a decoder that corrects every lighter
fault set come from the lightest logical fault sets, and $P_L$ is expected to scale as
$p^{\lceil D/2 \rceil}$. A slope well above $\lceil D/2 \rceil$ means that the failures come from
much heavier configurations: at these error rates we are far from this asymptotic regime. This
holds even for the one-gross circuits, whose slopes barely change when the non-converged shots are
removed. The second effect is that the decoder fails to converge more often as $p$ grows, which
adds failures that rise faster still. It dominates the three-gross memory, whose failures are
mostly non-converged at every sampled $p$, and the two-gross memory above
$p \approx 4\times10^{-3}$. \Cref{fig:postselect} separates the two effects by repeating the fits
over the converged shots only. The memory slopes drop from $p^{12}$ to $p^{9}$ (two-gross) and
from $p^{15}$ to $p^{10}$ (three-gross), and the dissection slopes, fitted up to
$p = 3\times10^{-3}$, change by at most one. The converged-only slopes of all three memory
circuits remain well above $\lceil D/2 \rceil$, so the first effect alone places these error
rates far from the asymptotic regime.

\end{document}